\documentclass[11pt,a4paper]{article}
\ifdefined\pdfinfoomitdate
  \pdftrailerid{}
\fi

\usepackage[utf8]{inputenc}

\usepackage{natbib}
\setcitestyle{authoryear,open={(},close={)},citesep={,}}

\usepackage{bibunits}
\defaultbibliographystyle{apalike}

\usepackage{amsmath,amssymb,amsthm,mathtools}
\usepackage{aliascnt}

\usepackage{mathrsfs}
\usepackage{dsfont}

\usepackage[dvipsnames]{xcolor}

\usepackage{graphicx}
\graphicspath{{figures/}}
\newcommand{\NullCalibrationFigure}{%
  \includegraphics[width=\linewidth]{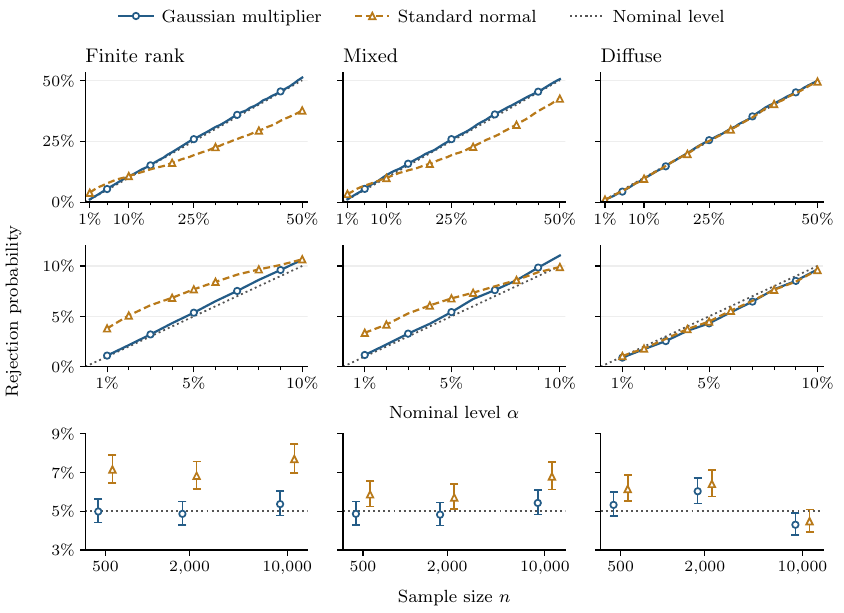}}
\newcommand{\LocalPowerFigure}{%
  \includegraphics[width=\linewidth]{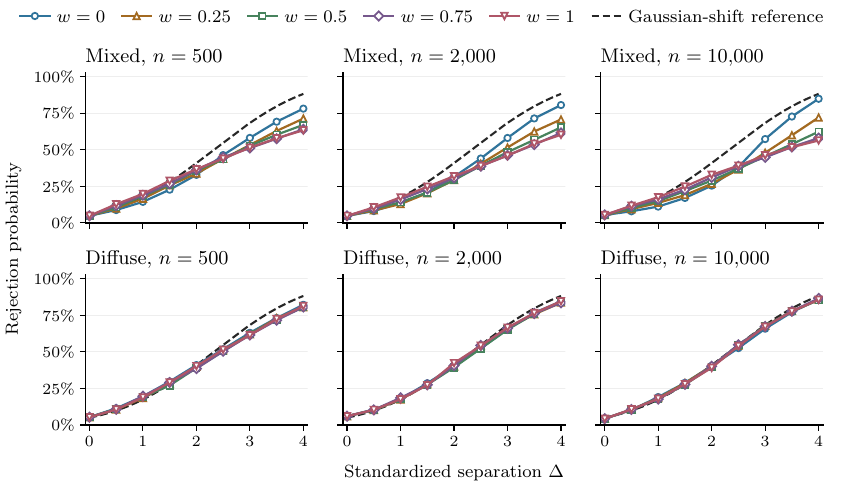}}
\newcommand{\DetectionBoundaryFigure}{%
  \includegraphics[width=\linewidth]{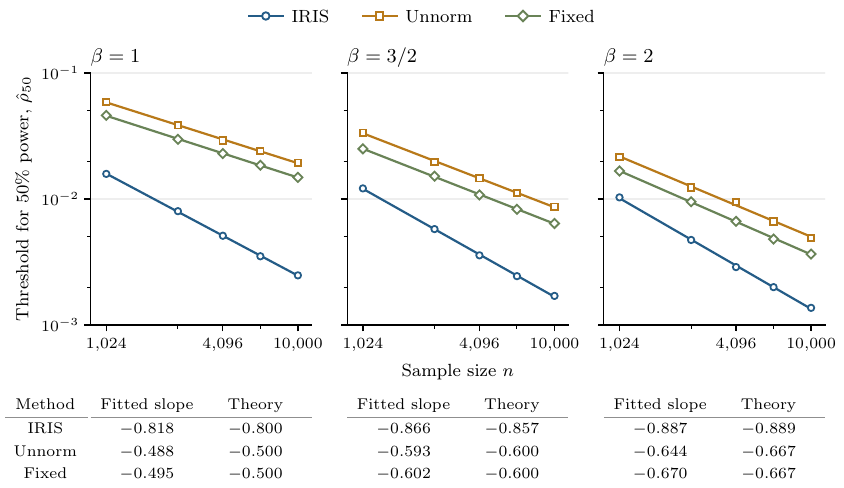}}
\newcommand{\AdjustedPowerFigure}{%
  \includegraphics[width=\linewidth]{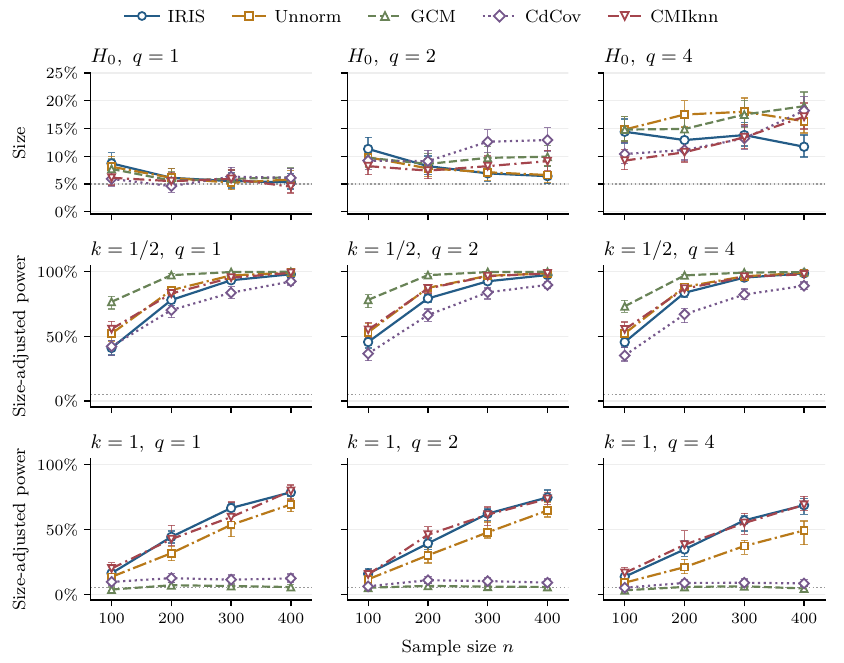}}
\newcommand{\KnownCalibrationFigure}{%
  \includegraphics[width=\linewidth]{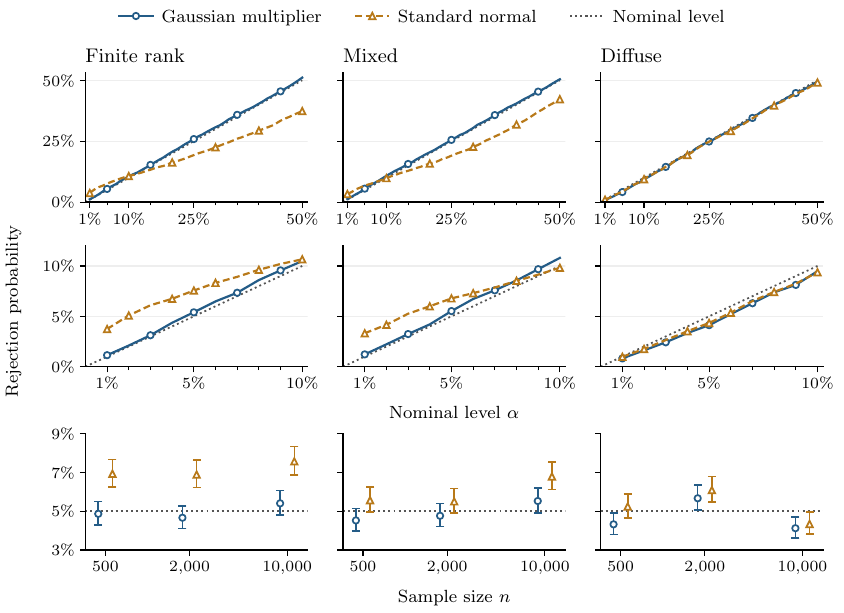}}
\newcommand{\KnownPowerFigure}{%
  \includegraphics[width=\linewidth]{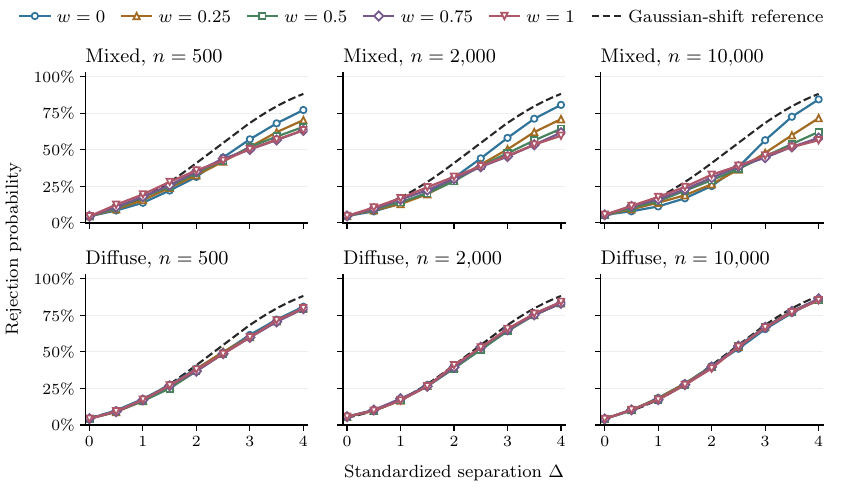}}
\newcommand{\RawPowerFigure}{%
  \includegraphics[width=\linewidth]{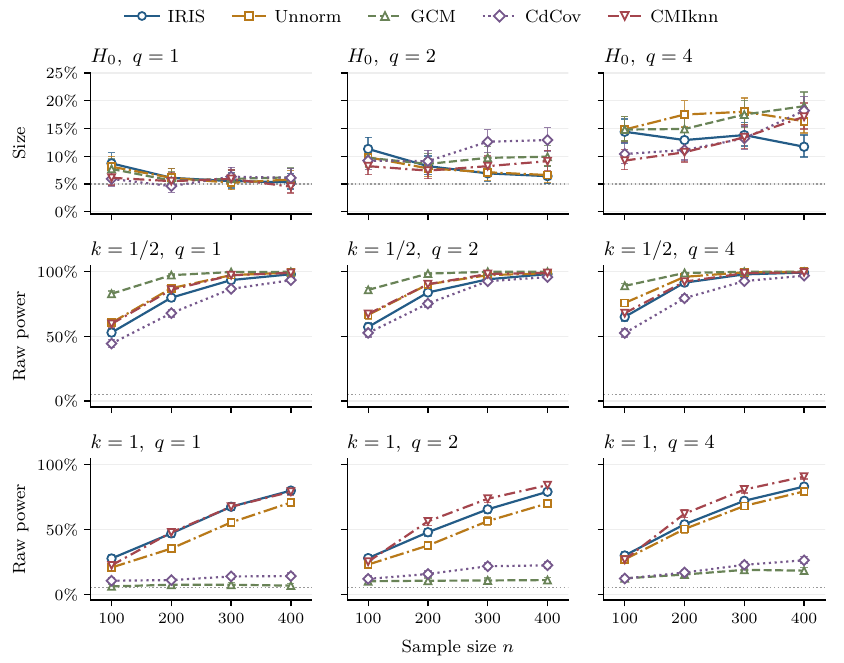}}
\newcommand{\PopulationBiasFigure}{%
  \includegraphics[width=\linewidth]{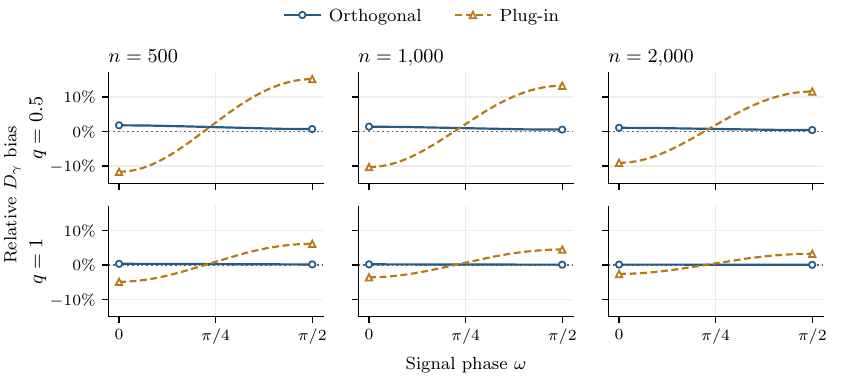}}
\usepackage{float}
\usepackage{placeins}
\usepackage{needspace}
\usepackage{caption}
\usepackage{array}
\usepackage{booktabs}

\usepackage[shortlabels]{enumitem}

\setlist{
topsep=0.35em,
itemsep=0.15em,
parsep=0pt,
partopsep=0pt
}

\setlist[itemize,1]{
leftmargin=*,
label=(\bullet)
}

\setlist[itemize,2]{
leftmargin=*,
label=(\circ)
}

\setlist[enumerate,1]{
leftmargin=*,
label=\textup{(\roman*)},
ref=\textup{(\roman*)}
}

\setlist[enumerate,2]{
leftmargin=*,
label=\textup{(\alph*)},
ref=\theenumi\textup{(\alph*)}
}

\allowdisplaybreaks
\usepackage{microtype}

\usepackage{titling}
\usepackage{abstract}

\pretitle{%
\begin{center}
\begin{minipage}{0.94\textwidth}
\centering
\LARGE\bfseries
}

\posttitle{%
\par
\end{minipage}
\end{center}
\vspace{0.2em}
}

\preauthor{%
\begin{center}
\large\scshape
}

\postauthor{%
\par
\end{center}
\vspace{-0.6em}
}

\predate{%
\begin{center}
\normalsize\itshape
}

\postdate{%
\par
\end{center}
\vspace{-0.45em}
}

\newcommand{\paperkeywords}[1]{%
\begin{center}
\begin{minipage}{0.86\textwidth}
\normalsize
\noindent\textbf{Keywords:} #1
\end{minipage}
\end{center}
}

\usepackage[
a4paper,
left=2.5cm,
right=2.5cm,
top=2.5cm,
bottom=2.5cm
]{geometry}

\usepackage[
colorlinks=true,
linkcolor=blue,
citecolor=blue,
urlcolor=blue
]{hyperref}

\usepackage[noabbrev]{cleveref}

\newtheoremstyle{plainthm}
{6pt}
{6pt}
{\itshape}
{}
{\normalfont\bfseries}
{.}
{0.5em}
{\thmname{#1}\thmnumber{ #2}\thmnote{\normalfont\ (#3)}}

\newtheoremstyle{definitionthm}
{6pt}
{6pt}
{\normalfont}
{}
{\normalfont\bfseries}
{.}
{0.5em}
{\thmname{#1}\thmnumber{ #2}\thmnote{\normalfont\ (#3)}}

\newtheoremstyle{remarkthm}
{6pt}
{6pt}
{\normalfont}
{}
{\normalfont\bfseries}
{.}
{0.5em}
{\thmname{#1}\thmnumber{ #2}\thmnote{\normalfont\ (#3)}}

\theoremstyle{plainthm}

\newtheorem{theorem}{Theorem}[section]

\newaliascnt{lemma}{theorem}
\newtheorem{lemma}[lemma]{Lemma}
\aliascntresetthe{lemma}

\newaliascnt{corollary}{theorem}
\newtheorem{corollary}[corollary]{Corollary}
\aliascntresetthe{corollary}

\newaliascnt{proposition}{theorem}
\newtheorem{proposition}[proposition]{Proposition}
\aliascntresetthe{proposition}

\theoremstyle{definitionthm}

\newaliascnt{condition}{theorem}
\newtheorem{condition}[condition]{Condition}
\aliascntresetthe{condition}

\newtheorem{example}{Example}[section]

\newtheorem{assumption}{Assumption}[section]

\theoremstyle{remarkthm}

\newtheorem{remark}{Remark}[section]

\DeclareRobustCommand{\eqrefs}[1]{\labelcref{#1}}
\DeclareRobustCommand{\crefplainname}[1]{#1}
\SetEnumitemKey{romanparts}{label=\textup{(\roman*)},
  before*={\renewcommand*{\theenumi}{(\roman{enumi})}}}
\SetEnumitemKey{alphaparts}{label=\textup{(\alph*)},
  before*={}}

\newcommand{\SetReferenceNames}{%
  \crefname{theorem}{\crefplainname{Theorem}}{\crefplainname{Theorems}}%
  \Crefname{theorem}{\crefplainname{Theorem}}{\crefplainname{Theorems}}%
  \crefname{lemma}{\crefplainname{Lemma}}{\crefplainname{Lemmas}}%
  \Crefname{lemma}{\crefplainname{Lemma}}{\crefplainname{Lemmas}}%
  \crefname{corollary}{\crefplainname{corollary}}{\crefplainname{corollaries}}%
  \Crefname{corollary}{\crefplainname{Corollary}}{\crefplainname{Corollaries}}%
  \crefname{proposition}{\crefplainname{Proposition}}{\crefplainname{Propositions}}%
  \Crefname{proposition}{\crefplainname{Proposition}}{\crefplainname{Propositions}}%
  \crefname{definition}{\crefplainname{definition}}{\crefplainname{definitions}}%
  \Crefname{definition}{\crefplainname{Definition}}{\crefplainname{Definitions}}%
  \crefname{remark}{\crefplainname{remark}}{\crefplainname{remarks}}%
  \Crefname{remark}{\crefplainname{Remark}}{\crefplainname{Remarks}}%
  \crefname{condition}{\crefplainname{condition}}{\crefplainname{conditions}}%
  \Crefname{condition}{\crefplainname{Condition}}{\crefplainname{Conditions}}%
  \crefname{example}{\crefplainname{example}}{\crefplainname{examples}}%
  \Crefname{example}{\crefplainname{Example}}{\crefplainname{Examples}}%
  \crefname{assumption}{\crefplainname{Assumption}}{\crefplainname{Assumptions}}%
  \Crefname{assumption}{\crefplainname{Assumption}}{\crefplainname{Assumptions}}%
  \crefname{section}{\crefplainname{Section}}{\crefplainname{Sections}}%
  \Crefname{section}{\crefplainname{Section}}{\crefplainname{Sections}}%
  \crefname{subsection}{\crefplainname{Section}}{\crefplainname{Sections}}%
  \Crefname{subsection}{\crefplainname{Section}}{\crefplainname{Sections}}%
  \crefname{subsubsection}{\crefplainname{Section}}{\crefplainname{Sections}}%
  \Crefname{subsubsection}{\crefplainname{Section}}{\crefplainname{Sections}}%
  \crefname{figure}{\crefplainname{figure}}{\crefplainname{figures}}%
  \Crefname{figure}{\crefplainname{Figure}}{\crefplainname{Figures}}%
  \crefname{table}{\crefplainname{table}}{\crefplainname{tables}}%
  \Crefname{table}{\crefplainname{Table}}{\crefplainname{Tables}}%
  \crefname{equation}{\crefplainname{equation}}{\crefplainname{equations}}%
  \Crefname{equation}{\crefplainname{Equation}}{\crefplainname{Equations}}%
}

\DeclareMathOperator{\Cov}{Cov}
\DeclareMathOperator{\Var}{Var}
\DeclareMathOperator{\tr}{tr}
\DeclareMathOperator{\diag}{diag}
\DeclareMathOperator{\ran}{ran}

\newcommand{\E}{\mathbb E}
\newcommand{\PP}{\mathbb P}
\newcommand{\indep}{\mathrel{\perp\mkern-10mu\perp}}
\newcommand{\wh}[1]{\widehat{#1}}
\newcommand{\wt}[1]{\widetilde{#1}}
\newcommand{\PCI}{P^{\mathrm{CI}}}
\newcommand{\Dfun}[2]{\mathfrak D_{#1,#2}}
\newcommand{\HSnorm}[1]{\left\|#1\right\|_{\mathrm{HS}}}
\newcommand{\HSnorminline}[1]{\lVert{#1}\rVert_{\mathrm{HS}}}
\newcommand{\opnorm}[1]{\left\|#1\right\|_{\mathrm{op}}}
\newcommand{\Fnorm}[1]{\left\|#1\right\|_{\mathrm{F}}}
\newcommand{\EP}{\E_P}
\newcommand{\EQ}{\E_Q}
\newcommand{\cF}{\mathcal F}
\newcommand{\HXYZ}{\mathcal H_{\mathit{XYZ}}}
\newcommand{\cH}{\mathcal H}
\newcommand{\cJ}{\mathcal J}
\newcommand{\cP}{\mathcal P}
\newcommand{\cS}{\mathcal S}
\newcommand{\cX}{\mathcal X}
\newcommand{\cY}{\mathcal Y}
\newcommand{\cZ}{\mathcal Z}
\SetReferenceNames
\newcommand{\PaperTitle}{%
Kernel Score Tests for Independence and Conditional Independence via Regularized Pearson Divergence%
}

\newcommand{\PaperAuthorsMain}{%
Ryunosuke Miyazaki and Yoshimasa Uematsu%
}

\newcommand{\PaperAffiliations}{%
Department of Social Data Science, Hitotsubashi University%
}

\newcommand{\PaperYoshimasaEmail}{%
yoshimasa.uematsu@r.hit-u.ac.jp%
}

\newcommand{\PaperKeywordList}[2]{%
#1{Conditional mean embedding}#2%
#1{Degenerate U-statistic}#2%
#1{$f$-divergence}#2%
#1{Gaussian multiplier bootstrap}#2%
#1{Minimax separation rates}#2%
#1{Neyman orthogonality}%
}
\newcommand{\PaperKeywords}{\PaperKeywordList{}{, }.}

\newcommand{\PaperAIStatement}{%
\section*{Statement on AI use}
The authors used OpenAI Codex (Astra 6.2 and 6.3) to help clarify the
manuscript's language and mathematical exposition, to assist in developing
proofs and checking mathematical arguments for gaps and errors, and to
develop and test the simulation code.
They take full responsibility for the manuscript, including its references,
and for the code and results.%
}
\newcommand{\PaperAbstract}{%
We measure departures from conditional independence by Pearson divergence from
the unique null law preserving both conditional marginals and the conditioning
distribution.
The variational representation of this coordinate-invariant divergence yields
a kernel score test that normalizes conditionally centered interactions by
their ridge-regularized reference covariance without explicitly estimating
the density ratio.
Under suitable kernel conditions on Polish spaces, the population criterion
characterizes conditional independence and increases to Pearson divergence as
the ridge vanishes.
Under a Lindeberg condition and suitable estimation rates, the null law
of the studentized test statistic and the conditional law of its Gaussian
multiplier counterpart share a Gaussian quadratic approximation.
This yields asymptotically correct size uniformly over null laws with
persistent, diffuse or mixed spectra.
Local power can depend on signal alignment with persistent directions and
follows a Gaussian-shift curve under spectral diffuseness.
On sufficiently smooth fixed-marginal source classes with polynomial or
exponential spectral decay, the shrinking-ridge test attains minimax
separation rates for a class of smooth $f$-divergences under nuisance-rate
conditions.
Along certain alternative sequences, power tends to one for this test and to
the nominal level for its unnormalized and fixed-ridge counterparts.
Simulations and an intracranial EEG study of postoperative seizure outcomes
illustrate the test.
}

\hypersetup{
pdftitle={\PaperTitle},
pdfauthor={\PaperAuthorsMain}
}

\makeatletter

\newenvironment{supplementformat}{%
\setlength{\parskip}{0pt}%
\setlength{\abovedisplayskip}{6pt plus 2pt minus 3pt}%
\setlength{\belowdisplayskip}{6pt plus 2pt minus 3pt}%
\setlength{\abovedisplayshortskip}{3pt plus 2pt minus 2pt}%
\setlength{\belowdisplayshortskip}{3pt plus 2pt minus 2pt}%
\setlist{
topsep=0.25em,
itemsep=0.10em,
parsep=0pt,
partopsep=0pt
}%
\captionsetup{font=normalsize,labelfont=bf}%
\renewcommand\section{%
\@startsection{section}{1}{\z@}%
{-2.0ex plus -0.5ex minus -0.2ex}%
{0.9ex plus 0.2ex}%
{\normalfont\Large\bfseries}%
}%
\renewcommand\subsection{%
\@startsection{subsection}{2}{\z@}%
{-1.6ex plus -0.4ex minus -0.2ex}%
{0.65ex plus 0.15ex}%
{\normalfont\large\bfseries}%
}%
\renewcommand\subsubsection{%
\@startsection{subsubsection}{3}{\z@}%
{-1.3ex plus -0.3ex minus -0.2ex}%
{0.5ex plus 0.1ex}%
{\normalfont\large\bfseries}%
}%
}{}

\makeatother

\begin{document}

\begin{bibunit}[apalike]
\makeatletter
\def\@extra@b@citeb{.main}
\def\@extra@binfo{.main}
\makeatother

\title{\PaperTitle}

\author{\PaperAuthorsMain\thanks{Corresponding author
  (\href{mailto:\PaperYoshimasaEmail}{\texttt{\PaperYoshimasaEmail}}).}}

\date{\PaperAffiliations}

\maketitle

\begin{abstract}
\PaperAbstract
\end{abstract}

\paperkeywords{\PaperKeywords}

\section{Introduction}
\label{sec:introduction-fixed}

Independence and conditional independence (CI) play a central role in graphical modeling, causal inference and variable selection \citep{Lauritzen1996,SpirtesGlymourScheines2000,Candesetal2018}. To quantify departures from CI, we compare the joint law $P$ of $(X,Y,Z)$ with the reference law $\PCI=P_{X\mid Z}P_{Y\mid Z}P_Z$, the unique CI law with the same $(X,Z)$- and $(Y,Z)$-marginals as $P$. When $Z$ is constant, $\PCI$ reduces to $P_X\otimes P_Y$.
We measure the discrepancy by Pearson divergence,
\begin{align}
\chi^2(P\|\PCI) &= \int\left(\frac{\mathrm{d}P}{\mathrm{d}\PCI}-1\right)^2\,\mathrm{d}\PCI, \label{PD}
\end{align}
with value $+\infty$ if $P\not\ll\PCI$. We choose this as the population target for our test statistic for three reasons. First, it is invariant under separate invertible Borel transformations of $X$, $Y$, and $Z$ \citep{Csiszar1967,LieseVajda2006}. Second, along bounded perturbations of $\PCI$ that preserve both marginals, it captures, up to scale, the local quadratic behavior of a broad class of smooth $f$-divergences (Supplementary \Cref{rem:supp-fisher-information}). Third, and most importantly, it has a direct interpretation
in terms of the signal-to-noise ratio. When finite, Pearson divergence equals the largest squared mean shift from $\PCI$ to $P$ over scores with variance at most one under $\PCI$. We elaborate on this variational interpretation below and explain how it motivates our test.

A natural approach to testing CI based on \eqref{PD} would be to estimate the density ratio $\mathrm{d}P/\mathrm{d}\PCI$, a potentially difficult task in high dimensions \citep{NguyenWainwrightJordan2010}. When conditional densities exist, this ratio takes the form $p_{Y\mid X,Z}/p_{Y\mid Z}$. Estimating the numerator requires learning how the entire conditional distribution of $Y$ varies with both $X$ and $Z$, with estimation rates that can depend on the dimensions of all three variables \citep{LiNeykovBalakrishnan2022}. It would therefore be desirable to restrict nuisance estimation to the two conditional marginals $P_{X\mid Z}$ and $P_{Y\mid Z}$ while retaining Pearson divergence as a measure of departure from CI.

Kernel methods offer a promising approach to this problem. In fact, kernel tests of independence \citep{Grettonetal2007Independence,Shekharetal2023} and CI \citep{Zhang2011,Zhangetal2025} can avoid density estimation by working with moments of kernel features. For CI, regressing kernel features of $X$ and $Y$ separately on $Z$ allows us to measure departures from CI through cross-moments of the residuals. The resulting population measures of dependence, however, generally depend on the choice of kernel and need not coincide with Pearson divergence. We therefore ask whether kernel features can recover Pearson divergence without explicit estimation of the density ratio and, if so, whether a test based on observations from $P$ alone can attain the same minimax separation rate as if $\PCI$ were known. We answer both questions in the affirmative.

\subsection{Three main contributions}

First, we propose a kernel score test for independence and CI, called \emph{independence via reference-normalized interaction scores} (IRIS). Writing $\EP$ for expectation under $P$, we have the variational representation of \eqref{PD} under $\PCI$ when finite:
\begin{align}
\chi^2(P\|\PCI) = \sup_{f\in\cF} \frac{(\E_P[f]-\E_{\PCI}[f])^2}{\Var_{\PCI}(f)},\label{eq:variational-intro}
\end{align}
where $\cF = \{f\in L^2(\PCI):\Var_{\PCI}(f)>0\}$. This representation allows us to work with moments of $f$ rather than the density ratio itself. We seek a subclass of $\cF$ that preserves the supremum while simplifying nuisance estimation. To this end, we form an interaction score $\Psi_P$ as the tensor product of the two residuals described above and the kernel feature of $Z$. We consider its scalar projections $f=\langle h,\Psi_P\rangle$, with $h$ ranging over the same Hilbert space as $\Psi_P$. This reduces nuisance estimation to the first two conditional moments of the kernel features of $X$ and $Y$ given $Z$. Crucially, under suitable kernel conditions, these projections can approximate the centered density ratio $\mathrm{d}P/\mathrm{d}\PCI-1$ arbitrarily well in $L^2(\PCI)$, leaving the supremum unchanged. Maximizing the ratio over $h$ with a ridge penalty $\gamma\|h\|^2$ added to the denominator yields the regularized Pearson divergence $\Dfun{\gamma}{P}$. We show in \cref{thm:projected-chi-square} that $\Dfun{\gamma}{P}$ characterizes CI on Polish spaces for every $\gamma>0$ and increases to $\chi^2(P\|\PCI)$ as $\gamma\downarrow0$, even when the limit is infinite.

Second, we show that observations from $P$ alone suffice to attain the same minimax separation rate as if $\PCI$ were known. The variances of the projections introduced above are determined by the covariance operator of $\Psi_P$ under $\PCI$, which we estimate by exploiting the conditional product structure of $\PCI$. Under a smoothness condition of order $\beta\geq1$ on the centered density ratio, the minimax separation rate in Pearson divergence for fixed marginals is $n^{-2b\beta/(2b\beta+1)}$ for eigenvalues decaying as $j^{-b}$, $b>1$, and $\sqrt{\log n}/n$ for exponential decay (\Cref{thm:intrinsic-detection-phase-transition}). The lower bounds hold even when $\PCI$ is known, and IRIS with a suitably chosen shrinking ridge $\gamma_n\downarrow0$ attains these rates under the stated nuisance estimation conditions. In contrast, the unnormalized and fixed-ridge tests share the slower worst-case separation rate $n^{-\beta/(\beta+1)}$ (\Cref{prop:main-fixed-whitening-gap}). For certain sequences of alternatives with signals concentrated in directions of small reference variance, the power of IRIS tends to one while that of both benchmarks tends to the nominal level.

Third, we establish the uniform asymptotic validity of the Gaussian multiplier bootstrap for IRIS. A common Gaussian quadratic approximation to the null and conditional bootstrap distributions yields asymptotically correct size uniformly over the null class and all levels $\alpha\in(0,1)$ without requiring spectral convergence (\Cref{thm:uniform-null-calibration}). Standard-normal critical values share this guarantee if and only if the largest variance share of a single spectral component vanishes uniformly over the null class (\Cref{prop:standard-normal-calibration}\textup{\ref{item:normal-critical-values}}). For the oracle test at the minimax ridge, multiplier calibration improves upon standard-normal calibration by capturing the leading skewness correction (\Cref{prop:standard-normal-calibration}\textup{\ref{item:oracle-calibration}}). Even for equally strong signals, local power can depend on their direction but follows a Gaussian-shift curve under the analogous spectral condition on local alternatives (\Cref{thm:regime-adaptive-local-power}).

Underlying these results is a general theory of Gaussian quadratic approximation for studentized U-statistics based on pairwise inner products of i.i.d.\ Hilbert-space observations. We derive dimension-free bounds on the approximation errors for both the sampling and conditional multiplier laws in terms of a single truncated moment of the normalized inner product and establish matching worst-case lower bounds (Supplementary Theorem~\ref{thm:supp-spectral-compactification} and Proposition~\ref{prop:supp-sharp-rates}).

\subsection{Related work}

Our test connects two approaches to CI testing. One quantifies departures from CI by a weighted Hellinger distance \citep{SuandWhite2008} or conditional mutual information \citep{Runge2018,Mukherjeeetal2020}. The other uses regression residuals to detect conditional dependence, as in the generalized covariance measure of \citet{ShahandPeters2020} and related tests \citep{Scheideggeretal2022,Lundborgetal2022,FernandezandRivera2024,Bergenetal2026}. For random objects on metric spaces of negative type, \citet{ZhangYangShao2026} learn conditional laws in a finite-dimensional embedding space. Closer to our approach, \citet{miyazaki2026sgcm} use spectral coordinates to estimate the squared norm of a conditional cross-covariance operator. We use the same residual cross-moments but normalize the interaction score by its covariance under $\PCI$ to recover Pearson divergence as the ridge vanishes. Section~\ref{sec:normalization-choice} explains how this choice differs from the two-sided normalization of \citet{fukumizu2007kernel}.

Normalizing by the reference covariance links our approach to spectral regularization in kernel two-sample tests \citep{HarchaouiBachMoulines2008,Hagrassetal2024} and goodness-of-fit tests \citep{BalasubramanianLiYuan2021,HagrassSriperumbudurLi2024GOF,HagrassSriperumbudurBalasubramanian2026}. In fact, evaluating the DrMMD criterion of \citet{ChenEtAl2025} at $P$ and $\PCI$ with our conditionally centered interaction kernel gives $(1+\gamma)\Dfun{\gamma}{P}$. In CI testing, however, we have no separate sample from $\PCI$. This raises the question of how estimating the reference covariance affects the minimax separation rate. For independence, \citet{Albertetal2022} derive adaptive $L^2$-separation bounds over Sobolev balls. For CI, \citet{Neykovetal2021} impose smoothness on conditional laws. On our fixed-marginal classes, the reference spectrum and the smoothness of the departure from CI determine the minimax rate for known $\PCI$. We give separate conditions on the prediction accuracy of the nuisance regressions under which the same rate is attainable from $P$ alone.

\section{Pearson divergence and kernel interaction scores}
\label{sec:setup}

\subsection{The CI reference and Pearson divergence}
\label{sec:pearson-target}

Let $O=(X,Y,Z)$ have law $P$ on the product of Polish spaces
$\cX$, $\cY$ and $\cZ$.
Using regular conditional distributions,
define the CI reference law by
\begin{equation*}
 \PCI(\mathrm{d}x,\mathrm{d}y,\mathrm{d}z)
 \coloneqq
 P_{X\mid Z=z}(\mathrm{d}x)P_{Y\mid Z=z}(\mathrm{d}y)P_Z(\mathrm{d}z).
\end{equation*}
This coupling preserves the $(X,Z)$- and $(Y,Z)$-marginals
of $P$ and is the unique law with these marginals under
which $X\indep Y\mid Z$. Consequently, $P=\PCI$ if and
only if $X\indep Y\mid Z$ under $P$.
We then test the pair of hypotheses,
\begin{equation*}
 H_0: P=\PCI
 \qquad\text{versus}\qquad
 H_1: P\ne\PCI.
\end{equation*}
Unconditional independence is covered as the special case $\cZ=\{z_0\}$.
In this case we identify $P$ with the law of $(X,Y)$ and $\PCI$ with
$P_X\otimes P_Y$, omitting the constant $Z$-coordinate from the notation.
In the kernel construction of Section~\ref{sec:kernel-representation},
we take the kernel on $\cZ$ to be identically one and omit the corresponding
tensor factor.

To quantify departures from CI, we compare the conditional law of $Y$ given $(X,Z)$ with its conditional law given $Z$ alone. Since $P$ and $\PCI$ share the same $(X,Z)$-marginal, their density ratio, when it exists, is precisely the ratio of these two conditional laws. The Pearson divergence in \eqref{PD} is the mean squared deviation of this ratio from one under $\PCI$. This divergence is invariant under separate Borel isomorphisms of $X$, $Y$, and $Z$, such as changes of measurement units.
It is also unchanged when $Z$ is replaced by $(Z,U)$, provided that $U$ gives no additional information about $(X,Y)$ once $Z$ is known.

Suppose that $\chi^2(P\|\PCI)<\infty$ and let $\delta_P=\mathrm{d}P/\mathrm{d}\PCI-1$. To verify the variational representation in \eqref{eq:variational-intro}, note that for any $f\in L^2(\PCI)$,
\begin{align}
\EP[f]-\E_{\PCI}[f]=\langle f-\E_{\PCI}[f],\delta_P\rangle_{L^2(\PCI)}.
\notag
\end{align}
Cauchy--Schwarz bounds the ratio in \eqref{eq:variational-intro} by $\|\delta_P\|_{L^2(\PCI)}^2=\chi^2(P\|\PCI)$, with equality at $f=\delta_P$ whenever $P\ne\PCI$. Since $P$ and $\PCI$ share the same $(X,Z)$- and $(Y,Z)$-marginals, the two conditional mean restrictions hold for $f=\delta_P$:
\begin{align}
\E_{\PCI}[f\mid X,Z]=\E_{\PCI}[f\mid Y,Z]=0.\label{cond_mean_rest}
\end{align}
Thus, restricting $\cF$ in \eqref{eq:variational-intro} to functions satisfying \eqref{cond_mean_rest} leaves the supremum unchanged.

\subsection{A kernel representation of Pearson divergence}
\label{sec:kernel-representation}

We now show that further restricting $\cF$ to suitably constructed kernel scores leaves the supremum in \eqref{eq:variational-intro} unchanged. For $J\in\{X,Y,Z\}$, let $k_J$ be a real-valued kernel with reproducing kernel Hilbert space (RKHS) $\cH_J$ and Borel measurable feature map $\phi_J(u)=k_J(u,\cdot)$. We assume $\sup_u k_J(u,u)\leq\kappa_J^2<\infty$. The RKHSs are then separable \citep{OwhadiandScovel2017}. Henceforth, $J$ ranges over $\{X,Y\}$. To construct an interaction score whose scalar projections satisfy the conditional mean restrictions in \eqref{cond_mean_rest}, we center the features of $X$ and $Y$ by subtracting their respective conditional mean embeddings (CMEs), $\mu_{J\mid Z,P}(z)=\EP[\phi_J(J)\mid Z=z]$ \citep{ParkandMuandet2020}. We define the interaction score by
\begin{align}
\Psi_P(O)\coloneqq(\phi_X(X)-\mu_{X\mid Z,P}(Z))\otimes(\phi_Y(Y)-\mu_{Y\mid Z,P}(Z))\otimes\phi_Z(Z)\in\HXYZ,
\notag
\end{align}
where $\HXYZ\coloneqq\cH_X\otimes\cH_Y\otimes\cH_Z$ is the Hilbert-space tensor product. The factor $\phi_Z(Z)$ captures interactions that might otherwise cancel across values of $Z$. Under $\PCI$, the two residuals are centered and independent conditional on $Z$. Consequently, $\Psi_P$ has mean zero given either $(X,Z)$ or $(Y,Z)$, and so does every scalar projection $f_h(O)=\langle h,\Psi_P(O)\rangle$ with $h\in\HXYZ$.

To evaluate the variational quotient in \eqref{eq:variational-intro} for these projections, define the mean shift and reference covariance operator by
\begin{align}
\Sigma_P\coloneqq\EP[\Psi_P(O)],\qquad \Gamma_{\PCI}\coloneqq\Cov_{\PCI}(\Psi_P(O)).
\notag
\end{align}
Since $\E_{\PCI}[\Psi_P(O)]=0$, the mean shift and reference variance of $f_h$ are $\langle h,\Sigma_P\rangle$ and $\langle h,\Gamma_{\PCI}h\rangle$, respectively. As $\Gamma_{\PCI}$ need not have a bounded inverse, we regularize the quotient by adding a ridge penalty to the reference variance. For $\gamma>0$, this yields the regularized Pearson divergence,
\begin{align}
\mathfrak D_{\gamma,P}\coloneqq\sup_{0\ne h\in\HXYZ}\frac{\langle h,\Sigma_P\rangle^2}{\langle h,\Gamma_{\PCI}h\rangle+\gamma\|h\|_{\HXYZ}^2}=\left\langle\Sigma_P,(\Gamma_{\PCI}+\gamma I)^{-1}\Sigma_P\right\rangle.
\label{eq:population-ridge-functional}
\end{align}
The last equality follows from Cauchy--Schwarz, with the supremum attained at $h=(\Gamma_{\PCI}+\gamma I)^{-1}\Sigma_P$ when $\Sigma_P\ne0$.

Each scalar projection $f_h$ admits a natural interpretation as a likelihood score. For fixed $h\in\HXYZ$, consider the path through $\PCI$ defined by $\mathrm{d}P_t/\mathrm{d}\PCI=1+tf_h$ for sufficiently small $|t|$. By \eqref{cond_mean_rest}, this path preserves both marginals, and hence the CI reference law. At $t=0$, the likelihood score is $f_h$, and the Fisher information per observation is $\E_{\PCI}[f_h^2]=\langle h,\Gamma_{\PCI}h\rangle$. This information also determines, up to scale, the local curvature of every smooth $f$-divergence considered here along the path (Supplementary \Cref{rem:supp-fisher-information}). Thus \eqref{eq:population-ridge-functional} adapts \citeauthor{Rao1948}'s \citeyearpar{Rao1948} score principle by maximizing the squared mean shift relative to ridge-regularized Fisher information.

The variational representation in \eqref{eq:variational-intro} assumes finite Pearson divergence. The regularized criterion in \eqref{eq:population-ridge-functional}, however, is finite for every $P$ and every $\gamma>0$, even when $P\not\ll\PCI$. Since $\mathfrak D_{\gamma,P}$ is nonincreasing in $\gamma>0$, we define
\begin{align}
\mathfrak D_{0,P}\coloneqq\lim_{\gamma\downarrow0}\mathfrak D_{\gamma,P}=\sup_{\gamma>0}\mathfrak D_{\gamma,P}\in[0,\infty].
\notag
\end{align}

We now give sufficient conditions on the kernels for recovering Pearson divergence. Recall that a kernel is characteristic if its mean embedding is injective on probability measures and integrally strictly positive definite (ISPD) if the embedding is injective on finite signed Borel measures.

\begin{assumption}
\label{ass:mu-kernels}
The kernels $k_X$ and $k_Y$ are characteristic, and $k_Z$ is ISPD.
\end{assumption}

\begin{theorem}
\label{thm:projected-chi-square}
Under \cref{ass:mu-kernels}, for every Borel probability measure $P$,
\begin{equation}
 \mathfrak D_{\gamma,P}=0
 \quad\Longleftrightarrow\quad
 P=\PCI
 \qquad(\gamma\geq0).
 \label{eq:ridge-identification}
\end{equation}
Moreover,
\begin{equation}
 \mathfrak D_{0,P}=\chi^2(P\|\PCI).
 \label{eq:pearson-limit-identity}
\end{equation}
\end{theorem}

The key to \eqref{eq:pearson-limit-identity} is the completeness of the scalar projections of $\Psi_P$ under \cref{ass:mu-kernels}:
\begin{align}
\overline{\{f_h:h\in\HXYZ\}}^{\,L^2(\PCI)}=\left\{f\in L^2(\PCI):\E_{\PCI}[f\mid X,Z]=\E_{\PCI}[f\mid Y,Z]=0\right\}.
\notag
\end{align}
The inclusion from left to right follows from conditional centering, while the reverse inclusion follows from the kernel conditions (Supplementary \Cref{prop:supp-full-score-completeness}\textup{(ii)}). When $\chi^2(P\|\PCI)<\infty$, the centered density ratio $\delta_P$ belongs to this subspace, as shown in Section~\ref{sec:pearson-target}. Thus, the projections $f_h$ can approximate $\delta_P$ arbitrarily well in $L^2(\PCI)$, leaving the supremum in \eqref{eq:variational-intro} unchanged. The proof in Supplementary \Cref{sec:supp-pearson-representation} also establishes \eqref{eq:pearson-limit-identity} when Pearson divergence is infinite.

To see how regularization affects the recovery of Pearson divergence, suppose that $\chi^2(P\|\PCI)<\infty$. Let $(e_{j,P})_j$ be an orthonormal eigenbasis of the positive spectral subspace of $\Gamma_{\PCI}$, with corresponding eigenvalues $\lambda_{j,P}>0$, and define
\begin{align}
s_{j,P}\coloneqq\lambda_{j,P}^{-1/2}\langle e_{j,P},\Psi_P(\cdot)\rangle_{\HXYZ}.
\notag
\end{align}
By the completeness property above, the scores $(s_{j,P})_j$ form an orthonormal basis of the same subspace of $L^2(\PCI)$ (see the argument following the proof of Supplementary \Cref{prop:supp-full-score-completeness}). Hence $\delta_P$ admits the $L^2(\PCI)$ expansion
\[
\delta_P=\sum_j\delta_{j,P}s_{j,P}
\quad
\text{with}
\quad
\delta_{j,P}
\coloneqq
\langle\delta_P,s_{j,P}\rangle_{L^2(\PCI)}
=
\lambda_{j,P}^{-1/2}
\langle e_{j,P},\Sigma_P\rangle_{\HXYZ}.
\]
Parseval's identity and the spectral decomposition of $\Gamma_{\PCI}$ give
\begin{equation}
 \mathfrak D_{0, P}=\sum_j\delta_{j,P}^2,\qquad
 \|\Sigma_P\|_{\HXYZ}^2=\sum_j\lambda_{j,P}\delta_{j,P}^2,\qquad
 \mathfrak D_{\gamma, P}
 =\sum_j\frac{\lambda_{j,P}}
 {\lambda_{j,P}+\gamma}\delta_{j,P}^2.
 \label{eq:main-source-spectral-representation}
\end{equation}
Reference normalization, based on the covariance of $\Psi_P$ under $\PCI$,  replaces the weight $\lambda_{j,P}$
by $\lambda_{j,P}/(\lambda_{j,P}+\gamma)$, bringing it closer to the unit
weight of Pearson divergence as $\gamma\downarrow0$. \Cref{sec:intrinsic-source-separation} examines how much of the divergence is retained as alternatives approach CI.

\subsection{Comparison with related criteria}
\label{sec:normalization-choice}

Reference normalization allows us to compare departures from CI on a common scale across laws with the same $(X,Z)$- and $(Y,Z)$-marginals. For fixed $h\in\HXYZ$, these marginals determine both the score $f_h$ and its variance under $\PCI$. A Wald-type normalization instead uses $\Var_P(f_h)$ in the denominator of \eqref{eq:population-ridge-functional}. Although the two variances coincide under CI, $\Var_P(f_h)$ can vary with the dependence between $X$ and $Y$ given $Z$ even when both marginals are held fixed. Under \Cref{ass:mu-kernels}, both criteria have kernel-independent limits as the ridge vanishes (Supplementary \Cref{rem:supp-wald-limit}), but these limits can differ even for binary variables. Let $Z$ be constant and let $X$ and $Y$ each be uniform on $\{-1,1\}$, with $\EP[XY]=\rho$ and $|\rho|<1$. Every projection of $\Psi_P$ is proportional to $XY$, whose variance is $1$ under $\PCI$ and $1-\rho^2$ under $P$. The reference and Wald limits are therefore $\rho^2$ and $\rho^2/(1-\rho^2)$, respectively.

The choice of $\PCI$ also determines how the limit in \eqref{eq:pearson-limit-identity} weights conditional departures. Since $P$ and $\PCI$ share the same $Z$-marginal,
\begin{align}
\chi^2(P\|\PCI)=\int_{\cZ}\chi^2\!\left(P_{XY\mid Z=z}\,\middle\|\,P_{X\mid Z=z}\otimes P_{Y\mid Z=z}\right)P_Z(\mathrm{d}z).
\label{eq:extended-pearson-equality}
\end{align}
Write $D_z$ for the integrand in \eqref{eq:extended-pearson-equality}. The weighting by $P_Z$ makes Pearson divergence invariant to the addition of any conditioning variable $U$ satisfying $U\indep(X,Y)\mid Z$. For unconditional independence, \citet{fukumizu2007kernel} also recover the divergence under their assumptions. For CI, however, their equation~(4) augments both $X$ and $Y$ with $Z$. When $Z$ has finite support and their Theorem~4 applies to the augmented variables, the two criteria weight the same conditional divergences differently.
\begin{align}
\chi^2(P\|\PCI)=\sum_z P(Z=z)D_z,\qquad \HSnorm{V_{(Y,Z),(X,Z)\mid Z}}^2=\sum_z D_z.
\notag
\end{align}
In the binary example above, let $Z$ now have $m$ support points and be independent of $(X,Y)$. Each stratum has divergence $\rho^2$, so Pearson divergence remains $\rho^2$, whereas the two-sided criterion equals $m\rho^2$. Supplementary \Cref{rem:supp-fukumizu} gives the derivation and discusses the nonatomic case and one-sided augmentation.

To see the role of conditional centering, consider the (de)-regularized maximum mean discrepancy (DrMMD) of \citet{ChenEtAl2025}. Like our criterion, DrMMD uses the spectral filter $\lambda\mapsto\lambda/(\lambda+\gamma)$ to recover Pearson divergence as the ridge vanishes. Indeed, taking our interaction score $\Psi_P$ as the feature map in their equation~(4) yields $(1+\gamma)\Dfun{\gamma}{P}$. Exploiting the CI structure offers two advantages. First, it allows us to relax the assumptions needed to recover Pearson divergence. Their Proposition~3.3 assumes a $c_0$-universal kernel and finite Pearson divergence. Since conditional centering confines the scalar projections of $\Psi_P$ to a proper subspace of $L^2(\PCI)$, their result does not directly apply. Nevertheless, \Cref{thm:projected-chi-square} establishes convergence to Pearson divergence without either assumption.

Second, when Pearson divergence is finite, our criterion approximates it at least as closely as the rescaled DrMMD based on the original product kernel at every positive ridge. Specifically, writing $\mathrm{DrMMD}_\gamma^\Phi$ for their criterion with feature map $\Phi=\phi_X(X)\otimes\phi_Y(Y)\otimes\phi_Z(Z)$, we have
\begin{align}
\frac{\mathrm{DrMMD}_\gamma^\Phi(P\Vert\PCI)}{1+\gamma}\leq\Dfun{\gamma}{P}\leq\chi^2(P\Vert\PCI).
\notag
\end{align}
The first inequality follows from their equation~(4) by noting that $\Phi-\Psi_P$ has the same mean under $P$ and $\PCI$ and is orthogonal to $\Psi_P$ under $\PCI$. Thus, conditional centering preserves the entire mean shift while removing variation unrelated to departures from CI.

\section{Construction of the test}
\label{sec:reference-normalized-test}

Let $O_1,\ldots,O_n\overset{\mathrm{i.i.d.}}{\sim}P$, where $O_i=(X_i,Y_i,Z_i)$. Since $\Sigma_P=\EP[\Psi_P(O)]$, we can rewrite \eqref{eq:population-ridge-functional} as
\begin{align}
\mathfrak D_{\gamma,P}=\|\EP[W_{\gamma,P}(O)]\|^2=\EP\left[\left\langle W_{\gamma,P}(O_1),W_{\gamma,P}(O_2)\right\rangle\right],
\notag
\end{align}
where $W_{\gamma,P}(O)\coloneqq(\Gamma_{\PCI}+\gamma I)^{-1/2}\Psi_P(O)$ is the reference-normalized interaction score underlying IRIS, and the second equality follows from the independence of $O_1$ and $O_2$. If $\Psi_P$ and $\Gamma_{\PCI}$ were known, replacing the last expectation by the average over all ordered pairs of distinct observations would yield an unbiased estimator of $\mathfrak D_{\gamma,P}$. We now show how to estimate both quantities from the same sample, without observations from $\PCI$.

\subsection{Estimation of the regularized divergence}

We first estimate the interaction score by $K$-fold cross-fitting. For fixed $K\geq2$, partition $\{1,\ldots,n\}$ independently of the observations into folds $I_1,\ldots,I_K$, with $|I_k|\asymp n$ uniformly in $k$.

For each $k\in\{1,\ldots,K\}$ and $i\in I_k$, we estimate the interaction score $\Psi_P(O_i)$ by
\begin{align}
\wh\Psi_i\coloneqq\wh\varepsilon_{X,i}\otimes\wh\varepsilon_{Y,i}\otimes\phi_Z(Z_i)
\quad
\text{with}
\quad \wh\varepsilon_{J,i}\coloneqq\phi_J(J_i)-\wh\mu_{J,i},
\end{align}
where $\wh\mu_{J,i}\coloneqq\wh\mu_{J\mid Z}^{(-k)}(Z_i)$ is the value at $Z_i$ of the CME estimator fitted using only observations outside $I_k$. Conditional on the training sample and $Z_i$, the true residuals have mean zero. Consequently, the terms linear in the CME estimation errors vanish in the conditional expectation of $\wh\Psi_i-\Psi_P(O_i)$, leaving only the contribution of their tensor product \citep{Niuetal2024a,miyazaki2026sgcm}.

We next estimate $\Gamma_{\PCI}$ from the same sample. Let ${\mathsf C}_{J\mid Z,P}(z)=\Cov_P(\phi_J(J)\mid Z=z)$. Using the same training samples as above, we fit conditional covariance functions $\wh{{\mathsf C}}_{J\mid Z}^{(-k)}$ taking values in the self-adjoint Hilbert--Schmidt operators on $\cH_J$. For each $k\in\{1,\ldots,K\}$ and $i\in I_k$, write $\wh{{\mathsf C}}_{J,i}=\wh{{\mathsf C}}_{J\mid Z}^{(-k)}(Z_i)$ and $\wh{{\mathsf S}}_{J,i}=\wh\varepsilon_{J,i}^{\otimes2}$, where $u^{\otimes2}$ denotes the outer product $u\otimes u$. Our estimator of $\Gamma_{\PCI}$ is
\begin{align}
\wh\Gamma_n\coloneqq\frac1n\sum_{i=1}^n\wh\Phi_{\Gamma,i}
~~\text{with}~~
\wh\Phi_{\Gamma,i}\coloneqq\bigl(\wh{{\mathsf S}}_{X,i}\boxtimes\wh{{\mathsf C}}_{Y,i}+\wh{{\mathsf C}}_{X,i}\boxtimes\wh{{\mathsf S}}_{Y,i}-\wh{{\mathsf C}}_{X,i}\boxtimes\wh{{\mathsf C}}_{Y,i}\bigr)\boxtimes\phi_Z(Z_i)^{\otimes2},
\label{eq:reference-covariance-estimator}
\end{align}
where $\boxtimes$ denotes the tensor product of operators.

To motivate this construction, recall that $\PCI$ preserves both conditional marginal laws while making $X$ and $Y$ conditionally independent given $Z$. Consequently,
\begin{align}
\Gamma_{\PCI}=\E_{P_Z}\left[{\mathsf C}_{X\mid Z,P}(Z)\boxtimes{\mathsf C}_{Y\mid Z,P}(Z)\boxtimes\phi_Z(Z)^{\otimes2}\right].
\label{eq:gamma-conditional-factorization}
\end{align}
A direct plug-in estimator of \eqref{eq:gamma-conditional-factorization} generally incurs a bias that is first order in the conditional covariance estimation errors. To correct this bias, we add two terms to the plug-in product $\wh{{\mathsf C}}_{X,i}\boxtimes\wh{{\mathsf C}}_{Y,i}$. Each term is obtained by replacing one fitted covariance $\wh{{\mathsf C}}_{J,i}$ with $\wh{{\mathsf S}}_{J,i}-\wh{{\mathsf C}}_{J,i}$ while keeping the other fixed. Conditional on the training sample and $Z_i$, these corrections cancel the first-order terms, yielding the Neyman-orthogonal covariance score in \eqref{eq:reference-covariance-estimator} \citep[Definition~2.1]{Chernozhukovetal2018}. The remaining conditional bias involves only the tensor squares of the two CME errors and the tensor product of the two covariance estimation errors (Supplementary equation~\eqref{eq:supp-cross-fitted-covariance-bias}).

We use the same reference covariance estimate $\wh\Gamma_n$ for all pairs. Since the bias correction may render $\wh\Gamma_n$ indefinite, we floor the eigenvalues of $\wh\Gamma_n+\gamma I$ at $\gamma/2$ to ensure that its inverse square root is well defined. For $i\ne j$, define
\begin{align}
\wh h_{ij}(\gamma)\coloneqq\left\langle(\wh\Gamma_n+\gamma I)^{-1/2}\wh\Psi_i,\,(\wh\Gamma_n+\gamma I)^{-1/2}\wh\Psi_j\right\rangle.
\notag
\end{align}
Averaging over all ordered pairs of distinct observations, both within and across folds, gives
\begin{align}
\wh{\mathfrak D}_{n,\gamma}\coloneqq\frac1{n(n-1)}\sum_{i\ne j}\wh h_{ij}(\gamma).
\label{eq:feasible-u-divergence}
\end{align}

For unconditional independence, the conditional feature means and covariances reduce to marginal moments. Since the effect of estimating these moments by sample averages can be analyzed directly, we use the full sample without cross-fitting. For every $i$, set
\begin{align}
\wh\mu_{J,i}=\overline\phi_J\coloneqq\frac1n\sum_{j=1}^n\phi_J(J_j),\qquad
\wh{{\mathsf C}}_{J,i}=\wh{{\mathsf C}}_J\coloneqq\frac1n\sum_{j=1}^n\{\phi_J(J_j)-\overline\phi_J\}^{\otimes2},
\notag
\end{align}
so that \eqref{eq:reference-covariance-estimator} reduces to $\wh\Gamma_n=\wh{{\mathsf C}}_X\boxtimes\wh{{\mathsf C}}_Y$. The pair statistic and calibration remain unchanged.

\subsection{Studentization and Gaussian multiplier calibration}
\label{sec:testing-procedure}

To calibrate IRIS, we first studentize the pair statistic and then use a Gaussian multiplier bootstrap to obtain critical values. For testing, take $\gamma=\gamma_n>0$. Since the null variance of the pair statistic depends on both $P$ and $\gamma_n$, studentization puts its fluctuations under CI on a common scale. To derive the appropriate normalization, first consider the oracle statistic based on $W_{\gamma_n,P}$. Let $\mathsf M_{\gamma,P}=\EP[W_{\gamma,P}(O)^{\otimes2}]$ and define
\begin{align}
\sigma_{n,P}^2\coloneqq\EP[\langle W_{\gamma_n,P}(O_1),W_{\gamma_n,P}(O_2)\rangle^2]=\tr(\mathsf M_{\gamma_n,P}^2).
\notag
\end{align}
Under CI, $\EP[W_{\gamma_n,P}(O)]=0$, so inner products from distinct unordered pairs are uncorrelated. The average over all ordered pairs $i\ne j$ therefore has variance $2\sigma_{n,P}^2/\{n(n-1)\}$. In this subsection, we suppress the ridge argument $\gamma_n$ in the fitted pairs $\wh h_{ij}$ and their scale $\wh\sigma_n$, and write $\wh{\mathfrak D}_n=\wh{\mathfrak D}_{n,\gamma_n}$. Replacing the oracle inner products by the fitted pairs gives
\begin{align}
\wh\sigma_n^2\coloneqq\frac1{n(n-1)}\sum_{i\ne j}\wh h_{ij}^2,\qquad
\wh T_n\coloneqq\frac{\sqrt{n(n-1)}\,\wh{\mathfrak D}_n}{\sqrt2\,\wh\sigma_n}=\frac{\sum_{i\ne j}\wh h_{ij}}{\{2\sum_{i\ne j}\wh h_{ij}^2\}^{1/2}}.
\label{eq:feasible-null-statistic}
\end{align}

Even after studentization, the spectral weights in \eqref{eq:main-source-spectral-representation} determine the shape of the Gaussian quadratic approximation to the null distribution (Section~\ref{sec:uniform-null-theory}). Gaussian multiplier calibration avoids estimating these weights separately or refitting the conditional moments. Holding the fitted pairs fixed, draw $\xi_1,\ldots,\xi_n\overset{\mathrm{i.i.d.}}{\sim}N(0,1)$ and form
\begin{align}
\wh T_n^{\ast}\coloneqq\frac{\sum_{i\ne j}\xi_i\xi_j\wh h_{ij}}{\{2\sum_{i\ne j}\wh h_{ij}^2\}^{1/2}}.
\label{eq:main-multiplier-statistic}
\end{align}
When $\wh\sigma_n>0$, this centered Gaussian quadratic form has conditional variance one. Let $\hat c_n(1-\alpha)$ be the empirical $(1-\alpha)$-quantile of $B_n\to\infty$ conditionally i.i.d.\ copies of $\wh T_n^\ast$, defined by the generalized inverse. The rejection indicator for IRIS is
\begin{align}
\varphi_{n,\alpha}\coloneqq\mathds1\{\wh T_n>\hat c_n(1-\alpha)\}.
\label{eq:finite-bootstrap-test-rule}
\end{align}

\section{Theory}
\label{sec:asymptotic-theory}

This section establishes uniform asymptotic size control for IRIS without requiring convergence to a fixed limiting null distribution, characterizes uniform and local power, and derives minimax separation rates in smooth $f$-divergences. Throughout this section, $\gamma_n>0$ is deterministic and we write $\mathsf M_{n,P}\coloneqq\mathsf M_{\gamma_n,P}$. Supplementary \Cref{sec:supp-data-adaptive-ridge} treats data-dependent ridge selection under stability conditions.

Let $\cP$ denote the set of Borel probability laws on $\cX\times\cY\times\cZ$, and write
\begin{align}
\cP_0\coloneqq\{P\in\cP:X\indep Y\mid Z\},\qquad \cP_1\coloneqq\cP\setminus\cP_0.
\notag
\end{align}
For CI testing, some restriction on the null class is unavoidable. For example, in the Euclidean setting with continuous $Z$, no test valid over all absolutely continuous CI laws has nontrivial power against any absolutely continuous alternative \citep{ShahandPeters2020}. We therefore consider deterministic sequences of null and alternative classes $\cP_{0,n}\subseteq\cP_0$ and $\cP_{1,n}\subseteq\cP_1$. We state the assumptions on a generic deterministic class $\mathcal C_n\subseteq\cP$, with $\sigma_{n,P}>0$ for all $P\in\mathcal C_n$ and all sufficiently large $n$. Each result specifies the relevant class sequence, and all stochastic orders are uniform over the class under consideration.

Our analysis of null calibration and local power proceeds in two steps. We first establish distributional approximations for the oracle statistic and its multiplier analogue, treating $\Psi_P$ and $\Gamma_{\PCI}$ as known. We then control the effects of replacing these quantities by their estimators. \Cref{ass:pair-fourth-moment,ass:empirical-nuisance-rates} correspond to these two steps, respectively.

For $i\ne j$, write $h_{n,P,ij}\coloneqq\langle W_{\gamma_n,P}(O_i),W_{\gamma_n,P}(O_j)\rangle$. Let $T_n^\circ$ and $T_n^{\circ\ast}$ denote the oracle versions of \eqref{eq:feasible-null-statistic} and \eqref{eq:main-multiplier-statistic}, respectively, obtained by replacing the fitted pairs $\wh h_{ij}$ with $h_{n,P,ij}$. Recall from Section~\ref{sec:testing-procedure} that $\sigma_{n,P}^2=\EP[h_{n,P,12}^2]$.

\begin{assumption}
\label{ass:pair-fourth-moment}
For every $\varepsilon>0$,
\begin{align}
\sup_{P\in\mathcal C_n}\frac{\EP[h_{n,P,12}^2\,\mathds 1\{|h_{n,P,12}|>\varepsilon n\sigma_{n,P}\}]}{\sigma_{n,P}^2}\to0.
\label{eq:pair-fourth-moment}
\end{align}
\end{assumption}

This Lindeberg condition requires that exceptionally large inner products account for a vanishing fraction of the second moment. It underlies the Gaussian quadratic approximations to the sampling law of $T_n^\circ$ and the conditional law of $T_n^{\circ\ast}$ (Supplementary \Cref{thm:supp-spectral-compactification}). It is also necessary and sufficient for uniform ratio consistency of the oracle estimator of $\sigma_{n,P}^2$:
\begin{align}
\frac{1}{n(n-1)\sigma_{n,P}^2}\sum_{i\ne j}h_{n,P,ij}^2\xrightarrow{P}1
\notag
\end{align}
uniformly over $P\in\mathcal C_n$. Since the boundedness of the kernels implies $|h_{n,P,12}|\lesssim\gamma_n^{-1}$, a simple sufficient condition for \eqref{eq:pair-fourth-moment} is $\inf_{P\in\mathcal C_n}n\gamma_n\sigma_{n,P}\to\infty$ (Supplementary \Cref{rem:supp-pair-fourth-moment-sufficient}). In particular, this condition holds automatically in the minimax setting of Section~\ref{sec:intrinsic-source-separation}.

We now turn to the second step. To transfer the distributional approximations for $T_n^\circ$ and $T_n^{\circ\ast}$ to their feasible counterparts, we need to control both the sum of the pairwise errors, $\sum_{i\ne j}e_{ij}$ with $e_{ij}\coloneqq\wh h_{ij}-h_{n,P,ij}$, and the sum of their squares, $\sum_{i\ne j}e_{ij}^2$. The former governs the change in the numerator of \eqref{eq:feasible-null-statistic}, while the latter controls both studentization and multiplier calibration. Indeed, writing $\sigma_n^\circ$ for the oracle counterpart of $\wh\sigma_n$, we have
\begin{align}
|\wh\sigma_n-\sigma_n^\circ|^2\leq\frac{1}{n(n-1)}\sum_{i\ne j}e_{ij}^2,\qquad
\operatorname{Var}_{\xi}\left(\sum_{i\ne j}\xi_i\xi_j e_{ij}\right)=2\sum_{i\ne j}e_{ij}^2,
\notag
\end{align}
where $\operatorname{Var}_{\xi}$ denotes variance over the multipliers conditional on the data. The inequality follows from the reverse triangle inequality and the equality from the symmetry of $e_{ij}$ and the independence of the standard Gaussian multipliers.

To control $\sum_{i\ne j}e_{ij}$ and $\sum_{i\ne j}e_{ij}^2$, we separately assess the effects of estimating the interaction scores and the reference covariance operator. Since both estimators are constructed from fitted conditional feature moments, we express these effects in terms of the corresponding prediction errors. Letting $\Delta_{\mu,J,i}=\wh\mu_{J,i}-\mu_{J\mid Z,P}(Z_i)$ and $\Delta_{C,J,i}=\wh{{\mathsf C}}_{J,i}-{\mathsf C}_{J\mid Z,P}(Z_i)$, we define the empirical mean squared prediction errors by
\begin{align}
R_{\mu,J,n,P}^2\coloneqq\frac1n\sum_{i=1}^n\left\|\Delta_{\mu,J,i}\right\|_{\cH_J}^2,\qquad R_{C,J,n,P}^2\coloneqq\frac1n\sum_{i=1}^n\HSnorm{\Delta_{C,J,i}}^2.
\label{eq:empirical-cme-errors}
\end{align}

The prediction errors in \eqref{eq:empirical-cme-errors} yield the following bounds for the interaction scores and the reference covariance operator (Supplementary Section~\ref{B1}).
\begin{align}
&\left\|\frac{1}{\sqrt n}\sum_{i=1}^n\{\wh\Psi_i-\Psi_P(O_i)\}\right\|^2+\frac1n\sum_{i=1}^n\|\wh\Psi_i-\Psi_P(O_i)\|^2=O_P(E_{\mu,n,P}),\notag\\
&\HSnorm{\wh\Gamma_n-\Gamma_{\PCI}}=O_P(n^{-1/2}+E_{\Gamma,n,P}),
\notag
\end{align}
where $E_{\mu,n,P}\coloneqq R_{\mu,X,n,P}^2+R_{\mu,Y,n,P}^2+nR_{\mu,X,n,P}^2R_{\mu,Y,n,P}^2$ and $E_{\Gamma,n,P}\coloneqq n^{-1/2}(R_{C,X,n,P}+R_{C,Y,n,P}+V_{\mu C,n,P})+R_{C,X,n,P}R_{C,Y,n,P}+B_{\mu C,n,P}$. Here,
\begin{align}
B_{\mu C,n,P}\coloneqq\frac1n\sum_{i=1}^n\left\{\left\|\Delta_{\mu,X,i}\right\|_{\cH_X}^2\HSnorm{\wh{{\mathsf C}}_{Y,i}}+\HSnorm{\wh{{\mathsf C}}_{X,i}}\left\|\Delta_{\mu,Y,i}\right\|_{\cH_Y}^2\right\},
\label{eq:main-weighted-mean-covariance-bias}
\end{align}
and $V_{\mu C,n,P}^2$ is defined analogously by squaring each fitted covariance norm. Both bounds apply under cross-fitting and, for unconditional independence, under full-sample estimation, in which case $E_{\mu,n,P}+E_{\Gamma,n,P}=O_P(n^{-1})$. Since a shrinking ridge can amplify both estimation errors through the regularized inverse, we impose the following rate conditions.

\begin{assumption}
\label{ass:empirical-nuisance-rates}
Uniformly over $P\in\mathcal C_n$,
\begin{align}
E_{\mu,n,P}=o_P\left(\frac{\gamma_n\sigma_{n,P}^2}{\tr(\mathsf M_{n,P})}\right),\qquad n^{-1/2}+E_{\Gamma,n,P}=o_P\left(\frac{\gamma_n\sigma_{n,P}}{\tr(\mathsf M_{n,P})}\right).
\label{eq:class-feasible-replacement}
\end{align}
\end{assumption}

Under the null and the local alternatives considered in Section~\ref{sec:uniform-power}, \Cref{ass:empirical-nuisance-rates} implies that, uniformly over the corresponding class,
\begin{align}
\sum_{i\ne j}e_{ij}=o_P(n\sigma_{n,P}),\qquad \sum_{i\ne j}e_{ij}^2=o_P(n^2\sigma_{n,P}^2).
\notag
\end{align}
By \Cref{ass:pair-fourth-moment}, the common oracle denominator in \eqref{eq:feasible-null-statistic} and \eqref{eq:main-multiplier-statistic} is asymptotically equivalent in probability to $\sqrt{2n(n-1)}\,\sigma_{n,P}$. The two bounds above ensure that replacing the oracle pairs by their fitted counterparts changes both numerators and their common denominator by $o_P(n\sigma_{n,P})$. Thus, the distributional approximations in the first step carry over to the feasible statistics (Supplementary \Cref{sec:supp-common-reductions,sec:supp-gaussian-multiplier-bootstrap}).

To illustrate the requirements of \Cref{ass:empirical-nuisance-rates}, suppose that the fitted covariance operators admit a common $O_P(1)$ bound in Hilbert--Schmidt norm over all $i$ and $J$, and that $R_{\mu,J,n,P}$ and $R_{C,J,n,P}$ are both $O_P(r_n)$ for each $J$, where $r_n\to0$ is deterministic. Then $B_{\mu C,n,P}+V_{\mu C,n,P}^2=O_P(r_n^2)$, and hence
\begin{align}
E_{\mu,n,P}=O_P(r_n^2+nr_n^4),\qquad E_{\Gamma,n,P}=O_P(n^{-1/2}r_n+r_n^2).
\notag
\end{align}
Section~\ref{sec:uniform-null-theory} illustrates how fast the ridge may vanish for a given prediction rate under the null. Supplementary \Cref{sec:supp-polynomial-rates} gives further sufficient conditions.

\subsection{Regime-adaptive null calibration}
\label{sec:uniform-null-theory}

The spectral weights in \eqref{eq:main-source-spectral-representation} also govern the shape of the null distribution after studentization. We show that, under CI, the sampling law of $\wh T_n$ and the conditional multiplier law of $\wh T_n^\ast$ are approximated by the law of a common Gaussian quadratic form with these weights.

For a nonnegative trace-class operator $\mathsf A$ on $\HXYZ$, let $G_{\mathsf A}$ be a centered Gaussian element with covariance $\mathsf A$. Write $\PP_G$ for probability over the auxiliary Gaussian variables. Here $\PP_P$ includes all randomization in the test, and $\PP_P^\ast$ refers to the multipliers conditional on the data and the folds. Define the central Gaussian quadratic form
\begin{align}
Q_{n,P}\coloneqq\frac{\left\|G_{\mathsf M_{n,P}}\right\|^2-\tr(\mathsf M_{n,P})}{\sqrt2\,\sigma_{n,P}}.
\notag
\end{align}
We call its law the central comparison law and write $F_{n,P}$ for its cdf. Under CI, $\mathsf M_{n,P}=\Gamma_{\PCI}(\Gamma_{\PCI}+\gamma_n I)^{-1}$, which together with $\zeta_j\overset{\mathrm{i.i.d.}}{\sim}N(0,1)$ for $j\geq1$ yields
\begin{align}
Q_{n,P}\overset{d}{=}\frac{1}{\sqrt2\,\sigma_{n,P}}\sum_{j\geq1}\frac{\lambda_{j,P}}{\lambda_{j,P}+\gamma_n}(\zeta_j^2-1),\qquad \sigma_{n,P}^2=\sum_{j\geq1}\left(\frac{\lambda_{j,P}}{\lambda_{j,P}+\gamma_n}\right)^2.
\notag
\end{align}

\begin{theorem}
\label{thm:uniform-null-calibration}
Suppose that \Cref{ass:pair-fourth-moment,ass:empirical-nuisance-rates} hold with $\mathcal C_n=\cP_{0,n}$. Then
\begin{align}
\sup_{P\in\cP_{0,n}}\sup_{t\in\mathbb R}\left|\PP_P(\wh T_n\leq t)-F_{n,P}(t)\right|\to0
\label{eq:feasible-gaussian-quadratic-approximation}
\end{align}
and, for every $\varepsilon>0$,
\begin{align}
\sup_{P\in\cP_{0,n}}\PP_P\left(\sup_{t\in\mathbb R}\left|\PP_P^{\ast}(\wh T_n^{\ast}\leq t)-F_{n,P}(t)\right|>\varepsilon\right)\to0.
\label{eq:uniform-bootstrap-consistency}
\end{align}
Consequently,
\begin{align}
\sup_{P\in\cP_{0,n}}\sup_{\alpha\in(0,1)}|\PP_P(\varphi_{n,\alpha}=1)-\alpha|\to0.
\label{eq:uniform-bootstrap-size}
\end{align}
\end{theorem}

The common comparison law $F_{n,P}$ may vary with both $n$ and $P$, allowing for uniform size control in \eqref{eq:uniform-bootstrap-size} without requiring spectral convergence. For the underlying oracle approximations, Supplementary Theorem~\ref{thm:supp-spectral-compactification} and Proposition~\ref{prop:supp-sharp-rates} establish dimension-free Kolmogorov bounds and matching worst-case lower bounds for general i.i.d.\ Hilbert-space scores.

\Cref{thm:uniform-null-calibration} establishes the uniform validity of Gaussian multiplier calibration. A natural question is whether standard-normal critical values provide the same guarantee and, when they do, whether multiplier calibration offers any improvement in accuracy. To address these questions, for $\sigma_{n,P}>0$, write $\kappa_{n,P}\coloneqq\opnorm{\mathsf M_{n,P}}/\sigma_{n,P}$ and $S_{3,n,P}\coloneqq\tr(\mathsf M_{n,P}^3)/\sigma_{n,P}^3$. Under CI, $\kappa_{n,P}^2$ is the largest share of the variance of $Q_{n,P}$ contributed by a single spectral component, and $2\sqrt2\,S_{3,n,P}$ is the skewness of $Q_{n,P}$. Let $\Phi$ denote the standard normal cdf and $z_p$ its $p$-quantile.

\begin{proposition}
\label{prop:standard-normal-calibration}
\begin{enumerate}[romanparts]
\item\label{item:normal-critical-values} \textup{Normal critical values.}
Under the assumptions of \mbox{\Cref{thm:uniform-null-calibration}},
\[
 \sup_{P\in\cP_{0,n}}\sup_{0<\alpha<1}
 \big|\PP_P(\wh T_n>z_{1-\alpha})-\alpha\big|\to0
 \quad\Longleftrightarrow\quad
 \sup_{P\in\cP_{0,n}}\kappa_{n,P}\to0.
\]
The same criterion applies to \eqref{eq:uniform-bootstrap-consistency}
with $\Phi$ in place of $F_{n,P}$.
\item\label{item:normal-approximation} \textup{Normal approximation.}
For $P\in\cP_{0,n}$ with $\sigma_{n,P}>0$,
\[
 \|F_{n,P}-\Phi\|_\infty
 =\frac{S_{3,n,P}}{3\sqrt\pi}\{1+O(\kappa_{n,P}^2)\}
 \asymp S_{3,n,P},
\]
with universal implied constants.
\item\label{item:oracle-calibration} \textup{Oracle calibration.} Suppose that one of the following spectral conditions holds:
\begin{align}
\textup{(Poly)}\quad \lambda_{j,P}\asymp j^{-b},\quad b>1,\qquad \textup{(Exp)}\quad \lambda_{j,P}\asymp e^{-a_{\mathrm e}j},\quad a_{\mathrm e}>0,
\label{eq:main-source-spectral-reference-classes}
\end{align}
uniformly over $P\in\cP_{0,n}$ and $j\geq1$. For a fixed $\beta\geq1$, take the corresponding minimax ridge $\gamma_n=\gamma_n^\star$ defined in \eqref{eq:main-minimax-rates}. Let $c_p^\circ$ denote the exact conditional $p$-quantile of $T_n^{\circ\ast}$ given the data. Then, uniformly over $P\in\cP_{0,n}$,
\[
 \begin{aligned}
 \sup_{0<\alpha<1}\big|\PP_P(T_n^\circ>z_{1-\alpha})-\alpha\big|
 &=\frac{S_{3,n,P}}{3\sqrt\pi}+O(S_{3,n,P}^2),\\
 \sup_{0<\alpha<1}\big|\PP_P(T_n^\circ>c_{1-\alpha}^\circ)-\alpha\big|
 &\lesssim S_{3,n,P}^2.
 \end{aligned}
\]
\end{enumerate}
\end{proposition}

Standard-normal critical values thus provide the same uniform size guarantee if and only if the largest variance share of a single spectral component vanishes uniformly over the null class. Even then, the normal approximation error for $Q_{n,P}$ is of order $S_{3,n,P}$ and can decay slowly. For the oracle test at the minimax ridge, Gaussian multiplier calibration with exact conditional critical values captures the leading skewness correction, reducing the maximal absolute size distortion from order $S_{3,n,P}$ to at most order $S_{3,n,P}^2$. The rates in part~\textup{\ref{item:oracle-calibration}} also hold for the corresponding Kolmogorov errors, measured in root mean square for the conditional multiplier law (Supplementary \Cref{prop:oracle-ridge-accuracy}\textup{\ref{item:supp-oracle-ridge-accuracy}}). For the feasible test, however, estimation and Monte Carlo errors may affect the rate of size distortion.

If $\gamma_n\to0$ and either spectral condition in \eqref{eq:main-source-spectral-reference-classes} holds, Supplementary \Cref{lem:supp-source-spectral-effective-dimension} gives, uniformly over $P\in\cP_{0,n}$,
\begin{align}
S_{3,n,P}\asymp\kappa_{n,P}\asymp
\begin{cases}
\gamma_n^{1/(2b)}, & \textup{(Poly)},\\
\{\log(1/\gamma_n)\}^{-1/2}, & \textup{(Exp)}.
\end{cases}
\notag
\end{align}
In particular, under \textup{(Exp)} with $\gamma_n=n^{-s}$ for any fixed $s>0$, the normal approximation error in part~\textup{\ref{item:normal-approximation}} decreases only at rate $(\log n)^{-1/2}$.

In both regimes, $n\gamma_n\to\infty$ suffices for \Cref{ass:pair-fourth-moment}, and \Cref{ass:empirical-nuisance-rates} reduces to
\begin{align}
E_{\mu,n,P}=o_P(\gamma_n),\qquad n^{-1/2}+E_{\Gamma,n,P}=o_P(\gamma_n\kappa_{n,P}),
\notag
\end{align}
uniformly over $P\in\cP_{0,n}$. For example, in the setting following \Cref{ass:empirical-nuisance-rates}, $r_n=n^{-1/3}$ gives $E_{\mu,n,P}=O_P(n^{-1/3})$ and $E_{\Gamma,n,P}=O_P(n^{-2/3})$, so both assumptions hold for $\gamma_n=n^{-s}$ with $0<s<1/3$ in either regime. Supplementary \Cref{sec:supp-polynomial-rates} gives further sufficient conditions.

\subsection{Uniform and local power}
\label{sec:uniform-power}

We next ask how large the regularized divergence must be for the test to detect departures from CI. To compare the signal with the scale of the pair statistic, define the standardized separation for $P\in\cP$ with $\sigma_{n,P}>0$ by
\begin{align}
\Delta_{n,P}\coloneqq\frac{\sqrt{n(n-1)}\,\Dfun{\gamma_n}{P}}{\sigma_{n,P}}.
\label{eq:standardized-separation}
\end{align}
Indeed, replacing the oracle scale estimator $\sigma_n^\circ$ in $T_n^\circ$ by its population counterpart $\sigma_{n,P}$ yields a statistic with expectation $\Delta_{n,P}/\sqrt2$. For $c>0$, let
\begin{align}
\cP_{1,n}^{\Delta}(c)\coloneqq\left\{P\in\cP_{1,n}:\sigma_{n,P}>0,\ \Delta_{n,P}\geq c\right\}.
\notag
\end{align}

\begin{theorem}
\label{thm:uniform-ridge-power}
Fix $\alpha\in(0,1)$. Suppose that, for some $c_0>0$, \Cref{ass:empirical-nuisance-rates} holds with $\mathcal C_n=\cP_{1,n}^{\Delta}(c_0)$. Then
\begin{enumerate}[romanparts]
\item\label{item:power-fixed-target} For every target power $\pi\in(\alpha,1)$, there exists a finite $c_\pi\geq c_0$ such that
\begin{align}
\liminf_{n\to\infty}\inf_{P\in\cP_{1,n}^{\Delta}(c_\pi)}\PP_P(\varphi_{n,\alpha}=1)\geq\pi.
\label{eq:nontrivial-uniform-ridge-power}
\end{align}
\item\label{item:power-consistency} For every sequence $c_n\to\infty$,
\begin{align}
\inf_{P\in\cP_{1,n}^{\Delta}(c_n)}\PP_P(\varphi_{n,\alpha}=1)\to1.
\notag
\end{align}
\end{enumerate}
\end{theorem}

\Cref{thm:uniform-ridge-power} guarantees power uniformly over signal directions once the standardized separation is sufficiently large. This result does not require \Cref{ass:pair-fourth-moment}. At bounded separation, however, does $\Delta_{n,P}$ alone determine local power?

To address this question, for $\gamma>0$, define $\eta_{\gamma,P}\coloneqq\EP[W_{\gamma,P}(O)]$ and $\mathsf C_{\gamma,P}\coloneqq\Cov_P(W_{\gamma,P}(O))$. Let $\eta=\eta_{\gamma_n,P}$ and $\mathsf C=\mathsf C_{\gamma_n,P}$. Define the noncentral Gaussian quadratic form
\begin{align}
Q_{n,P}^{\mathrm{loc}}&\coloneqq\frac{\|G_{\mathsf C}+\sqrt{n-1}\,\eta\|^2-\tr(\mathsf C)}{\sqrt2\,\sigma_{n,P}}
\notag\\
&=\frac{\|G_{\mathsf C}\|^2-\tr(\mathsf C)}{\sqrt2\,\sigma_{n,P}}+\frac{\sqrt{2(n-1)}\,\langle G_{\mathsf C},\eta\rangle}{\sigma_{n,P}}+d_{n,P},
\notag
\end{align}
where $d_{n,P}=\E_G[Q_{n,P}^{\mathrm{loc}}]=\sqrt{(n-1)/n}\,\Delta_{n,P}/\sqrt2$. We call $Q_{n,P}^{\mathrm{loc}}$ the local form and its law the local comparison law. At bounded separation, this law approximates the sampling law of $\wh T_n$, accounting for the mean shift under the alternative. The multiplier-weighted scores, however, have conditional mean zero, and the central comparison law continues to approximate the conditional law of $\wh T_n^\ast$. For $p\in(0,1)$, let $c_{n,P}(p)$ denote the $p$-quantile of the central form $Q_{n,P}$.

For fixed $C<\infty$, let
\begin{align}
\cP_{1,n}^{\mathrm{loc}}(C)\coloneqq\left\{P\in\cP_{1,n}:\sigma_{n,P}>0,\ \Delta_{n,P}\leq C\right\}.
\notag
\end{align}

\begin{theorem}
\label{thm:regime-adaptive-local-power}
Suppose that \Cref{ass:pair-fourth-moment,ass:empirical-nuisance-rates} hold with $\mathcal C_n=\cP_{1,n}^{\mathrm{loc}}(C)$. Then
\begin{align}
\sup_{P\in\cP_{1,n}^{\mathrm{loc}}(C)}\sup_{\alpha\in(0,1)}\left|\PP_P(\varphi_{n,\alpha}=1)-\PP_G(Q_{n,P}^{\mathrm{loc}}>c_{n,P}(1-\alpha))\right|\to0.
\label{eq:alternative-local-power-approximation}
\end{align}
\end{theorem}

\Cref{thm:regime-adaptive-local-power} shows that, even at fixed $\Delta_{n,P}$, local power can depend on the direction of $\eta$. Indeed, the variance of the linear term in $Q_{n,P}^{\mathrm{loc}}$ is
\begin{align}
\Var_G\left(\frac{\sqrt{2(n-1)}\,\langle G_{\mathsf C},\eta\rangle}{\sigma_{n,P}}\right)=\frac{2(n-1)\langle\eta,\mathsf C\eta\rangle}{\sigma_{n,P}^2}\leq 2\Delta_{n,P}\kappa_{n,P},
\notag
\end{align}
where the inequality follows from $\mathsf C\preceq\mathsf M_{n,P}$ and $\|\eta\|^2=\Dfun{\gamma_n}{P}$. Thus, this variance depends on the alignment of the signal with the eigenspaces of $\mathsf C$ but vanishes at bounded separation when $\kappa_{n,P}\to0$.

Under the assumptions of \Cref{thm:regime-adaptive-local-power}, take any deterministic subclass $\mathcal D_n\subseteq\cP_{1,n}^{\mathrm{loc}}(C)$ satisfying $\sup_{P\in\mathcal D_n}\kappa_{n,P}\to0$. Then \eqref{eq:alternative-local-power-approximation} reduces to the Gaussian-shift power curve
\begin{align}
\PP_P(\varphi_{n,\alpha}=1)=1-\Phi\!\left(z_{1-\alpha}-\frac{\Delta_{n,P}}{\sqrt2}\right)+o(1)
\notag
\end{align}
uniformly over $P\in\mathcal D_n$ and $\alpha\in(0,1)$ (Supplementary \Cref{cor:supp-local-power-spectral-regimes}). In this regime, $\Delta_{n,P}$ alone determines local power to first order at each level $\alpha$.

\subsection{Minimax separation in smooth \texorpdfstring{$f$}{f}-divergences}
\label{sec:intrinsic-source-separation}

Section~\ref{sec:uniform-power} characterizes power in terms of the regularized divergence, which increases to Pearson divergence for each fixed $P$ as the ridge vanishes (\Cref{thm:projected-chi-square}). Can a shrinking ridge retain a positive fraction of Pearson divergence uniformly as alternatives approach CI? Can IRIS attain the same minimax separation rate as if $\PCI$ were known?

Suppose that \Cref{ass:mu-kernels} holds. Fix $\beta>0$ and assume that the null classes $\cP_{0,n}$ are eventually nonempty and satisfy either \textup{(Poly)} or \textup{(Exp)} in \eqref{eq:main-source-spectral-reference-classes}. For examples of eigenvalue decay for Gaussian and periodic spline kernels, see \citet{BachJordan2002} and \citet{HarchaouiBachMoulines2008}.

For each $Q\in\cP_{0,n}$, we consider departures from CI with $\PCI=Q$, thereby fixing both the $(X,Z)$- and $(Y,Z)$-marginals and hence the reference covariance operator. For fixed $0<\underline\ell<1<\overline\ell<\infty$, let $\cP_n$ consist of all laws $P$ with $\PCI\in\cP_{0,n}$, $P\ll\PCI$, and
\begin{align}
\underline\ell\leq\frac{\mathrm{d}P}{\mathrm{d}\PCI}\leq\overline\ell\quad \PCI\text{-a.s.},\qquad
\sum_j\lambda_{j,P}^{-\beta}\delta_{j,P}^2\leq1.
\label{eq:main-source-spectral-class}
\end{align}
The source condition in \eqref{eq:main-source-spectral-class} limits the Pearson signal in directions of small reference variance. In particular, $\sum_{\lambda_{j,P}<t}\delta_{j,P}^2\leq t^\beta$ for every $t>0$.

Let $f:(0,\infty)\to\mathbb R$ be convex on its domain and twice continuously differentiable near $1$, with $f(1)=0$ and $f''(1)>0$. For $\rho\geq0$, define
\begin{align}
\cP_n^f(\rho)\coloneqq\left\{P\in\cP_n:\int f\!\left(\frac{\mathrm{d}P}{\mathrm{d}\PCI}\right)\,\mathrm{d}\PCI\geq\rho\right\}.
\label{eq:main-f-divergence-alternatives}
\end{align}
This class of divergences includes Pearson, Kullback--Leibler, squared Hellinger and Jensen--Shannon divergences. Under the likelihood-ratio bounds in \eqref{eq:main-source-spectral-class}, each is uniformly comparable to Pearson divergence over $\cP_n$ (Supplementary \Cref{lem:supp-f-divergence-comparison}). Within $\cP_n$, we test CI against $f$-divergence alternatives,
\begin{align}
H_0:P\in\cP_{0,n}\qquad\text{versus}\qquad H_1(\rho):P\in\cP_n^f(\rho),\qquad \rho>0.
\notag
\end{align}

To see how much Pearson divergence regularization retains, suppose $\beta\geq1$ and write $d=\chi^2(P\|\PCI)>0$. Applying Jensen's inequality to the spectral representation in \eqref{eq:main-source-spectral-representation} with weights $\delta_{j,P}^2/d$ and using the source condition in \eqref{eq:main-source-spectral-class} gives
\begin{align}
\Dfun{\gamma}{P}\geq\frac{d}{1+\gamma\left(\sum_j\lambda_{j,P}^{-\beta}\delta_{j,P}^2/d\right)^{1/\beta}}\geq\frac{d}{1+\gamma d^{-1/\beta}}.
\notag
\end{align}
Thus, for every fixed $c>0$, regularization retains at least a fraction $(1+c^{-1/\beta})^{-1}$ of the Pearson signal whenever $d\geq c\gamma^\beta$.

On the other hand, \eqref{eq:standardized-separation} measures the regularized signal relative to a scale of order $\sigma_{n,P}/n$. Under CI, the spectral estimates in Section~\ref{sec:uniform-null-theory} give $\sigma_{n,P}\asymp\gamma_n^{-1/(2b)}$ under \textup{(Poly)} and $\sigma_{n,P}\asymp\sqrt{\log(1/\gamma_n)}$ under \textup{(Exp)} as $\gamma_n\to0$. The likelihood-ratio bounds in \eqref{eq:main-source-spectral-class} ensure that these orders hold uniformly over $\cP_n$. Balancing $\gamma_n^\beta$ with $\sigma_{n,P}/n$ leads to the following separation and ridge sequences for $n\geq3$,
\begin{align}
\rho_n^\star\coloneqq
\begin{cases}
n^{-2b\beta/(2b\beta+1)}, & \textup{(Poly)},\\[1mm]
\sqrt{\log n}/n, & \textup{(Exp)},
\end{cases}
\qquad
\gamma_n^\star\coloneqq(\rho_n^\star)^{1/\beta}.
\label{eq:main-minimax-rates}
\end{align}
We henceforth take $\gamma_n=\gamma_n^\star$. At this ridge, $S_{3,n,P}\asymp\kappa_{n,P}\asymp(n\rho_n^\star)^{-1}$ uniformly over $P\in\cP_{0,n}$ in both regimes.

A direct application of \Cref{ass:empirical-nuisance-rates} at this ridge would impose substantial smoothness restrictions. Indeed, the $n^{-1/2}$ term in \eqref{eq:class-feasible-replacement} alone requires $n^{-1/2}=o(\gamma_n^\star/(n\rho_n^\star))$, or equivalently $\beta>2+1/(2b)$ under \textup{(Poly)} and $\beta>2$ under \textup{(Exp)}. By analyzing the sampling variation of $\wh\Gamma_n$ jointly with the pair statistic, we remove these restrictions. Specifically, it suffices that, uniformly over $P\in\cP_n$,
\begin{align}
E_{\mu,n,P}=o_P(\gamma_n^\star),\qquad E_{\Gamma,n,P}=o_P\left(\frac{\gamma_n^\star}{n\rho_n^\star}\right).
\label{eq:main-intrinsic-nuisance-rates}
\end{align}

\begin{theorem}
\label{thm:intrinsic-detection-phase-transition}
Fix $\alpha\in(0,1)$ and suppose $\beta\geq1$.
\begin{enumerate}[romanparts]
\item\label{item:minimax-achievability} \emph{Achievability.} Suppose either \eqref{eq:main-intrinsic-nuisance-rates} holds or $\cZ$ is a singleton and the marginal feature means and covariances are estimated from the full sample without cross-fitting. Then
\begin{align}
\sup_{P\in\cP_{0,n}}\left|\PP_P(\varphi_{n,\alpha}=1)-\alpha\right|\to0.
\label{eq:main-source-spectral-level}
\end{align}
For every fixed $c>0$,
\begin{align}
\liminf_{n\to\infty}\inf_{P\in\cP_n^f(c\rho_n^\star)}\PP_P(\varphi_{n,\alpha}=1)>\alpha.
\label{eq:main-source-spectral-boundary-power}
\end{align}
For every $\pi\in(\alpha,1)$, there exists $0<C_\pi<\infty$ such that
\begin{align}
\liminf_{n\to\infty}\inf_{P\in\cP_n^f(C_\pi\rho_n^\star)}\PP_P(\varphi_{n,\alpha}=1)\geq\pi.
\label{eq:main-source-spectral-power}
\end{align}
Moreover, for every sequence $M_n\to\infty$,
\begin{align}
\inf_{P\in\cP_n^f(M_n\rho_n^\star)}\PP_P(\varphi_{n,\alpha}=1)\to1.
\label{eq:main-source-spectral-consistency}
\end{align}

\item\label{item:minimax-converse} \emph{Minimax converse.} For every $\pi\in(\alpha,1)$, there exists $c_\pi>0$ such that, for every sequence of measurable test functions $\psi_n:(\cX\times\cY\times\cZ)^n\to[0,1]$ with
\begin{align}
\limsup_{n\to\infty}\sup_{P\in\cP_{0,n}}\EP[\psi_n]\leq\alpha,
\notag
\end{align}
\begin{align}
\limsup_{n\to\infty}\inf_{P\in\cP_n^f(c_\pi\rho_n^\star)}\EP[\psi_n]\leq\pi.
\label{eq:main-source-spectral-minimax-small-constant}
\end{align}
\end{enumerate}
\end{theorem}

Under \Cref{thm:intrinsic-detection-phase-transition}\textup{\ref{item:minimax-achievability}}, $\sup_{P\in\cP_n}\kappa_{n,P}\to0$ at $\gamma_n^\star$, and the Gaussian-shift power approximation following \Cref{thm:regime-adaptive-local-power} holds uniformly over $\cP_n$ for each fixed $\alpha\in(0,1)$. The signal retention bound above ensures that $\Delta_{n,P}$ is bounded away from zero uniformly over $\cP_n^f(c\rho_n^\star)$ for every fixed $c>0$, yielding \eqref{eq:main-source-spectral-boundary-power}.

\Cref{thm:intrinsic-detection-phase-transition} establishes $\rho_n^\star$ as the minimax separation rate. For $0<\rho_n=o(\rho_n^\star)$, nestedness of the alternative classes and \eqref{eq:main-source-spectral-minimax-small-constant} imply that every asymptotically level-$\alpha$ test has worst-case power at most $\alpha+o(1)$. Moreover, the lower bound holds even for a singleton null class $\cP_{0,n}=\{Q_n\}$, in which case all alternatives share the same known CI reference law $Q_n$. Thus, under \Cref{thm:intrinsic-detection-phase-transition}\textup{\ref{item:minimax-achievability}}, estimating the conditional moments incurs no loss in the separation rate.

Supplementary \Cref{sec:supp-generic-minimax-compatibility} gives sufficient prediction rates for \eqref{eq:main-intrinsic-nuisance-rates} when $\beta>1$. At $\beta=1$, however, \eqref{eq:main-intrinsic-nuisance-rates} requires $E_{\Gamma,n,P}=o_P(n^{-1})$, which does not follow even from root-$n$ prediction rates alone. The following example establishes minimax optimality even at $\beta=1$ by controlling the estimation errors after reference normalization directly (Supplementary \Cref{sec:supp-binary-minimax}).

\begin{example}
\label{ex:binary-continuous-z}
For binary $X$ and $Y$ with nondegenerate conditional distributions, \eqref{eq:extended-pearson-equality} reduces to
\begin{align}
\chi^2(P\|\PCI)=\EP\!\left[\operatorname{Corr}_P(X,Y\mid Z)^2\right].
\notag
\end{align}
Thus, conditional correlations of opposite signs do not cancel across values of $Z$.

Let $Z$ be uniform on the circle $[0,1)$. Suppose that each conditional probability $p_J(z)=\PP_P(J=1\mid Z=z)$ is uniformly bounded away from zero and one and uniformly $s$-H\"older on each interval of a fixed, known finite partition, with $1/2<s\leq1$. For $Q=\PCI$, the kernels in Supplementary \Cref{sec:supp-detection-boundary} give $\lambda_{j,Q}\asymp j^{-2}$.

Divide each interval into $\lfloor\sqrt n/\log n\rfloor$ equal cells. In each training sample, the cell means $\wh p_J$, set to $1/2$ on empty cells, satisfy $\|\wh p_J-p_J\|_{L^4(P_Z)}=o_P(n^{-1/4})$ uniformly over $P\in\cP_n$. With the corresponding Bernoulli variance estimates and the orthogonal covariance score in \eqref{eq:reference-covariance-estimator}, IRIS attains the same minimax separation rate as if both conditional probabilities were known. On the source class \eqref{eq:main-source-spectral-class}, for every fixed $\beta\geq1$, the ridge and separation rate are
\begin{align}
\gamma_n^\star=n^{-4/(4\beta+1)},\qquad \rho_n^\star=n^{-4\beta/(4\beta+1)}.
\notag
\end{align}
In particular, at $\beta=1$ the minimax separation rate for the $L^2(P_Z)$ norm of the conditional correlation is $n^{-2/5}$.
\end{example}

To isolate the effect of the shrinking ridge, we compare IRIS with two benchmarks that use the same fitted interaction scores, studentization and multiplier calibration. Their pair kernels are
\begin{align}
\wh h_{ij}^{\mathrm{unnorm}}\coloneqq\langle\wh\Psi_i,\wh\Psi_j\rangle,\qquad
\wh h_{ij}^{\mathrm{fix}}\coloneqq\wh h_{ij}(\bar\gamma),
\label{eq:main-benchmark-pairs}
\end{align}
where $\bar\gamma>0$ is fixed. Write $\varphi_{n,\alpha}^{\mathrm{unnorm}}$ and $\varphi_{n,\alpha}^{\mathrm{fix}}$ for the corresponding tests. Here $a_n\ll b_n$ means $a_n=o(b_n)$.

\begin{proposition}
\label{prop:main-fixed-whitening-gap}
Suppose the achievability conditions of \cref{thm:intrinsic-detection-phase-transition} hold. In either spectral regime, the unnormalized and fixed-ridge tests share the worst-case separation rate $r_n\coloneqq n^{-\beta/(\beta+1)}$ in Pearson divergence. Moreover, there exists a sequence $P_n\in\cP_n$ such that
\begin{align}
\rho_n^\star\ll\int f\!\left(\frac{\mathrm{d}P_n}{\mathrm{d}P_n^{\mathrm{CI}}}\right)\,\mathrm{d}P_n^{\mathrm{CI}}\ll r_n
\notag
\end{align}
and
\begin{align}
\PP_{P_n}(\varphi_{n,\alpha}=1)\to1,\qquad
\PP_{P_n}(\varphi_{n,\alpha}^{\mathrm{unnorm}}=1)\to\alpha,\qquad
\PP_{P_n}(\varphi_{n,\alpha}^{\mathrm{fix}}=1)\to\alpha.
\label{eq:main-benchmark-power-gap}
\end{align}
\end{proposition}

To see why the benchmarks have a slower separation rate, consider a Pearson signal of magnitude $d$ concentrated in a single direction with $\lambda_{j,P}\asymp d^{1/\beta}$, as permitted by the source condition. Both benchmark weights are then of order $\lambda_{j,P}$, leaving a signal of order $d^{1+1/\beta}$. Equating this with their null scale $n^{-1}$ gives $d\asymp n^{-\beta/(\beta+1)}$. Along the alternatives in \eqref{eq:main-benchmark-power-gap}, the weight at $\gamma_n^\star$ tends to one. Supplementary \Cref{prop:supp-benchmark-separation} gives matching bounds for both benchmarks.

\section{Simulations and real data analysis}
\label{sec:numerical-illustration}

We examine how the spectrum affects null calibration and local power and compare the detection boundaries of three tests.

For the kernel score tests, we estimate conditional moments by five-fold cross-fitting and use $4{,}999$ Gaussian multiplier draws per dataset
($1{,}999$ in \cref{sec:main-sim-comparison}).
For resampling tests with $B_n$ draws, we report $p=(B+1)/(B_n+1)$,
where $B$ counts resampled statistics at least as large as the observed statistic.
Supplementary \Cref{sec:supp-additional-numerical-details}
gives the simulation settings and compares orthogonal and plug-in
covariance estimation.

\subsection[Null calibration]{Null calibration}
\label{sec:main-sim-null}

We compare Gaussian multiplier and standard-normal critical values
for the same studentized statistic across three spectral designs.

\begin{figure}[!htb]
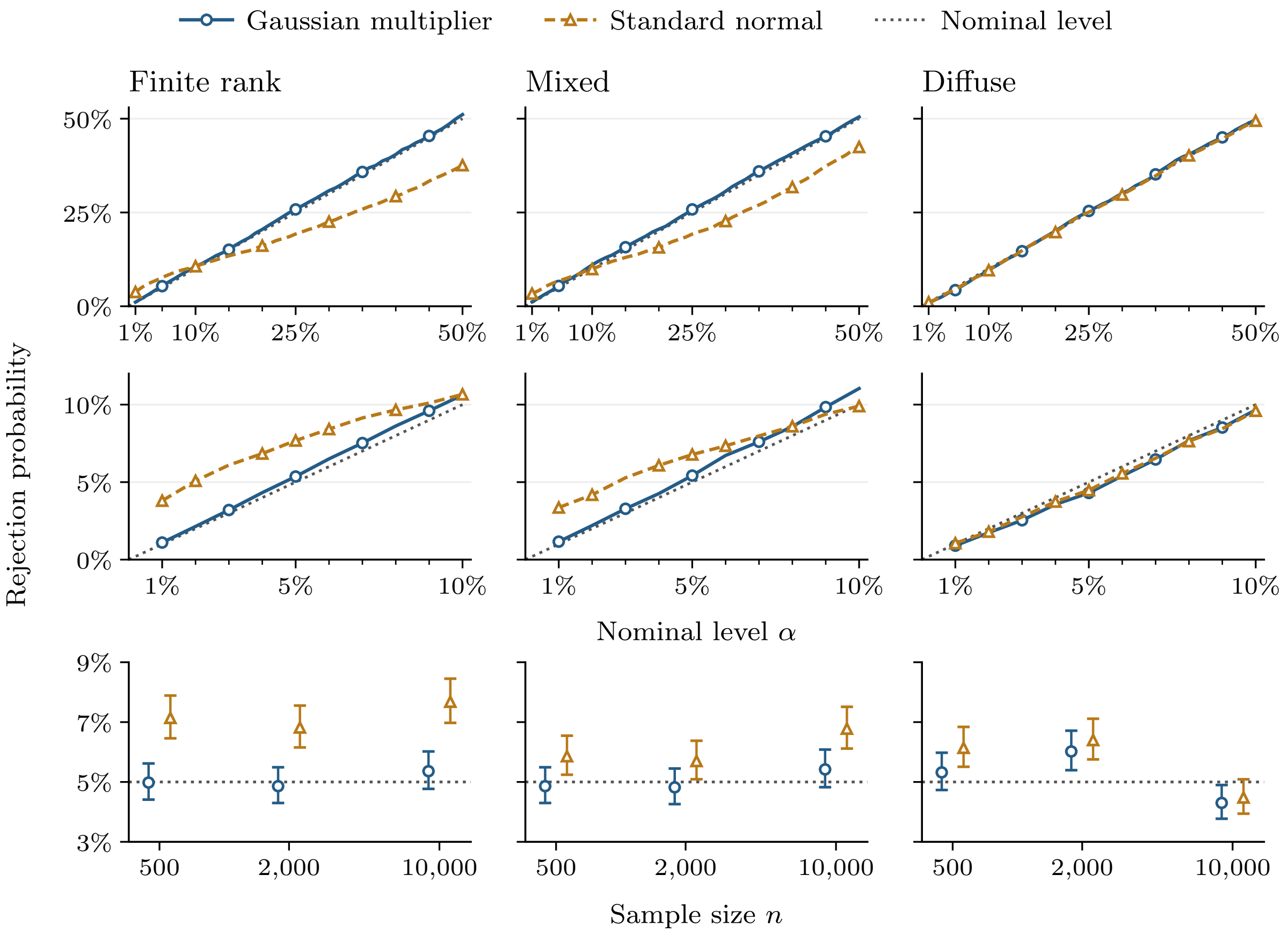

 \centering
 \NullCalibrationFigure
 \caption{Null rejection rates with estimated conditional moments. The top two
 rows use $n=10{,}000$. The bottom row shows size at $5\%$ with pointwise
 $95\%$ Wilson intervals.}
\label{fig:main-null-calibration}
\end{figure}

The null calibration and local power experiments share a binary-response
model. We draw $n$ i.i.d.\ observations with
$Z\sim\operatorname{Bernoulli}(1/2)$ and $X\mid Z=z$ uniform on
$\{1,\ldots,r_z\}$. The entries below give the category counts $(r_0,r_1)$.
\[
\begin{array}{r@{\qquad}c@{\qquad}c@{\qquad}c}
 n & \text{Finite rank} & \text{Mixed} & \text{Diffuse}\\
 500      & (2,2) & (2,50)  & (50,50)\\
 2{,}000  & (2,2) & (2,200) & (200,200)\\
 10{,}000 & (2,2) & (2,\,1{,}000) & (1{,}000,\,1{,}000)
\end{array}
\]
Given $X=x$ and $Z=z$, we draw $Y$ according to
\begin{equation}
 \PP(Y=y\mid X=x,Z=z)=\frac{1+y\,\theta_z c_{r_z}(x)}{2},
 \qquad y\in\{-1,1\}.
 \label{eq:main-binary-response}
\end{equation}
Here $c_{r_z}(x)=-1$ for $x\le r_z/2$ and $+1$ otherwise.
Since the two halves are equally likely given $Z=z$, $Y$ is uniform on
$\{-1,1\}$ in that stratum and
$\operatorname{Corr}(Y,c_{r_z}(X)\mid Z=z)=\theta_z$.
For fixed category counts, varying the correlations preserves both
conditional marginals. The resulting laws share the CI reference
distribution $\PCI$ obtained by setting $\theta_0=\theta_1=0$.

With Dirac kernels on $X$, $Y$, and $Z$, stratum $z$ contributes $r_z-1$
positive eigenvalues to $\Gamma_{\PCI}$, each equal to $1/(4r_z)$.
We estimate the two conditional marginal distributions by their empirical
frequencies within each training stratum.

At the $5\%$ level, multiplier rejection rates ranged from $4.30\%$ to
$6.02\%$ across the nine settings (\Cref{fig:main-null-calibration}).
At $n=10{,}000$, standard-normal critical values gave rejection rates of
$7.68\%$ and $6.78\%$ in the finite-rank and mixed designs, respectively.
The two calibrations gave similar rates in the diffuse design at this
sample size.

\subsection[Local power]{Local power}
\label{sec:main-sim-local}

At fixed standardized separation $\Delta$, we vary the fraction $w$
of the squared filtered signal in stratum $0$. In the mixed design,
$w=0$ places the signal in the small-eigenvalue subspace and $w=1$ in
the large-eigenvalue direction. In the diffuse design, the two strata
have identical spectra.

For $\Delta=0.5,1,\ldots,4$ and $w\in\{0,1/4,1/2,3/4,1\}$, we set
$\theta_0,\theta_1\geq0$ in \eqref{eq:main-binary-response} before sampling
(Supplementary equations
\eqrefs{eq:supp-local-power-density,eq:supp-local-power-calibration}).

\begin{figure}[!htb]
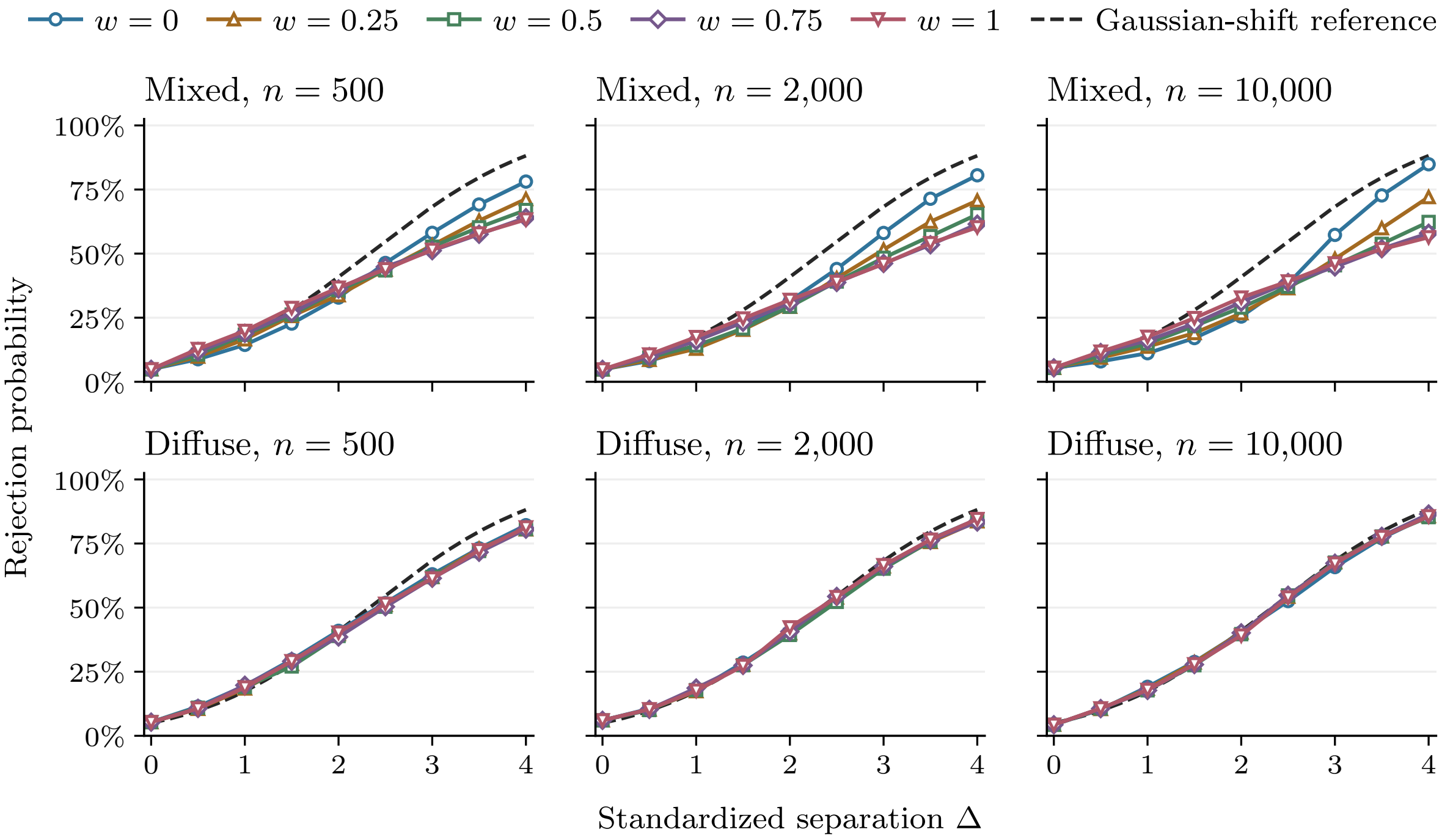

 \centering
 \LocalPowerFigure
 \caption{Local power of the $5\%$ multiplier test with estimated conditional
 moments. The dashed curve shows the Gaussian-shift reference
 $1-\Phi(z_{0.95}-\Delta/\sqrt{2})$.}
\label{fig:main-power-curves}
\end{figure}

In the mixed design at $n=10{,}000$, the $5\%$ multiplier test had
higher power for $w=1$ than for $w=0$ at $\Delta=2$
(\Cref{fig:main-power-curves}). At $\Delta=4$, the ordering reversed
and power was $28.5$ percentage points higher for $w=0$. In the diffuse
design, power varied by at most $3$ percentage points across allocations
at fixed $n$ and $\Delta$.

The quadratic approximation in \eqref{eq:alternative-local-power-approximation}
captured the reversal. Across the $120$ mixed-design alternatives, its
mean absolute difference from empirical power was $1.03$ percentage
points, compared with $11.26$ for the Gaussian shift. Both errors were
small in the diffuse design
(Supplementary \Cref{sec:supp-local-power}).

\subsection[Detection boundary]{Detection boundary}
\label{sec:main-sim-boundary}

We compare the estimated Pearson divergence $\wh\rho_{50}$ required
for $50\%$ power at the nominal $5\%$ level in a special case of
\Cref{ex:binary-continuous-z} with conditional correlation $h_{\rho,\beta}(Z)$.
As the Pearson divergence
$\rho=\mathbb E[h_{\rho,\beta}(Z)^2]$ decreases, we shift the signal to
higher frequencies while maintaining equality in the source constraint
in \eqref{eq:main-source-spectral-class}.

We compare IRIS with the unnormalized test (Unnorm) and the fixed-ridge
test (Fixed). All three use the same periodic kernel on $Z$ ($b=2$),
cross-fitted cell means and multiplier draws
(Supplementary \Cref{sec:supp-detection-boundary}).

\begin{figure}[!htb]
 \centering
 \DetectionBoundaryFigure
 \caption{Estimated Pearson divergence required for $50\%$ power at the
 nominal $5\%$ level, based on $2{,}000$ replications per condition.
 Solid lines are least-squares fits on logarithmic scales. The table
 compares the fitted slopes across all five sample sizes with the
 theoretical separation-rate exponents.}
 \label{fig:main-detection-boundary}
\end{figure}

For all three source indices, $\wh\rho_{50}$ decreased faster with $n$
for IRIS than for either benchmark
(\Cref{fig:main-detection-boundary}). The fitted slopes for IRIS were close to the
theoretical exponents in \eqref{eq:main-minimax-rates}. At $n=10{,}000$,
IRIS required $13\%$, $20\%$ and $28\%$ of the
Pearson divergence needed by Unnorm for $\beta=1$,
$3/2$ and $2$, respectively.

\subsection[Gaussian-mixture comparison]{Gaussian-mixture comparison}
\label{sec:main-sim-comparison}

We examine how reference normalization affects power across dependence
patterns at a fixed Pearson divergence $\rho=2/25$.
We compare IRIS and Unnorm with GCM \citep{ShahandPeters2020},
conditional distance covariance (CdCov)
\citep{Wangetal2015a}, and CMIknn \citep{Runge2018}.

\begin{figure}[!htb]
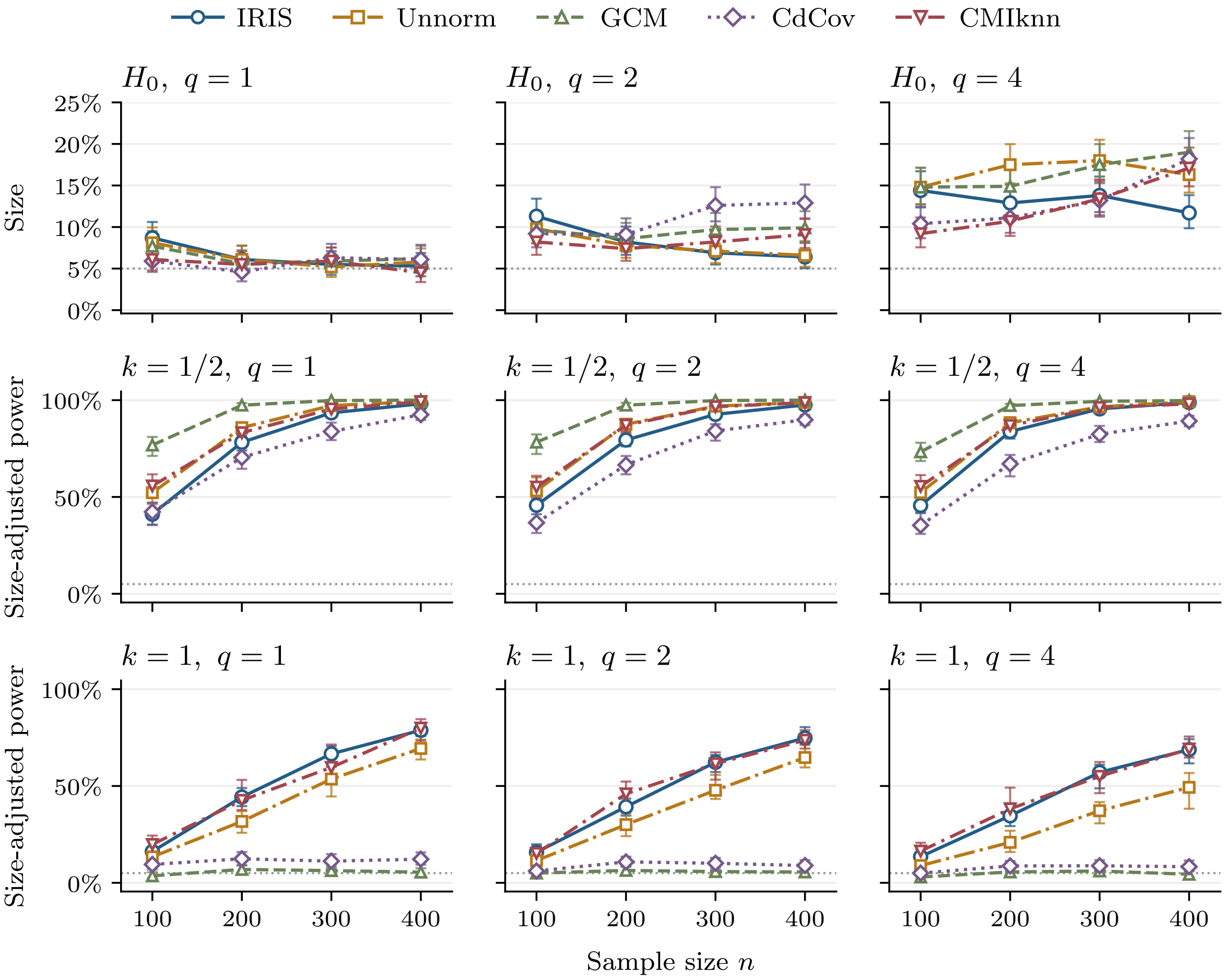

 \centering
 \AdjustedPowerFigure
 \caption{Null rejection rates at the $5\%$ level (top) and size-adjusted power
 at Pearson divergence $\rho=2/25$ for $k=1/2$ (middle) and $k=1$ (bottom).
 Bars give pointwise $95\%$ Wilson intervals for size and paired bootstrap
 intervals for power ($1{,}999$ resamples with recalibrated null cutoffs).}
 \label{fig:main-gaussian-comparison}
\end{figure}

We draw $Z\sim N(0,I_3)$ and, given $Z=z$, draw
$X$ from the Gaussian mixture
\[
 (1-p_q(z))N(-0.8,0.6^2)+p_q(z)N(0.8,0.6^2),
 \qquad p_q(z)\coloneqq\tfrac12+\tfrac25\sqrt{\tfrac25}\cos(2\pi q\Phi(z_1)).
\]
Here $q\in\{1,2,4\}$ counts the cycles of the mixture weight as the
percentile $\Phi(z_1)$ runs from zero to one. Write $f_z$ and $F_z$ for
the mixture density and cdf. Given $X=x$ and $Z=z$, we then draw $Y$
from the density
\[
 f_z(y)\{1+\sqrt{\rho}\,h_k(F_z(x))h_k(F_z(y))\},
 \qquad h_k(u)\coloneqq\sqrt2\cos(2\pi ku),\qquad k\in\{1/2,1,2\}.
\]
At $\rho=0$, $X$ and $Y$ are independent draws from the same mixture
given $Z=z$. Since $h_k$ has mean zero and unit $L^2[0,1]$ norm, both
conditional marginals remain $F_z$ and the population Pearson divergence
is $\rho$ for every $q$ and $k$.

Under the alternatives, the conditional ranks $F_z(X)$ and $F_z(Y)$
tend to be low together or high together at $k=1/2$. At $k=1$, the
conditional ranks are uncorrelated, yet pairs of central ranks and pairs
of extreme ranks, even in opposite tails, occur more often than under CI.

All five tests use the same samples at $n\in\{100,200,300,400\}$.
For each $(n,q)$, we calibrate each test to reject $5\%$ of the null
samples in expectation. Supplementary \Cref{sec:supp-gaussian-comparison}
gives the implementation details and raw power.

At $n=400$ and $q=4$, the IRIS rejection rate at the nominal $5\%$
level was $11.7\%$ with estimated conditional moments and $4.7\%$
with known moments on the same $1{,}000$ null samples.

\Cref{fig:main-gaussian-comparison} shows null rejection rates and
size-adjusted power. Across the $12$ combinations of $n$ and $q$, the
estimated power difference (IRIS minus Unnorm) ranged from $-11.1$ to
$-0.4$ percentage points at $k=1/2$ and from $2.8$ to $19.8$
points at $k=1$. At $n=400$, $q=4$ and $k=1$, estimated size-adjusted
power was $68.8\%$ for IRIS, $49.3\%$ for Unnorm and $69.1\%$
for CMIknn. At $k=2$, the maximum across all five tests and all
$(n,q)$ was $7.6\%$.

\subsection{Intracranial EEG and postoperative seizure outcome}
\label{sec:epilepsy-eeg}

Estimates of the probability of complete seizure freedom 12 months after
epilepsy surgery can inform preoperative counseling. High-frequency
oscillations recorded on intracranial EEG have been studied as markers
of seizure-generating tissue
\citep{jacobs2010hfo,zweiphenning2022hfo,dimakopoulos2025hfo}.
The same mean rate of candidate events can reflect activity concentrated
at a few electrode contacts or spread across many. We therefore test
whether the empirical distribution \(X_i\) of log-transformed event rates
across contacts is associated with postoperative seizure outcome \(Y_i\),
conditional on the mean rate, contact count, age, sex and recording center.

We used version~1.1.3 of
\href{https://doi.org/10.18112/openneuro.ds005398.v1.1.3}{OpenNeuro dataset ds005398}
\citep{Zhangetal2026OpenNeuro}.
Of the 162 patients who underwent resection, we analyzed the 159 with
preoperative grid or strip recordings. Each patient contributed one
observation. We processed the first five minutes of each patient's sleep
recording at 1~kHz using a common average reference. For patient \(i\),
let \(r_{ij}\) denote the rate of candidate events per minute detected
at contact \(j\) by an 80--300~Hz short-time energy detector. With \(m_i\)
denoting the number of eligible contacts, including those with no events,
we set
\[
 X_i=\frac{1}{m_i}\sum_{j=1}^{m_i}\delta_{\log(1+r_{ij})},
 \qquad
 \bar r_i=\frac{1}{m_i}\sum_{j=1}^{m_i}r_{ij}.
\]
Under the 12-month outcome definition of
\citet{zhang2025hfo}, 110 patients were completely seizure-free (Engel IA)
and 49 had other outcomes.

For \(X\), we used the Gaussian kernel \(\exp(-W_2^2/h^2)\), where \(W_2\)
is the \(2\)-Wasserstein distance and \(h\) its median over distinct patient
pairs. For \(Y\), we used the equality kernel
\(k_Y(y,y')=\mathds{1}\{y=y'\}\). For \(Z\), we used the product of
equality kernels for center and sex and Gaussian kernels with median
bandwidths for age, \(\log(1+\bar r_i)\) and \(\log m_i\).
We estimated the conditional feature moments by kernel ridge regression
with patient-level folds stratified by recording center. All four tests
shared the same patient-level Gaussian multiplier draws.

For CI given the five covariates, IRIS and Unnorm
gave \(p=0.0026\) and \(p=0.0132\), respectively. The estimated regularized
divergence was \(0.0481\). For unconditional independence, the corresponding
\(p\)-values were \(0.4528\) and \(0.7160\). After Holm adjustment across
the four tests, the conditional \(p\)-values were \(0.0104\) for IRIS and
\(0.0396\) for Unnorm. These findings warrant validation in an independent
cohort.

\section{Discussion}
\label{sec:discussion}

IRIS exploits the conditional product structure of $\PCI$ to recover Pearson divergence without explicitly estimating the density ratio or requiring a separate sample from $\PCI$. Under \Cref{ass:mu-kernels}, the population criterion recovers Pearson divergence for every fixed distribution as the ridge vanishes. For testing, the key question is how much of this divergence is retained as alternatives approach CI. On the source classes considered in Section~\ref{sec:intrinsic-source-separation}, a suitably shrinking ridge retains a positive fraction of the Pearson signal uniformly at the detection boundary. The matching lower bound for a known CI reference law shows that, under the conditions of \Cref{thm:intrinsic-detection-phase-transition}\textup{\ref{item:minimax-achievability}}, estimating the conditional moments from the same sample incurs no loss in the minimax separation rate for any of the smooth $f$-divergences considered here.

The spectral weights in \eqref{eq:main-source-spectral-representation} link power and calibration. They determine both the fraction of the Pearson signal retained in each direction and the contribution of that direction to the Gaussian quadratic form approximating the null distribution. Gaussian multiplier calibration accommodates different spectral regimes and, even when standard-normal critical values are asymptotically valid, captures the leading skewness correction for the oracle test at the minimax ridge. The underlying Gaussian approximation theory applies more generally to tests of a zero mean in a Hilbert space. Supplementary Theorem~\ref{thm:supp-spectral-compactification} and Proposition~\ref{prop:supp-sharp-rates} provide dimension-free bounds and matching worst-case lower bounds for the sampling and conditional multiplier laws of studentized sums of pairwise inner products of i.i.d.\ scores. Applications involving estimated scores require additional control of estimation error.

The improvement in worst-case separation over the unnormalized and fixed-ridge tests does not imply greater power against every alternative. Signal direction affects power in two ways. At a given Pearson divergence, the allocation of the signal across eigenspaces determines how much survives regularization. Even at a given standardized separation, local power can depend on signal direction, although this dependence vanishes to first order under spectral diffuseness (Section~\ref{sec:uniform-power}). The experiments in Sections~\ref{sec:main-sim-local} and~\ref{sec:main-sim-comparison} illustrate these distinctions. In particular, in the Gaussian-mixture experiment, the relative power of IRIS and the unnormalized test reverses across dependence patterns even though the likelihood ratio under $\PCI$ has the same distribution, and hence every $f$-divergence considered here remains unchanged.

These findings suggest two directions for further research. First, in the spirit of \citet{BickelRitovStoker2006}, one could choose kernels to emphasize interactions of scientific interest, such as low-order associations or dependence concentrated in a particular region of $Z$. An open question is how to balance sensitivity to such departures against power over broader classes of alternatives. Second, the optimal ridge depends on the smoothness of the departure from CI. Under the conditions of Supplementary \Cref{cor:supp-adaptive-source-spectral-rate}, scaling the ridge in \eqref{eq:main-minimax-rates} by an estimated Schatten norm of the reference covariance preserves the minimax separation rate, but its decay rate still depends on the source index $\beta$. It remains to determine whether one can adapt to unknown $\beta$ while maintaining uniform size control, and what loss in separation rate, if any, such adaptation entails.

\PaperAIStatement

\phantomsection

\end{bibunit}

\makeatletter

\providecommand*{\theHsection}{}
\providecommand*{\theHsubsection}{}
\providecommand*{\theHsubsubsection}{}
\providecommand*{\theHequation}{}
\providecommand*{\theHfigure}{}
\providecommand*{\theHtable}{}
\providecommand*{\theHtheorem}{}
\providecommand*{\theHlemma}{}
\providecommand*{\theHproposition}{}
\providecommand*{\theHcorollary}{}
\providecommand*{\theHcondition}{}
\providecommand*{\theHexample}{}
\providecommand*{\theHassumption}{}
\providecommand*{\theHremark}{}

\newcommand{\switchtosupplementnumbering}{%
\setcounter{section}{0}%
\setcounter{subsection}{0}%
\setcounter{subsubsection}{0}%
\setcounter{equation}{0}%
\setcounter{figure}{0}%
\setcounter{table}{0}%
\setcounter{theorem}{0}%
\setcounter{example}{0}%
\setcounter{assumption}{0}%
\setcounter{remark}{0}%
\@addtoreset{assumption}{section}%
\@addtoreset{figure}{section}%
\@addtoreset{table}{section}%
\@addtoreset{equation}{section}%
\renewcommand{\thesection}{\Alph{section}}%
\renewcommand{\thesubsection}{\thesection.\arabic{subsection}}%
\renewcommand{\thesubsubsection}{%
\thesubsection.\arabic{subsubsection}}%
\renewcommand{\theequation}{\thesection.\arabic{equation}}%
\renewcommand{\thefigure}{\thesection.\arabic{figure}}%
\renewcommand{\thetable}{\thesection.\arabic{table}}%
\renewcommand{\theexample}{\thesection.\arabic{example}}%
\renewcommand{\theassumption}{\thesection.\arabic{assumption}}%
\renewcommand{\theremark}{\thesection.\arabic{remark}}%
\renewcommand*{\theHsection}{%
supp.section.\Alph{section}}%
\renewcommand*{\theHsubsection}{%
supp.section.\Alph{section}.\arabic{subsection}}%
\renewcommand*{\theHsubsubsection}{%
supp.section.\Alph{section}.\arabic{subsection}.\arabic{subsubsection}}%
\renewcommand*{\theHequation}{%
supp.equation.%
\ifnum\value{section}=0 A\else\Alph{section}\fi.%
\arabic{equation}}%
\renewcommand*{\theHfigure}{%
supp.figure.\Alph{section}.\arabic{figure}}%
\renewcommand*{\theHtable}{%
supp.table.\Alph{section}.\arabic{table}}%
\renewcommand*{\theHtheorem}{%
supp.theorem.\Alph{section}.\arabic{theorem}}%
\renewcommand*{\theHlemma}{%
supp.lemma.\Alph{section}.\arabic{theorem}}%
\renewcommand*{\theHproposition}{%
supp.proposition.\Alph{section}.\arabic{theorem}}%
\renewcommand*{\theHcorollary}{%
supp.corollary.\Alph{section}.\arabic{theorem}}%
\renewcommand*{\theHcondition}{%
supp.condition.\Alph{section}.\arabic{theorem}}%
\renewcommand*{\theHexample}{%
supp.example.\Alph{section}.\arabic{example}}%
\renewcommand*{\theHassumption}{%
supp.assumption.\Alph{section}.\arabic{assumption}}%
\renewcommand*{\theHremark}{%
supp.remark.\Alph{section}.\arabic{remark}}%
}

\makeatother

\clearpage

\begin{bibunit}[apalike]

\makeatletter
\def\@extra@b@citeb{.supp}
\def\@extra@binfo{.supp}
\makeatother

\switchtosupplementnumbering

\begin{center}

\begin{minipage}{0.94\textwidth}
\centering

{\LARGE\bfseries
Supplementary Material for\par
\vspace{2mm}
\PaperTitle\par}

\end{minipage}

\par
\vspace{12pt}

{\normalsize
\PaperAuthorsMain\par}

\vspace{0.2cm}

{\itshape\normalsize
\PaperAffiliations\par}

\end{center}

\vspace{0.8cm}

\begingroup
\begin{supplementformat}

\setcounter{tocdepth}{2}
\phantomsection
\addcontentsline{toc}{part}{Supplementary Material}
\hypersetup{bookmarksnumbered=true}

\section*{Organization of the Supplement}

\Cref{sec:supp-population-theory} establishes the population characterization
of CI and the recovery of Pearson divergence (\Cref{thm:projected-chi-square}).
\Cref{sec:supp-common-reductions} controls the effects of estimating the
interaction scores and reference covariance.
\Cref{sec:supp-gaussian-multiplier-bootstrap} proves the results on
null calibration
(\Cref{thm:uniform-null-calibration} and \Cref{prop:standard-normal-calibration})
and power (\Cref{thm:uniform-ridge-power} and \Cref{thm:regime-adaptive-local-power}).
\Cref{sec:supp-intrinsic-separation} establishes minimax separation rates in
smooth $f$-divergences and compares the proposed test with the unnormalized
and fixed-ridge benchmarks
(\Cref{thm:intrinsic-detection-phase-transition} and \Cref{prop:main-fixed-whitening-gap}).

\Cref{sec:supp-uniform-mds-tools} develops general results for second-order
U-statistics whose kernels are inner products of i.i.d.\ Hilbert-space-valued
scores. \Cref{thm:supp-spectral-compactification} gives uniform Gaussian and
multiplier approximations without requiring convergence of the normalized
spectrum. \Cref{thm:supp-centered-pair-gaussian-comparison} provides a
quantitative Gaussian comparison bound for shifted U-statistics, and
\Cref{lem:supp-diffuse-gaussian-comparison} characterizes when the Gaussian
quadratic comparison laws are asymptotically normal.

\Cref{sec:supp-data-adaptive-ridge} extends the theory to data-dependent
ridges, including covariance-scaled choices that preserve minimax rates.
\Cref{sec:supp-polynomial-rates} gives sufficient prediction-rate conditions,
and \Cref{sec:supp-additional-numerical-details} provides simulation details.

\section*{Notation and Convention}
Write $\wh{\mathfrak D}_n=\wh{\mathfrak D}_{n,\gamma_n}$, $N=n(n-1)$ and
$\mathscr D_n=\sigma(O_1,\ldots,O_n)$. Sums over $i\ne j$ count ordered pairs.
Let $\mathscr A_n$ be generated by external fold or learner randomization,
independent of the data and multipliers and identically distributed across $P$.

Unsubscripted $\PP$ and $\E$ refer to the joint law, including auxiliary randomness.
A subscript naming an auxiliary variable indicates integration over that variable alone.
In particular, $\PP_G$, $\E_G$ and $\Var_G$ refer to the auxiliary Gaussian variables.
Unless otherwise stated, $\PP_P^\ast$ and $\EP^\ast$ condition on $\mathscr D_n\vee\mathscr A_n$,
where $\mathscr F\vee\mathscr G=\sigma(\mathscr F\cup\mathscr G)$.

Let $F_U$ denote the cdf of $U$ under the indicated law. For cdfs $F,G$, write
$\|F-G\|_\infty=\sup_{t\in\mathbb R}|F(t)-G(t)|$. We use the Kolmogorov distances
\[
 d_{\mathrm K}(U,V)=\|F_U-F_V\|_\infty,\qquad
 d_{\mathrm K}^\ast(U,V)=\sup_{t\in\mathbb R}|\PP_P^\ast(U\leq t)-F_V(t)|.
\]
In $d_{\mathrm K}^\ast$, only the first law is conditional.

For real $a,b$, write $a\vee b=\max\{a,b\}$, $a\wedge b=\min\{a,b\}$ and $(a)_+=a\vee0$.
For nonnegative quantities, $a\lesssim b$ (equivalently, $b\gtrsim a$) means $a\leq Cb$
with $C$ uniform over the indicated range. Subscripts indicate additional dependence of $C$.
Write $a\asymp b$ if $a\lesssim b$ and $b\lesssim a$.
For positive sequences, $a_n\ll b_n$ means $a_n=o(b_n)$.
For measures, $P\ll Q$ denotes absolute continuity.

We use $\opnorm{\cdot}$, $\HSnorminline{\cdot}$, $\|\cdot\|_{\mathrm{tr}}$
and $\Fnorm{\cdot}$ for the operator, Hilbert--Schmidt (HS), trace and
Frobenius norms, respectively, and $\langle\cdot,\cdot\rangle_{\mathrm{HS}}$ for the HS inner product.
For self-adjoint operators, $\mathsf A\preceq\mathsf B$ means that $\mathsf B-\mathsf A$ is positive semidefinite.

Unless otherwise stated, stochastic orders are uniform over the indicated class.
In particular, $o_P(1)$ and $O_P(1)$ denote uniform convergence to zero in probability and
uniform boundedness in probability, respectively.
Empty suprema of nonnegative quantities equal zero, and worst-case power over an empty alternative class equals one.

The estimator $\wh\Gamma_n$ need not be positive semidefinite in finite samples.
For any possibly data-dependent $\gamma>0$, the eigenvalue floor is inactive on
\[
 \Omega_n^{\mathrm{pos}}(\gamma)
 \coloneqq\{\wh\Gamma_n+\gamma I\succeq(\gamma/2)I\}.
\]
If the pairwise scale is zero, the test does not reject.
We extend auxiliary random quantities by zero outside their defining events.

\section{Population characterization and properties}
\label{sec:supp-population-theory}

Since $P$ and $\PCI$ share the $(X,Z)$- and $(Y,Z)$-marginals, we use
the same bounded Borel versions of the CMEs and conditional covariance
operators under both laws. The score $\Psi_P$ is bounded and strongly
measurable in the separable space $\HXYZ$. The map $u\mapsto u^{\otimes2}$
is continuous from $\HXYZ$ into the trace class and satisfies
$\|u^{\otimes2}\|_{\mathrm{tr}}=\|u\|^2$. Thus $\Psi_P^{\otimes2}$ is
Bochner integrable in trace norm.

Under $\PCI$, CI gives $\E_{\PCI}[\Psi_P\mid Z]=0$ and
\[
 \E_{\PCI}[\Psi_P^{\otimes2}\mid Z]
 ={\mathsf C}_{X\mid Z,P}(Z)
 \boxtimes{\mathsf C}_{Y\mid Z,P}(Z)
 \boxtimes\phi_Z(Z)^{\otimes2}.
\]
By the conditional variance identity,
$\|{\mathsf C}_{J\mid Z,P}(Z)\|_{\mathrm{tr}}\leq\kappa_J^2$
for $J\in\{X,Y\}$, so the right-hand side has trace norm at most
$\kappa_X^2\kappa_Y^2\kappa_Z^2$.
Taking expectations gives~\eqref{eq:gamma-conditional-factorization}
since $\Gamma_{\PCI}=\E_{\PCI}[\Psi_P^{\otimes2}]$.

Define the bounded linear score operator
\({\mathsf J}_P:\HXYZ\to L^2(\PCI)\) by
\begin{equation}
({\mathsf J}_Pg)(o)
\coloneqq
\langle g,\Psi_P(o)\rangle.
\label{eq:supp-score-operator-definition}
\end{equation}

When integrating $\mathsf J_Pg$ against a finite signed measure $R$, we use
the pointwise formula \eqref{eq:supp-score-operator-definition}, since $R$
need not be absolutely continuous with respect to $\PCI$.
The adjoint of $\mathsf J_P$ satisfies
\begin{equation}
{\mathsf J}_P^*f
=
\E_{\PCI}[f(O)\Psi_P(O)],
\qquad f\in L^2(\PCI).
\label{eq:supp-score-adjoint-definition}
\end{equation}

Consequently, for $g,h\in\HXYZ$,
\begin{equation}
\langle g,{\mathsf J}_P^*{\mathsf J}_Ph\rangle
=
\langle {\mathsf J}_Pg,{\mathsf J}_Ph\rangle_{L^2(\PCI)}
=
\E_{\PCI}
[\langle g,\Psi_P\rangle
 \langle h,\Psi_P\rangle]
=
\langle g,\Gamma_{\PCI}h\rangle.
\label{eq:supp-score-operator-covariance}
\end{equation}
Thus $\Gamma_{\PCI}={\mathsf J}_P^*{\mathsf J}_P$, and
\[
\tr(\Gamma_{\PCI})
=
\E_{\PCI}[\|\Psi_P\|^2].
\]

Define the closed score space and the conditional-interaction space by
\begin{equation}
 \mathcal L_P\coloneqq \overline{\ran({\mathsf J}_P)}^{\,L^2(\PCI)},\quad
 \mathcal I_{\PCI}
 \coloneqq \left\{
 r\in L^2(\PCI):
 \E_{\PCI}[r\mid X,Z]=\E_{\PCI}[r\mid Y,Z]=0
 \right\}.
\label{eq:supp-score-interaction-spaces}
\end{equation}

\begin{proposition}
\label{prop:supp-full-score-completeness}
Under \Cref{ass:mu-kernels}:
\begin{enumerate}[romanparts]
\item\label{item:supp-score-separation} If a finite signed Borel measure $R$ on $\cX\times\cY\times\cZ$
satisfies $R_{XZ}=R_{YZ}=0$ and $\int {\mathsf J}_Pu\,\mathrm{d}R=0$ for every
$u\in\HXYZ$, then $R=0$.
\item\label{item:supp-score-closure} $\mathcal L_P=\mathcal I_{\PCI}$.
\end{enumerate}
\end{proposition}

\begin{proof}
For part~\textup{\ref*{item:supp-score-separation}}, let $f\in\cH_X$, $g\in\cH_Y$, and $h\in\cH_Z$.
With the chosen Borel versions of the CMEs, the reproducing property gives
the pointwise identity
\begin{equation}
 {\mathsf J}_P(f\otimes g\otimes h)
 =(f(X)-\E_{\PCI}[f(X)\mid Z])
  (g(Y)-\E_{\PCI}[g(Y)\mid Z])h(Z).
 \label{eq:supp-centered-product-score}
\end{equation}
For any constants $c,d$, the product $(f(X)+c)(g(Y)+d)h(Z)$ differs
from the right-hand side of \eqref{eq:supp-centered-product-score} by a sum
of bounded Borel functions, each depending only on $(X,Z)$ or $(Y,Z)$.
These functions integrate to zero against $R$ because $R_{XZ}=R_{YZ}=0$.
The hypothesis on the score integrals therefore gives
\begin{equation}
 \int f(X)g(Y)h(Z)\,\mathrm{d}R=0
 \label{eq:supp-signed-measure-product-annihilation}
\end{equation}
for $f\in\cH_X+\mathbb R$, $g\in\cH_Y+\mathbb R$, and $h\in\cH_Z$.

Let $m=|R|(\cX\times\cY\times\cZ)$. If $m=0$, then $R=0$.
Otherwise, let $\nu=|R|/m$ and denote its marginals by $\nu_X,\nu_Y,\nu_Z$.
Since $k_X$ and $k_Y$ are characteristic, $\cH_X+\mathbb R$ and
$\cH_Y+\mathbb R$ are dense in $L^2(\nu_X)$ and $L^2(\nu_Y)$,
respectively \citep[Proposition~5]{Fukumizuetal2009}.
The space $\cH_Z$ is dense in $L^2(\nu_Z)$ as well.
Indeed, if $a\in L^2(\nu_Z)$ is orthogonal to $\cH_Z$, the finite signed
measure $a\,\nu_Z$ has zero kernel mean. Since $k_Z$ is ISPD,
$a\,\nu_Z=0$ and hence $a=0$ in $L^2(\nu_Z)$.

The three classes in \eqref{eq:supp-signed-measure-product-annihilation}
consist of bounded Borel functions. With two factors fixed, the integral
is continuous in the third factor with respect to its marginal $L^2$ norm.
For example, Cauchy--Schwarz gives
\[
 \left|\int f(X)g(Y)h(Z)\,\mathrm{d}R\right|
 \leq m\|f\|_{L^2(\nu_X)}\|g\|_\infty\|h\|_\infty.
\]
By density, we may now replace $f$, $g$, and $h$
in \eqref{eq:supp-signed-measure-product-annihilation} one at a time by
indicators of Borel sets. Thus $R$ vanishes on every Borel rectangle.
Since the coordinate spaces are Polish, these rectangles form a generating
$\pi$-system for the Borel $\sigma$-field. The Borel sets $A$ with $R(A)=0$
form a $\lambda$-system containing all such rectangles. Hence $R=0$ by the
$\pi$--$\lambda$ theorem \citep[Theorem~1.1]{Kallenberg2021}.

For part~\textup{\ref*{item:supp-score-closure}}, CI under $\PCI$ gives
\[
 \begin{aligned}
 &\E_{\PCI}[{\mathsf J}_P(f\otimes g\otimes h)\mid X,Z]\\
 &\quad=(f(X)-\E_{\PCI}[f(X)\mid Z])h(Z)\times
 (\E_{\PCI}[g(Y)\mid X,Z]-\E_{\PCI}[g(Y)\mid Z])=0.
 \end{aligned}
\]
The conditional expectation given $(Y,Z)$ likewise vanishes.
By linearity, density of finite sums of elementary tensors, and continuity
of ${\mathsf J}_P$ and conditional expectation, it follows that
$\mathcal L_P\subseteq\mathcal I_{\PCI}$.

For the reverse inclusion, let
$r\in\mathcal I_{\PCI}\cap\mathcal L_P^\perp$ and define $R=r\PCI$.
This is a finite signed Borel measure because
$r\in L^2(\PCI)\subset L^1(\PCI)$.
For every bounded Borel function $a(X,Z)$,
\[
 \int a(X,Z)\,\mathrm{d}R
 =\E_{\PCI}[a(X,Z)r]
 =\E_{\PCI}\left[a(X,Z)\E_{\PCI}[r\mid X,Z]\right]=0.
\]
Thus $R_{XZ}=0$, and the same argument gives $R_{YZ}=0$.
Moreover, $r\in\mathcal L_P^\perp$ gives, for every $u\in\HXYZ$,
\[
 \int {\mathsf J}_Pu\,\mathrm{d}R
 =\langle r,{\mathsf J}_Pu\rangle_{L^2(\PCI)}=0.
\]
Part~\textup{\ref*{item:supp-score-separation}} therefore gives $R=0$, hence $r=0$ in $L^2(\PCI)$.
Consequently, $\mathcal I_{\PCI}\cap\mathcal L_P^\perp=\{0\}$.
Since both spaces are closed and
$\mathcal L_P\subseteq\mathcal I_{\PCI}$, this proves
$\mathcal L_P=\mathcal I_{\PCI}$.
\end{proof}

For each law $P$, let $(e_{j,P})_j$ be an orthonormal eigenbasis for the
positive spectral subspace of $\Gamma_{\PCI}$, with corresponding eigenvalues
$\lambda_{j,P}>0$. Set
\begin{equation}
 s_{j,P}\coloneqq\lambda_{j,P}^{-1/2}
 \langle e_{j,P},\Psi_P(\cdot)\rangle.
\label{eq:supp-spectral-score-definition}
\end{equation}
Since $\Gamma_{\PCI}={\mathsf J}_P^*{\mathsf J}_P$, the functions in
\eqref{eq:supp-spectral-score-definition} form an orthonormal basis of
$\mathcal L_P$. Under \Cref{ass:mu-kernels},
\Cref{prop:supp-full-score-completeness}\textup{\ref{item:supp-score-closure}} identifies this space
with $\mathcal I_{\PCI}$. If
$\delta_P=\mathrm{d}P/\mathrm{d}\PCI-1\in L^2(\PCI)$, the common marginals imply
$\delta_P\in\mathcal I_{\PCI}$. Its coordinates in this basis are
\[
 \delta_{j,P}=\langle\delta_P,s_{j,P}\rangle_{L^2(\PCI)}
 =\lambda_{j,P}^{-1/2}\langle e_{j,P},\Sigma_P\rangle.
\]

\subsection{Pearson representation and intrinsic properties}
\label{sec:supp-pearson-representation}

\begin{proof}[Proof of \Cref{thm:projected-chi-square}]
By \eqref{eq:supp-score-operator-covariance},
completing the square gives, for $\gamma>0$,
\begin{equation}
 \mathfrak D_{\gamma, P}
 =\sup_{g\in\HXYZ}
 \left\{
 2\langle\Sigma_P,g\rangle
 -\|{\mathsf J}_Pg\|_{L^2(\PCI)}^2
 -\gamma\|g\|^2
 \right\}.
 \label{eq:supp-pearson-ridge-variational}
\end{equation}
Taking the supremum over $\gamma>0$ and interchanging
the two suprema yields
\begin{equation}
 \mathfrak D_{0, P}
 =\sup_{g\in\HXYZ}
 \left\{
 2\langle\Sigma_P,g\rangle
 -\|{\mathsf J}_Pg\|_{L^2(\PCI)}^2
 \right\}
 \in[0,\infty].
 \label{eq:supp-pearson-endpoint-variational}
\end{equation}

Write $Q=\PCI$. If $\chi^2(P\|Q)<\infty$, then $\delta_P=\mathrm dP/\mathrm dQ-1\in L^2(Q)$.
Since $\E_Q[\Psi_P]=0$, \eqref{eq:supp-score-adjoint-definition} gives
$\Sigma_P=\E_Q[\delta_P\Psi_P]=\mathsf J_P^*\delta_P$.
Completing the square in \eqref{eq:supp-pearson-endpoint-variational} yields
\[
 \begin{aligned}
 \mathfrak D_{0,P}
 &=\sup_{g\in\HXYZ}\bigl\{2\langle\mathsf J_Pg,\delta_P\rangle_{L^2(Q)}
 -\|\mathsf J_Pg\|_{L^2(Q)}^2\bigr\}\\
 &=\|\delta_P\|_{L^2(Q)}^2-\inf_{g\in\HXYZ}\|\mathsf J_Pg-\delta_P\|_{L^2(Q)}^2
 \leq\chi^2(P\|Q).
 \end{aligned}
\]

For the reverse inequality, suppose $\mathfrak D_{0,P}<\infty$.
Replacing $g$ by $tg$ in \eqref{eq:supp-pearson-endpoint-variational} and taking the supremum over $t\in\mathbb R$ gives
\begin{equation}
 |\langle\Sigma_P,g\rangle|
 \leq\mathfrak D_{0,P}^{1/2}\|\mathsf J_Pg\|_{L^2(Q)}.
 \label{eq:supp-pearson-functional-bound}
\end{equation}
In particular, $\langle\Sigma_P,g\rangle=0$ on $\ker\mathsf J_P$.
Thus $\mathsf J_Pg\mapsto\langle\Sigma_P,g\rangle$ extends uniquely to a bounded linear functional on
$\mathcal L_P=\overline{\ran(\mathsf J_P)}^{\,L^2(Q)}$.
By the Riesz representation theorem, there is a unique $\delta^\star\in\mathcal L_P$ such that
\begin{equation}
 \mathsf J_P^*\delta^\star=\Sigma_P,\qquad
 \|\delta^\star\|_{L^2(Q)}^2\leq\mathfrak D_{0,P}.
 \label{eq:supp-pearson-riesz-representer}
\end{equation}
By \Cref{prop:supp-full-score-completeness}\textup{\ref{item:supp-score-closure}},
$\delta^\star\in\mathcal I_Q$, so
$\E_Q[\delta^\star\mid X,Z]=\E_Q[\delta^\star\mid Y,Z]=0$.
Since $P$ and $Q$ share the $(X,Z)$- and $(Y,Z)$-marginals, the finite signed measure
$R=P-Q-\delta^\star Q$ satisfies $R_{XZ}=R_{YZ}=0$.
For every $g\in\HXYZ$, \eqref{eq:supp-pearson-riesz-representer} gives
\begin{equation}
 \int\mathsf J_Pg\,\mathrm dR
 =\langle g,\Sigma_P-\mathsf J_P^*\delta^\star\rangle=0.
 \label{eq:supp-pearson-signed-annihilation}
\end{equation}
Hence $R=0$ by \Cref{prop:supp-full-score-completeness}\textup{\ref{item:supp-score-separation}}.
Combining the two bounds gives
\begin{equation}
 P=(1+\delta^\star)Q,\qquad
 \mathfrak D_{0,P}\leq\chi^2(P\|Q)=\|\delta^\star\|_{L^2(Q)}^2\leq\mathfrak D_{0,P}.
 \label{eq:supp-finite-implies-density}
\end{equation}
Thus \eqref{eq:pearson-limit-identity} holds whenever either side is finite, and hence in $[0,\infty]$.
When the common value is finite, \eqrefs{eq:supp-score-adjoint-definition,eq:supp-score-operator-covariance} give
\begin{equation}
 \Sigma_P=\mathsf J_P^*\delta_P,\qquad
 \Gamma_{\PCI}=\mathsf J_P^*\mathsf J_P.
 \label{eq:supp-pearson-adjoint-identities}
\end{equation}

Finally, if $\Sigma_P\ne0$, taking $g=t\Sigma_P$ for sufficiently small $t>0$
makes both objectives in \eqrefs{eq:supp-pearson-ridge-variational,eq:supp-pearson-endpoint-variational} positive.
Thus, for every $\gamma>0$,
\begin{equation}
 \mathfrak D_{\gamma,P}=0
 \quad\Longleftrightarrow\quad
 \Sigma_P=0
 \quad\Longleftrightarrow\quad
 \mathfrak D_{0,P}=0.
 \label{eq:supp-positive-ridge-zero-equivalence}
\end{equation}
Since $\chi^2(P\|Q)=0$ if and only if $P=Q$, this proves \eqref{eq:ridge-identification}.
\end{proof}

For finite Pearson divergence, the loss due to regularization is the
minimum penalized squared error in approximating the centered density
ratio by interaction scores. Completing the square in
\eqref{eq:supp-pearson-ridge-variational} using
\eqref{eq:supp-pearson-adjoint-identities} gives, for every $\gamma>0$,
\begin{equation}
 \chi^2(P\|\PCI)-\Dfun{\gamma}{P}
 =
 \min_{g\in\HXYZ}
 \left\{
 \|\delta_P-\mathsf J_Pg\|_{L^2(\PCI)}^2+\gamma\|g\|_{\HXYZ}^2
 \right\}.
 \label{eq:supp-density-ratio-approximation}
\end{equation}
The unique minimizer is $g=(\Gamma_{\PCI}+\gamma I)^{-1}\Sigma_P$.

\begin{proof}[Proof of \eqref{eq:extended-pearson-equality}]
Let
\[
 N_z
 \coloneqq
 P_{XY\mid Z=z}
 +
 P_{X\mid Z=z}\otimes P_{Y\mid Z=z}.
\]
Apply Theorem~9.27 of \citet{Kallenberg2021} to the probability kernel
that assigns half of $P_{XY\mid Z=z}$ to mark $0$ and half of
$P_{X\mid Z=z}\otimes P_{Y\mid Z=z}$ to mark $1$.
Its $(X,Y)$-marginal is $N_z/2$, so the conditional probabilities
of the marks give jointly measurable versions
\[
 a_z
 =
 \frac{\mathrm{d}P_{XY\mid Z=z}}{\mathrm{d}N_z},
 \qquad
 b_z
 =
 \frac{\mathrm{d}(P_{X\mid Z=z}\otimes P_{Y\mid Z=z})}{\mathrm{d}N_z}
\]
for $P_Z$-almost every $z$.
In particular, $a_z+b_z=1$ $N_z$-a.e.

Since $P$ and $\PCI$ share the $Z$-marginal,
\[
 (P+\PCI)(\mathrm{d}x,\mathrm{d}y,\mathrm{d}z)
 =
 P_Z(\mathrm{d}z)N_z(\mathrm{d}x,\mathrm{d}y).
\]
Consequently, uniqueness of Radon--Nikodym
derivatives gives, $(P+\PCI)$-a.e.,
\[
 \frac{\mathrm{d}P}{\mathrm{d}(P+\PCI)}(x,y,z)=a_z(x,y),
 \qquad
 \frac{\mathrm{d}\PCI}{\mathrm{d}(P+\PCI)}(x,y,z)=b_z(x,y).
\]
We interpret $(a-b)^2/b$ as $+\infty$ when
$b=0<a$, and as $0$ when $a=b=0$.
With these conventions, integrating $(a_z-b_z)^2/b_z$ with respect to
$P+\PCI$ gives $\chi^2(P\|\PCI)$.

Since the extended-valued integrand is
nonnegative and jointly measurable,
the kernel integration formula
\citep[Chapter~3, (2) and
Lemma~3.2(i)]{Kallenberg2021} gives
\begin{equation}
 \chi^2(P\|\PCI)
 =\E_{P_Z}\!\left[\int
 \frac{(a_Z-b_Z)^2}{b_Z}\,\mathrm{d}N_Z\right]
 =\E_{P_Z}\!\bigl[\chi^2(P_{XY\mid Z}\,\|\,P_{X\mid Z}\otimes P_{Y\mid Z})\bigr].
\label{eq:supp-pearson-conditional-disintegration}
\end{equation}
The second equality follows from the extended Pearson divergence
representation with dominating measure $N_z$ and holds in $[0,\infty]$.
\end{proof}

\begin{remark}
\label{rem:supp-fisher-information}
The reference covariance determines the local curvature of smooth
$f$-divergences along kernel score directions.
For bounded $h\in\mathcal I_{\PCI}$ and sufficiently small $|t|$, the path
$\mathrm{d}P_t/\mathrm{d}\PCI=1+th$ preserves both marginals by
\eqref{eq:supp-score-interaction-spaces}, so $P_t^{\mathrm{CI}}=\PCI$.
For $f$ as in \Cref{sec:intrinsic-source-separation}, Taylor expansion at
$1$ and $\E_{\PCI}[h]=0$ give
\[
 \chi^2(P_t\|\PCI)=t^2\E_{\PCI}[h^2],\qquad
 \int f(1+th)\,\mathrm{d}\PCI
 =\tfrac12 f''(1)\chi^2(P_t\|\PCI)+o(t^2)
 \quad(t\to0).
\]
In particular, $f(u)=u\log u$ gives
$I_{P_t}(X;Y\mid Z)=\tfrac12\chi^2(P_t\|\PCI)+o(t^2)$.

For every $g\in\HXYZ$, $h=\mathsf J_Pg$ is bounded and belongs to
$\mathcal I_{\PCI}$. At $t=0$, the score is $\mathsf J_Pg$ and the
Fisher information per observation is
$\E_{\PCI}[h^2]=\langle g,\Gamma_{\PCI}g\rangle$ by
\eqref{eq:supp-score-operator-covariance}. Thus
$\Gamma_{\PCI}=\mathsf J_P^*\mathsf J_P$ is the Fisher information
operator for these perturbations.
\end{remark}

A scalar example connects this interpretation to efficient scores in
regression. For bounded scalar $X$ and $Y$, taking $\phi_X(x)=x$,
$\phi_Y(y)=y$ and $\phi_Z(z)=1$ gives the residual product
\[
 R=(X-\EP[X\mid Z])(Y-\EP[Y\mid Z])
\]
underlying the generalized covariance measure of \citet{ShahandPeters2020}.
In the canonical generalized partially linear model with natural parameter
$\beta X+b(Z)$ for $Y\mid X,Z$, $R$ and $\Var_{\PCI}(R)$ are the efficient
score and information for $\beta$ at zero under the conditions of
\citet[Section~5.3]{Niuetal2024a}.
A single score direction can miss departures from CI. Under
\Cref{ass:mu-kernels}, every departure from CI yields a nonzero mean in
at least one kernel score direction by \Cref{thm:projected-chi-square}.

Pearson divergence also controls conditional mutual information and
total variation (TV) distance. Jensen's and Cauchy--Schwarz inequalities give,
respectively,
\[
 I_P(X;Y\mid Z)\leq\log\{1+\chi^2(P\|\PCI)\},
 \qquad
 \|P-\PCI\|_{\mathrm{TV}}\leq\tfrac12\sqrt{\chi^2(P\|\PCI)}.
\]

\begin{proposition}
\label{prop:supp-intrinsic-pearson-transformations}
Let $T_X:\cX\to\cX'$, $T_Y:\cY\to\cY'$ and $T_Z:\cZ\to\cZ'$
be Borel maps into Polish spaces, with $T_Z$ bijective, and set
$F\coloneqq (T_X,T_Y,T_Z)$. Then
\begin{equation}
 \chi^2\left(
  F_\#P
  \,\middle\|
  (F_\#P)^{\mathrm{CI}}
 \right)
 \leq
 \chi^2(P\|\PCI).
 \label{eq:conditional-pearson-data-processing}
\end{equation}
If $\chi^2(P\|\PCI)<\infty$, then
\begin{equation*}
 \chi^2(P\|\PCI)
 =\chi^2\left(F_\#P\,\middle\|(F_\#P)^{\mathrm{CI}}\right)+\left\|\delta_P-\E_{\PCI}[\delta_P\mid\sigma(F)]\right\|_{L^2(\PCI)}^2,
\end{equation*}
and equality in \eqref{eq:conditional-pearson-data-processing} holds if and
only if $\delta_P$ has a $\sigma(F)$-measurable version.

If $T_X$ and $T_Y$ are also bijective, then equality holds in $[0,\infty]$:
\begin{equation}
 \chi^2\left(
  F_\#P
  \,\middle\|
  (F_\#P)^{\mathrm{CI}}
 \right)
 =
 \chi^2(P\|\PCI).
 \label{eq:conditional-pearson-reparameterization}
\end{equation}
The Pearson divergence from the CI reference distribution is also symmetric in $X$ and $Y$.
\end{proposition}

\begin{proof}
Borel bijections between Polish spaces have Borel inverses
\citep[Proposition~4.5.1]{Srivastava1998}.
Thus $\sigma(T_Z(Z))=\sigma(Z)$, and regular conditional distributions give
$(F_\#P)^{\mathrm{CI}}=F_\#\PCI$.
Suppose first that $\chi^2(P\|\PCI)<\infty$.
The pushforward Radon--Nikodym derivative satisfies
\begin{equation}
 \frac{\mathrm{d}F_\#P}{\mathrm{d}F_\#\PCI}(F(O))-1
 =\E_{\PCI}[\delta_P\mid\sigma(F)]
 \qquad \PCI\text{-a.s.}
 \label{eq:supp-pearson-pushforward-density}
\end{equation}
Equation~\eqref{eq:supp-pearson-pushforward-density} and the
$L^2(\PCI)$-projection identity give
\begin{equation}
\begin{aligned}
 \chi^2(F_\#P\|F_\#\PCI)
 &=\left\|\E_{\PCI}[\delta_P\mid\sigma(F)]\right\|_{L^2(\PCI)}^2\\
 &=\|\delta_P\|_{L^2(\PCI)}^2
 -\left\|\delta_P-\E_{\PCI}[\delta_P\mid\sigma(F)]\right\|_{L^2(\PCI)}^2\\
 &\leq\|\delta_P\|_{L^2(\PCI)}^2=\chi^2(P\|\PCI).
\end{aligned}
 \label{eq:supp-pearson-conditional-jensen}
\end{equation}

In the finite case, this proves the decomposition and
\eqref{eq:conditional-pearson-data-processing}, with equality in the latter
precisely when $\delta_P$ has a $\sigma(F)$-measurable version.
If $\chi^2(P\|\PCI)=+\infty$,
\eqref{eq:conditional-pearson-data-processing} is immediate.

If $T_X$ and $T_Y$ are also bijective, applying the inequality to
$F^{-1}$ gives \eqref{eq:conditional-pearson-reparameterization} in $[0,\infty]$.
For the swap
$S(x,y,z)=(y,x,z)$, $(S_\#P)^{\mathrm{CI}}=S_\#\PCI$.
Invariance of Pearson divergence under $S$ gives symmetry in $X$ and $Y$.
\end{proof}

\begin{remark}
\label{rem:supp-fukumizu}
The weighting in \eqref{eq:extended-pearson-equality} makes Pearson
divergence invariant to the addition of conditioning variables that
carry no further information about $(X,Y)$ given $Z$. Indeed, if
$U\indep(X,Y)\mid Z$, the conditional joint and marginal laws given
$(Z,U)$ agree a.s.\ with those given $Z$. Integrating the
conditional divergence therefore gives the same value, even when it
is infinite.

The two-sided criterion of \citet[equation~(4)]{fukumizu2007kernel}
can behave differently. Suppose that $Z$ has finite support and that
the integral representation in their Theorem~4 applies to $(X,Z)$ and
$(Y,Z)$. Writing $D_z$ for the conditional Pearson divergence in
\eqref{eq:extended-pearson-equality} and $p_z=P(Z=z)$, we obtain
\[
 \|V_{(Y,Z),(X,Z)\mid Z}\|_{\mathrm{HS}}^2=\sum_z D_z,
 \qquad
 \chi^2(P\|\PCI)=\sum_z p_zD_z.
\]
For each $z$ with $p_z>0$, the diagonal stratum on which both
$Z$-coordinates equal $z$ has mass $p_z^2$ under $P_{XZ}\otimes P_{YZ}$.
On this stratum, the densities of $((X,Z),(Y,Z))$ under $P$ and $\PCI$
relative to the product measure differ by $\delta_P/p_z$.
Squaring and integrating cancels the factor $p_z^2$, giving $D_z$.

Consequently, adjoining to $Z$ a variable $U$ that has $m$ support points
and is independent of $(X,Y,Z)$ multiplies the two-sided criterion by $m$
whenever the representation applies before and after augmentation.
Each conditional divergence is then counted $m$ times.
If $P_Z$ has a nonatomic component of positive mass, the diagonal
restricted to that component has zero mass under $P_{XZ}\otimes P_{YZ}$
and positive mass under the joint law of the augmented variables.
This precludes the above density representation. The operator
characterization of CI still holds under the conditions of their
Theorem~3(ii).

The one-sided construction, with $Z$ appended only to $X$, retains
the invariance. Suppose that $P\ll\PCI\ll P_{XZ}\otimes P_Y$.
Whenever the integral representation applies, a change of measure gives
\[
 \|V_{Y,(X,Z)\mid Z}\|_{\mathrm{HS}}^2
 =\int\left(\frac{\mathrm{d}P}{\mathrm{d}\PCI}-1\right)^2
 \frac{\mathrm{d}\PCI}{\mathrm{d}(P_{XZ}\otimes P_Y)}\,\mathrm{d}\PCI.
\]
If $U\indep(X,Y)\mid Z$, replacing $Z$ by $(Z,U)$ leaves both density
ratios unchanged a.s. Thus the one-sided criterion is invariant
whenever the representation applies before and after augmentation.
\end{remark}

\begin{remark}
\label{rem:supp-wald-limit}
Under \Cref{ass:mu-kernels}, Wald-type normalization also yields a
kernel-independent limit, which need not equal $\chi^2(P\|\PCI)$.

For $u\in\HXYZ$, write $s_u=\langle u,\Psi_P\rangle$.
Replacing the reference variance in \eqref{eq:population-ridge-functional}
by the variance under $P$ gives, for $\gamma>0$,
\[
 \mathfrak W_{\gamma,P}\coloneqq\sup_{0\ne u\in\HXYZ}\frac{(\EP s_u)^2}{\Var_P(s_u)+\gamma\|u\|^2}=\sup_{u\in\HXYZ}\left\{2\EP s_u-\Var_P(s_u)-\gamma\|u\|^2\right\}.
\]
Maximizing the quadratic over multiples of each nonzero $u$ gives
the quotient, as in \eqref{eq:supp-pearson-ridge-variational}.

Let $\mathcal S$ be the span of the products on the right of
\eqref{eq:supp-centered-product-score} for arbitrary bounded Borel $f,g,h$.
The scores $s_u$ and $\mathcal S$ have the same $L^2(P)$ closure.
Indeed, finite sums of elementary tensors approximate each $u$, and
$\Psi_P$ is bounded.
For the converse, use the density of $\cH_X+\mathbb R$, $\cH_Y+\mathbb R$
and $\cH_Z$ in the respective marginal $L^2$ spaces, as in the proof of
\Cref{prop:supp-full-score-completeness}\textup{\ref{item:supp-score-separation}}.
Approximate one factor at a time with the other two fixed and bounded.
Conditional centering is an $L^2$ contraction and removes additive constants in $f$ and $g$.

Taking the supremum over $\gamma>0$ removes the penalty.
Since the mean and variance are continuous on $L^2(P)$, we obtain
\[
 \mathfrak W_{0,P}\coloneqq\lim_{\gamma\downarrow0}\mathfrak W_{\gamma,P}=\sup_{s\in\mathcal S}\left\{2\EP s-\Var_P(s)\right\}.
\]
The right-hand side depends only on $P$.

To see when the limit is infinite, consider how well the scores
approximate the constant $1$. Since
$\EP[(1-s_u)^2]=(1-\EP s_u)^2+\Var_P(s_u)$,
minimizing the penalized error over scalar multiples of each $u$ gives
\[
 (1+\mathfrak W_{\gamma,P})^{-1}=\inf_{u\in\HXYZ}\bigl(\EP[(1-s_u)^2]+\gamma\|u\|^2\bigr)\;\to\;\inf_{s\in\mathcal S}\EP[(1-s)^2]\qquad(\gamma\downarrow0).
\]
Thus $\mathfrak W_{0,P}=+\infty$ if and only if $1$ belongs to
the $L^2(P)$ closure of $\mathcal S$.

To relate the limit to Pearson divergence with the two laws reversed,
suppose that $\PCI\ll P$ and $r=\mathrm{d}\PCI/\mathrm{d}P\in L^2(P)$.
For $s\in\mathcal S$, conditional independence under $\PCI$ gives
$\E_{\PCI}s=0$. Since $\EP r=1$,
\[
 \EP s=\EP[(1-r)s]=\langle 1-r,s-\EP s\rangle_{L^2(P)}.
\]
Let $\mathcal M_P$ be the $L^2(P)$ closure of
$\{s-\EP s:s\in\mathcal S\}$ and $\Pi_{\mathcal M_P}$ the orthogonal
projection onto $\mathcal M_P$.
Since $\Var_P(s)=\|s-\EP s\|_{L^2(P)}^2$, completing the square gives
\[
 \mathfrak W_{0,P}=\|1-r\|_{L^2(P)}^2-\inf_{t\in\mathcal M_P}\|1-r-t\|_{L^2(P)}^2=\|\Pi_{\mathcal M_P}(1-r)\|_{L^2(P)}^2\leq\chi^2(\PCI\|P).
\]
Equality holds if and only if $1-r\in\mathcal M_P$.
\end{remark}

\section{Replacement bounds}
\label{sec:supp-common-reductions}

We bound the effects of estimating the interaction scores and the reference
covariance on the pair average and the studentizer.
\Cref{prop:supp-aggregate-feasible-replacement} uses a bound on the total
relative covariance error. \Cref{prop:supp-source-spectral-raw-replacement}
treats the oracle covariance fluctuation and the nuisance remainder separately.

For $P\in\cP$ and $n\geq2$, let $O_1,\ldots,O_n\overset{\mathrm{i.i.d.}}{\sim}P$.
For $\gamma>0$, the oracle pair kernel and its second-moment scale are
\[
 h_{\gamma,P}(o,o')
 \coloneqq\langle W_{\gamma,P}(o),W_{\gamma,P}(o')\rangle,
 \quad \sigma_{\gamma,P}^2
 \coloneqq\EP[h_{\gamma,P}(O_1,O_2)^2]
 =\tr(\mathsf M_{\gamma,P}^2).
\]
Throughout this section, an omitted ridge argument means evaluation at
the deterministic ridge $\gamma_n>0$. In particular,
$\sigma_{n,P}=\sigma_{\gamma_n,P}$ as in \Cref{sec:testing-procedure}.
We write
\begin{equation}
 W_{n,P}\coloneqq W_{\gamma_n,P},\qquad
 \eta_{n,P}\coloneqq \eta_{\gamma_n,P},\qquad
 \mathsf M_{n,P}\coloneqq \mathsf M_{\gamma_n,P},\qquad
 \mathsf C_{n,P}\coloneqq \mathsf C_{\gamma_n,P}.
 \label{eq:supp-ridge-sequence-notation}
\end{equation}
The oracle counterpart of \eqref{eq:feasible-u-divergence} is the ordered-pair average
\begin{equation}
 D_{n,P}^{\circ}(\gamma)
 \coloneqq\frac1N\sum_{i\ne j}
 h_{\gamma,P}(O_i,O_j).
 \label{eq:supp-oracle-pair-average}
\end{equation}
Write $W_{n,P,i}=W_{n,P}(O_i)$ and
$h_{n,P,ij}=h_{\gamma_n,P}(O_i,O_j)=\langle W_{n,P,i},W_{n,P,j}\rangle$.

Let $m_{1,n,P}=\tr(\mathsf M_{n,P})$. Since
$\|\Psi_P(o)\|\leq M_\Psi\coloneqq 4\kappa_X\kappa_Y\kappa_Z$,
\begin{equation}
 \EP[\|W_{n,P}\|^4]
 \leq\frac{M_\Psi^2}{\gamma_n}\EP[\|W_{n,P}\|^2]
 =\frac{M_\Psi^2m_{1,n,P}}{\gamma_n}.
 \label{eq:supp-ridge-fourth-moment-envelope}
\end{equation}
For $\sigma_{n,P}>0$, denote the two scales in
\eqref{eq:class-feasible-replacement} by
\begin{equation}
 \tau_{\mu,n,P}\coloneqq \frac{\gamma_n\sigma_{n,P}^2}{m_{1,n,P}},
 \qquad
 \tau_{\Gamma,n,P}\coloneqq \frac{\gamma_n\sigma_{n,P}}{m_{1,n,P}}.
 \label{eq:replacement-tolerances}
\end{equation}
By \eqref{eq:supp-ridge-fourth-moment-envelope} and
\Cref{rem:supp-pair-fourth-moment-sufficient}, \Cref{ass:pair-fourth-moment}
holds on any class $\mathcal C_n$ with $\sigma_{n,P}>0$ if
\begin{equation}
 \sup_{P\in\mathcal C_n}\frac{1}{n\tau_{\mu,n,P}}
 =\sup_{P\in\mathcal C_n}
 \frac{m_{1,n,P}}{n\gamma_n\sigma_{n,P}^2}
 \to0.
 \label{eq:supp-fourth-moment-envelope-sufficient}
\end{equation}

Since $\mathsf M_{n,P}=\mathsf C_{n,P}+\eta_{n,P}^{\otimes2}$,
\[
 \sigma_{n,P}^2=\tr(\mathsf C_{n,P}^2)
 +2\langle\eta_{n,P},\mathsf C_{n,P}\eta_{n,P}\rangle
 +\|\eta_{n,P}\|^4\geq\Dfun{\gamma_n}{P}^2.
\]
Under CI, $\eta_{n,P}=0$ and
$\mathsf M_{n,P}=\mathsf C_{n,P}=\Gamma_{\PCI}(\Gamma_{\PCI}+\gamma_n I)^{-1}$
as in \Cref{sec:uniform-null-theory}.

The sum of squared oracle kernel values is
\begin{equation}
 V_{n,P}^{\circ}(\gamma)\coloneqq \sum_{i\ne j}h_{\gamma,P}(O_i,O_j)^2.
\label{eq:supp-population-benchmark-effect}
\end{equation}

For $\gamma>0$ and $i=1,\ldots,n$, define the score and covariance errors
relative to $\Gamma_{\PCI}+\gamma I$ by
\begin{equation}
\begin{aligned}
 e_{n,P,i}(\gamma)
 &\coloneqq(\Gamma_{\PCI}+\gamma I)^{-1/2}
 \{\wh\Psi_i-\Psi_P(O_i)\},\\
 {\mathsf E}_{n,P}(\gamma)
 &\coloneqq(\Gamma_{\PCI}+\gamma I)^{-1/2}
 (\wh\Gamma_n-\Gamma_{\PCI})(\Gamma_{\PCI}+\gamma I)^{-1/2}.
\end{aligned}
 \label{eq:supp-relative-score-covariance-errors}
\end{equation}
With $\mathsf B_{n,P}=\Gamma_{\PCI}+\gamma_n I$, we have
\begin{equation}
 \wh\Gamma_n+\gamma_n {{I}}
 =\mathsf B_{n,P}^{1/2}
 ({{I}}+{\mathsf E}_{n,P})
 \mathsf B_{n,P}^{1/2}.
 \label{eq:supp-relative-covariance-factorization}
\end{equation}
Hence, for $0\leq\delta<1$,
\begin{equation}
 \opnorm{{\mathsf E}_{n,P}}\leq\delta
 \quad\Longrightarrow\quad
 \wh\Gamma_n+\gamma_n {{I}}
 \succeq(1-\delta)\mathsf B_{n,P}
 \succeq(1-\delta)\gamma_n {{I}}.
 \label{eq:supp-relative-ridge-positivity}
\end{equation}
On $\Omega_n^{\mathrm{pos}}(\gamma_n)$,
\eqref{eq:supp-relative-covariance-factorization} gives
\[
 (\wh\Gamma_n+\gamma_n {{I}})^{-1}
 =\mathsf B_{n,P}^{-1/2}
 ({{I}}+{\mathsf E}_{n,P})^{-1}
 \mathsf B_{n,P}^{-1/2},
\]
and therefore
\begin{equation}
\wh h_{ij}
 =\left\langle
 W_{n,P,i}+e_{n,P,i},
 ({{I}}+{\mathsf E}_{n,P})^{-1}(W_{n,P,j}+e_{n,P,j})
  \right\rangle.
 \label{eq:common-congruence-identity}
\end{equation}

For $\gamma>0$, we combine the fitted reference covariance with the
oracle interaction scores. On $\Omega_n^{\mathrm{pos}}(\gamma)$, set
\begin{equation}
\begin{aligned}
 \wt h_{n,P,ij}^{\,\Gamma}(\gamma)
 &\coloneqq\langle W_{\gamma,P}(O_i),
 (I+{\mathsf E}_{n,P}(\gamma))^{-1}W_{\gamma,P}(O_j)\rangle,
 \qquad i\ne j,\\
 \wt D_{n,P}^{\,\Gamma}(\gamma)
 &\coloneqq\frac1N\sum_{i\ne j}\wt h_{n,P,ij}^{\,\Gamma}(\gamma).
\end{aligned}
 \label{eq:supp-oracle-score-fitted-covariance-pairs}
\end{equation}
The two terms below correspond to estimating the reference covariance
and the interaction scores, respectively.
\begin{equation}
 \wh{\mathfrak D}_{n,\gamma_n}-D_{n,P}^{\circ}
 =(\wt D_{n,P}^{\,\Gamma}-D_{n,P}^{\circ})
 +(\wh{\mathfrak D}_{n,\gamma_n}-\wt D_{n,P}^{\,\Gamma}).
 \label{eq:supp-common-replacement-decomposition}
\end{equation}

At a general ridge, define
\begin{equation}
 S_{e,n,P}(\gamma)\coloneqq \frac1{\sqrt n}\sum_{i=1}^ne_{n,P,i}(\gamma),
 \qquad
 r_{e,n,P}(\gamma)^2\coloneqq
 \frac1n\sum_{i=1}^n\left\|e_{n,P,i}(\gamma)\right\|^2.
 \label{eq:supp-aggregate-score-errors}
\end{equation}
Set
\begin{equation}
 S_{W,n,P}\coloneqq \frac1{\sqrt n}\sum_iW_{n,P,i}.
 \label{eq:supp-oracle-and-fitted-score-sums}
\end{equation}
For any $P\in\cP$, independence of the observations gives
\begin{equation}
\begin{aligned}
 \EP\left[\left\|S_{W,n,P}\right\|^2\right]
 &=\frac1n\EP\left[\left\|\sum_i W_{n,P,i}\right\|^2\right]
 =m_{1,n,P}+(n-1)\Dfun{\gamma_n}{P},\\
 \EP\left[\frac1n\sum_i\left\|W_{n,P,i}\right\|^2\right]&=m_{1,n,P}.
\end{aligned}
 \label{eq:supp-aggregate-oracle-moment-identities}
\end{equation}
Consequently, Markov's inequality yields, uniformly over any class
$\mathcal C_n\subseteq\cP$,
\begin{equation}
 \left\|S_{W,n,P}\right\|
 =O_P\left(\{m_{1,n,P}+n\Dfun{\gamma_n}{P}\}^{1/2}\right),
 \qquad
 \frac1n\sum_i\left\|W_{n,P,i}\right\|^2=O_P(m_{1,n,P}).
 \label{eq:supp-aggregate-oracle-energy-bounds}
\end{equation}

\begin{lemma}
\label{lem:supp-empirical-gram-operator-bound}
Let $v_1,\ldots,v_n$ belong to a separable real Hilbert space $\mathcal H$
and put $\mathsf A_n\coloneqq n^{-1}\sum_i v_i^{\otimes2}$.
\begin{enumerate}[romanparts]
\item\label{item:supp-empirical-gram}
For every bounded linear operator $\mathsf K$ on $\mathcal H$,
\begin{equation}
 \frac1{n^2}\sum_{i,j}|\langle v_i,\mathsf K v_j\rangle|^2
 \leq\opnorm{\mathsf K}^2\HSnorm{\mathsf A_n}^2.
 \label{eq:supp-signed-ridge-empirical-gram-bound}
\end{equation}

\item\label{item:supp-empirical-second-moment}
Set $v_i=W_i$, where $W_1,\ldots,W_n$ are i.i.d.\ under $P$ with finite fourth moment.
Put $\mathsf M\coloneqq\EP[W_1^{\otimes2}]$ and
$\sigma\coloneqq\HSnorminline{\mathsf M}$.
For every deterministic $I\subseteq\{1,\ldots,n\}$,
\begin{equation}
 \EP\HSnorm{\frac1n\sum_{i\notin I}(W_i^{\otimes2}-\mathsf M)}^2
 =\frac{n-|I|}{n^2}\big\{\EP\|W_1\|^4-\sigma^2\big\}.
 \label{eq:supp-empirical-second-moment-variance}
\end{equation}
Consequently, along any such model sequence with $\sigma>0$,
$\EP\|W_1\|^4/(n\sigma^2)\to0$ implies
$\HSnorminline{\mathsf A_n}/\sigma=1+o_P(1)$.
This convergence is uniform whenever the moment ratio tends to zero uniformly.
\end{enumerate}
\end{lemma}

\begin{proof}
\emph{Part~\textup{\ref*{item:supp-empirical-gram}}.}
For $u,v\in\mathcal H$, we have
$\langle u^{\otimes2},v^{\otimes2}\rangle_{\mathrm{HS}}=|\langle u,v\rangle|^2$
and $(\mathsf K v)^{\otimes2}=\mathsf K v^{\otimes2}\mathsf K^*$.
Cauchy--Schwarz and the ideal property then give
\[
 \frac1{n^2}\sum_{i,j}|\langle v_i,\mathsf K v_j\rangle|^2
 =\langle\mathsf A_n,\mathsf K\mathsf A_n\mathsf K^*\rangle_{\mathrm{HS}}
 \leq\HSnorm{\mathsf A_n}\,\HSnorm{\mathsf K\mathsf A_n\mathsf K^*}
 \leq\opnorm{\mathsf K}^2\HSnorm{\mathsf A_n}^2.
\]

\emph{Part~\textup{\ref*{item:supp-empirical-second-moment}}.}
Independence and centering eliminate the cross terms in expectation.
Each of the $n-|I|$ remaining terms in \eqref{eq:supp-empirical-second-moment-variance}
has weight $1/n^2$, and
\[
 \EP\HSnorm{W_1^{\otimes2}-\mathsf M}^2
 =\EP\HSnorm{W_1^{\otimes2}}^2-\HSnorm{\mathsf M}^2
 =\EP\|W_1\|^4-\sigma^2.
\]
For $\sigma>0$, the reverse triangle inequality and
\eqref{eq:supp-empirical-second-moment-variance} with $I=\varnothing$ give
\[
 \EP\left[\left(\frac{\HSnorm{\mathsf A_n}}{\sigma}-1\right)^2\right]
 \leq\frac{\EP\HSnorm{\mathsf A_n-\mathsf M}^2}{\sigma^2}
 \leq\frac{\EP\|W_1\|^4}{n\sigma^2}.
\]
Markov's inequality gives the stated convergence, including its uniform version.
\end{proof}

For $D\geq0$ and $\sigma>0$, put $\Delta=\sqrt N D/\sigma$.
For a zero-diagonal matrix $H$, consider the two quantities
\begin{equation}
 \frac{|\sum_{i\ne j}H_{ij}|}{ND+\sqrt N\,\sigma},
 \qquad
 \frac{\Fnorm{H}}{\sqrt N\,\sigma}.
 \label{eq:supp-score-numerator-perturbation}
\end{equation}
For $u=(u_i)_{i=1}^n\in\mathcal H^n$, write
$S_u=n^{-1/2}\sum_i u_i$ and $r_u^2=n^{-1}\sum_i\|u_i\|^2$.
All pair matrices have zero diagonal. For a bounded operator $\mathsf K$,
let $H=H_{\mathsf K}(u,v)$ have entries $\langle u_i,\mathsf K v_j\rangle$ for $i\ne j$.
Both quantities in \eqref{eq:supp-score-numerator-perturbation} are bounded by
\begin{equation}
 \frac{n\opnorm{\mathsf K}}{\sqrt N\,\sigma}
 \left(\frac{\|S_u\|\|S_v\|}{1+\Delta}+r_u r_v\right).
 \label{eq:supp-score-pair-square-perturbation}
\end{equation}
Indeed, subtracting the diagonal gives
\begin{equation}
 \sum_{i\ne j}\langle u_i,\mathsf K v_j\rangle
 =n\langle S_u,\mathsf K S_v\rangle-\sum_i\langle u_i,\mathsf K v_i\rangle .
 \label{eq:supp-common-covariance-numerator-identity}
\end{equation}
By Cauchy--Schwarz,
\[
 \left|\sum_i\langle u_i,\mathsf K v_i\rangle\right|
 \vee\Fnorm{H_{\mathsf K}(u,v)}
 \leq n\opnorm{\mathsf K}r_u r_v.
\]
Since $ND+\sqrt N\,\sigma=\sqrt N\,\sigma(1+\Delta)$ and $\Delta\geq0$,
\eqref{eq:supp-score-pair-square-perturbation} follows.
For $u=v$, \Cref{lem:supp-empirical-gram-operator-bound}\textup{\ref{item:supp-empirical-gram}} also gives
\begin{equation}
 \Fnorm{H_{\mathsf K}(u,u)}
 \leq\opnorm{\mathsf K}\HSnorm{\sum_i u_i^{\otimes2}}
 \leq n\opnorm{\mathsf K}r_u^2 .
 \label{eq:supp-common-covariance-square-bound}
\end{equation}

For symmetric zero-diagonal matrices ${\mathsf A},{\mathsf B}$, the reverse triangle inequality gives
\begin{equation}
 |\Fnorm {\mathsf A}-\Fnorm {\mathsf B}|\leq\Fnorm{{\mathsf A}-{\mathsf B}}.
 \label{eq:supp-pair-matrix-norm-transfer}
\end{equation}
If both norms are positive and $\xi\sim N(0,I_n)$, then
\begin{equation}
 \frac12\E_\xi\left[\left\{\xi^\top
 \left(\frac {\mathsf A}{\Fnorm {\mathsf A}}-\frac {\mathsf B}{\Fnorm {\mathsf B}}\right)\xi\right\}^2\right]
 =\Fnorm{\frac {\mathsf A}{\Fnorm {\mathsf A}}-\frac {\mathsf B}{\Fnorm {\mathsf B}}}^2
 \leq\frac{4\Fnorm{{\mathsf A}-{\mathsf B}}^2}{\Fnorm {\mathsf B}^2}.
 \label{eq:supp-pair-matrix-multiplier-transfer}
\end{equation}
The equality follows from the Gaussian quadratic-form variance identity
and zero trace; the inequality follows by adding and subtracting
${\mathsf A}/\Fnorm {\mathsf B}$ and applying \eqref{eq:supp-pair-matrix-norm-transfer}.

Evaluate all quantities at a deterministic ridge $\gamma>0$,
possibly depending on $n,P$, with $\sigma_{\gamma,P}>0$.
Under their respective assumptions,
\Cref{prop:supp-aggregate-feasible-replacement} and \Cref{prop:supp-source-spectral-raw-replacement}
establish, uniformly over their model classes,
\begin{align}
 \frac{\sqrt N
 |\wh{\mathfrak D}_{n,\gamma}-D^\circ_{n,P}(\gamma)|}
 {\sigma_{\gamma,P}+\sqrt N\Dfun{\gamma}{P}}
 &=o_P(1),
 \label{eq:supp-aggregate-numerator-replacement}\\
 \frac{\left\{\sum_{i\ne j}
 (\wh h_{ij}(\gamma)-h_{\gamma,P}(O_i,O_j))^2\right\}^{1/2}}
 {\sqrt N\sigma_{\gamma,P}}
 &=o_P(1).
 \label{eq:supp-aggregate-pairwise-replacement}
\end{align}
The left sides are the two quantities in \eqref{eq:supp-score-numerator-perturbation} for
$H_{ij}=\wh h_{ij}(\gamma)-h_{\gamma,P}(O_i,O_j)$, $i\ne j$,
$D=\Dfun{\gamma}{P}$ and $\sigma=\sigma_{\gamma,P}$.
In \eqref{eq:supp-aggregate-numerator-replacement}, errors can cancel across pairs.
By \eqref{eq:supp-pair-matrix-norm-transfer}, the bound in
\eqref{eq:supp-aggregate-pairwise-replacement} controls the error in the studentizer.
If
$\sqrt{V_{n,P}^{\circ}(\gamma)}/(\sqrt N\sigma_{\gamma,P})$ is bounded away
from zero in probability uniformly,
\eqref{eq:supp-pair-matrix-multiplier-transfer} also gives an $o_P(1)$
conditional mean-square difference between the studentized multiplier
statistics constructed using the same Gaussian multipliers.

\begin{proposition}
\label{prop:supp-aggregate-feasible-replacement}
Let $(\mathcal C_n)_{n\geq2}$ be a deterministic sequence of classes
with $\sigma_{n,P}>0$ for every $n\geq2$ and $P\in\mathcal C_n$;
all stochastic orders below hold uniformly over $P\in\mathcal C_n$.
Suppose that
\begin{equation}
 \frac{\sqrt{m_{1,n,P}}}{\sigma_{n,P}}\left\|S_{e,n,P}\right\|
 =o_P(1),\qquad
 \frac{m_{1,n,P}}{\sigma_{n,P}^{2}}r_{e,n,P}^{2}
 =o_P(1),
 \label{eq:supp-aggregate-score-rates}
\end{equation}
and
\begin{equation}
 \frac{m_{1,n,P}}{\sigma_{n,P}}\opnorm{{\mathsf E}_{n,P}}
 =o_P(1).
 \label{eq:supp-aggregate-covariance-rate}
\end{equation}
Then \eqrefs{eq:supp-aggregate-numerator-replacement,eq:supp-aggregate-pairwise-replacement}
hold at $\gamma=\gamma_n$.
\end{proposition}

\begin{proof}
Suppress $n,P$ and take $D=\Dfun{\gamma_n}{P}$ in
\eqref{eq:supp-score-numerator-perturbation}. Since $\sigma\leq m_1$ and $n-1\leq\sqrt N$,
\eqref{eq:supp-aggregate-oracle-moment-identities} gives
\[
 \frac{\EP\|S_W\|^2}{1+\Delta}
 =\frac{m_1+(n-1)D}{1+\Delta}\leq m_1,\qquad \EP r_W^2=m_1.
\]
Thus Markov's inequality and \eqref{eq:supp-aggregate-score-rates} give, uniformly,
\begin{equation}
 \frac{\|S_W\|}{\sqrt{1+\Delta}}=O_P(\sqrt{m_1}),\qquad
 r_W=O_P(\sqrt{m_1}),\qquad
 \|S_e\|+r_e=o_P(\sigma/\sqrt{m_1}).
 \label{eq:supp-aggregate-normalized-input-rates}
\end{equation}
For bounded $\mathsf A,\mathsf A_0$ and $H=H_{\mathsf A-\mathsf A_0}(W,W)$,
\eqref{eq:supp-score-pair-square-perturbation} bounds both quantities in
\eqref{eq:supp-score-numerator-perturbation} by
\begin{equation}
 \frac{n\opnorm{\mathsf A-\mathsf A_0}}{\sqrt N\,\sigma}
 \left(\frac{\|S_W\|^2}{1+\Delta}+r_W^2\right).
 \label{eq:supp-aggregate-covariance-numerator-bound}
\end{equation}
For $H=H_{\mathsf A}(W+e,W+e)-H_{\mathsf A}(W,W)$, bilinearity and
\eqref{eq:supp-score-pair-square-perturbation} bound both quantities by
\begin{equation}
 \frac{n\opnorm{\mathsf A}}{\sqrt N\,\sigma}
 \left\{\frac{\|S_e\|(2\|S_W\|+\|S_e\|)}{1+\Delta}
 +r_e(2r_W+r_e)\right\}.
 \label{eq:supp-aggregate-score-numerator-bound}
\end{equation}
On $\{\opnorm{\mathsf E}\leq1/2\}$, take $\mathsf A=(I+\mathsf E)^{-1}$
and $\mathsf A_0=I$. Then $\opnorm{\mathsf A}\leq2$ and
$\opnorm{\mathsf A-I}\leq2\opnorm{\mathsf E}$.
By \eqref{eq:common-congruence-identity},
\eqrefs{eq:supp-aggregate-covariance-rate,eq:supp-aggregate-normalized-input-rates,eq:supp-aggregate-covariance-numerator-bound,eq:supp-aggregate-score-numerator-bound}
and $\sigma\leq m_1$, both quantities in \eqref{eq:supp-score-numerator-perturbation} are $o_P(1)$ for
\begin{equation}
 H=\wt h^{\,\Gamma}-h\qquad\text{and}\qquad H=\wh h-\wt h^{\,\Gamma}.
 \label{eq:supp-common-pairwise-error-bound}
\end{equation}
The event has probability tending uniformly to one, so the triangle inequality gives
\eqrefs{eq:supp-aggregate-numerator-replacement,eq:supp-aggregate-pairwise-replacement}.
\end{proof}

\subsection{Nuisance-rate verification}\label{B1}

For any deterministic sequence of classes $\mathcal C_n\subseteq\cP$,
we show that \Cref{ass:empirical-nuisance-rates} implies
\eqrefs{eq:supp-aggregate-score-rates,eq:supp-aggregate-covariance-rate}.

Under cross-fitting, let
\[
 \mathscr F_{k,Z}
 \coloneqq\mathscr A_n\vee\sigma(O_j:j\notin I_k)\vee\sigma(Z_i:i\in I_k).
\]
Given $\mathscr F_{k,Z}$, the fitted functions for fold $k$ are fixed and
the pairs $(X_i,Y_i)$, $i\in I_k$, are independent with respective laws
$P_{XY\mid Z}(\cdot\mid Z_i)$.

Let $A_1,\ldots,A_n$ be Hilbert-space-valued random elements.
Suppose that within each fold $I_k$ the $A_i$ are conditionally independent
and centered given $\mathscr F_{k,Z}$, with
\[
 \EP[\|A_i\|^2\mid\mathscr F_{k,Z}]\leq C v_i^2
\]
for a common constant $C$ and nonnegative $\mathscr F_{k,Z}$-measurable $v_i$. Put
\[
 Z(A,v)\coloneqq
 \left(\sum_{k=1}^K
 \frac{\|\sum_{i\in I_k}A_i\|^2}{\sum_{i\in I_k}v_i^2}\right)^{1/2},
\]
omitting terms with zero denominator. Since
\[
 \EP\Big[\Big\|\sum_{i\in I_k}A_i\Big\|^2\Bigm|\mathscr F_{k,Z}\Big]
 =\sum_{i\in I_k}\EP[\|A_i\|^2\mid\mathscr F_{k,Z}]
 \leq C\sum_{i\in I_k}v_i^2,
\]
the omitted numerators vanish a.s.\ and $\EP[Z(A,v)^2]\leq CK$.
Markov's inequality and
Cauchy--Schwarz across folds give, for $t>0$,
\begin{equation}
 \PP_P(Z(A,v)>t)\leq CKt^{-2},\qquad
 \left\|\frac1n\sum_i A_i\right\|
 \leq\frac{Z(A,v)}n\left(\sum_i v_i^2\right)^{1/2}.
 \label{eq:supp-foldwise-aggregation}
\end{equation}
For fixed $K$, $Z(A,v)=O_P(1)$ uniformly over $P\in\mathcal C_n$.

For $J\in\{X,Y\}$, write
$\varepsilon_{J,i}\coloneqq \phi_J(J_i)-\mu_{J\mid Z,P}(Z_i)$
for the residual, omitting $P$ from the subscript.
When $\cZ$ is a singleton, write
$\mu_J\coloneqq \EP[\phi_J(J)]=\mu_{J\mid Z,P}(Z_i)$ and
$\mathsf C_J\coloneqq \Cov_P(\phi_J(J))$, and set
\[
 a_J\coloneqq \overline\phi_J-\mu_J=\frac1n\sum_i\varepsilon_{J,i},
 \qquad {\mathsf H}_J\coloneqq \frac1n\sum_i(\varepsilon_{J,i}^{\otimes2}-{\mathsf C}_J).
\]
Thus $\Delta_{\mu,J,i}=a_J$ and $\Delta_{C,J,i}=\wh {\mathsf C}_J-{\mathsf C}_J$ for every $i$.
Sample centering gives
\begin{equation}
 \wh {\mathsf C}_J-{\mathsf C}_J={\mathsf H}_J-a_J^{\otimes2},\qquad
 \EP\|a_J\|^2\leq\kappa_J^2/n,\qquad
 \EP\HSnorm{{\mathsf H}_J}^2\leq C/n.
 \label{eq:supp-full-sample-moment-identities}
\end{equation}
The moment bounds follow from the variance identity in $\cH_J$ and
\Cref{lem:supp-empirical-gram-operator-bound}\textup{\ref{item:supp-empirical-second-moment}} with
$W_i=\varepsilon_{J,i}$ and $I=\varnothing$, respectively.
Equation~\eqref{eq:supp-full-sample-moment-identities} gives $\|a_J\|+\HSnorminline{{\mathsf H}_J}
+\HSnorminline{\wh {\mathsf C}_J-{\mathsf C}_J}=O_P(n^{-1/2})$ uniformly under the kernel bounds.
The i.i.d.\ property of the pairs $(X_i,Y_i)$ suffices under both the null
and the alternatives.
Also, $\wh {\mathsf C}_J\succeq0$ and
$\HSnorminline{\wh {\mathsf C}_J}\leq\tr(\wh {\mathsf C}_J)
=n^{-1}\sum_i\|\phi_J(J_i)\|^2-\|\overline\phi_J\|^2\leq\kappa_J^2$.
Hence $\wh\Gamma_n=\wh {\mathsf C}_X\boxtimes\wh {\mathsf C}_Y\succeq0$.

\begin{lemma}
\label{lem:supp-empirical-to-score}
For either nuisance construction, there exists a nonnegative random
variable $Z_{\mu,n,P}=O_P(1)$, uniformly over $P\in\mathcal C_n$, such that
\begin{equation}
 \gamma_n r_{e,n,P}^2
 \leq C{E}_{\mu,n,P},
 \qquad
 \sqrt{\gamma_n}\,\left\|S_{e,n,P}\right\|
 \leq Z_{\mu,n,P}{E}_{\mu,n,P}^{1/2}.
 \label{eq:supp-direct-empirical-score-bounds}
\end{equation}
\end{lemma}

\begin{proof}
The ridge bound $\opnorm{\mathsf B_{n,P}^{-1/2}}\leq\gamma_n^{-1/2}$,
the kernel bounds, and $(a+b+c)^2\leq3(a^2+b^2+c^2)$ imply
\begin{equation}
\begin{aligned}
 \left\|e_{n,P,i}\right\|^2
 &=\left\|\mathsf B_{n,P}^{-1/2}
   \{\wh\Psi_i-\Psi_P(O_i)\}\right\|^2\\
 &\leq\|\phi_Z(Z_i)\|^2\gamma_n^{-1}
 \left\|-\Delta_{\mu,X,i}\otimes\varepsilon_{Y,i}
 -\varepsilon_{X,i}\otimes\Delta_{\mu,Y,i}
 +\Delta_{\mu,X,i}\otimes\Delta_{\mu,Y,i}\right\|^2\\
 &\leq C\gamma_n^{-1}\left(
 \left\|\Delta_{\mu,X,i}\right\|^2+\left\|\Delta_{\mu,Y,i}\right\|^2
 +\left\|\Delta_{\mu,X,i}\right\|^2\left\|\Delta_{\mu,Y,i}\right\|^2\right).
\end{aligned}
 \label{eq:supp-pointwise-score-error-bound}
\end{equation}
The average over $i$ of the last term in parentheses in
\eqref{eq:supp-pointwise-score-error-bound} is at most $n{R}_{\mu,X,n,P}^2{R}_{\mu,Y,n,P}^2$,
which is $n$ times the product of the two mean squared errors.
This gives the first inequality in \eqref{eq:supp-direct-empirical-score-bounds}.

With full-sample centering, $\Delta_{\mu,J,i}=a_J$ for every $i$,
and averaging the score error before regularization gives
\begin{equation}
 \frac1n\sum_i\{\wh\Psi_i-\Psi_P(O_i)\}=-a_X\otimes a_Y,
 \qquad S_{e,n,P}=-\sqrt n\,\mathsf B_{n,P}^{-1/2}(a_X\otimes a_Y).
 \label{eq:supp-full-sample-score-identity}
\end{equation}
Consequently,
\[
 \sqrt{\gamma_n}\|S_{e,n,P}\|
 \leq\sqrt n\,\|a_X\|\|a_Y\|
 \leq{E}_{\mu,n,P}^{1/2}.
\]
Equation~\eqref{eq:supp-full-sample-score-identity} thus proves the second
bound with $Z_{\mu,n,P}=1$ in this case.

Under cross-fitting, let
\[
 A_i\coloneqq
 -\bigl(\Delta_{\mu,X,i}\otimes\varepsilon_{Y,i}
 +\varepsilon_{X,i}\otimes\Delta_{\mu,Y,i}\bigr)\otimes\phi_Z(Z_i).
\]
Given $\mathscr F_{k,Z}$, the $A_i$, $i\in I_k$, are independent and centered.
The kernel bounds give
\[
 \|A_i\|^2\leq Cv_i^2,\qquad
 v_i^2\coloneqq\|\Delta_{\mu,X,i}\|^2+\|\Delta_{\mu,Y,i}\|^2.
\]
Since $\sqrt{\gamma_n}\,\mathsf B_{n,P}^{-1/2}$ is a contraction,
\eqref{eq:supp-foldwise-aggregation} and Cauchy--Schwarz give
\begin{equation}
\begin{aligned}
 \sqrt{\gamma_n}\|S_{e,n,P}\|
 &\leq\left\|\frac1{\sqrt n}\sum_i A_i\right\|
 +C\sqrt n\,R_{\mu,X,n,P}R_{\mu,Y,n,P}\\
 &\leq Z(A,v)\sqrt{R_{\mu,X,n,P}^2+R_{\mu,Y,n,P}^2}
 +C\sqrt n\,R_{\mu,X,n,P}R_{\mu,Y,n,P}\\
 &\leq\sqrt{Z(A,v)^2+C^2}\,E_{\mu,n,P}^{1/2}.
\end{aligned}
 \label{eq:supp-cross-fitted-linear-score-bound}
\end{equation}
Thus the second bound in \eqref{eq:supp-direct-empirical-score-bounds} holds with
$Z_{\mu,n,P}=\sqrt{Z(A,v)^2+C^2}=O_P(1)$ uniformly over $P\in\mathcal C_n$.
\end{proof}

Use $\wh {\mathsf S}_{J,i}$ from the score in
\eqref{eq:reference-covariance-estimator} and $\Delta_{C,J,i}$ defined just before
\eqref{eq:empirical-cme-errors}. For
$i=1,\ldots,n$ and $J\in\{X,Y\}$, write
\(
 {\mathsf S}_{J,i}\coloneqq \varepsilon_{J,i}^{\otimes2}\) and \(
 {\mathsf C}_{J,i}\coloneqq {\mathsf C}_{J\mid Z,P}(Z_i),
\)
with $P$ omitted from these subscripts.
Define the oracle covariance score by
\begin{equation}
 \Phi_{\Gamma,P}^{\mathrm{orc}}(O_i)
 \coloneqq
 \{{\mathsf S}_{X,i}\boxtimes {\mathsf C}_{Y,i}
 +{\mathsf C}_{X,i}\boxtimes {\mathsf S}_{Y,i}
 -{\mathsf C}_{X,i}\boxtimes {\mathsf C}_{Y,i}\}
 \boxtimes\phi_Z(Z_i)^{\otimes2},
 \label{eq:supp-oracle-covariance-score}
\end{equation}
and set
\begin{equation}
 {\mathsf R}_{\Gamma,n,P}
 \coloneqq
 \frac1n\sum_{i=1}^n
 (\wh\Phi_{\Gamma,i}
 -\Phi_{\Gamma,P}^{\mathrm{orc}}(O_i)).
\label{eq:supp-covariance-remainder-definition}
\end{equation}

For either nuisance construction, we have
\begin{equation}
 \wh\Gamma_n-\Gamma_{\PCI}=\frac1n\sum_{i=1}^n(\Phi_{\Gamma,P}^{\mathrm{orc}}(O_i)-\Gamma_{\PCI})+{\mathsf R}_{\Gamma,n,P},\qquad \EP[\Phi_{\Gamma,P}^{\mathrm{orc}}(O_i)]=\Gamma_{\PCI}.
 \label{eq:supp-orthogonal-covariance-oracle-decomposition}
\end{equation}
The mean identity follows from \eqref{eq:gamma-conditional-factorization}
by conditioning on $Z_i$ in \eqref{eq:supp-oracle-covariance-score}.

\begin{proposition}
\label{prop:supp-orthogonal-covariance-rate}
For either nuisance construction, there exists $Z_{\Gamma,n,P}\geq0$ with
$Z_{\Gamma,n,P}=O_P(1)$ uniformly over $P\in\mathcal C_n$ such that
\begin{equation}
 \HSnorm{{\mathsf R}_{\Gamma,n,P}}
 \leq Z_{\Gamma,n,P}{E}_{\Gamma,n,P},
 \qquad
 \HSnorm{\wh\Gamma_n-\Gamma_{\PCI}}
 \leq Z_{\Gamma,n,P}
 \{n^{-1/2}+{E}_{\Gamma,n,P}\}.
 \label{eq:supp-empirical-pooled-covariance-rate}
\end{equation}
When $\cZ$ is a singleton and the full-sample marginal estimators are used,
\begin{equation}
 {E}_{\mu,n,P}+{E}_{\Gamma,n,P}=O_P(n^{-1}),\qquad
  \HSnorm{{\mathsf R}_{\Gamma,n,P}}=O_P(n^{-1}).
 \label{eq:supp-full-sample-nuisance-rates}
\end{equation}
\end{proposition}

\begin{proof}
By \eqref{eq:supp-orthogonal-covariance-oracle-decomposition},
independence and uniform boundedness of the oracle covariance scores give
\[
 \EP\left[
 \HSnorm{\frac1n\sum_{i=1}^n
 \bigl(\Phi_{\Gamma,P}^{\mathrm{orc}}(O_i)-\Gamma_{\PCI}\bigr)}^2
 \right]\leq\frac Cn.
\]
It remains to bound $\HSnorminline{\mathsf R_{\Gamma,n,P}}$.

Write $\Delta_{S,J,i}\coloneqq\wh {\mathsf S}_{J,i}-{\mathsf S}_{J,i}
=-\varepsilon_{J,i}\otimes\Delta_{\mu,J,i}
-\Delta_{\mu,J,i}\otimes\varepsilon_{J,i}
+\Delta_{\mu,J,i}^{\otimes2}$.
Expanding the score in \eqref{eq:reference-covariance-estimator} gives
\begin{equation}
\begin{aligned}
 \wh\Phi_{\Gamma,i}-\Phi_{\Gamma,P}^{\mathrm{orc}}(O_i)
 &=\bigl\{({\mathsf S}_{X,i}-{\mathsf C}_{X,i})\boxtimes\Delta_{C,Y,i}
 +\Delta_{C,X,i}\boxtimes({\mathsf S}_{Y,i}-{\mathsf C}_{Y,i})
 -\Delta_{C,X,i}\boxtimes\Delta_{C,Y,i}\\
 &\quad+\Delta_{S,X,i}\boxtimes\wh {\mathsf C}_{Y,i}
 +\wh {\mathsf C}_{X,i}\boxtimes\Delta_{S,Y,i}\bigr\}
 \boxtimes\phi_Z(Z_i)^{\otimes2}.
\end{aligned}
\label{eq:supp-direct-covariance-decomposition}
\end{equation}

With the full-sample marginal estimators,
$n^{-1}\sum_i({\mathsf S}_{J,i}-{\mathsf C}_J)={\mathsf H}_J$ and
$n^{-1}\sum_i\Delta_{S,J,i}=-a_J^{\otimes2}$.
We average \eqref{eq:supp-direct-covariance-decomposition} and apply
the triangle inequality and the tensor cross-norm identity to obtain
\begin{equation}
\begin{aligned}
 \HSnorm{{\mathsf R}_{\Gamma,n,P}}
 &\leq\HSnorm{{\mathsf H}_X}{R}_{C,Y,n,P}+\HSnorm{{\mathsf H}_Y}{R}_{C,X,n,P}
 +{R}_{C,X,n,P}{R}_{C,Y,n,P}+{B}_{\mu C,n,P}\\
 &\leq\bigl[1+\sqrt n\{\HSnorm{{\mathsf H}_X}+\HSnorm{{\mathsf H}_Y}\}\bigr]{E}_{\Gamma,n,P}.
\end{aligned}
 \label{eq:supp-full-sample-covariance-rate-bound}
\end{equation}
By \eqref{eq:supp-full-sample-moment-identities}, the bracket is uniformly
$O_P(1)$. Since $\HSnorminline{\wh{\mathsf C}_J}\leq\kappa_J^2$, the same
moment bounds give $V_{\mu C,n,P}=O_P(n^{-1/2})$ and $B_{\mu C,n,P}=O_P(n^{-1})$.
The definitions of $E_{\mu,n,P}$ and $E_{\Gamma,n,P}$ together with
\eqref{eq:supp-full-sample-covariance-rate-bound} now yield
\eqref{eq:supp-full-sample-nuisance-rates}.

Under cross-fitting,
\[
 \EP[{\mathsf S}_{J,i}-{\mathsf C}_{J,i}\mid\mathscr F_{k,Z}]=0,
 \qquad
 \EP[\Delta_{S,J,i}\mid\mathscr F_{k,Z}]
 =\Delta_{\mu,J,i}^{\otimes2},\qquad i\in I_k.
\]
Thus \eqref{eq:supp-direct-covariance-decomposition} gives
\begin{equation}
\begin{aligned}
 &\EP[\wh\Phi_{\Gamma,i}-\Phi_{\Gamma,P}^{\mathrm{orc}}(O_i)\mid\mathscr F_{k,Z}]\\
 &\qquad=
 \{-\Delta_{C,X,i}\boxtimes\Delta_{C,Y,i}
 +\Delta_{\mu,X,i}^{\otimes2}\boxtimes\wh {\mathsf C}_{Y,i}
 +\wh {\mathsf C}_{X,i}\boxtimes\Delta_{\mu,Y,i}^{\otimes2}\}
 \boxtimes\phi_Z(Z_i)^{\otimes2}.
\end{aligned}
 \label{eq:supp-cross-fitted-covariance-bias}
\end{equation}
Set
\[
 {\mathsf A}_i\coloneqq\wh\Phi_{\Gamma,i}-\Phi_{\Gamma,P}^{\mathrm{orc}}(O_i)
 -\EP[\wh\Phi_{\Gamma,i}-\Phi_{\Gamma,P}^{\mathrm{orc}}(O_i)\mid\mathscr F_{k,Z}].
\]
Given $\mathscr F_{k,Z}$, the variables $\mathsf A_i$ with $i\in I_k$
are independent and have mean zero.
By \eqref{eq:supp-direct-covariance-decomposition} and the kernel bounds,
\[
\begin{aligned}
 \EP[\HSnorm{{\mathsf A}_i}^2\mid\mathscr F_{k,Z}]
 &\leq C\bigl\{\HSnorm{\Delta_{C,X,i}}^2+\HSnorm{\Delta_{C,Y,i}}^2\\
 &\quad+\|\Delta_{\mu,X,i}\|^2\HSnorm{\wh {\mathsf C}_{Y,i}}^2
 +\HSnorm{\wh {\mathsf C}_{X,i}}^2\|\Delta_{\mu,Y,i}\|^2\bigr\}.
\end{aligned}
\]
By \eqrefs{eq:supp-foldwise-aggregation,eq:supp-cross-fitted-covariance-bias}
and Cauchy--Schwarz, for a nonnegative uniformly tight $Z_{\Gamma,n,P}\geq C$,
\begin{equation}
\begin{aligned}
 \HSnorm{{\mathsf R}_{\Gamma,n,P}}
 &\leq\frac{Z_{\Gamma,n,P}}{\sqrt n}
 \bigl({R}_{C,X,n,P}^2+{R}_{C,Y,n,P}^2+{V}_{\mu C,n,P}^2\bigr)^{1/2}\\
 &\quad +C\{{R}_{C,X,n,P}{R}_{C,Y,n,P}+{B}_{\mu C,n,P}\}
 \leq Z_{\Gamma,n,P}{E}_{\Gamma,n,P}.
\end{aligned}
 \label{eq:supp-cross-fitted-covariance-remainder-bound}
\end{equation}
Take $Z_{\Gamma,n,P}$ to be the maximum of the coefficient of
$E_{\Gamma,n,P}$ in \eqref{eq:supp-full-sample-covariance-rate-bound} or
\eqref{eq:supp-cross-fitted-covariance-remainder-bound} and $\sqrt n$ times
the HS norm of the centered oracle average.
The initial second-moment bound ensures that the latter is also uniformly tight.
Thus \eqref{eq:supp-orthogonal-covariance-oracle-decomposition} and the triangle
inequality give both bounds in \eqref{eq:supp-empirical-pooled-covariance-rate}.
\end{proof}

Under \Cref{ass:empirical-nuisance-rates} on $\mathcal C_n$,
\Cref{lem:supp-empirical-to-score} and
$\tau_{\mu,n,P}=\gamma_n\sigma_{n,P}^2/m_{1,n,P}$ give
\begin{equation}
 \thickmuskip=2mu
 \frac{m_{1,n,P}}{\sigma_{n,P}^2}r_{e,n,P}^2
 \leq C\frac{E_{\mu,n,P}}{\tau_{\mu,n,P}}=o_P(1),\enspace
 \frac{\sqrt{m_{1,n,P}}}{\sigma_{n,P}}\|S_{e,n,P}\|
 \leq Z_{\mu,n,P}\sqrt{\frac{E_{\mu,n,P}}{\tau_{\mu,n,P}}}=o_P(1).
 \label{eq:supp-score-rate-conversion}
\end{equation}
By \Cref{prop:supp-orthogonal-covariance-rate} and the bound
$\opnorm{{\mathsf E}_{n,P}}\leq\gamma_n^{-1}
 \HSnorminline{\wh\Gamma_n-\Gamma_{\PCI}}$, we obtain
\begin{equation}
 \frac{m_{1,n,P}}{\sigma_{n,P}}
 \opnorm{{\mathsf E}_{n,P}}
 \leq Z_{\Gamma,n,P}\left\{
 \frac1{\sqrt n\,\tau_{\Gamma,n,P}}
 +\frac{{E}_{\Gamma,n,P}}{\tau_{\Gamma,n,P}}\right\}=o_P(1).
 \label{eq:supp-covariance-rate-conversion}
\end{equation}
The factors $Z_{\mu,n,P}$ and $Z_{\Gamma,n,P}$ are uniformly tight. Equations~\eqrefs{eq:supp-score-rate-conversion,eq:supp-covariance-rate-conversion}
verify \eqrefs{eq:supp-aggregate-score-rates,eq:supp-aggregate-covariance-rate},
so \Cref{prop:supp-aggregate-feasible-replacement} applies on $\mathcal C_n$.

For the full-sample marginal estimators with $\cZ$ a singleton,
\eqref{eq:supp-full-sample-nuisance-rates} shows that
\Cref{ass:pair-fourth-moment,ass:empirical-nuisance-rates} hold under
\eqref{eq:supp-fourth-moment-envelope-sufficient} and
\mbox{$\sup_{P\in\mathcal C_n}(\sqrt n\,\tau_{\Gamma,n,P})^{-1}\to0$}.

\section{Null calibration and power}
\label{sec:supp-gaussian-multiplier-bootstrap}

We transfer the oracle approximations of \Cref{sec:supp-uniform-mds-tools}
to the fitted statistic and its multiplier analogue. For large standardized
separation, a direct bound on the probability of nonrejection suffices.
For the scores in \Cref{sec:reference-normalized-test}, the replacement
bounds in \eqref{eq:supp-generic-power-replacement} are equivalent to
\eqrefs{eq:supp-aggregate-numerator-replacement,eq:supp-aggregate-pairwise-replacement}.

For fitted pairs $\wh h_{ij}$, write
$\wh{\mathfrak D}_n=N^{-1}\sum_{i\ne j}\wh h_{ij}$ and
$\wh V_n=\sum_{i\ne j}\wh h_{ij}^2$.
For the pairs in \eqref{eq:feasible-null-statistic},
$\wh V_n=N\wh\sigma_n(\gamma_n)^2$.

\subsection{Null approximation and multiplier calibration}

\begin{proposition}
\label{prop:supp-common-inferential-transfer}
In the setting of \Cref{thm:supp-spectral-compactification}, let
$\wh h_{ij}$ be symmetric $\mathscr F_n$-measurable fitted pairs.
Here $\PP_P^\ast$ and $\EP^\ast$ condition on $\mathscr F_n$, which
makes the oracle scores and fitted pairs measurable and is independent
of the Gaussian multipliers. For the test in \Cref{sec:testing-procedure},
take $\mathscr F_n=\mathscr D_n\vee\mathscr A_n$.
Use \eqrefs{eq:feasible-null-statistic,eq:main-multiplier-statistic}
with these pairs, setting both statistics to zero when $\wh V_n=0$.
Suppose that, uniformly over $P\in\mathcal C_n$,
\[
 \sum_{i\ne j}(\wh h_{ij}-h_{ij})^2=o_P(N\sigma^2).
\]
Then $\wh V_n/(N\sigma^2)\to1$ uniformly in probability if and only if
\eqref{eq:supp-pair-fourth-moment} holds.
Under this Lindeberg condition the following comparisons hold uniformly.
\begin{enumerate}[romanparts]
\item\label{item:supp-transfer-sampling} If \eqref{eq:supp-pair-bounded-signal} holds and
$\sum_{i\ne j}(\wh h_{ij}-h_{ij})=o_P(\sqrt N\,\sigma)$ uniformly, then
\begin{equation}
 \sup_t|\PP_P(\wh T_n\leq t)-\PP_G(Q_{n,P}^{\mathrm{loc}}\leq t)|
 =o(1).
 \label{eq:alternative-local-observed-approximation}
\end{equation}
\item\label{item:supp-transfer-multiplier} Without either additional condition in \textup{\ref*{item:supp-transfer-sampling}},
\begin{equation}
 \sup_t|\PP_P^\ast(\wh T_n^\ast\leq t)-\PP_G(Q_{n,P}\leq t)|
 =o_P(1).
 \label{eq:alternative-local-bootstrap-approximation}
\end{equation}
\end{enumerate}
\end{proposition}

\begin{proof}
By \eqref{eq:supp-pair-matrix-norm-transfer},
\[
 \left|\sqrt{\wh V_n/(N\sigma^2)}-\sqrt{R_{n,P}}\right|
 \leq\left\{\frac{\sum_{i\ne j}(\wh h_{ij}-h_{ij})^2}{N\sigma^2}\right\}^{1/2}
 =o_P(1).
\]
The equivalence follows from \Cref{thm:supp-spectral-compactification}\textup{\ref{item:supp-pair-studentization}}.
Under \eqref{eq:supp-pair-fourth-moment}, both normalized scales converge
to one uniformly in probability. We work on the $\mathscr F_n$-measurable
event $\{\wh V_n V_{n,P}^\circ>0\}$, whose complement has probability $o(1)$.

Under the two additional assumptions of
\Cref{prop:supp-common-inferential-transfer}\textup{\ref{item:supp-transfer-sampling}},
\Cref{lem:supp-full-pair-moments}
gives $ND_{n,P}^\circ=O_P(\sqrt N\,\sigma)$, hence $T_{n,P}^\circ=O_P(1)$.
It follows that
\begin{equation}
 \wh T_n-T_{n,P}^{\circ}
 =\frac{N(\wh{\mathfrak D}_n-D_{n,P}^{\circ})}{\sqrt{2\wh V_n}}
 +T_{n,P}^{\circ}\left(\sqrt{\frac{V_{n,P}^{\circ}}{\wh V_n}}-1\right)
 =o_P(1).
 \label{eq:proof-observed-reduction}
\end{equation}
Apply \Cref{thm:supp-spectral-compactification}\textup{\ref{item:supp-pair-sampling}}, including
\eqref{eq:supp-pair-local-anticoncentration}, and
\eqref{eq:supp-cdf-perturbation-transfer}.

For common multipliers, \eqref{eq:supp-pair-matrix-multiplier-transfer} gives
\begin{equation}
 \EP^{\ast} [(\wh T_n^{\ast}-T_{n,P}^{\circ\ast})^2]
 \leq\frac{4\sum_{i\ne j}(\wh h_{ij}-h_{ij})^2}{V_{n,P}^{\circ}}
 =o_P(1).
 \label{eq:proof-multiplier-reduction}
\end{equation}
Conditionally on $\mathscr F_n$, both statistics are Gaussian quadratic forms
and $T_{n,P}^{\circ\ast}$ has variance one. By
\Cref{lem:supp-gaussian-quadratic-anticoncentration} and
\eqref{eq:proof-multiplier-reduction}, the Kolmogorov distance between
their conditional laws is $o_P(1)$ uniformly in $P$.
The result follows from \Cref{thm:supp-spectral-compactification}\textup{\ref{item:supp-pair-multiplier}}.
\end{proof}

\begin{proof}[Proof of \Cref{thm:uniform-null-calibration}]
Under $H_0$, $\eta_{n,P}=0$, $\Delta_{n,P}=0$ and $\mathsf C_{n,P}=\mathsf M_{n,P}$,
so $Q_{n,P}^{\mathrm{loc}}\overset{d}{=}Q_{n,P}$.
\Cref{ass:pair-fourth-moment} gives \eqref{eq:supp-pair-fourth-moment}.
Under \Cref{ass:empirical-nuisance-rates},
\Cref{prop:supp-aggregate-feasible-replacement} gives the replacement bounds.
\Cref{prop:supp-common-inferential-transfer} thus gives
\eqrefs{eq:feasible-gaussian-quadratic-approximation,eq:uniform-bootstrap-consistency}.

Since $B_n\to\infty$ and $F_{n,P}$ is continuous
(\Cref{lem:supp-gaussian-quadratic-anticoncentration}),
\Cref{lem:supp-monte-carlo-cdf-quantile-transfer}
gives \eqref{eq:uniform-bootstrap-size}.
\end{proof}

\begin{proof}[Proof of \Cref{prop:standard-normal-calibration}]
Since $z_{1-\alpha}$ ranges over $\mathbb R$, for any real-valued statistic $U$,
\[
 \sup_{0<\alpha<1}|\PP_P(U>z_{1-\alpha})-\alpha|=\|F_U-\Phi\|_\infty.
\]
Taking $U=\wh T_n$ and using the reverse triangle inequality in
\eqrefs{eq:feasible-gaussian-quadratic-approximation,eq:uniform-bootstrap-consistency},
we see that both convergence statements in part~\textup{\ref*{item:normal-critical-values}}
are equivalent to
\[
 \sup_{P\in\cP_{0,n}}\|F_{n,P}-\Phi\|_\infty\to0.
\]
\Cref{lem:supp-diffuse-gaussian-comparison}\textup{\ref{item:supp-central-normal-bounds}}
gives the spectral criterion in part~\textup{\ref*{item:normal-critical-values}}
and the two-sided bound in part~\textup{\ref*{item:normal-approximation}}.
The expansion follows from
\Cref{cor:supp-gaussian-quadratic-expansion}\textup{\ref{item:supp-gaussian-quadratic-distance}}
and $S_5\leq\kappa^2S_3$.

Under uniform spectral diffuseness, $S_4\leq\kappa S_3=o(S_3)$ uniformly in $P$.
For each fixed $z$ with $|z|\ne1$,
\Cref{cor:supp-gaussian-quadratic-expansion}\textup{\ref{item:supp-gaussian-quadratic-cdf}}
therefore gives
\[
 \PP_G(Q_{n,P}>z)-\{1-\Phi(z)\}
 =\tfrac{\sqrt2}{3}S_{3,n,P}(z^2-1)\phi(z)+o(S_{3,n,P}).
\]

If $\gamma_n\to0$ and either condition in \eqref{eq:main-source-spectral-reference-classes}
holds, \Cref{lem:supp-source-spectral-effective-dimension} gives, uniformly over $P\in\cP_{0,n}$,
\[
 \tr(\mathsf M_{n,P}^q)\asymp\sigma_{n,P}^2\quad(q=1,2,3),\qquad
 \opnorm{\mathsf M_{n,P}}\asymp1,\qquad
 S_{3,n,P}\asymp\kappa_{n,P}\asymp\sigma_{n,P}^{-1}\to0.
\]
These estimates give the stated reduction of \eqref{eq:class-feasible-replacement}.
For bounded kernels, $n\gamma_n\to\infty$ suffices for \eqref{eq:pair-fourth-moment}
by \Cref{rem:supp-pair-fourth-moment-sufficient}.

For part~\textup{\ref*{item:oracle-calibration}}, take $\gamma_n=\gamma_n^\star$.
By \eqref{eq:main-minimax-rates}, $S_{3,n,P}\asymp(n\rho_n^\star)^{-1}$.
The opening identity with $U=T_n^\circ$ and
\Cref{prop:oracle-ridge-accuracy}\textup{\ref{item:supp-oracle-ridge-accuracy}}
give the normal expansion. The multiplier bound follows from \Cref{cor:supp-oracle-size-distortion}.
\end{proof}

\Needspace{5\baselineskip}
\subsection{Uniform power}
\label{sec:supp-power-local-effect}

\begin{proposition}
\label{prop:supp-common-power-transfer}
Fix $\alpha\in(0,1)$ and a deterministic ridge $\gamma=\gamma_{n,P}>0$.
In the setting of \Cref{subsec:supp-gaussian-pair-comparison},
form the test in \Cref{sec:testing-procedure} from symmetric
$(\mathscr D_n\vee\mathscr A_n)$-measurable fitted pairs $\wh h_{ij}$
using $B_n\geq1$ Gaussian multiplier draws.
Suppose that, uniformly over $P\in\mathcal C_n$,
\begin{equation}
 |\wh{\mathfrak D}_n-D_{n,P}^{\circ}|
 =o_P\!\Bigl(\|\eta_{n,P}\|^2+\frac{\sigma_{n,P}}{\sqrt N}\Bigr),\quad
 \Bigl\{\frac1N\sum_{i\ne j}(\wh h_{ij}-h_{n,P,ij})^2\Bigr\}^{1/2}
 =o_P(\sigma_{n,P}).
 \label{eq:supp-generic-power-replacement}
\end{equation}
Then, for every fixed $c\geq1$,
\begin{equation}
 \limsup_{n\to\infty}
 \sup_{\substack{P\in\mathcal C_n\\\Delta_{n,P}\geq c}}
 \PP_P(\varphi_{n,\alpha}=0)
 \leq\frac{25+512/\alpha}{c}.
 \label{eq:supp-common-power-transfer-bound}
\end{equation}
In particular, for every $c_n\to\infty$,
\begin{equation}
 \PP_P(\varphi_{n,\alpha}=1)\to1
 \quad\text{uniformly over }P\in\mathcal C_n\text{ with }\Delta_{n,P}\geq c_n.
 \label{eq:supp-common-power-transfer-consistency}
\end{equation}
\end{proposition}

\begin{proof}
Write $D=\|\eta_{n,P}\|^2$ and $\sigma=\sigma_{n,P}$.
For $\Delta_{n,P}=\sqrt N D/\sigma\geq c\geq1$,
\Cref{lem:supp-full-pair-moments} gives
\begin{equation}
 \frac{\EP[(D_{n,P}^\circ-D)^2]}{D^2}\leq\frac4c+\frac2{c^2},
 \qquad \EP[V_{n,P}^\circ]=N\sigma^2.
 \label{eq:supp-oracle-power-probability-bounds}
\end{equation}
Fix $0<\delta<1$. Since $D\geq\sigma/\sqrt N$,
\eqrefs{eq:supp-generic-power-replacement,eq:supp-pair-matrix-norm-transfer}
give, uniformly,
\begin{align}
 \PP_P(|\wh{\mathfrak D}_n-D_{n,P}^\circ|>\delta D)&=o(1),
 \label{eq:supp-generic-power-numerator-tail}\\
 \PP_P(|\sqrt{\wh V_n}-\sqrt{V_{n,P}^\circ}|>\delta\sqrt N\,\sigma)&=o(1).
 \label{eq:supp-generic-power-scale-replacement}
\end{align}
Let $A$ be the event that neither error exceeds its threshold.
Put $p=\PP_P^\ast(\varphi_{n,\alpha}=0)$ and
$q=\sqrt{2\wh V_n}\,\hat c_n(1-\alpha)/N$.
Nonrejection implies $\wh{\mathfrak D}_n\leq q$, also when $\wh V_n=0$
since then both sides vanish. Thus, on $A$,
\begin{equation}
 (1-\delta)D\sqrt p
 \leq |D_{n,P}^\circ-D|+(\wh{\mathfrak D}_n)_+\sqrt p
 \leq |D_{n,P}^\circ-D|+\sqrt{\EP^\ast[(q)_+^2]}.
 \label{eq:supp-feasible-power-lower-bound}
\end{equation}
At least $\lfloor B_n\alpha\rfloor+1$ draws equal or exceed the
unaugmented empirical quantile. Hence \eqref{eq:main-multiplier-statistic} gives
\begin{equation}
 \alpha (q)_+^2\leq\frac{2\wh V_n}{N^2 B_n}
 \sum_{b=1}^{B_n}(\wh T_n^{\ast(b)})^2,\qquad
 \EP^\ast[(q)_+^2]\leq\frac{2\wh V_n}{\alpha N^2}.
 \label{eq:supp-finite-bootstrap-critical-tightness}
\end{equation}
Since $\|\mathds1_A\sqrt{\wh V_n}\|_{L^2}\leq(1+\delta)\sqrt N\,\sigma$,
taking $L^2$ norms on $A$ in \eqref{eq:supp-feasible-power-lower-bound} gives
\[
 (1-\delta)\sqrt{\EP[\mathds1_A p]}
 \leq\sqrt{4/c+2/c^2}+(1+\delta)\sqrt{2/\alpha}/c .
\]
Now $\PP_P(\varphi_{n,\alpha}=0)=\EP[p]\leq\EP[\mathds1_A p]+o(1)$.
Let $n\to\infty$ and then $\delta\downarrow0$ to obtain
\begin{equation}
 \limsup_{n\to\infty}
 \sup_{\substack{P\in\mathcal C_n\\\Delta_{n,P}\geq c}}
 \PP_P(\varphi_{n,\alpha}=0)
 \leq\left(\sqrt{4/c+2/c^2}+\frac{\sqrt{2/\alpha}}c\right)^2
 \leq\frac{12+4/\alpha}{c}.
 \label{eq:supp-generic-power-nonrejection-bound}
\end{equation}
This implies \eqref{eq:supp-common-power-transfer-bound}.
For $c_n\to\infty$, eventually $c_n\geq c$ for each fixed $c\geq1$.
Letting $c\to\infty$ gives \eqref{eq:supp-common-power-transfer-consistency}.
\end{proof}

\begin{proof}[Proof of \Cref{thm:uniform-ridge-power}]
\Cref{ass:empirical-nuisance-rates} and
\eqrefs{eq:supp-score-rate-conversion,eq:supp-covariance-rate-conversion}
verify the hypotheses of \Cref{prop:supp-aggregate-feasible-replacement} on
$\mathcal C_n=\cP_{1,n}^{\Delta}(c_0)$, and hence the two bounds in
\eqref{eq:supp-generic-power-replacement}.
Apply \Cref{prop:supp-common-power-transfer} with
$W_{n,P,i}=W_{\gamma_n,P}(O_i)$.
For $\pi\in(\alpha,1)$, take
$c_\pi=\max\{c_0,1,(25+512/\alpha)/(1-\pi)\}$.
Applying \eqref{eq:supp-common-power-transfer-bound} at $c=c_\pi$ proves
part~\textup{\ref*{item:power-fixed-target}}.
For $c_n\to\infty$, eventually $c_n\geq c_0$, so
\eqref{eq:supp-common-power-transfer-consistency} proves part~\textup{\ref*{item:power-consistency}}.
\end{proof}

\subsection{Local power}
\label{sec:supp-local-asymptotic-power}

Throughout this subsection, let $F_{n,P}$ and $H_{n,P}$ denote the cdfs
of $Q_{n,P}$ and $Q_{n,P}^{\mathrm{loc}}$, respectively.

\begin{proof}[Proof of \Cref{thm:regime-adaptive-local-power}]
On $\mathcal C_n=\cP_{1,n}^{\mathrm{loc}}(C)$,
\Cref{ass:pair-fourth-moment} gives \eqref{eq:supp-pair-fourth-moment}, and
\Cref{ass:empirical-nuisance-rates} together with
\Cref{prop:supp-aggregate-feasible-replacement} gives \eqref{eq:supp-generic-power-replacement}.
Since $\Delta_{n,P}\leq C$, \Cref{prop:supp-common-inferential-transfer}
yields \eqrefs{eq:alternative-local-observed-approximation,eq:alternative-local-bootstrap-approximation}.

Apply \Cref{lem:supp-monte-carlo-cdf-quantile-transfer} with $Y=\wh T_n$,
$F=F_{n,P}$, $H=H_{n,P}$ and $p=1-\alpha$.
By \eqref{eq:supp-monte-carlo-quantile-transfer}, continuity of $F_{n,P}$ and the endpoint conventions,
\[
 F_{n,P}(q_{p^+})-F_{n,P}(q_{p^-})=p^+-p^-\leq2\varepsilon_n.
\]
Thus, by \eqref{eq:supp-monte-carlo-local-rejection-transfer}, it suffices
for \eqref{eq:alternative-local-power-approximation} to show that, for
every deterministic sequence $\delta_n\geq0$ tending to zero,
\begin{equation}
 \sup_{P\in\mathcal C_n}
 \sup_{\substack{-\infty\leq u\leq v\leq+\infty\\
                 F_{n,P}(v)-F_{n,P}(u)\leq\delta_n}}
 \{H_{n,P}(v)-H_{n,P}(u)\}\to0.
 \label{eq:supp-local-target-cdf-bracket-collapse}
\end{equation}

Suppose otherwise. Along a subsequence, choose $P_n\in\mathcal C_n$ and
intervals with $F_{n,P_n}$-probability at most $\delta_n$ and
$H_{n,P_n}$-probability at least $2\varepsilon$ for some $\varepsilon>0$.
Since $\Delta_{n,P}\leq C$, $\kappa_{n,P}\leq1$ and $\E_G[Q_{n,P}^2]=1$,
\eqref{eq:supp-vanishing-signal-local-coupling} gives uniform tightness
of the local forms. Intersect each interval with $(-R,R]$ for a sufficiently
large fixed $R$. The resulting intervals $(u_n,v_n]$ satisfy
\[
 F_{n,P_n}(v_n)-F_{n,P_n}(u_n)\leq\delta_n,\qquad
 \varepsilon\leq H_{n,P_n}(v_n)-H_{n,P_n}(u_n)\lesssim\sqrt{v_n-u_n},
\]
where the last bound follows from \eqref{eq:supp-pair-local-anticoncentration}.
By compactness and a diagonal argument for the profiles in
\eqref{eq:supp-pair-spectral-profiles}, pass to a further subsequence with
\[
 (u_n,v_n)\to(u,v),\qquad u<v,\qquad b_{n,j}\to b_j\quad(j\geq1).
\]
By \Cref{prop:supp-spectral-limits},
$F_{n,P_n}$ converges uniformly to the continuous cdf $F_b$ of $Q_b$.
Since the support of $Q_b$ is an interval unbounded above and $F_b$ is
strictly increasing in its interior,
\[
 F_b(v)-F_b(u)=\lim_{n\to\infty}\{F_{n,P_n}(v_n)-F_{n,P_n}(u_n)\}=0
 \quad\Longrightarrow\quad F_b(v)=0.
\]

Suppress $n,P_n$ on $\mathsf C,\mathsf M,\eta$.
For $g\sim N(0,1)$ independent of $G_{\mathsf C}$,
\[
 \mathsf M=\mathsf C+\eta\otimes\eta,\qquad
 G_{\mathsf M}\overset{d}{=}G_{\mathsf C}+g\eta.
\]
In an eigenbasis of $\mathsf C$, the independent squared coordinates of
$G_{\mathsf C}+s\eta$ are stochastically nondecreasing in $|s|$,
including the deterministic terms from $\ker\mathsf C$.
This order is preserved under summation and passage to the limit.
Conditioning on $g$ and using $\tr(\mathsf M)\geq\tr(\mathsf C)$ in
\eqref{eq:supp-pair-gaussian-comparison-laws} gives
\[
 0<\varepsilon\leq H_{n,P_n}(v_n)
 \leq\frac{F_{n,P_n}(v_n)}{\PP_G(|g|\leq\sqrt{n-1})}\to0,
\]
a contradiction.
\end{proof}

\Needspace{3\baselineskip}
\begin{corollary}
\label{cor:supp-local-power-spectral-regimes}
Under the assumptions of \Cref{thm:regime-adaptive-local-power}, for every
deterministic sequence $\varepsilon_n\downarrow0$,
\begin{equation}
 \sup_{\alpha\in(0,1)}
 \sup_{\substack{P\in\cP_{1,n}^{\mathrm{loc}}(C)\\
 \kappa_{n,P}\leq\varepsilon_n}}
 \left|
  \PP_P(\varphi_{n,\alpha}=1)
  -\left\{
   1-\Phi\left(z_{1-\alpha}-\Delta_{n,P}/\sqrt2\right)
  \right\}
 \right|
 \to0.
 \label{eq:supp-uniform-diffuse-local-power}
\end{equation}
\end{corollary}

\begin{corollary}
\label{cor:supp-threshold-power}
In the setting of \Cref{prop:supp-common-inferential-transfer}, assume
\eqrefs{eq:supp-generic-power-replacement,eq:supp-pair-fourth-moment,eq:supp-pair-spectral-diffuseness}
and $B_n\to\infty$. Put $D=\|\eta\|^2$ and
$\wh\sigma_n^2=\wh V_n/N$.
Let $\wh q_p^\ast$ be the empirical $p$-quantile of $B_n$ conditionally
i.i.d.\ copies of $\sqrt{2/N}\,\wh\sigma_n\wh T_n^\ast$ given $\mathscr F_n$,
optionally augmented by one observation at $+\infty$.
Set $\wh q_p^\ast=0$ when $\wh\sigma_n=0$.
For each fixed $\alpha\in(0,1)$ and $0<C<\infty$,
\[
 \PP_P(\wh{\mathfrak D}_n>t+\wh q_{1-\alpha}^\ast)
 =\Phi\left(\frac{\sqrt N(D-t)}{\sqrt2\,\sigma}-z_{1-\alpha}\right)+o(1)
\]
uniformly over $P\in\mathcal C_n$ and $0\leq t\leq C\sigma/\sqrt N$.
Under \eqref{eq:supp-pair-bounded-signal}, the approximation holds
uniformly over all $\alpha\in(0,1)$ on this range and uniformly over
all $t\geq0$ at each fixed $\alpha\in(0,1)$.
\end{corollary}

\begin{proof}[Proof of \Cref{cor:supp-local-power-spectral-regimes} and \Cref{cor:supp-threshold-power}]
For \Cref{cor:supp-threshold-power}, put $a=\sqrt N/(\sqrt2\,\sigma)$,
$s=a(D-t)$ and $p=1-\alpha$.
By \eqref{eq:supp-generic-power-replacement}, the pairwise bound in
\Cref{prop:supp-common-inferential-transfer} holds for all signals and
the numerator bound holds under \eqref{eq:supp-pair-bounded-signal}.
Thus $\wh\sigma_n/\sigma=1+o_P(1)$ and, by
\Cref{lem:supp-diffuse-gaussian-comparison} and \eqref{eq:supp-cdf-perturbation-transfer},
\begin{equation}
 \begin{aligned}
 \sup_x\left|\PP_P^\ast\big((\wh\sigma_n/\sigma)\wh T_n^\ast\leq x\big)-\Phi(x)\right|
 &=o_P(1),\\
 \sup_x\left|\PP_P(a\wh{\mathfrak D}_n\leq x)-\Phi(x-aD)\right|
 &=o(1)\quad\text{under \eqref{eq:supp-pair-bounded-signal}}.
 \end{aligned}
 \label{eq:supp-diffuse-local-gaussian-comparison}
\end{equation}
Indeed, $\EP^\ast[(\wh T_n^\ast)^2]\leq1$ and, for bounded $\Delta_{n,P}$,
$a\wh{\mathfrak D}_n=(\wh\sigma_n/\sigma)\wh T_n=\wh T_n+o_P(1)$.
On $\{\wh\sigma_n>0\}$, an event of probability tending uniformly to one,
$a\wh q_p^\ast$ is the empirical quantile for the first line, with the same
augmentation. Hence \eqref{eq:supp-monte-carlo-quantile-transfer} in \Cref{lem:supp-monte-carlo-cdf-quantile-transfer} gives
$a\wh q_p^\ast=z_p+o_P(1)$ for fixed $p$.

For bounded $\Delta_{n,P}$, apply \eqref{eq:supp-monte-carlo-local-rejection-transfer} in \Cref{lem:supp-monte-carlo-cdf-quantile-transfer}
with $Y=a(\wh{\mathfrak D}_n-t)$, $F=\Phi$ and $H=\Phi(\cdot-s)$.
By \eqref{eq:supp-diffuse-local-gaussian-comparison},
\[
 \left|\PP_P(\wh{\mathfrak D}_n>t+\wh q_p^\ast)-\Phi(s-z_p)\right|
 \leq\max_\pm|\Phi(z_{p^\pm}-s)-\Phi(z_p-s)|+o(1).
\]
For fixed $p$, the maximum tends to zero uniformly in $t$ since
$z_{p^\pm}\to z_p$ and $\Phi$ is Lipschitz.
For $0\leq t\leq C\sigma/\sqrt N$, $s$ is bounded, so convergence is
uniform in $p$ as well. Indeed, for $0\leq u<v\leq1$, with
$z_0=-\infty$ and $z_1=+\infty$, Cauchy--Schwarz gives
\[
 \Phi(z_v-s)-\Phi(z_u-s)
 =\int_{z_u}^{z_v} e^{sx-s^2/2}\,d\Phi(x)
 \leq e^{s^2/2}\sqrt{v-u}.
\]

If $\Delta_{n,P}\to\infty$, \eqref{eq:supp-oracle-power-probability-bounds}
with $c=\Delta_{n,P}$ and \eqref{eq:supp-generic-power-replacement} give
$\wh{\mathfrak D}_n/D\to1$ in probability.
For fixed $p$ and $0\leq t\leq C\sigma/\sqrt N$,
$a(t+\wh q_p^\ast)=O_P(1)$ while $aD=\Delta_{n,P}/\sqrt2\to\infty$.
Thus both the rejection probability and $\Phi(s-z_p)$ tend to one.
Uniformity follows since along any sequence $P_n\in\mathcal C_n$,
every subsequence has a further subsequence on which $\Delta_{n,P_n}$
is bounded or tends to infinity.

For \Cref{cor:supp-local-power-spectral-regimes}, the proof of
\Cref{thm:regime-adaptive-local-power} verifies
\eqrefs{eq:supp-generic-power-replacement,eq:supp-pair-fourth-moment}
on $\cP_{1,n}^{\mathrm{loc}}(C)$. On the subclass with
$\kappa_{n,P}\leq\varepsilon_n$, apply \Cref{cor:supp-threshold-power}
at $t=0$ without appending $+\infty$ to the draws used to compute the
empirical quantile, and use $aD=\Delta_{n,P}/\sqrt2$.
\end{proof}

\section{Minimax separation in smooth \texorpdfstring{$f$}{f}-divergences}
\label{sec:supp-intrinsic-separation}

\subsection{Population identities and separation scales}
\label{sec:supp-source-spectral-separation}

We first show that bounds on the likelihood ratio yield a uniform comparison
between smooth $f$-divergences and Pearson divergence. We then derive bounds
for the regularized signal $\mathfrak D_{\gamma,P}$ and the population scale
$\sigma_{\gamma,P}$ in terms of the reference spectrum.

We work under \Cref{ass:mu-kernels} throughout this section.
For fixed $\beta$, the spectral bounds hold uniformly over
CI reference laws $Q$ in each regime of
\eqref{eq:main-source-spectral-reference-classes}.

For each CI reference law $Q$, fix an orthonormal eigenbasis $(e_{j,Q})_j$
of the positive spectral subspace of $\Gamma_Q$, with eigenvalues
$\lambda_{j,Q}$ in nonincreasing order. The identities in
\Cref{lem:supp-source-spectral-representation} also hold in finite rank.
For $\delta\in\mathcal I_Q$, write
\[
 \delta_j\coloneqq\langle\delta,s_{j,Q}\rangle_{L^2(Q)},
\]
where $\mathcal I_Q$ and $s_{j,Q}$ are defined in
\eqrefs{eq:supp-score-interaction-spaces,eq:supp-spectral-score-definition}
with $P=Q$. Define the source class by
\begin{equation}
 \cS_\beta(Q)\coloneqq
 \Bigl\{(1+\delta)Q:\delta\in\mathcal I_Q,\quad
 \underline\ell\leq1+\delta\leq\overline\ell\ Q\text{-a.s.},\quad
 \sum\nolimits_j\lambda_{j,Q}^{-\beta}\delta_j^2\leq1\Bigr\}.
 \label{eq:supp-source-class-definition}
\end{equation}

Suppose $P\ll Q$ and the likelihood ratio $\mathrm{d}P/\mathrm{d}Q$ lies in
$[\underline\ell,\overline\ell]$ $Q$-a.s.
Then $\PCI=Q$ if and only if $\mathrm{d}P/\mathrm{d}Q-1\in\mathcal I_Q$.
For $\rho\geq0$, define
\begin{equation}
 \cP_n(\rho)
 \coloneqq
 \bigcup_{Q\in\cP_{0,n}}
 \left\{
  P\in\cS_\beta(Q):\mathfrak D_{0, P}\geq\rho
 \right\}.
\label{eq:supp-source-alternative-class}
\end{equation}
At $\rho=0$, this class equals $\cP_n$.

Let $f$ satisfy the conditions in \Cref{sec:intrinsic-source-separation}.
For $P\in\cP_n$, write
\[
 D_f(P\|\PCI)\coloneqq\int f\!\left(\frac{\mathrm{d}P}{\mathrm{d}\PCI}\right)\,\mathrm{d}\PCI.
\]

\Needspace{4\baselineskip}
\begin{lemma}
\label{lem:supp-f-divergence-comparison}
There exist $0<c_f\leq C_f<\infty$, depending only on
$f,\underline\ell,\overline\ell$, such that, uniformly in $n$ and
$P\in\cP_n$,
\begin{equation}
 c_f\mathfrak D_{0,P}
 \leq D_f(P\|\PCI)
 \leq C_f\mathfrak D_{0,P}.
 \label{eq:supp-f-divergence-comparison}
\end{equation}
For every $\rho\geq0$,
\begin{equation}
 \cP_n(\rho/c_f)
 \subseteq\cP_n^f(\rho)
 \subseteq\cP_n(\rho/C_f).
 \label{eq:supp-f-divergence-classes}
\end{equation}
\end{lemma}

\begin{proof}
Since $f(1)=0$ and $\int\delta_P\,\mathrm{d}\PCI=0$, subtracting the tangent
$f'(1)(t-1)$ from $f(t)$ leaves $D_f(P\|\PCI)$ unchanged.
By Taylor's theorem, the ratio
\[
 \frac{f(t)-f'(1)(t-1)}{(t-1)^2}
\]
extends continuously to $t=1$ with value $f''(1)/2>0$.
By convexity, the numerator is nonnegative. If it vanished at some $t\ne1$,
the tangent and chord bounds would give, for every $u$ between $1$ and $t$,
\[
 f'(1)(u-1)\leq f(u)\leq\frac{u-1}{t-1}f(t)=f'(1)(u-1).
\]
Thus $f$ would be affine on this interval, contradicting $f''(1)>0$.

The ratio is therefore bounded above and away from zero on
$[\underline\ell,\overline\ell]$. Substituting $t=1+\delta_P$ in the
resulting quadratic bounds and integrating with respect to $\PCI$ gives
\eqref{eq:supp-f-divergence-comparison} by \eqref{eq:pearson-limit-identity}.
The inclusions in \eqref{eq:supp-f-divergence-classes} follow immediately.
\end{proof}

\Cref{thm:intrinsic-detection-phase-transition} assumes $\beta\geq1$.
Under \textup{(Exp)}, the proof of part~\textup{\ref*{item:minimax-converse}} also establishes
\eqref{eq:main-source-spectral-minimax-small-constant} for $0<\beta<1$.

For a CI reference $Q$ and $\gamma>0$, use the score in
\Cref{sec:reference-normalized-test} with $P=Q$, and write
\begin{equation}
 \Gamma_{Q,\gamma}\coloneqq \Gamma_Q+\gamma {{I}},\qquad \mathsf M_{\gamma,Q}=\EQ[W_{\gamma,Q}^{\otimes2}]=\Gamma_Q\Gamma_{Q,\gamma}^{-1}.
 \label{eq:supp-source-ridge-notation}
\end{equation}
When $Q=\PCI$ and $\gamma=\gamma_n$, we have $\Gamma_{Q,\gamma}=\mathsf B_{n,P}$.
For $P=(1+\delta)Q$ under the assumptions of
\Cref{lem:supp-source-spectral-representation}, the score identity and the scale at a general ridge are
\begin{equation}
 W_{\gamma,P}=W_{\gamma,Q},\qquad
 \sigma_{\gamma,P}=\HSnorm{\mathsf M_{\gamma,P}}.
 \label{eq:supp-source-moment-notation}
\end{equation}
Equality of the score maps does not identify their moments under
different laws. In particular,
\[
 \mathsf M_{\gamma,P}
 =\mathsf M_{\gamma,Q}
   +\EQ[\delta W_{\gamma,Q}^{\otimes2}],\qquad
 \mathsf C_{\gamma,P}
 =\mathsf M_{\gamma,P}-\eta_{\gamma,P}^{\otimes2}.
\]
At ridge $\gamma$, the Gaussian elements defining the local and central forms in
\eqref{eq:supp-pair-gaussian-comparison-laws} have covariances
$\mathsf C_{\gamma,P}$ and $\mathsf M_{\gamma,P}$, respectively.
Define
\begin{equation}
 d_{1,Q,\gamma}\coloneqq \tr(\mathsf M_{\gamma,Q})=\sum_j\frac{\lambda_{j,Q}}{\lambda_{j,Q}+\gamma},\qquad d_{2,Q,\gamma}^2\coloneqq \tr(\mathsf M_{\gamma,Q}^2)=\sum_j\left(\frac{\lambda_{j,Q}}{\lambda_{j,Q}+\gamma}\right)^2.
 \label{eq:supp-effective-dimension-notation}
\end{equation}

\Needspace{4\baselineskip}
\begin{lemma}
\label{lem:supp-source-spectral-representation}
Let $Q$ be a CI law and let $P=(1+\delta)Q$, where
$\delta\in\mathcal I_Q$ satisfies
$\underline\ell\leq1+\delta\leq\overline\ell$ $Q$-a.s. Then
\begin{equation}
 P_{XZ}=Q_{XZ},
 \quad P_{YZ}=Q_{YZ},
 \quad \PCI=Q,
 \quad
 \Psi_P=\Psi_Q,
 \quad \Sigma_P={\mathsf J}_Q^*\delta.
 \label{eq:supp-source-fixed-marginals-and-score}
\end{equation}
Here $\mathsf{J}_Q$ is the score operator defined in
\eqref{eq:supp-score-operator-definition}, with $P=Q$.
The score identity holds $Q$-a.s.\ and hence $P$-a.s.
Moreover,
\begin{align}
 \mathfrak D_{0, P}
 &=\left\|\delta\right\|_{L^2(Q)}^2
 =\sum_j\delta_j^2,
 \label{eq:supp-source-d0-representation}\\
 \mathfrak D_{\gamma, P}
 &=\sum_j
 \frac{\lambda_{j,Q}}{\lambda_{j,Q}+\gamma}\delta_j^2,
 \qquad \gamma>0.
 \label{eq:supp-source-dgamma-representation}
\end{align}
\end{lemma}

\begin{proof}
As $\EQ[\delta]=0$ and $1+\delta\geq\underline\ell>0$ $Q$-a.s.,
$P=(1+\delta)Q$ is a probability law equivalent to $Q$.
Since $\delta\in\mathcal I_Q$, the likelihood ratio $1+\delta$ has
conditional expectation one under $Q$ given either $(X,Z)$ or $(Y,Z)$.
Hence $P$ and $Q$ share both marginals, so $\PCI=Q$ and
$\Psi_P=\Psi_Q$ $Q$-a.s.
With $\delta_P=\delta$ and $\mathsf J_P=\mathsf J_Q$,
\eqref{eq:supp-pearson-adjoint-identities} gives $\Sigma_P=\mathsf J_Q^*\delta$.

Since $\delta\in L^2(Q)$, \eqrefs{eq:pearson-limit-identity,eq:main-source-spectral-representation}
give \eqrefs{eq:supp-source-d0-representation,eq:supp-source-dgamma-representation}
in the eigenbasis $(e_{j,Q})_j$ of the positive spectral subspace of $\Gamma_Q$.
Moreover, \eqrefs{eq:supp-spectral-score-definition,eq:supp-pearson-adjoint-identities}
and the expansion of $\delta$ in $(s_{j,Q})_j$ give
\begin{equation}
 {\mathsf J}_Q^*s_{j,Q}=\sqrt{\lambda_{j,Q}}e_{j,Q},
 \qquad
 {\mathsf J}_Q^*\delta=\sum_j
 \sqrt{\lambda_{j,Q}}\delta_j e_{j,Q},
 \label{eq:supp-source-spectral-adjoint-coordinates}
\end{equation}
where the series converges in $\HXYZ$ by boundedness of $\mathsf J_Q^*$.
\end{proof}

\begin{lemma}
\label{lem:supp-source-spectral-interpolation}
Under the assumptions of
\Cref{lem:supp-source-spectral-representation}, let $\beta,R>0$
and suppose $\sum_j\lambda_{j,Q}^{-\beta}\delta_j^2\leq R^2$.
Then, for every $r,\gamma>0$,
\begin{equation}
 \mathfrak D_{\gamma, P}
 \geq
 \frac{r}{1+r}
 \left\{\mathfrak D_{0, P}-R^2(r\gamma)^\beta\right\}.
 \label{eq:supp-source-spectral-interpolation}
\end{equation}
If $\beta\geq1$ and $d=\mathfrak D_{0,P}>0$, then for every $\gamma>0$,
\[
 \Dfun{\gamma}{P}\geq\frac{d}{1+\gamma(R^2/d)^{1/\beta}}.
\]
\end{lemma}

\begin{proof}
For $r,\gamma>0$, the source condition gives
\begin{equation}
 \sum_{\lambda_{j,Q}<r\gamma}\delta_j^2
 \leq(r\gamma)^\beta\sum_{\lambda_{j,Q}<r\gamma}
 \lambda_{j,Q}^{-\beta}\delta_j^2\leq R^2(r\gamma)^\beta.
 \label{eq:supp-source-low-spectrum-bound}
\end{equation}
For $\lambda_{j,Q}\geq r\gamma$, the weight
$\lambda_{j,Q}/(\lambda_{j,Q}+\gamma)$ is at least $r/(1+r)$.
The spectral representations in \Cref{lem:supp-source-spectral-representation}
and \eqref{eq:supp-source-low-spectrum-bound} give
\eqref{eq:supp-source-spectral-interpolation}.

For $\beta\geq1$, $g(x)=(1+\gamma x^{1/\beta})^{-1}$ is convex and
decreasing on $(0,\infty)$. If $d>0$, the weights
$p_j=\delta_j^2/d$ sum to one by \Cref{lem:supp-source-spectral-representation}.
The same spectral representation, Jensen's inequality and the source condition give
\[
 \frac{\Dfun{\gamma}{P}}{d}
 =\sum_j p_j g(\lambda_{j,Q}^{-\beta})
 \geq g\left(\sum_j p_j\lambda_{j,Q}^{-\beta}\right)
 \geq g(R^2/d).
\]
\end{proof}

\begin{lemma}
\label{lem:supp-source-spectral-studentizer}
Under the assumptions of \Cref{lem:supp-source-spectral-representation},
the following comparisons hold for every $\gamma>0$:
\begin{equation}
 \underline\ell \mathsf M_{\gamma,Q}\preceq \mathsf M_{\gamma,P}\preceq
 \overline\ell \mathsf M_{\gamma,Q}.
 \label{eq:supp-source-spectral-loewner}
\end{equation}
In particular, uniformly over the likelihood-ratio envelope,
\begin{equation}
 \underline\ell d_{1,Q,\gamma}\leq \tr(\mathsf M_{\gamma,P})\leq
 \overline\ell d_{1,Q,\gamma},\qquad
 \underline\ell d_{2,Q,\gamma}\leq\sigma_{\gamma,P}\leq
 \overline\ell d_{2,Q,\gamma}.
 \label{eq:supp-source-spectral-studentizer-comparison}
\end{equation}

\end{lemma}

\begin{proof}
Since $\EQ[W_{\gamma,Q}\otimes W_{\gamma,Q}]=\mathsf M_{\gamma,Q}$,
for every $h\in\HXYZ$,
\[
 \langle h,\mathsf M_{\gamma,P}h\rangle
 =\EQ\left[(1+\delta)\langle h,W_{\gamma,Q}\rangle^2\right]
 \in[\underline\ell\,\langle h,\mathsf M_{\gamma,Q}h\rangle,
 \overline\ell\,\langle h,\mathsf M_{\gamma,Q}h\rangle].
\]
Eigenvalue monotonicity for positive compact operators and the definitions of
the trace and the HS norm give the two norm comparisons.
\end{proof}

\Needspace{4\baselineskip}
\begin{lemma}
\label{lem:supp-source-spectral-effective-dimension}
Let $\lambda_1\geq\lambda_2\geq\cdots>0$ satisfy either spectral decay
condition in \eqref{eq:main-source-spectral-reference-classes}, and write
$N(t)=\#\{j:\lambda_j\geq t\}$. For all sufficiently small $t>0$,
\[
 N(t)\asymp
 \begin{cases}
 t^{-1/b},&\textup{(Poly)},\\
 \log(e/t),&\textup{(Exp)},
 \end{cases}
 \qquad t\leq\lambda_{N(t)}\leq At.
\]
For $0<\gamma\leq1$ and $q\in\{1,2,3,4\}$,
\[
 \sum_j\left(\frac{\lambda_j}{\lambda_j+\gamma}\right)^q\asymp1+N(\gamma),
 \qquad \frac{\lambda_1}{\lambda_1+\gamma}\asymp1 .
\]
The constants and the upper threshold for $t$ depend only on the decay
parameter and the comparison constants in \eqref{eq:main-source-spectral-reference-classes}.
In particular, for a CI reference law $Q$ in the selected class,
\begin{equation}
 \tr(\mathsf M_{\gamma,Q}^q)=\sum_j\left(\frac{\lambda_{j,Q}}{\lambda_{j,Q}+\gamma}\right)^q\asymp d_{1,Q,\gamma}\asymp d_{2,Q,\gamma}^2\asymp\begin{cases}\gamma^{-1/b},&\textup{(Poly)},\\ \log(e/\gamma),&\textup{(Exp)}.\end{cases}
 \label{eq:supp-source-spectral-effective-dimension}
\end{equation}
Moreover,
\begin{equation}
 \frac{\opnorm{\mathsf M_{\gamma,Q}}}{d_{2,Q,\gamma}}\asymp
 \begin{cases}
  \gamma^{1/(2b)}, & \textup{(Poly)},\\
  \{\log(e/\gamma)\}^{-1/2}, & \textup{(Exp)}.
 \end{cases}
 \label{eq:supp-source-spectral-concentration}
\end{equation}
At $\gamma=\gamma_n$, this ratio equals $\kappa_{n,Q}$ from
\Cref{sec:uniform-null-theory}.
\end{lemma}

\begin{proof}
Inverting the bounds in \eqref{eq:main-source-spectral-reference-classes}
gives, as $t\downarrow0$,
\[
 N(t)\asymp t^{-1/b}\quad\text{under \textup{(Poly)}},\qquad
 N(t)=a_{\mathrm e}^{-1}\log(1/t)+O(1)\quad\text{under \textup{(Exp)}}.
\]
The same bounds give $\lambda_j/\lambda_{j+1}\leq A$ uniformly in $j$.
Thus, for $t$ sufficiently small and $j=N(t)$,
$t\leq\lambda_j\leq A\lambda_{j+1}<At$.
By monotonicity, $1+N(t)$ is uniformly comparable to $t^{-1/b}$ under
\textup{(Poly)} and to $\log(e/t)$ under \textup{(Exp)} on $(0,1]$.

Since $\lambda_1$ is bounded away from zero, $\lambda_1/(\lambda_1+\gamma)\asymp1$
for $0<\gamma\leq1$. Each $\lambda_j\geq\gamma$ contributes at least $2^{-q}$,
so
\[
 1+N(\gamma)
 \lesssim\sum_j\left(\frac{\lambda_j}{\lambda_j+\gamma}\right)^q
 \leq\sum_j\min(1,\lambda_j/\gamma)
 =\frac1\gamma\int_0^\gamma N(t)\,\mathrm{d}t
 \lesssim 1+N(\gamma).
\]
The equality follows by integrating the indicators of $\{t\leq\lambda_j\}$.
The averages of $t^{-1/b}$ and $\log(e/t)$ over $(0,\gamma)$ are
$b\gamma^{-1/b}/(b-1)$ and $1+\log(e/\gamma)$, respectively,
which proves the last bound. For $\Gamma_Q$, \eqrefs{eq:supp-source-ridge-notation,eq:supp-effective-dimension-notation}
now give \eqref{eq:supp-source-spectral-effective-dimension}.
Since $\opnorm{\mathsf M_{\gamma,Q}}=\lambda_{1,Q}/(\lambda_{1,Q}+\gamma)\asymp1$,
\eqref{eq:supp-source-spectral-concentration} follows.
\end{proof}

\subsection{Minimax upper bound}
\label{sec:supp-feasible-minimax-upper}

We prove \Cref{thm:intrinsic-detection-phase-transition}\textup{\ref{item:minimax-achievability}}
by analyzing the fluctuation of the reference covariance estimator
jointly with the pair statistic.

Let $Q$ be a CI law satisfying either spectral condition in
\eqref{eq:main-source-spectral-reference-classes}, let $P\in\cS_\beta(Q)$
and let $0<\gamma\leq1$. Write $W=W_{\gamma,Q}$ and define
\begin{equation}
 \Xi\coloneqq\Gamma_{Q,\gamma}^{-1/2}
 \{\Phi_{\Gamma,Q}^{\mathrm{orc}}-\Gamma_Q\}\Gamma_{Q,\gamma}^{-1/2},
 \qquad
 \overline\Xi_n\coloneqq\frac1n\sum_{i=1}^n\Xi_i.
 \label{eq:supp-ridge-fluctuation-notation}
\end{equation}
For $O_1,\ldots,O_n\overset{\mathrm{i.i.d.}}{\sim}P$, let
$W_i=W(O_i)$ and $\Xi_i=\Xi(O_i)$.
Within expectations, $W$ and $\Xi$ are evaluated at the same observation
under the indicated law.

By \cref{lem:supp-source-spectral-studentizer} and \cref{lem:supp-source-spectral-effective-dimension},
uniformly over the source class and $0<\gamma\leq1$,
\begin{equation}
 \tr(\mathsf M_{\gamma,P})\asymp d_{1,Q,\gamma}
 \asymp d_{2,Q,\gamma}^2\asymp\sigma_{\gamma,P}^2,
 \qquad d_{2,Q,\gamma}\geq c>0.
 \label{eq:supp-signed-ridge-dimension-comparison}
\end{equation}

For the pairs and average defined by
\eqref{eq:supp-oracle-score-fitted-covariance-pairs}, write
$\wt h_{ij}^{\,\Gamma}=\wt h_{n,P,ij}^{\,\Gamma}(\gamma)$ and
$\wt D_n^{\,\Gamma}=\wt D_{n,P}^{\,\Gamma}(\gamma)$.
For $n\geq2$, let $D_{n,P}^{\circ}=D_{n,P}^{\circ}(\gamma)$ be defined by
\eqref{eq:supp-oracle-pair-average}.
On $\{\opnorm{\overline\Xi_n}\leq1/2\}$, define
\begin{equation}
 \wt D_n^{\,o}
 \coloneqq\frac1N\sum_{i\ne j}
 \langle W_i,({{I}}+\overline\Xi_n)^{-1}W_j\rangle.
 \label{eq:supp-signed-ridge-oracle-pair-average}
\end{equation}
On the intersection with $\Omega_n^{\mathrm{pos}}(\gamma)$,
adding and subtracting $\wt D_n^{\,o}$ in
\eqref{eq:supp-common-replacement-decomposition} gives
\begin{equation}
\begin{aligned}
 \wh{\mathfrak D}_{n,\gamma}-D_{n,P}^{\circ}
 &=(\wt D_n^{\,o}-D_{n,P}^{\circ})
   +(\wt D_n^{\,\Gamma}-\wt D_n^{\,o})
   +(\wh{\mathfrak D}_{n,\gamma}-\wt D_n^{\,\Gamma}).
\end{aligned}
\label{eq:supp-signed-ridge-replacement-decomposition}
\end{equation}
The first difference results from replacing the population reference
covariance with the sample mean of the oracle covariance scores.
The remaining two differences arise from nuisance estimation in the
reference covariance and the interaction scores, respectively.
On $\{\opnorm{\overline\Xi_n}\leq1/2\}$, substituting the resolvent expansion
\begin{equation}
 ({{I}}+\overline\Xi_n)^{-1}
 ={{I}}-\overline\Xi_n+\overline\Xi_n^2
 -\overline\Xi_n^3({{I}}+\overline\Xi_n)^{-1}
 \label{eq:supp-signed-ridge-resolvent-expansion}
\end{equation}
into \eqref{eq:supp-signed-ridge-oracle-pair-average} gives
\begin{equation}
 \wt D_n^{\,o}-D_{n,P}^{\circ}=L_n+H_n+R_n,
 \label{eq:supp-signed-ridge-oracle-remainder-decomposition}
\end{equation}
where
\begin{align}
 L_n&\coloneqq-\frac1N\sum_{i\ne j}
 \langle W_i,\overline\Xi_nW_j\rangle,
 \label{eq:supp-ridge-expansion-linear-term}\\
 H_n&\coloneqq\frac1N\sum_{i\ne j}
 \langle W_i,\overline\Xi_n^2W_j\rangle,
 \label{eq:supp-ridge-expansion-quadratic-term}\\
 R_n&\coloneqq-\frac1N\sum_{i\ne j}
 \langle W_i,\overline\Xi_n^3({{I}}+\overline\Xi_n)^{-1}W_j\rangle.
 \label{eq:supp-ridge-expansion-remainder}
\end{align}
\Cref{lem:supp-signed-ridge-linear-term}, \Cref{lem:supp-signed-ridge-quadratic-term}, and \Cref{lem:supp-signed-ridge-remainder}
bound these three terms at the scale
$\sigma_{\gamma,P}/n+\mathfrak D_{\gamma,P}$.

\begin{lemma}
\label{lem:supp-signed-ridge-operator-contractions}
Let $Q$ be a CI law satisfying either spectral condition in
\eqref{eq:main-source-spectral-reference-classes},
let $P\in\cS_\beta(Q)$, and let $0<\gamma\leq1$.
With the notation of \eqref{eq:supp-ridge-fluctuation-notation},
we have, uniformly over the source class,
\begin{equation}
 \EP[\Xi]=0,
 \qquad
 \opnorm{\Xi}\leq C\gamma^{-1},
 \qquad
 \|W\|^2\leq C\gamma^{-1}.
 \label{eq:supp-signed-ridge-pointwise-bounds}
\end{equation}
Moreover,
\begin{equation}
 \EP[\Xi^2]
 \preceq C\gamma^{-1}\mathsf M_{\gamma,Q}.
 \label{eq:supp-signed-ridge-operator-moments}
\end{equation}
In addition, for every $u\in\HXYZ$ and every deterministic bounded linear
operator $\mathsf H:\HXYZ\to\HXYZ$,
\begin{equation}
 \EQ[\langle W,\mathsf H\Xi u\rangle]=0.
 \label{eq:supp-reference-operator-orthogonality}
\end{equation}
In particular, $\EQ[\Xi W]=0$ and, for every
$u\in\HXYZ$,
\begin{equation}
 |\langle u,\EP[\Xi W]\rangle|^2
 \leq C\gamma^{-2}\mathfrak D_{0,P}\langle u,\mathsf M_{\gamma,Q}u\rangle.
 \label{eq:supp-signed-ridge-tilted-mixed-moment}
\end{equation}
\end{lemma}

\begin{proof}
Write \eqref{eq:supp-oracle-covariance-score} at $Q$ as
$\Phi_{\Gamma,Q}^{\mathrm{orc}}=\mathsf A_1+\mathsf A_2-\mathsf A_3$.
The three tensor products depend only on $(X,Z)$, $(Y,Z)$ and $Z$, respectively.
By boundedness of the feature maps, the marginal identities in
\cref{lem:supp-source-spectral-representation} and
\eqref{eq:gamma-conditional-factorization},
\begin{equation}
 0\preceq\mathsf A_j\preceq CI,\qquad
 \EP[\mathsf A_j]=\EQ[\mathsf A_j]=\Gamma_Q,\qquad j=1,2,3.
 \label{eq:supp-oracle-covariance-score-decomposition}
\end{equation}
Thus \eqref{eq:supp-signed-ridge-pointwise-bounds} follows from
\eqref{eq:supp-ridge-fluctuation-notation}, boundedness of $\Psi_Q$
and $\Gamma_{Q,\gamma}^{-1}\preceq\gamma^{-1}I$.
By Cauchy--Schwarz applied to the vectors $\mathsf A_j u$ for arbitrary
$u\in\HXYZ$ and the bound $\mathsf A_j^2\preceq C\mathsf A_j$,
\begin{equation}
 \EP[(\Phi_{\Gamma,Q}^{\mathrm{orc}}-\Gamma_Q)^2]
 =\EP[(\Phi_{\Gamma,Q}^{\mathrm{orc}})^2]-\Gamma_Q^2
 \preceq 3\sum_{j=1}^3\EP[\mathsf A_j^2]\preceq C\Gamma_Q.
 \label{eq:supp-oracle-covariance-second-moment-calculation}
\end{equation}
By \eqrefs{eq:supp-ridge-fluctuation-notation,eq:supp-oracle-covariance-second-moment-calculation}
and $\Gamma_{Q,\gamma}^{-1}\preceq\gamma^{-1}I$,
\[
 \EP[\Xi^2]\preceq
 \gamma^{-1}\Gamma_{Q,\gamma}^{-1/2}
 \EP[(\Phi_{\Gamma,Q}^{\mathrm{orc}}-\Gamma_Q)^2]\Gamma_{Q,\gamma}^{-1/2}
 \preceq C\gamma^{-1}\mathsf M_{\gamma,Q},
\]
which proves \eqref{eq:supp-signed-ridge-operator-moments}.

For fixed $u$ and $\mathsf H$, \eqref{eq:supp-ridge-fluctuation-notation} gives
\[
 \mathsf H\Xi u
 =\mathsf H\Gamma_{Q,\gamma}^{-1/2}(\mathsf A_1-\mathsf A_3)\Gamma_{Q,\gamma}^{-1/2}u
 +\mathsf H\Gamma_{Q,\gamma}^{-1/2}(\mathsf A_2-\Gamma_Q)\Gamma_{Q,\gamma}^{-1/2}u.
\]
Since $\EQ[W\mid X,Z]=\EQ[W\mid Y,Z]=0$, conditioning on $(X,Z)$ in the first term
and on $(Y,Z)$ in the second proves \eqref{eq:supp-reference-operator-orthogonality}.
Taking $\mathsf H=I$ and using self-adjointness of $\Xi$ gives $\EQ[\Xi W]=0$.
Since $\mathrm{d}P/\mathrm{d}Q=1+\delta$, Cauchy--Schwarz gives
\[
 |\langle u,\EP[\Xi W]\rangle|^2
 =|\EQ[\delta\langle W,\Xi u\rangle]|^2
 \leq\mathfrak D_{0,P}\,\EQ[\|W\|^2\|\Xi u\|^2]
 \leq C\gamma^{-2}\mathfrak D_{0,P}\langle u,\mathsf M_{\gamma,Q}u\rangle,
\]
where we used $\EQ[\delta^2]=\mathfrak D_{0,P}$ from
\cref{lem:supp-source-spectral-representation} and
\eqrefs{eq:supp-signed-ridge-pointwise-bounds,eq:supp-signed-ridge-operator-moments}
with $P=Q$.
\end{proof}

We use disjoint blocks to bound second moments of U-statistics
\citep[Section~1.1, proof of Theorem~3]{Lee2019}.
Let $f$ be a square-integrable, possibly nonsymmetric kernel of order
$1\leq k\leq\min\{4,n\}$ with values in a separable Hilbert space.
Fix disjoint blocks $J_1,\ldots,J_k$ of size $s=\lfloor n/k\rfloor$.
For a uniform permutation $\pi$ of $\{1,\ldots,n\}$ independent of the sample, put
\[
 U_{n,k}(f)\coloneqq\frac{(n-k)!}{n!}
 \sum_{\substack{i_1,\ldots,i_k\\\text{distinct}}}
 f(O_{i_1},\ldots,O_{i_k}),\quad
 T_\pi\coloneqq\frac1{s^k}\sum_{i_1\in J_1,\ldots,i_k\in J_k}
 f(O_{\pi(i_1)},\ldots,O_{\pi(i_k)}).
\]
For each choice $i_j\in J_j$, $j=1,\ldots,k$, $\pi$ maps $(i_1,\ldots,i_k)$
to each ordered $k$-tuple of distinct indices with probability $(n-k)!/n!$. Thus
\[
 \E[f(O_{\pi(i_1)},\ldots,O_{\pi(i_k)})\mid O_1,\ldots,O_n]
 =\E[T_\pi\mid O_1,\ldots,O_n]=U_{n,k}(f).
\]
Conditional Jensen's inequality and exchangeability of the sample give
\begin{equation}
 \EP\|U_{n,k}(f)\|^2
 \leq\E\|T_\pi\|^2
 =\EP\left\|
 \frac1{s^k}\sum_{i_1\in J_1,\ldots,i_k\in J_k}
 f(O_{i_1},\ldots,O_{i_k})
 \right\|^2.
 \label{eq:supp-block-jensen}
\end{equation}
For variances, apply \eqref{eq:supp-block-jensen} to $f-\EP f$.
Write $\overline{g}_j\coloneqq s^{-1}\sum_{i\in J_j}g(O_i)$. In particular,
\[
 \overline{W}_j=\frac1s\sum_{i\in J_j}W_i,\qquad
 \overline\Xi_{J_j}\coloneqq\frac1s\sum_{i\in J_j}\Xi_i,\qquad
 \overline{\Xi^m W}_j=\frac1s\sum_{i\in J_j}\Xi_i^m W_i,\quad m=1,2.
\]
For square-integrable Hilbert-space-valued $g$, independence gives
\[
\begin{aligned}
 \EP[\overline{g}_j^{\otimes2}]
 &=s^{-1}\EP[g^{\otimes2}]+(1-s^{-1})(\EP g)^{\otimes2},\\
 \EP\|\overline{g}_j\|^2
 &=s^{-1}\EP\|g\|^2+(1-s^{-1})\|\EP g\|^2.
\end{aligned}
\]
Both identities hold conditionally on the other blocks. For $g=W$, set
\[
 \eta=\EP W,\quad D=\mathfrak D_{\gamma,P}=\|\eta\|^2,\quad
 \sigma=\sigma_{\gamma,P},\quad r=D+\frac{\sigma}{n},\quad
 \mathsf K\coloneqq\EP[\overline{W}_j^{\otimes2}].
\]

\Needspace{4\baselineskip}
\begin{lemma}
\label{lem:supp-block-moments}
Under the assumptions of \Cref{lem:supp-signed-ridge-operator-contractions},
the bounds below hold uniformly.
\begin{enumerate}[romanparts,beginpenalty=10000]
\item\label{item:supp-block-second-moment}
For $1\leq j\leq k$,
\begin{equation}
 \HSnorm{\mathsf K}\lesssim r,\qquad
 \tr(\mathsf K)\lesssim D+\sigma^2/n,\qquad
 \EP[\overline\Xi_{J_j}^2]\preceq\frac C{n\gamma}I.
 \label{eq:supp-block-second-moment}
\end{equation}
\item\label{item:supp-block-trace}
For $k\geq2$, let $\mathsf A$ be a random bounded operator independent
of the first two blocks and satisfying
$\EP[\mathsf A^*\mathsf A],\EP[\mathsf A\mathsf A^*]\preceq qI$.
Then
\begin{equation}
 \EP\langle\overline{W}_1,\mathsf A\overline{W}_2\rangle^2\lesssim qr^2.
 \label{eq:supp-block-trace}
\end{equation}
\item\label{item:supp-block-variance}
For $k\geq2$ and $V_m=\Xi^m W$, $m=1,2$,
\begin{equation}
 \|\EP V_m\|^2\lesssim\gamma^{1-2m}\sigma^2,\quad
 s\Var_P\langle\overline{\Xi^m W}_1,\overline{W}_2\rangle
 \lesssim\gamma^{-2m}(D+\sigma^2/n+\gamma\sigma^2).
 \label{eq:supp-block-variance}
\end{equation}
\end{enumerate}
\end{lemma}

\begin{proof}
\emph{Part~\textup{\ref*{item:supp-block-second-moment}}.}
By independence and $\EP[\Xi]=0$,
\[
 \mathsf K=s^{-1}\mathsf M_{\gamma,P}+(1-s^{-1})\eta^{\otimes2},
 \qquad \EP[\overline\Xi_{J_j}^2]=s^{-1}\EP[\Xi^2].
\]
Since $s\asymp n$ and $\HSnorm{\eta^{\otimes2}}=\tr(\eta^{\otimes2})=D$,
\eqref{eq:supp-signed-ridge-dimension-comparison}, \cref{lem:supp-signed-ridge-operator-contractions}
and $\mathsf M_{\gamma,Q}\preceq I$ give \eqref{eq:supp-block-second-moment}.

\emph{Part~\textup{\ref*{item:supp-block-trace}}.}
By independence, the Cauchy--Schwarz inequality for the Hilbert--Schmidt
inner product and part~\textup{\ref{item:supp-block-second-moment}},
\[
\begin{aligned}
 \EP\langle\overline{W}_1,\mathsf A\overline{W}_2\rangle^2
 &=\EP\tr(\mathsf K\mathsf A\mathsf K\mathsf A^*)
 =\EP\langle\mathsf K\mathsf A,\mathsf A\mathsf K\rangle_{\mathrm{HS}}\\
 &\leq\tfrac12\EP\big(\HSnorm{\mathsf K\mathsf A}^2+\HSnorm{\mathsf A\mathsf K}^2\big)\\
 &=\tfrac12\tr\{\mathsf K^2\EP[\mathsf A^*\mathsf A+\mathsf A\mathsf A^*]\}
 \leq q\HSnorm{\mathsf K}^2\lesssim qr^2.
\end{aligned}
\]

\emph{Part~\textup{\ref*{item:supp-block-variance}}.}
For every unit vector $u$, Cauchy--Schwarz, \eqref{eq:supp-signed-ridge-dimension-comparison}
and \cref{lem:supp-signed-ridge-operator-contractions} give
\[
 \begin{aligned}
 \EP\langle V_m,u\rangle^2
 &\lesssim\gamma^{-1}\EP\|\Xi^m u\|^2\lesssim\gamma^{-2m},\\
 |\langle\EP V_m,u\rangle|^2
 &\leq\EP\|\Xi u\|^2\,\EP\|\Xi^{m-1}W\|^2
 \lesssim\gamma^{1-2m}\sigma^2.
 \end{aligned}
\]
Taking suprema over $u$ gives $\Cov_P(V_m)\preceq C\gamma^{-2m}I$
and the first bound in \eqref{eq:supp-block-variance}.
By the law of total variance given $\overline{W}_2$,
\[
\begin{aligned}
 s\Var_P\langle\overline{\Xi^m W}_1,\overline{W}_2\rangle
 &=\tr\{\mathsf K\Cov_P(V_m)\}+\Var_P\langle\EP V_m,W\rangle\\
 &\leq\tr(\mathsf K)\opnorm{\Cov_P(V_m)}
 +\opnorm{\mathsf M_{\gamma,P}}\|\EP V_m\|^2\\
 &\lesssim\gamma^{-2m}(D+\sigma^2/n+\gamma\sigma^2),
\end{aligned}
\]
where we used part~\textup{\ref{item:supp-block-second-moment}} and
$\mathsf M_{\gamma,P}\preceq\overline\ell\,\mathsf M_{\gamma,Q}\preceq\overline\ell I$
by \cref{lem:supp-source-spectral-studentizer} and \eqref{eq:supp-source-ridge-notation}.
\end{proof}

\begin{lemma}
\label{lem:supp-signed-ridge-linear-term}
Under the assumptions of \Cref{lem:supp-signed-ridge-operator-contractions},
for $n\geq3$ we have
\begin{align}
 \EP\left[
 \left\{
  \frac{n(L_n-\EP[L_n])}
  {\sigma_{\gamma,P}+n\mathfrak D_{\gamma, P}}
 \right\}^2\right]
 &\leq C\left\{
 \frac{1}{n\gamma}+\frac{1}{n^2\gamma^2}
 \right\},
 \label{eq:supp-signed-ridge-linear-variance}\\
 n|\EP[L_n]|
 &\leq C\gamma^{-1}\sqrt{\mathfrak D_{0, P}\mathfrak D_{\gamma, P}},
 \label{eq:supp-signed-ridge-linear-bias}
\end{align}
uniformly over the source class.
\end{lemma}

\begin{proof}
Expanding $\overline\Xi_n$ in \eqref{eq:supp-ridge-expansion-linear-term}
gives $n-2$ choices of $k$ outside $\{i,j\}$. By self-adjointness, the sums
for $k=i$ and $k=j$ agree after exchanging $i$ and $j$. Thus
\begin{gather}
 h_3\coloneqq\langle W_1,\Xi_3W_2\rangle,\qquad
 h_2\coloneqq\langle\Xi_1W_1,W_2\rangle,
 \label{eq:supp-signed-ridge-linear-kernels}\\
 -nL_n=\frac1N\sum_{i\ne j}\sum_{k=1}^n\langle W_i,\Xi_kW_j\rangle
 =(n-2)U_{n,3}(h_3)+2U_{n,2}(h_2).
 \label{eq:supp-signed-ridge-exact-u-decomposition}
\end{gather}
By \cref{lem:supp-signed-ridge-operator-contractions},
$\EP[h_3]=\langle\eta,\EP[\Xi]\eta\rangle=0$ and, taking $u=\eta$,
\begin{equation}
 n|\EP L_n|=2|\langle\EP[\Xi W],\eta\rangle|
 \lesssim\gamma^{-1}\sqrt{\mathfrak D_{0,P}D}.
 \label{eq:supp-signed-ridge-repeated-index-mean}
\end{equation}
Apply \eqref{eq:supp-block-jensen} to the centered kernels.
In \cref{lem:supp-block-moments}, use parts~\textup{\ref{item:supp-block-second-moment}}
and~\textup{\ref{item:supp-block-trace}} with $\mathsf A=\overline\Xi_{J_3}$ for $h_3$
and part~\textup{\ref{item:supp-block-variance}} with $m=1$ for $h_2$. Thus
\begin{equation}
\begin{aligned}
 \Var_P(U_{n,3}(h_3))
 &\leq\EP\langle\overline{W}_1,\overline\Xi_{J_3}\overline{W}_2\rangle^2
 \lesssim\frac{r^2}{n\gamma},\\
 \Var_P(U_{n,2}(h_2))
 &\leq\Var_P\langle\overline{\Xi W}_1,\overline{W}_2\rangle
 \lesssim\frac{D+\sigma^2/n+\gamma\sigma^2}{n\gamma^2},\\
 \Var_P(L_n)
 &\lesssim\Var_P(U_{n,3}(h_3))+n^{-2}\Var_P(U_{n,2}(h_2))\\
 &\lesssim\frac{r^2}{n\gamma}
 +\frac{D+\sigma^2/n+\gamma\sigma^2}{n^3\gamma^2}
 \lesssim r^2\left(\frac1{n\gamma}+\frac1{n^2\gamma^2}\right).
\end{aligned}
 \label{eq:supp-signed-ridge-combined-variance}
\end{equation}
We used the $L^2$ triangle inequality in \eqref{eq:supp-signed-ridge-exact-u-decomposition}
and $nD+\sigma^2\lesssim(nr)^2$ for \mbox{$\sigma\gtrsim1$}.
\end{proof}

For the quadratic term, remainder and replacement bounds, take a deterministic ridge
$\gamma_{n,P}^{\circ}$, possibly depending on $P$, satisfying
\begin{equation}
 c_\gamma\gamma_n^\star\leq\gamma_{n,P}^{\circ}
 \leq C_\gamma\gamma_n^\star,
 \label{eq:supp-signed-ridge-comparable-range}
\end{equation}
where $0<c_\gamma\leq C_\gamma<\infty$ are independent of $n$ and $P$.
For $\beta\geq1$, $P\in\cS_\beta(Q)$ and $\gamma=\gamma_{n,P}^{\circ}$,
\cref{lem:supp-source-spectral-studentizer}, \cref{lem:supp-source-spectral-effective-dimension}
and \eqref{eq:main-minimax-rates} give, uniformly,
\begin{equation}
 d_{1,Q,\gamma}^{1/2}
 \asymp d_{2,Q,\gamma}
 \asymp\sigma_{\gamma,P}
 \asymp n\gamma^\beta.
 \label{eq:supp-signed-ridge-effective-balance}
\end{equation}
Since $\sigma\to\infty$ and $\sigma\lesssim n\gamma$, we have
$n\gamma\to\infty$. By \eqrefs{eq:supp-ridge-fourth-moment-envelope,eq:supp-signed-ridge-dimension-comparison},
\begin{equation}
 \frac{\EP\|W_i\|^4}{n\sigma_{\gamma,P}^2}
 \leq C\frac{d_{1,Q,\gamma}}{n\gamma d_{2,Q,\gamma}^2}
 \leq\frac{C}{n\gamma}\to0.
 \label{eq:supp-signed-ridge-pair-fourth-moment}
\end{equation}

\begin{lemma}
\label{lem:supp-signed-ridge-quadratic-term}
Under the assumptions of \Cref{lem:supp-signed-ridge-operator-contractions},
suppose that $\beta\geq1$ and that $\gamma=\gamma_{n,P}^{\circ}$ satisfies
\eqref{eq:supp-signed-ridge-comparable-range}. Then
\begin{equation}
 \EP\left[\left\{
 \frac{nH_n}{\sigma_{\gamma,P}+n\mathfrak D_{\gamma, P}}
 \right\}^2\right]
 \leq\frac{C}{(n\gamma)^2},
 \label{eq:supp-signed-ridge-quadratic-moment}
\end{equation}
uniformly over the source class for all sufficiently large $n$.
\end{lemma}

\begin{proof}
Expanding $\overline\Xi_n^2$ in \eqref{eq:supp-ridge-expansion-quadratic-term} gives
\[
 n^2H_n=\frac1N\sum_{i\ne j}\sum_{k,\ell=1}^n
 \langle W_i,\Xi_k\Xi_\ell W_j\rangle.
\]
Let $f_4\coloneqq\langle W_1,\Xi_3\Xi_4W_2\rangle$ and
\begin{equation}
\begin{aligned}
 f_{3,0}&\coloneqq\langle W_1,\Xi_3^2W_2\rangle,
 & f_{3,1}&\coloneqq\langle W_1,\Xi_1\Xi_3W_2\rangle,
 & f_{3,2}&\coloneqq\langle W_1,\Xi_3\Xi_1W_2\rangle,\\
 f_{2,0}&\coloneqq\langle W_1,\Xi_1^2W_2\rangle,
 & f_{2,1}&\coloneqq\langle W_1,\Xi_1\Xi_2W_2\rangle,
 & f_{2,2}&\coloneqq\langle W_1,\Xi_2\Xi_1W_2\rangle.
\end{aligned}
 \label{eq:supp-signed-ridge-quadratic-raw-kernels}
\end{equation}
Since $\langle W_i,\Xi_k\Xi_\ell W_j\rangle=\langle W_j,\Xi_\ell\Xi_kW_i\rangle$,
grouping terms by the number of distinct indices gives, for~$n\geq4$,
\begin{equation}
\begin{aligned}
 n^2H_n&=(n-2)(n-3)U_{n,4}(f_4)
 +(n-2)U_{n,3}(f_{3,0}+2f_{3,1}+2f_{3,2})\\
 &\quad+U_{n,2}(2f_{2,0}+f_{2,1}+f_{2,2}).
\end{aligned}
 \label{eq:supp-signed-ridge-quadratic-u-decomposition}
\end{equation}
By the $L^2$ triangle inequality, it suffices to show that, for $j=0,1,2$,
\[
 \EP[U_{n,4}(f_4)^2]\lesssim\frac{r^2}{(n\gamma)^2},\qquad
 \EP[U_{n,3}(f_{3,j})^2]\lesssim\frac{r^2}{\gamma^2},\qquad
 \EP[U_{n,2}(f_{2,j})^2]\lesssim\frac{n^2r^2}{\gamma^2}.
\]
By \cref{lem:supp-source-spectral-interpolation} with $R=1$ and cutoff $\gamma$,
$\mathfrak D_{0,P}\leq2D+\gamma^\beta$.
For $\beta\geq1$, \eqrefs{eq:supp-signed-ridge-dimension-comparison,eq:supp-signed-ridge-effective-balance}
give $1\lesssim\sigma\asymp n\gamma^\beta\lesssim n\gamma$. Hence
\begin{equation}
 \mathfrak D_{0,P}+\frac1n\lesssim r,\qquad
 D+\frac{\sigma^2}{n}\lesssim\sigma r,\qquad
 \frac{\sigma}{n\gamma}\lesssim1.
 \label{eq:supp-signed-ridge-quadratic-normalization-bounds}
\end{equation}
For $f_4$, independence of blocks 3 and 4 and
\cref{lem:supp-block-moments}\textup{\ref{item:supp-block-second-moment}} give
\[
 \EP[\overline\Xi_{J_4}\overline\Xi_{J_3}^2\overline\Xi_{J_4}]
 =\EP\bigl[\overline\Xi_{J_4}\,\EP[\overline\Xi_{J_3}^2]\,\overline\Xi_{J_4}\bigr]
 \preceq\frac C{n\gamma}\EP[\overline\Xi_{J_4}^2]
 \preceq\frac{C^2}{(n\gamma)^2}I,
\]
and likewise with the blocks interchanged. For $f_{3,0}$, set
\mbox{$\overline{\Xi^2}_3=s^{-1}\sum_{i\in J_3}\Xi_i^2$}.
By \cref{lem:supp-signed-ridge-operator-contractions} and $s\gamma\gtrsim1$,
\[
 \EP[(\overline{\Xi^2}_3)^2]
 =s^{-1}\EP[\Xi^4]+(1-s^{-1})(\EP[\Xi^2])^2
 \preceq C(\gamma^{-2}+s^{-1}\gamma^{-3})I
 \preceq C\gamma^{-2}I.
\]
Thus \eqref{eq:supp-block-jensen} and
\cref{lem:supp-block-moments}\textup{\ref{item:supp-block-trace}} give
\begin{equation}
\begin{aligned}
 \EP[U_{n,4}(f_4)^2]
 &\leq\EP\langle\overline{W}_1,\overline\Xi_{J_3}\overline\Xi_{J_4}\overline{W}_2\rangle^2
 \lesssim\frac{r^2}{(n\gamma)^2},\\
 \EP[U_{n,3}(f_{3,0})^2]
 &\leq\EP\langle\overline{W}_1,\overline{\Xi^2}_3\overline{W}_2\rangle^2
 \lesssim\frac{r^2}{\gamma^2}.
\end{aligned}
 \label{eq:supp-signed-ridge-quadratic-reversed-contraction}
\end{equation}

For $f_{2,0}$, set $V_2=\Xi^2W$. By Cauchy--Schwarz and
\cref{lem:supp-block-moments}\textup{\ref{item:supp-block-variance}} with $m=2$,
\[
 |\langle\EP V_2,\eta\rangle|^2
 \leq D\|\EP V_2\|^2\lesssim\frac{D\sigma^2}{\gamma^3}.
\]
By \eqref{eq:supp-block-jensen}, block independence and the variance bound in
part~\textup{\ref{item:supp-block-variance}},
\begin{equation}
\begin{aligned}
 \EP[U_{n,2}(f_{2,0})^2]
 &\leq\EP\langle\overline{\Xi^2 W}_1,\overline{W}_2\rangle^2
 =|\langle\EP V_2,\eta\rangle|^2
 +\Var_P\langle\overline{\Xi^2 W}_1,\overline{W}_2\rangle\\
 &\lesssim\frac{D\sigma^2}{\gamma^3}
 +\frac{D+\sigma^2/n+\gamma\sigma^2}{n\gamma^4}
 \lesssim\frac{r\sigma^2}{\gamma^3}
 \lesssim\frac{n^2r^2}{\gamma^2},
\end{aligned}
 \label{eq:supp-signed-ridge-quadratic-kernel-means}
\end{equation}
where the last two inequalities follow from
\eqref{eq:supp-signed-ridge-quadratic-normalization-bounds} and $1\lesssim\sigma\leq nr$.

For the remaining four kernels, we bound block averages of $Q$-centered functions.
If $g\in L^2(Q)$ and $\EQ g=0$, \eqref{eq:supp-source-class-definition},
\cref{lem:supp-source-spectral-representation} and Cauchy--Schwarz give
\[
 \EP[g^2]\leq\overline\ell\,\EQ[g^2],\qquad
 (\EP g)^2=(\EQ[\delta g])^2
 \leq\EQ[\delta^2]\EQ[g^2]=\mathfrak D_{0,P}\EQ[g^2].
\]
Since $s\asymp n$, \eqref{eq:supp-signed-ridge-quadratic-normalization-bounds} gives
\begin{equation}
 \EP[\overline{g}_a^2]
 =s^{-1}\Var_P(g)+(\EP g)^2
 \leq(\overline\ell/s+\mathfrak D_{0,P})\EQ[g^2]\lesssim r\EQ[g^2].
 \label{eq:supp-block-tilt}
\end{equation}
If $\EQ g=0$ with the other blocks fixed, \eqref{eq:supp-block-tilt} holds conditionally by independence.

Let $O\sim Q$ be independent of the sample. For a fixed bounded operator $\mathsf H$ and vector $v$,
\cref{lem:supp-signed-ridge-operator-contractions} applied to $(I,\mathsf Hv)$ and $(\mathsf H,v)$ gives
\[
 \EQ\langle W,\Xi\mathsf Hv\rangle
 =\EQ\langle W,\mathsf H\Xi v\rangle=0.
\]
Since $\mathsf M_{\gamma,Q}\preceq I$, taking $P=Q$ gives
$\|W\|^2\lesssim\gamma^{-1}$ and $\EQ\|\Xi u\|^2\lesssim\gamma^{-1}\|u\|^2$. Hence
\begin{equation}
 \thickmuskip=3mu
 \EQ\langle W,\Xi\mathsf Hv\rangle^2
 \lesssim\gamma^{-1}\EQ\|\Xi\mathsf Hv\|^2
 \lesssim\gamma^{-2}\|\mathsf Hv\|^2,\quad
 \EQ\langle W,\mathsf H\Xi v\rangle^2
 \lesssim\gamma^{-1}\EQ\|\mathsf H\Xi v\|^2.
 \label{eq:supp-block-mixed-products}
\end{equation}

For $\mathsf H=\overline\Xi_{J_3}$, put
\[
 g_j(O)\coloneqq s^{-2}\sum_{k\in J_2,\,\ell\in J_3}f_{3,j}(O,O_k,O_\ell)
 =\begin{cases}
 \langle W,\Xi\mathsf H\overline{W}_2\rangle,& j=1,\\
 \langle W,\mathsf H\Xi\overline{W}_2\rangle,& j=2.
 \end{cases}
\]
Conditional on blocks 2 and 3, $\EQ[g_j(O)]=0$.
Since $O$, $\overline{W}_2$ and $\mathsf H$ are mutually independent,
\eqref{eq:supp-block-mixed-products} and
\cref{lem:supp-block-moments}\textup{\ref{item:supp-block-second-moment}} give
\[
\begin{aligned}
 \EP\EQ[g_1(O)^2]
 &\lesssim\gamma^{-2}\EP\|\mathsf H\overline{W}_2\|^2
 \lesssim\frac{\EP\|\overline{W}_2\|^2}{n\gamma^3},\\
 \EP\EQ[g_2(O)^2]
 &\lesssim\gamma^{-1}\EP\EQ\|\mathsf H\Xi\overline{W}_2\|^2
 \lesssim\frac{\EP\EQ\|\Xi\overline{W}_2\|^2}{n\gamma^2}
 \lesssim\frac{\EP\|\overline{W}_2\|^2}{n\gamma^3}.
\end{aligned}
\]
By \eqref{eq:supp-block-jensen} and a conditional application of \eqref{eq:supp-block-tilt}, for~$j=1,2$,
\begin{equation}
 \thickmuskip=2mu
 \EP[U_{n,3}(f_{3,j})^2]
 \leq\EP\Big[\Big(\frac1s\sum_{i\in J_1}g_j(O_i)\Big)^2\Big]
 \lesssim r\EP\EQ[g_j(O)^2]
 \lesssim\frac{r\EP\|\overline{W}_2\|^2}{n\gamma^3}
 \lesssim\frac{r^2}{\gamma^2},
 \label{eq:supp-signed-ridge-quadratic-projection-moments}
\end{equation}
where $\EP\|\overline{W}_2\|^2=\tr(\mathsf K)\lesssim\sigma r$ and
$\sigma\lesssim n\gamma$ by \cref{lem:supp-block-moments}\textup{\ref{item:supp-block-second-moment}}
and \eqref{eq:supp-signed-ridge-quadratic-normalization-bounds}.

Self-adjointness gives
\[
 f_{2,1}=\langle\Xi_1W_1,\Xi_2W_2\rangle,\qquad
 f_{2,2}=\langle\Xi_2W_1,\Xi_1W_2\rangle,
\]
so both kernels are symmetric. With $(\mathsf H,v)=(\Xi(o),W(o))$,
\eqref{eq:supp-reference-operator-orthogonality} in \cref{lem:supp-signed-ridge-operator-contractions}
and \eqref{eq:supp-block-mixed-products} give, for $Q$-a.e. $o$ and $j=1,2$,
\[
\begin{gathered}
 \EQ[f_{2,j}(O,o)]=\EQ[f_{2,j}(o,O)]=0,\\
 \EQ[f_{2,j}(O,o)^2]
 \lesssim\gamma^{-2}\opnorm{\Xi(o)}^2\|W(o)\|^2
 \lesssim\gamma^{-4}\|W(o)\|^2,
\end{gathered}
\]
where $\opnorm{\Xi(o)}\lesssim\gamma^{-1}$ by \cref{lem:supp-signed-ridge-operator-contractions}.
After \eqref{eq:supp-block-jensen}, apply \eqref{eq:supp-block-tilt} first to block 1 given block 2
and then to block 2 for fixed $O$. Thus
\begin{equation}
\begin{aligned}
 \EP[U_{n,2}(f_{2,j})^2]
 &\leq\EP\Bigg[\Bigg\{\frac1s\sum_{i\in J_1}
 \Big(\frac1s\sum_{\ell\in J_2}f_{2,j}(O_i,O_\ell)\Big)\Bigg\}^2\Bigg]\\
 &\lesssim r\,\EQ\EP\Big[\Big(\frac1s\sum_{\ell\in J_2}f_{2,j}(O,O_\ell)\Big)^2\Big]
 \lesssim r^2\E_{Q^{\otimes2}}[f_{2,j}^2]\\
 &\lesssim\frac{r^2}{\gamma^4}\EQ\|W\|^2
 \lesssim\frac{r^2\sigma^2}{\gamma^4}
 \lesssim\frac{n^2r^2}{\gamma^2},
\end{aligned}
 \label{eq:supp-signed-ridge-quadratic-inputs}
\end{equation}
where $\EQ\|W\|^2=d_{1,Q,\gamma}\asymp\sigma^2$ by
\eqrefs{eq:supp-effective-dimension-notation,eq:supp-signed-ridge-dimension-comparison}
and $\sigma\lesssim n\gamma$ by \eqref{eq:supp-signed-ridge-quadratic-normalization-bounds}.
Combining \eqrefs{eq:supp-signed-ridge-quadratic-reversed-contraction,eq:supp-signed-ridge-quadratic-kernel-means,eq:supp-signed-ridge-quadratic-projection-moments,eq:supp-signed-ridge-quadratic-inputs}
in \eqref{eq:supp-signed-ridge-quadratic-u-decomposition} gives
\[
 n^2\{\EP[H_n^2]\}^{1/2}
 \lesssim n^2\frac r{n\gamma}+n\frac r\gamma+\frac{nr}\gamma
 \lesssim\frac{nr}\gamma,\qquad
 \EP[H_n^2]\lesssim\frac{r^2}{(n\gamma)^2}.
\]
Since $nr=\sigma+nD$, this proves \eqref{eq:supp-signed-ridge-quadratic-moment}.
\end{proof}

\Needspace{4\baselineskip}
\begin{lemma}
\label{lem:supp-signed-ridge-remainder}
Under the assumptions of \Cref{lem:supp-signed-ridge-quadratic-term},
\begin{equation}
 \opnorm{\overline\Xi_n}=o_P(1),\qquad
 \frac{n|R_n|}{\sigma_{\gamma,P}+n\mathfrak D_{\gamma,P}}=o_P(1),
 \label{eq:supp-signed-ridge-remainder-negligible}
\end{equation}
uniformly over the source class.
\end{lemma}

\begin{proof}
By \cref{lem:supp-signed-ridge-operator-contractions} and
\eqref{eq:supp-source-ridge-notation}, there is a uniform constant $C_0>0$
such that
\begin{equation}
 \EP[\Xi_i]=0,\qquad \opnorm{\Xi_i}\leq C_0/\gamma,\qquad
 0\preceq\sum_{i=1}^n\EP[\Xi_i^2]
 \preceq\frac{C_0n}{\gamma}\mathsf M_{\gamma,Q}
 \preceq\frac{C_0n}{\gamma}I.
 \label{eq:supp-signed-ridge-operator-variance}
\end{equation}
With variance bound $C_0n/\gamma$, the trace factor in the Bernstein inequality of
\citet[equation~(3.9) and Section~3.2]{Minsker2017} is
$\tr(\sum_i\EP[\Xi_i^2])/(C_0n/\gamma)\leq\tr(\mathsf M_{\gamma,Q})=d_{1,Q,\gamma}$.
Applying the inequality to $\pm\Xi_i$ with \eqref{eq:supp-signed-ridge-operator-variance} gives, for $t>0$,
\begin{equation}
 \PP_P\left(\opnorm{\sum_{i=1}^n\Xi_i}>t\right)
 \leq14d_{1,Q,\gamma}\exp\left(-\frac{\gamma t^2}{2C_0(n+t/3)}\right),
 \quad \gamma t^2\geq C_0(n+t/3).
 \label{eq:supp-signed-ridge-operator-tail-bound}
\end{equation}
Put $\ell_\gamma=\log(2+d_{1,Q,\gamma})$. By \eqref{eq:supp-signed-ridge-effective-balance}, $d_{2,Q,\gamma}\to\infty$ uniformly over the source class.
Since $\beta\geq1$ and $\gamma\leq1$ for large $n$,
\[
 d_{2,Q,\gamma}\asymp n\gamma^\beta\leq n\gamma,\qquad
 \frac{\ell_\gamma}{n\gamma}
 \lesssim\frac{\log(2+d_{2,Q,\gamma})}{d_{2,Q,\gamma}}\to0.
\]
Take $t=4\sqrt{C_0n\ell_\gamma/\gamma}$. Then $t/n=o(1)$ and, for large $n$,
\[
 \frac{\gamma t^2}{2C_0(n+t/3)}
 =\frac{8\ell_\gamma}{1+t/(3n)}\geq6\ell_\gamma.
\]
Thus \eqref{eq:supp-signed-ridge-operator-tail-bound} applies and gives
\[
 \PP_P\left(\opnorm{\overline\Xi_n}>
 4\sqrt{\frac{C_0\ell_\gamma}{n\gamma}}\right)
 \leq14d_{1,Q,\gamma}e^{-6\ell_\gamma}=o(1).
\]
Hence, uniformly over the source class,
\begin{equation}
 \opnorm{\overline\Xi_n}
 =O_P\left(\sqrt{\frac{\ell_\gamma}{n\gamma}}\right)=o_P(1).
 \label{eq:supp-signed-ridge-operator-bernstein}
\end{equation}

On $\{\opnorm{\overline\Xi_n}\leq1/2\}$, put
${\mathsf K}_n^{(3)}=-\overline\Xi_n^3({{I}}+\overline\Xi_n)^{-1}$.
Then $\opnorm{{\mathsf K}_n^{(3)}}\leq2\opnorm{\overline\Xi_n}^3$.
By \eqrefs{eq:supp-common-covariance-numerator-identity,eq:supp-ridge-expansion-remainder},
\begin{equation}
 R_n=\frac1{n-1}
 \left\{\langle S_{W,n,P},{\mathsf K}_n^{(3)}S_{W,n,P}\rangle
 -\frac1n\sum_i\langle W_i,{\mathsf K}_n^{(3)}W_i\rangle\right\},
 \label{eq:supp-signed-ridge-remainder-identity}
\end{equation}
where $S_{W,n,P}$ in \eqref{eq:supp-oracle-and-fitted-score-sums}
is evaluated at $\gamma$.
By \eqref{eq:supp-signed-ridge-effective-balance} and
$d_{1,Q,\gamma}\geq d_{2,Q,\gamma}$,
\begin{equation}
 \frac{d_{1,Q,\gamma}+n\mathfrak D_{\gamma,P}}
 {\sigma_{\gamma,P}+n\mathfrak D_{\gamma,P}}
 \leq C\frac{d_{1,Q,\gamma}}{d_{2,Q,\gamma}}
 \asymp d_{2,Q,\gamma}.
 \label{eq:supp-signed-ridge-energy-ratio}
\end{equation}
By \eqref{eq:supp-aggregate-oracle-energy-bounds}, \eqref{eq:supp-signed-ridge-dimension-comparison}
and \eqrefs{eq:supp-signed-ridge-operator-bernstein,eq:supp-signed-ridge-remainder-identity,eq:supp-signed-ridge-energy-ratio},
\begin{equation}
 \begin{aligned}
 \frac{n|R_n|}{\sigma_{\gamma,P}+n\mathfrak D_{\gamma,P}}
 &\leq4\opnorm{\overline\Xi_n}^3
 \frac{\|S_{W,n,P}\|^2+n^{-1}\sum_i\|W_i\|^2}
 {\sigma_{\gamma,P}+n\mathfrak D_{\gamma,P}}\\
 &=O_P\!\left(\frac{d_{2,Q,\gamma}\ell_\gamma^{3/2}}{(n\gamma)^{3/2}}\right)
 =O_P\!\left(\frac{\log^{3/2}(2+d_{2,Q,\gamma})}{\sqrt{d_{2,Q,\gamma}}}\right)
 =o_P(1).
 \end{aligned}
 \label{eq:supp-signed-ridge-quadratic-remainder}
\end{equation}
\end{proof}

\Needspace{4\baselineskip}
\begin{proposition}
\label{prop:supp-source-spectral-raw-replacement}
Fix $\beta\geq1$ and a spectral regime in
\eqref{eq:main-source-spectral-reference-classes}, and use either the
cross-fitted estimators or, when $\cZ$ is a singleton, the full-sample
marginal estimators.
For each $P\in\cP_n$, set $Q=\PCI$ and evaluate the ridge-dependent
quantities of \Cref{sec:supp-common-reductions} at a deterministic ridge
$\gamma=\gamma_{n,P}^{\circ}$ satisfying
\eqref{eq:supp-signed-ridge-comparable-range}.
Suppose that, uniformly over $P\in\cP_n$,
\begin{equation}
 \|S_{e,n,P}\|^2+r_{e,n,P}^2=o_P(1),\qquad
 \frac{d_{1,Q,\gamma}}{d_{2,Q,\gamma}}
 \left\|
 \Gamma_{Q,\gamma}^{-1/2}
 {\mathsf R}_{\Gamma,n,P}
 \Gamma_{Q,\gamma}^{-1/2}
 \right\|_{\mathrm{op}}=o_P(1).
\label{eq:supp-signed-ridge-relative-nuisance-rates}
\end{equation}
Then, uniformly over $P\in\cP_n$,
\begin{equation}
 \PP_P(\Omega_n^{\mathrm{pos}}(\gamma)^c)
 =o(1),
 \label{eq:supp-signed-ridge-good-event}
\end{equation}
and \eqrefs{eq:supp-aggregate-numerator-replacement,eq:supp-aggregate-pairwise-replacement}
hold.
\end{proposition}

\begin{proof}
Suppress $n,P$ on $e$ and $\mathsf E$, and recall $\Delta=\sqrt N D/\sigma$.

\emph{Numerator.}
We bound the three differences in \eqref{eq:supp-signed-ridge-replacement-decomposition} in order.
By \eqref{eq:supp-signed-ridge-quadratic-normalization-bounds}, $\sqrt{\mathfrak D_{0,P}D}\lesssim r$.
On $\{\opnorm{\overline\Xi_n}\leq1/2\}$,
\cref{lem:supp-signed-ridge-linear-term}, \cref{lem:supp-signed-ridge-quadratic-term} and \cref{lem:supp-signed-ridge-remainder}
applied to \eqref{eq:supp-signed-ridge-oracle-remainder-decomposition} give
\begin{equation}
 \frac{\sqrt N|\wt D_n^{\,o}-D_{n,P}^{\circ}|}{\sigma+\sqrt N D}
 \leq\frac{|L_n|+|H_n|+|R_n|}{r}=o_P(1).
 \label{eq:supp-signed-ridge-oracle-numerator-comparison}
\end{equation}

By \eqref{eq:supp-orthogonal-covariance-oracle-decomposition} and
\Cref{lem:supp-source-spectral-representation},
\begin{equation}
 \mathsf E-\overline\Xi_n
 =\Gamma_{Q,\gamma}^{-1/2}\mathsf R_{\Gamma,n,P}\Gamma_{Q,\gamma}^{-1/2}.
 \label{eq:E_n_P}
\end{equation}
Since $d_{1,Q,\gamma}/d_{2,Q,\gamma}\asymp\sigma\gtrsim1$ by
\eqref{eq:supp-signed-ridge-dimension-comparison}, \cref{lem:supp-signed-ridge-remainder}
and \eqref{eq:supp-signed-ridge-relative-nuisance-rates} give
\begin{align}
 \sigma\opnorm{\mathsf E-\overline\Xi_n}&=o_P(1),
 \label{eq:supp-signed-ridge-weighted-nuisance-error}\\
 \opnorm{\mathsf E}\vee\opnorm{\overline\Xi_n}
 &\leq\opnorm{\overline\Xi_n}+\opnorm{\mathsf E-\overline\Xi_n}=o_P(1).
 \label{eq:supp-minimax-inverse-event}
\end{align}
Thus \eqref{eq:supp-relative-ridge-positivity} gives \eqref{eq:supp-signed-ridge-good-event}.
Work on $\{\opnorm{\mathsf E}\vee\opnorm{\overline\Xi_n}\leq1/2\}$, whose probability tends uniformly to one.

Since $\tr(\mathsf M_{\gamma,P})\asymp\sigma^2$ by \eqref{eq:supp-signed-ridge-dimension-comparison},
the bounds for $W$ in \eqref{eq:supp-aggregate-normalized-input-rates} and the first condition in
\eqref{eq:supp-signed-ridge-relative-nuisance-rates} give
\begin{equation}
 \frac{\|S_W\|}{\sqrt{1+\Delta}}+r_W=O_P(\sigma),\qquad
 \|S_e\|+r_e=o_P(1).
 \label{eq:supp-signed-ridge-score-replacement-rates}
\end{equation}
The resolvent identity gives
\[
 \opnorm{(I+\mathsf E)^{-1}-(I+\overline\Xi_n)^{-1}}
 =\opnorm{(I+\mathsf E)^{-1}(\mathsf E-\overline\Xi_n)(I+\overline\Xi_n)^{-1}}
 \leq4\opnorm{\mathsf E-\overline\Xi_n}.
\]
Thus \eqrefs{eq:supp-aggregate-covariance-numerator-bound,eq:supp-signed-ridge-weighted-nuisance-error,eq:supp-signed-ridge-score-replacement-rates} give
\begin{equation}
 \frac{\sqrt N|\wt D_n^{\,\Gamma}-\wt D_n^{\,o}|}{\sigma+\sqrt N D}
 \leq\frac{4n\opnorm{\mathsf E-\overline\Xi_n}}{\sqrt N\,\sigma}
 \left(\frac{\|S_W\|^2}{1+\Delta}+r_W^2\right)
 =o_P(1).
 \label{eq:supp-signed-ridge-nuisance-numerator-bound}
\end{equation}
Since $\opnorm{(I+\mathsf E)^{-1}}\leq2$,
\eqrefs{eq:common-congruence-identity,eq:supp-aggregate-score-numerator-bound,eq:supp-signed-ridge-score-replacement-rates} give
\begin{equation}
 \frac{\sqrt N|\wh{\mathfrak D}_{n,\gamma}-\wt D_n^{\,\Gamma}|}{\sigma+\sqrt N D}
 \lesssim\frac{\|S_e\|+r_e}{\sigma}
 \left(\frac{\|S_W\|}{\sqrt{1+\Delta}}+r_W+\|S_e\|+r_e\right)=o_P(1).
 \label{eq:supp-signed-ridge-fitted-score-numerator-bound}
\end{equation}
Combining \eqref{eq:supp-signed-ridge-replacement-decomposition} with
\eqrefs{eq:supp-signed-ridge-oracle-numerator-comparison,eq:supp-signed-ridge-nuisance-numerator-bound,eq:supp-signed-ridge-fitted-score-numerator-bound}
proves \eqref{eq:supp-aggregate-numerator-replacement}.

\emph{Pairwise approximation.}
By \cref{lem:supp-empirical-gram-operator-bound}\textup{\ref{item:supp-empirical-second-moment}}
and \eqref{eq:supp-signed-ridge-pair-fourth-moment},
\[
 \frac1{\sigma}\HSnorm{\frac1n\sum_i W_i^{\otimes2}}=1+o_P(1).
\]
Apply Cauchy--Schwarz to $\wh h-\wt h^{\,\Gamma}$ in \eqref{eq:common-congruence-identity}
and \eqref{eq:supp-common-covariance-square-bound} to $\wt h^{\,\Gamma}-h$ with
$\opnorm{(I+\mathsf E)^{-1}-I}\leq2\opnorm{\mathsf E}$.
By \eqrefs{eq:supp-minimax-inverse-event,eq:supp-signed-ridge-score-replacement-rates},
\begin{equation}
 \frac{\Fnorm{\wh h-h}}{\sqrt N\,\sigma}
 \leq\frac{2n}{\sqrt N\,\sigma}
 \left\{r_e(2r_W+r_e)+\opnorm{\mathsf E}\HSnorm{\frac1n\sum_i W_i^{\otimes2}}\right\}
 =o_P(1),
 \label{eq:supp-signed-ridge-pairwise-replacement}
\end{equation}
which proves \eqref{eq:supp-aggregate-pairwise-replacement}.
\end{proof}

\begin{remark}
\label{rem:supp-intrinsic-to-relative-nuisance-rates}
Under \eqref{eq:main-intrinsic-nuisance-rates}, both conditions in
\eqref{eq:supp-signed-ridge-relative-nuisance-rates} hold uniformly over $P\in\cP_n$.
Here ${E}_{\Gamma,n,P}$ controls only the remainder
${\mathsf R}_{\Gamma,n,P}$ due to nuisance estimation.
Set $\gamma=\gamma_{n,P}^{\circ}\asymp\gamma_n^\star$ as in
\eqref{eq:supp-signed-ridge-comparable-range}. Then \Cref{lem:supp-empirical-to-score} gives
\[
 \|S_{e,n,P}\|^2+r_{e,n,P}^2
 \leq C(1+Z_{\mu,n,P}^2)\frac{{E}_{\mu,n,P}}{\gamma_n^\star}=o_P(1).
\]
By \eqrefs{eq:supp-signed-ridge-effective-balance,eq:main-minimax-rates},
$d_{1,Q,\gamma}/d_{2,Q,\gamma}\asymp n\gamma^\beta\asymp n\rho_n^\star$.
Since $\Gamma_{Q,\gamma}\succeq\gamma I$, the remainder bound in
\eqref{eq:supp-empirical-pooled-covariance-rate} and condition
\eqref{eq:main-intrinsic-nuisance-rates} yield
\[
 \frac{d_{1,Q,\gamma}}{d_{2,Q,\gamma}}
 \left\|\Gamma_{Q,\gamma}^{-1/2}{\mathsf R}_{\Gamma,n,P}
 \Gamma_{Q,\gamma}^{-1/2}\right\|_{\mathrm{op}}
 \leq CZ_{\Gamma,n,P}
 \frac{n\rho_n^\star{E}_{\Gamma,n,P}}{\gamma_n^\star}=o_P(1).
\]
The factors $Z_{\mu,n,P}$ and $Z_{\Gamma,n,P}$ are uniformly tight.
\end{remark}

\Needspace{4\baselineskip}
\begin{lemma}
\label{lem:supp-independence-relative-remainder}
Suppose $\cZ$ is a singleton and use the full-sample marginal estimators.
For $Q=\PCI=P_X\otimes P_Y$ and $0<\gamma\leq1$, uniformly over $P\in\cP_n$,
\begin{equation}
 \opnorm{\Gamma_{Q,\gamma}^{-1/2}\mathsf R_{\Gamma,n,P}\Gamma_{Q,\gamma}^{-1/2}}
 =O_P\left(\frac{\sqrt{d_{1,Q,\gamma}/\gamma}}{n}\right).
 \label{eq:supp-independence-relative-covariance-rate}
\end{equation}
\end{lemma}

\begin{proof}
Write $d_1=d_{1,Q,\gamma}$ and $W=W_{\gamma,Q}$.
For a Hilbert-space-valued function $F$, put $F_{ij}=F(X_i,Y_j)$, so that $W_{ii}=W_i$.
Including the diagonal, define
\[
 \overline{F}_{i\cdot}\coloneqq\frac1n\sum_j F_{ij},\qquad
 \overline{F}_{\cdot j}\coloneqq\frac1n\sum_i F_{ij},\qquad
 \overline{F}_{\cdot\cdot}\coloneqq\frac1{n^2}\sum_{i,j}F_{ij}.
\]
With the notation of \eqref{eq:supp-full-sample-moment-identities},
\[
 \overline{W}_{i\cdot}=\Gamma_{Q,\gamma}^{-1/2}(\varepsilon_{X,i}\otimes a_Y),\qquad
 \overline{W}_{\cdot j}=\Gamma_{Q,\gamma}^{-1/2}(a_X\otimes\varepsilon_{Y,j}),\qquad
 \overline{W}_{\cdot\cdot}=\Gamma_{Q,\gamma}^{-1/2}(a_X\otimes a_Y).
\]
Define the doubly centered operator
\[
 \mathsf T\coloneqq W^{\otimes2}-\EQ[W^{\otimes2}\mid X]
 -\EQ[W^{\otimes2}\mid Y]+\EQ[W^{\otimes2}].
\]
Since $Q=P_X\otimes P_Y$,
\[
 \mathsf T_{ij}=\Gamma_{Q,\gamma}^{-1/2}
 \{(\mathsf S_{X,i}-\mathsf C_X)\boxtimes(\mathsf S_{Y,j}-\mathsf C_Y)\}\Gamma_{Q,\gamma}^{-1/2},
 \qquad
 \overline{\mathsf T}_{\cdot\cdot}=\Gamma_{Q,\gamma}^{-1/2}
 (\mathsf H_X\boxtimes\mathsf H_Y)\Gamma_{Q,\gamma}^{-1/2}.
\]
Expanding $\wh\Gamma_n=\wh{\mathsf C}_X\boxtimes\wh{\mathsf C}_Y$ by
\eqref{eq:supp-full-sample-moment-identities} and subtracting the average oracle covariance score in
\eqrefs{eq:supp-oracle-covariance-score,eq:supp-covariance-remainder-definition} gives
\begin{equation}
 \Gamma_{Q,\gamma}^{-1/2}\mathsf R_{\Gamma,n,P}\Gamma_{Q,\gamma}^{-1/2}
 =\overline{\mathsf T}_{\cdot\cdot}
 -\frac1n\sum_i\overline{W}_{i\cdot}^{\otimes2}
 -\frac1n\sum_j\overline{W}_{\cdot j}^{\otimes2}
 +\overline{W}_{\cdot\cdot}^{\otimes2}.
 \label{eq:supp-independence-product-remainder}
\end{equation}

Suppose $\EQ\|F\|^2<\infty$ and $\EQ[F\mid X]=\EQ[F\mid Y]=0$. Then
\[
 (X_i,Y_j)\sim
 \begin{cases} Q,&i\ne j,\\ P,&i=j,\end{cases}
 \qquad
 \EP\|F_{ij}\|^2\leq\overline\ell\,\EQ\|F\|^2
 \quad\text{since }\mathrm dP/\mathrm dQ\leq\overline\ell.
\]
If an index occurs only once in $(i,j,i',j')$, conditioning on the other observations gives
$\EP\langle F_{ij},F_{i'j'}\rangle=0$.
This leaves at most $3n^2$ terms (three pairings) for the overall mean and $n$ for a fixed row or column.
Thus Cauchy--Schwarz gives
\begin{align}
 \EP\|\overline{F}_{\cdot\cdot}\|^2
 &=\frac1{n^4}\sum_{i,j,i',j'}\EP\langle F_{ij},F_{i'j'}\rangle
 \leq\frac{3\overline\ell}{n^2}\EQ\|F\|^2,
 \label{eq:supp-independence-relative-centering-moments}\\
 \EP\|\overline{F}_{i\cdot}\|^2\vee\EP\|\overline{F}_{\cdot j}\|^2
 &\leq\frac{\overline\ell}{n}\EQ\|F\|^2.
 \label{eq:supp-independence-cross-centering-moments}
\end{align}
Both $W$ and $\mathsf T$ have zero conditional means given $X$ and given $Y$ under $Q$.
Since $\EQ\|W\|^2=d_1$, \eqrefs{eq:supp-independence-relative-centering-moments,eq:supp-independence-cross-centering-moments} give
\[
 \EP\|\overline{W}_{\cdot\cdot}\|^2
 +\frac1n\sum_i\EP\|\overline{W}_{i\cdot}\|^2
 +\frac1n\sum_j\EP\|\overline{W}_{\cdot j}\|^2\lesssim\frac{d_1}{n}.
\]
Under $Q$, the two conditional expectations are commuting orthogonal projections.
Hence \eqref{eq:supp-independence-relative-centering-moments} and
\cref{lem:supp-signed-ridge-operator-contractions} give
\begin{equation}
 \EP\HSnorm{\overline{\mathsf T}_{\cdot\cdot}}^2
 \leq\frac{3\overline\ell}{n^2}\EQ\HSnorm{\mathsf T}^2
 \leq\frac{3\overline\ell}{n^2}\EQ\|W\|^4
 \lesssim\frac{d_1}{n^2\gamma}.
 \label{eq:supp-independence-product-moments}
\end{equation}
By \eqref{eq:supp-independence-product-remainder}, $\opnorm{u^{\otimes2}}=\|u\|^2$ and $\gamma d_1\lesssim1$,
\[
 \EP\opnorm{\Gamma_{Q,\gamma}^{-1/2}\mathsf R_{\Gamma,n,P}\Gamma_{Q,\gamma}^{-1/2}}
 \lesssim\frac{\sqrt{d_1/\gamma}}{n}+\frac{d_1}{n}
 \lesssim\frac{\sqrt{d_1/\gamma}}{n}.
\]
Markov's inequality proves \eqref{eq:supp-independence-relative-covariance-rate}.
\end{proof}

\begin{proof}[Proof of \Cref{thm:intrinsic-detection-phase-transition}\textup{\ref{item:minimax-achievability}}]
Take any deterministic $\gamma=\gamma_{n,P}^{\circ}$ satisfying
\eqref{eq:supp-signed-ridge-comparable-range}. All bounds are uniform over $P\in\cP_n$.
Under \eqref{eq:main-intrinsic-nuisance-rates}, \Cref{rem:supp-intrinsic-to-relative-nuisance-rates}
gives \eqref{eq:supp-signed-ridge-relative-nuisance-rates}.

For the full-sample marginal estimators, \eqrefs{eq:supp-direct-empirical-score-bounds,eq:supp-full-sample-nuisance-rates}
give $\|S_{e,n,P}\|^2+r_{e,n,P}^2=O_P((n\gamma)^{-1})=o_P(1)$.
Write $d_j=d_{j,Q,\gamma}$ for $j=1,2$, with $Q=\PCI$.
By \eqref{eq:supp-signed-ridge-effective-balance} and \cref{lem:supp-source-spectral-effective-dimension},
$d_2\asymp\sqrt{d_1}\asymp n\gamma^\beta$ and $\gamma d_1\to0$ in either spectral regime.
Hence \cref{lem:supp-independence-relative-remainder} and $\beta\geq1$ give
\begin{equation}
 \frac{d_1}{d_2}
 \opnorm{\Gamma_{Q,\gamma}^{-1/2}\mathsf R_{\Gamma,n,P}\Gamma_{Q,\gamma}^{-1/2}}
 =O_P\left(\frac{d_1}{n\sqrt\gamma}\right)
 =O_P\left(\gamma^{\beta-1}\sqrt{\gamma d_1}\right)=o_P(1).
 \label{eq:supp-independence-weighted-relative-remainder}
\end{equation}
Thus \eqref{eq:supp-signed-ridge-relative-nuisance-rates} holds in both cases, and
\cref{prop:supp-source-spectral-raw-replacement} gives \eqref{eq:supp-generic-power-replacement}.

The argument below applies to any symmetric
$(\mathscr D_n\vee\mathscr A_n)$-measurable fitted pairs satisfying
\eqref{eq:supp-generic-power-replacement} with oracle pairs at $\gamma$
and held fixed across multiplier draws.
By \Cref{lem:supp-source-spectral-studentizer} and
\eqref{eq:supp-signed-ridge-effective-balance},
\[
 \sigma_{n,P}\asymp n\rho_n^\star\to\infty,\qquad
 \kappa_{n,P}\leq\overline\ell/\sigma_{n,P}\to0.
\]
The Lindeberg condition \eqref{eq:supp-pair-fourth-moment} follows from
\eqref{eq:supp-signed-ridge-pair-fourth-moment} and
\Cref{rem:supp-pair-fourth-moment-sufficient}.
With $B_n\to\infty$, we apply \Cref{cor:supp-threshold-power} at $t=0$
without appending $+\infty$ to the draws used to compute the empirical quantile.
For each fixed $\alpha\in(0,1)$, this gives
\[
 \PP_P(\varphi_{n,\alpha}=1)
 =\Phi\left(\frac{\Delta_{n,P}}{\sqrt2}-z_{1-\alpha}\right)+o(1),
 \qquad \Delta_{n,P}=\frac{\sqrt N\,\Dfun{\gamma}{P}}{\sigma_{n,P}}.
\]
Under CI, $\Delta_{n,P}=0$, proving \eqref{eq:main-source-spectral-level}.
For $c>0$, put $u=c/C_f$. On $\cP_n^f(c\rho_n^\star)$,
\Cref{lem:supp-f-divergence-comparison} gives $\Dfun{0}{P}\geq u\rho_n^\star$.
Since $(\gamma_n^\star)^\beta=\rho_n^\star$,
\Cref{lem:supp-source-spectral-interpolation} with $R=1$ yields
\begin{equation}
 \Dfun{\gamma}{P}\geq\frac{u\rho_n^\star}{1+(\gamma/\gamma_n^\star)u^{-1/\beta}},
 \qquad
 \Delta_{n,P}\gtrsim\frac{u}{1+C_\gamma u^{-1/\beta}},
 \label{eq:supp-intrinsic-source-standardized-signal-bound}
\end{equation}
with constants independent of $c,n,P$. The bound on $\Delta_{n,P}$ is positive for
every $c>0$ and diverges as $c\to\infty$, proving
\eqrefs{eq:main-source-spectral-boundary-power,eq:main-source-spectral-power,eq:main-source-spectral-consistency}.
Taking $\gamma=\gamma_n^\star$ gives the result with $C_\gamma=1$.
\end{proof}

\subsection{Minimax lower bound}
\label{sec:supp-intrinsic-minimax-proof}

To prove \Cref{thm:intrinsic-detection-phase-transition}\textup{\ref{item:minimax-converse}},
we fix a CI reference law and average test power over all sign patterns
of the spectral coefficients.

\begin{lemma}
\label{lem:supp-hypercube-mixture}
Let $Q$ be a probability law. For $L\in\mathbb N=\{1,2,\ldots\}$, let
$s_1,\ldots,s_L$ be orthonormal, mean-zero elements of $L^2(Q)$.
Suppose that $t\geq0$ and
\[
 1+t\sum_{j=1}^L\theta_js_j\geq0
 \quad Q\text{-a.s.}\qquad\text{for every }\theta\in\{-1,1\}^L.
\]
Set $P_\theta\coloneqq(1+t\sum_{j=1}^L\theta_js_j)Q$ and
$\overline P^{(n)}\coloneqq 2^{-L}\sum_\theta P_\theta^{\otimes n}$. Then
\begin{equation}
 \chi^2(\overline P^{(n)}\|Q^{\otimes n})
 \leq\cosh(nt^2)^L-1\leq\exp(n^2Lt^4/2)-1.
 \label{eq:supp-hypercube-mixture-bound}
\end{equation}
Every measurable $[0,1]$-valued test $\phi$ satisfies
\begin{equation}
 \inf_\theta\E_{P_\theta^{\otimes n}}[\phi]
 \leq\E_{Q^{\otimes n}}[\phi]
 +\tfrac12\{\exp(n^2Lt^4/2)-1\}^{1/2}.
 \label{eq:supp-hypercube-mixture-power-bound}
\end{equation}
\end{lemma}

\begin{proof}
For independent uniform sign vectors $\theta,\theta'$, the $L^2(Q)$ inner
product of the two densities is $1+t^2\langle\theta,\theta'\rangle\geq0$.
Taking products, averaging and using $1+x\leq e^x$ gives
\begin{equation}
 1+\chi^2(\overline P^{(n)}\|Q^{\otimes n})
 =\E_{\theta,\theta'}[(1+t^2\langle\theta,\theta'\rangle)^n]
 \leq\cosh(nt^2)^L,
 \label{eq:supp-hypercube-mixture-likelihood-inner-product}
\end{equation}
since the products $\theta_j\theta'_j$ are independent uniform signs.
Now $\cosh u\leq e^{u^2/2}$ gives \eqref{eq:supp-hypercube-mixture-bound}.
The minimum power is at most the average. By Cauchy--Schwarz applied
to $\phi-1/2$ and the mixture likelihood ratio minus one under $Q^{\otimes n}$,
\[
 \E_{\overline P^{(n)}}[\phi]-\E_{Q^{\otimes n}}[\phi]
 \leq\tfrac12\sqrt{\chi^2(\overline P^{(n)}\|Q^{\otimes n})},
\]
which proves \eqref{eq:supp-hypercube-mixture-power-bound}.
\end{proof}

\Needspace{4\baselineskip}
\begin{proposition}
\label{prop:supp-source-spectral-lower-bound-no-localization}
Fix $\beta\geq1$. There exist $a_0>0$ and $N_0<\infty$,
depending only on the fixed class parameters, such that for every
sequence of CI references $Q_n^\circ$ satisfying \textup{(Poly)}
and every deterministic sequence $0<a_n\leq a_0$, the following hold
for all $n\geq N_0$.
Set
\[
 L_n\coloneqq \left\lceil n^{2/(2b\beta+1)}\right\rceil,
 \qquad \cJ_{L_n}\coloneqq \{L_n,\ldots,2L_n-1\},
\]
and, for $\theta\in\{-1,1\}^{\cJ_{L_n}}$, define
\begin{equation}
 t_n\coloneqq \left(\frac{a_n}{n\sqrt{L_n}}\right)^{1/2},
 \qquad
 \delta_{n,\theta}
 \coloneqq t_n\sum_{j\in\cJ_{L_n}}\theta_js_{j,Q_n^\circ},
 \qquad
 P_{n,\theta}\coloneqq (1+\delta_{n,\theta})Q_n^\circ.
 \label{eq:supp-source-spectral-dense-no-localization}
\end{equation}
Then, for every $\theta\in\{-1,1\}^{\cJ_{L_n}}$,
$P_{n,\theta}\in\cS_\beta(Q_n^\circ)$ and
\begin{equation}
 a_n\rho_n^\star
 \leq\Dfun{0}{P_{n,\theta}}
 =\frac{a_n\sqrt{L_n}}{n}
 \leq\sqrt2\,a_n\rho_n^\star.
 \label{eq:supp-source-spectral-dense-no-localization-signal}
\end{equation}
Moreover, every measurable $[0,1]$-valued test $\phi_n$ satisfies
\begin{equation}
 \inf_\theta\E_{P_{n,\theta}^{\otimes n}}[\phi_n]
 \leq\E_{(Q_n^\circ)^{\otimes n}}[\phi_n]+\frac12
 \left\{\exp\left(\frac{a_n^2}{2}\right)-1\right\}^{1/2}.
 \label{eq:supp-source-spectral-dense-no-localization-testing}
\end{equation}
\end{proposition}

\begin{proof}
Fix a CI law $Q$. For real coefficients supported on a finite set
$J$ of indices $j$ for which $\lambda_{j,Q}>0$, put
$\delta=\sum_{j\in J}u_js_{j,Q}\in\mathcal I_Q$.
Orthonormality and \eqref{eq:supp-spectral-score-definition} give
\begin{align}
 \sum_j\lambda_{j,Q}^{-q}\delta_j^2
 &=\sum_{j\in J}\lambda_{j,Q}^{-q}u_j^2,\qquad q\geq0,
 \label{eq:supp-dense-source-control}\\
 \|\delta\|_\infty^2
 &\leq M_\Psi^2\Big\|\sum_{j\in J}u_j\lambda_{j,Q}^{-1/2}e_{j,Q}\Big\|^2
 =M_\Psi^2\sum_{j\in J}\lambda_{j,Q}^{-1}u_j^2.
 \label{eq:supp-source-spectral-automatic-block-bound}
\end{align}
If the sum for $q=\beta$ is at most one and
$\|\delta\|_\infty\leq\min\{1-\underline\ell,\overline\ell-1\}$, then
$P=(1+\delta)Q\in\cS_\beta(Q)$ by \eqref{eq:supp-source-class-definition}.
By \Cref{lem:supp-source-spectral-representation}, $\PCI=Q$ and
$\Dfun{0}{P}=\sum_{j\in J}u_j^2$.

For either spectral regime take $Q=Q_n^\circ$, $L=|J|\geq1$ and
$u_j=t\theta_j$, where $\theta\in\{-1,1\}^J$ and
$t^2=a_n/(n\sqrt L)$. Whenever the two constraints above hold for all signs,
$P_{n,\theta}=(1+\delta)Q$ satisfies
\[
 \Dfun{0}{P_{n,\theta}}=Lt^2=a_n\sqrt L/n,\qquad n^2Lt^4=a_n^2.
\]
Thus \Cref{lem:supp-hypercube-mixture} gives
\eqref{eq:supp-source-spectral-dense-no-localization-testing} for any such block.

Under \textup{(Poly)}, take $J=\cJ_{L_n}$. Since
$\lambda_{j,Q}\gtrsim L_n^{-b}$ on $J$ and
$L_n^{b\beta+1/2}\leq2^{b\beta+1/2}n$,
\[
 t^2\sum_{j\in J}\lambda_{j,Q}^{-q}
 \lesssim a_n L_n^{bq+1/2}/n
 \lesssim a_n L_n^{-b(\beta-q)},\qquad q\in\{1,\beta\}.
\]
The source sum is at most $Ca_n$ and
\eqref{eq:supp-source-spectral-automatic-block-bound} gives
\begin{equation}
 \|\delta\|_\infty\leq C\sqrt{a_n}\,L_n^{-b(\beta-1)/2}
 \leq C\sqrt{a_n}\,n^{b(1-\beta)/(2b\beta+1)}
 \leq C\sqrt{a_n}.
 \label{eq:supp-dense-envelope-control}
\end{equation}
Choose $a_0>0$ so that $Ca_0\leq1$ and
$C\sqrt{a_0}\leq\min\{1-\underline\ell,\overline\ell-1\}$,
uniformly in $Q,n,\theta$. Both constraints hold for $0<a_n\leq a_0$.
Finally $n^{2/(2b\beta+1)}\leq L_n\leq2n^{2/(2b\beta+1)}$ gives
\eqref{eq:supp-source-spectral-dense-no-localization-signal}.
\end{proof}

\begin{proof}[Proof of \Cref{thm:intrinsic-detection-phase-transition}\textup{\ref{item:minimax-converse}}]
\leavevmode\par
For all sufficiently large $n$, choose $Q_n^\circ\in\cP_{0,n}$.
Use the sign construction in the proof of
\Cref{prop:supp-source-spectral-lower-bound-no-localization} with $a_n=a$.
Under \textup{(Poly)} and $\beta\geq1$ use the block there.
Under \textup{(Exp)}, for any $\beta>0$ set $d_\beta=\max(\beta,1)$ and
$J=\{1,\ldots,m\}$ with $m=\lfloor\log n/(a_{\mathrm e}d_\beta)\rfloor$.
For $q\in\{1,\beta\}$, the geometric sum gives
\[
 t^2\sum_{j\in J}\lambda_{j,Q_n^\circ}^{-q}
 \lesssim \frac{a e^{a_{\mathrm e}qm}}{n\sqrt m}
 \leq \frac{a n^{q/d_\beta-1}}{\sqrt m}=o(a).
\]
By \eqrefs{eq:supp-dense-source-control,eq:supp-source-spectral-automatic-block-bound},
both constraints hold uniformly for $0<a\leq a_0=1$ in this case.

Fix $\pi\in(\alpha,1)$ and choose $0<a\leq a_0$ as above with
$\tfrac12\sqrt{\exp(a^2/2)-1}<\pi-\alpha$.
By \Cref{lem:supp-f-divergence-comparison}, the alternatives lie in
$\cP_n^f(c_\pi\rho_n^\star)$ with
\[
 c_\pi=
 \begin{cases}
 c_f a,&\textup{(Poly)},\quad\beta\geq1,\\
 c_f a/\sqrt{2a_{\mathrm e}d_\beta},&\textup{(Exp)},\quad\beta>0,
 \end{cases}
\]
since $m\geq\log n/(2a_{\mathrm e}d_\beta)$ eventually.
For any test sequence $(\psi_n)$ satisfying the level condition,
apply \Cref{lem:supp-hypercube-mixture} with $n^2|J|t^4=a^2$.
Since $Q_n^\circ\in\cP_{0,n}$, we obtain
\[
 \limsup_{n\to\infty}
 \inf_{P\in\cP_n^f(c_\pi\rho_n^\star)}\EP[\psi_n]
 \leq\alpha+\tfrac12\sqrt{\exp(a^2/2)-1}<\pi.
\]
This proves \eqref{eq:main-source-spectral-minimax-small-constant} with $c_\pi$
independent of the test sequence.
\end{proof}

\subsection{Unnormalized and fixed-ridge benchmarks}
\label{sec:supp-fixed-kernel-benchmarks}

We prove \Cref{prop:main-fixed-whitening-gap} by establishing the common
worst-case separation rate of the two tests in \eqref{eq:main-benchmark-pairs}.
For fixed $\bar\gamma>0$, write
\[
 D_{\mathrm{unnorm}}(P)\coloneqq\|\Sigma_P\|^2,\qquad
 D_{\mathrm{fix}}(P)\coloneqq\Dfun{\bar\gamma}{P}.
\]

\Needspace{4\baselineskip}
\begin{lemma}
\label{lem:supp-benchmark-signal}
Let $Q$ be a CI law and $\beta>0$.
For every $P=(1+\delta)Q\in\cS_\beta(Q)$,
\begin{equation}
 D_{\mathrm{unnorm}}(P)=\sum_j\lambda_{j,Q}\delta_j^2
 \geq\Dfun{0}{P}^{1+1/\beta},\qquad
 D_{\mathrm{fix}}(P)
 \geq\frac{\Dfun{0}{P}^{1+1/\beta}}{\opnorm{\Gamma_Q}+\bar\gamma}.
 \label{eq:supp-benchmark-signal-lower}
\end{equation}
If, in addition, $Q$ satisfies either spectral condition in
\eqref{eq:main-source-spectral-reference-classes} and $\beta\geq1$, then,
for every sufficiently small $\rho>0$, there exists $P_\rho\in\cS_\beta(Q)$ such that
\[
 \Dfun{0}{P_\rho}=\rho,\qquad
 D_{\mathrm{unnorm}}(P_\rho)\asymp D_{\mathrm{fix}}(P_\rho)
 \asymp\rho^{1+1/\beta},
\]
uniformly over the selected reference class.
\end{lemma}

\begin{proof}
By \Cref{lem:supp-source-spectral-representation} and \eqref{eq:supp-source-spectral-adjoint-coordinates} in its proof,
$D_{\mathrm{unnorm}}(P)=\sum_j\lambda_{j,Q}\delta_j^2$.
H\"older's inequality and \eqref{eq:supp-source-class-definition} give
\[
 \Dfun{0}{P}^{1+1/\beta}
 =\left(\sum_j\delta_j^2\right)^{1+1/\beta}
 \leq D_{\mathrm{unnorm}}(P)
 \left(\sum_j\lambda_{j,Q}^{-\beta}\delta_j^2\right)^{1/\beta}
 \leq D_{\mathrm{unnorm}}(P).
\]
Since $\lambda_{j,Q}\leq\opnorm{\Gamma_Q}\leq M_\Psi^2$,
\eqref{eq:supp-source-dgamma-representation} in \Cref{lem:supp-source-spectral-representation} gives
\[
 \frac{D_{\mathrm{unnorm}}(P)}{\opnorm{\Gamma_Q}+\bar\gamma}
 \leq D_{\mathrm{fix}}(P)\leq\frac{D_{\mathrm{unnorm}}(P)}{\bar\gamma}.
\]
This proves \eqref{eq:supp-benchmark-signal-lower} and uniform comparability.

For sharpness, choose $K\geq1$ with
$M_\Psi/\sqrt K\leq\min\{1-\underline\ell,\overline\ell-1\}$.
For $t=K\rho^{1/\beta}$ and $j=N(t)$,
\Cref{lem:supp-source-spectral-effective-dimension} gives
$t\leq\lambda_{j,Q}\leq At$ uniformly in $Q$ for sufficiently small $\rho>0$.
Take $\delta_\rho=\sqrt\rho\,s_{j,Q}$.
By \eqrefs{eq:supp-dense-source-control,eq:supp-source-spectral-automatic-block-bound},
the source sum is $\rho\lambda_{j,Q}^{-\beta}\leq K^{-\beta}\leq1$ and
$\|\delta_\rho\|_\infty\leq M_\Psi\rho^{(\beta-1)/(2\beta)}/\sqrt K
\leq M_\Psi/\sqrt K$ since $\beta\geq1$.
Thus $P_\rho=(1+\delta_\rho)Q\in\cS_\beta(Q)$ with $P_\rho^{\mathrm{CI}}=Q$,
$\Dfun{0}{P_\rho}=\rho$ and
$D_{\mathrm{unnorm}}(P_\rho)=\rho\lambda_{j,Q}\asymp\rho^{1+1/\beta}$.
The same order follows for $D_{\mathrm{fix}}(P_\rho)$.
\end{proof}

\Needspace{4\baselineskip}
\begin{proposition}
\label{prop:supp-benchmark-separation}
Fix $\alpha\in(0,1)$ and $\beta\geq1$, and let $B_n\to\infty$.
In either spectral regime of \eqref{eq:main-source-spectral-reference-classes},
set $r_n\coloneqq n^{-\beta/(\beta+1)}$.
For $r\in\{\mathrm{unnorm},\mathrm{fix}\}$, suppose that, uniformly over $P\in\cP_n$,
$E_{\mu,n,P}=o_P(1)$ and, if $r=\mathrm{fix}$, $E_{\Gamma,n,P}=o_P(1)$.
Then
\[
 \sup_{Q\in\cP_{0,n}}
 |\PP_Q(\varphi_{n,\alpha}^{r}=1)-\alpha|\to0,\qquad
 \lim_{c\to\infty}\limsup_{n\to\infty}
 \sup_{P\in\cP_n(cr_n)}\PP_P(\varphi_{n,\alpha}^{r}=0)=0.
\]
Conversely, if the reference classes are eventually nonempty, then for every
positive $\rho_n=o(r_n)$ there exist $Q_n\in\cP_{0,n}$ and
$P_n\in\cS_\beta(Q_n)$ with $\Dfun{0}{P_n}=\rho_n$ for all sufficiently
large $n$ such that
\[
 \PP_{P_n}(\varphi_{n,\alpha}^{r}=1)\to\alpha.
\]
The same alternatives work for both benchmarks when both nuisance conditions hold.
\end{proposition}

\begin{proof}
Fix $r$ and put $Q=\PCI$. In the notation of \Cref{subsec:supp-gaussian-pair-comparison},
\[
 (W_{n,P,i},\mathsf M_{n,Q})=
 \begin{cases}
 (\Psi_P(O_i),\Gamma_Q),&r=\mathrm{unnorm},\\
 (W_{\bar\gamma,P}(O_i),\Gamma_Q\Gamma_{Q,\bar\gamma}^{-1}),&r=\mathrm{fix}.
 \end{cases}
\]
By \eqrefs{eq:supp-source-class-definition,eq:supp-source-fixed-marginals-and-score},
$\underline\ell\,\mathsf M_{n,Q}\preceq\mathsf M_{n,P}\preceq\overline\ell\,\mathsf M_{n,Q}$.
Since $\|\eta_{n,P}\|^2=D_r(P)$, $\lambda_{1,Q}\asymp1$ and $\|W_{n,P,1}\|\lesssim1$,
uniformly over $P\in\cP_n$,
\begin{equation}
 1\lesssim\opnorm{\mathsf M_{n,P}}\leq\sigma_{n,P}\leq\tr(\mathsf M_{n,P})\lesssim1,
 \qquad \Delta_{n,P}=\frac{\sqrt N\,D_r(P)}{\sigma_{n,P}}\asymp nD_r(P).
 \label{eq:supp-benchmark-moments}
\end{equation}
Hence $|h_{n,P,12}|/\sigma_{n,P}\lesssim1$, proving \eqref{eq:supp-pair-fourth-moment}. By \cref{lem:supp-empirical-to-score},
\[
 \|S_{e,n,P}(\bar\gamma)\|^2+r_{e,n,P}(\bar\gamma)^2
 \lesssim(1+Z_{\mu,n,P}^2)\frac{E_{\mu,n,P}}{\bar\gamma}=o_P(1).
\]
This also holds with $e_{n,P,i}(\bar\gamma)$ replaced by
$\wh\Psi_i-\Psi_P(O_i)=\Gamma_{Q,\bar\gamma}^{1/2}e_{n,P,i}(\bar\gamma)$
since $\opnorm{\Gamma_{Q,\bar\gamma}^{1/2}}\lesssim1$.
Only the fixed-ridge test needs the covariance bound from \cref{prop:supp-orthogonal-covariance-rate},
\[
 \opnorm{\mathsf E_{n,P}(\bar\gamma)}
 \leq\bar\gamma^{-1}\HSnorm{\wh\Gamma_n-\Gamma_Q}
 \leq\bar\gamma^{-1}Z_{\Gamma,n,P}(n^{-1/2}+E_{\Gamma,n,P})=o_P(1).
\]
Substitution in \eqrefs{eq:supp-aggregate-covariance-numerator-bound,eq:supp-aggregate-score-numerator-bound}
using \eqref{eq:supp-benchmark-moments} proves \eqref{eq:supp-generic-power-replacement} for both tests.

By \cref{lem:supp-benchmark-signal}, \eqref{eq:supp-benchmark-moments} and
\eqref{eq:supp-common-power-transfer-bound} in \cref{prop:supp-common-power-transfer},
for all sufficiently large fixed $c$,
\[
\begin{gathered}
 P\in\cP_n(cr_n)\quad\Longrightarrow\quad
 \Delta_{n,P}\gtrsim n\Dfun{0}{P}^{1+1/\beta}
 =\left(\frac{\Dfun{0}{P}}{r_n}\right)^{1+1/\beta}\geq c^{1+1/\beta},\\
 \limsup_{n\to\infty}\sup_{P\in\cP_n(cr_n)}
 \PP_P(\varphi_{n,\alpha}^r=0)\lesssim_\alpha c^{-(1+1/\beta)}
 \to0\qquad\text{as }c\to\infty.
\end{gathered}
\]

Fix $\mathcal C_n\subseteq\cP_n$ with $\sup_{P\in\mathcal C_n}nD_r(P)\to0$.
By \eqrefs{eq:supp-generic-power-replacement,eq:supp-benchmark-moments},
$\Delta_{n,P}=o(1)$ and $\wh{\mathfrak D}_n-D_{n,P}^{\circ}=o_P(\sigma_{n,P}/n)$ uniformly.
Thus \cref{prop:supp-common-inferential-transfer} and \cref{lem:supp-pair-vanishing-signal} give
\[
 d_{\mathrm K}(\wh T_n,Q_{n,P})
 \leq d_{\mathrm K}(\wh T_n,Q_{n,P}^{\mathrm{loc}})
 +d_{\mathrm K}(Q_{n,P}^{\mathrm{loc}},Q_{n,P})=o(1),\qquad
 d_{\mathrm K}^{\ast}(\wh T_n^\ast,Q_{n,P})=o_P(1).
\]
Since $Q_{n,P}$ has a continuous cdf by \cref{lem:supp-gaussian-quadratic-anticoncentration}
and $B_n\to\infty$, \eqref{eq:supp-monte-carlo-rejection-transfer} in
\cref{lem:supp-monte-carlo-cdf-quantile-transfer} yields
\[
 \sup_{P\in\mathcal C_n}|\PP_P(\varphi_{n,\alpha}^{r}=1)-\alpha|
 \leq\sup_{P\in\mathcal C_n}d_{\mathrm K}(\wh T_n,Q_{n,P})+o(1)=o(1).
\]
Take $\mathcal C_n=\cP_{0,n}$ for size, since $D_r=0$ under CI.
For $0<\rho_n=o(r_n)$ and any $Q_n\in\cP_{0,n}$ for large $n$,
\cref{lem:supp-benchmark-signal} gives a common $P_n\in\cS_\beta(Q_n)$ with
\[
 \Dfun{0}{P_n}=\rho_n,\qquad
 nD_r(P_n)\asymp n\rho_n^{1+1/\beta}
 =(\rho_n/r_n)^{1+1/\beta}\to0.
\]
Taking $\mathcal C_n=\{P_n\}$ proves the converse.
\end{proof}

\begin{proof}[Proof of \Cref{prop:main-fixed-whitening-gap}]
Uniformly over $P\in\cP_n$, we have $E_{\mu,n,P}+E_{\Gamma,n,P}=o_P(1)$ by
\eqref{eq:main-intrinsic-nuisance-rates} or, for the full-sample marginal
estimators, by \eqref{eq:supp-full-sample-nuisance-rates}.
Thus \Cref{prop:supp-benchmark-separation} gives the stated rate for both benchmarks.

By \eqref{eq:main-minimax-rates}, $\rho_n^\star=o(r_n)$ in both spectral regimes.
Set
\[
 \rho_n=(\rho_n^\star r_n)^{1/2},\qquad
 \rho_n^\star\ll\rho_n\ll r_n.
\]
The converse in \Cref{prop:supp-benchmark-separation} gives a common
sequence $P_n\in\cP_n$ with $\Dfun{0}{P_n}=\rho_n$ along which both
benchmarks have limiting power $\alpha$.
By \Cref{lem:supp-f-divergence-comparison},
$D_f(P_n\|P_n^{\mathrm{CI}})\asymp\rho_n$.
Hence \eqref{eq:main-source-spectral-consistency} gives
$\PP_{P_n}(\varphi_{n,\alpha}=1)\to1$, proving \eqref{eq:main-benchmark-power-gap}.
\end{proof}

\section{General Gaussian quadratic comparison and spectral limits}
\label{sec:supp-uniform-mds-tools}

We study studentized U-statistics of order two whose kernels are inner
products of i.i.d.\ Hilbert-space scores and may vary with $n$.
Under a common Lindeberg condition, we obtain uniform, dimension-free
Gaussian quadratic approximations to the conditional multiplier law
and, at bounded standardized separation, to the sampling law.
Neither approximation requires convergence of the normalized spectrum.

The main results are in \Cref{subsec:supp-gaussian-pair-comparison}.
\Cref{thm:supp-spectral-compactification} bounds both errors in terms of
a single truncated moment of the normalized inner product of two independent scores.
\Cref{prop:supp-sharp-rates} gives matching worst-case rates.
\Cref{lem:supp-diffuse-gaussian-comparison} characterizes
when the central and local comparison laws admit normal approximations, and
\Cref{cor:supp-gaussian-quadratic-expansion} identifies the leading
normal approximation error for the central form.

\subsection{Perturbation bounds, quantiles, and anti-concentration}

Let $T,S$ be real random variables on the same probability space. For $\varepsilon>0$,
\[
 \{S\leq t-\varepsilon\}\subseteq\{T\leq t\}\subseteq\{S\leq t+\varepsilon\}
 \qquad\text{on }\{|T-S|\leq\varepsilon\}.
\]
Since $\|F-F(\cdot-\varepsilon)\|_\infty=\|F(\cdot+\varepsilon)-F\|_\infty$,
these inclusions give, for any cdf $F$,
\begin{equation}
 \|F_T-F\|_\infty
 \leq\|F_S-F\|_\infty+\PP(|T-S|>\varepsilon)
 +\|F(\cdot+\varepsilon)-F\|_\infty.
 \label{eq:supp-cdf-perturbation-transfer}
\end{equation}
The same bound holds conditionally. Suppose the deterministic cdfs $F_{n,P}$ satisfy
\[
 \lim_{\varepsilon\downarrow0}\limsup_{n\to\infty}
 \sup_{P\in\mathcal C_n}
 \|F_{n,P}(\cdot+\varepsilon)-F_{n,P}\|_\infty=0.
\]
Then \eqref{eq:supp-cdf-perturbation-transfer} transfers a uniform cdf approximation by
$F_{n,P}$ from $S$ to $T$ whenever $T-S=o_P(1)$ uniformly over $P\in\mathcal C_n$.
For conditional laws, it suffices that
$\|\PP_P^\ast(S\leq\cdot)-F_{n,P}\|_\infty$ and
$\PP_P^\ast(|T-S|>\varepsilon)$ are uniformly $o_P(1)$ for every fixed $\varepsilon>0$.

For a cdf $K$ that may assign mass to $+\infty$, set
\[
 q(p;K)\coloneqq\inf\{t\in\mathbb R:K(t)\geq p\}\quad(0<p<1),\qquad \inf\varnothing=+\infty.
\]
We use $q(0;K)=-\infty$, $q(1;K)=+\infty$, $K(-\infty)=0$ and $K(+\infty)=1$.

\Needspace{4\baselineskip}
\begin{lemma}
\label{lem:supp-monte-carlo-cdf-quantile-transfer}
Let $Y$ be real-valued and let $F,H$ be deterministic cdfs on $\mathbb R$,
possibly depending on $n$ and $P$.
Conditional on a $\sigma$-field $\mathscr F_n$, let the $B_n$ draws be i.i.d.\ with cdf $\wh F^\ast$.
Let $K$ be their empirical cdf, optionally augmented by one observation at $+\infty$.
We allow $K$ to depend on $Y$.
Write $q_p=q(p;F)$ and $\wh q_p=q(p;K)$.

If $B_n\to\infty$ and $\|\wh F^\ast-F\|_\infty=o_P(1)$ uniformly over $P\in\mathcal C_n$,
there exists a deterministic $\varepsilon_n\downarrow0$ such that
\begin{equation}
 \sup_{P\in\mathcal C_n}\PP_P(\|K-F\|_\infty>\varepsilon_n)\leq\varepsilon_n.
 \label{eq:supp-monte-carlo-cdf-transfer}
\end{equation}
On $A=\{\|K-F\|_\infty\leq\varepsilon_n\}$, simultaneously for all $0<p<1$,
\begin{equation}
 q_{p^-}\leq\wh q_p\leq q_{p^+},\qquad
 p^-\coloneqq(p-\varepsilon_n)\vee0,\qquad p^+\coloneqq(p+\varepsilon_n)\wedge1.
 \label{eq:supp-monte-carlo-quantile-transfer}
\end{equation}
For each $p\in(0,1)$,
\begin{equation}
 \left|\PP_P(Y>\wh q_p)-\{1-H(q_p)\}\right|
 \leq \|F_Y-H\|_\infty+\varepsilon_n+\max_{\pm}|H(q_{p^\pm})-H(q_p)|.
 \label{eq:supp-monte-carlo-local-rejection-transfer}
\end{equation}
If $F$ is continuous for every $P\in\mathcal C_n$, then
\begin{equation}
 \sup_{P\in\mathcal C_n}\sup_{0<\alpha<1}
 \left|\PP_P(Y>\wh q_{1-\alpha})-\alpha\right|
 \leq \sup_{P\in\mathcal C_n}\|F_Y-F\|_\infty+2\varepsilon_n.
 \label{eq:supp-monte-carlo-rejection-transfer}
\end{equation}
\end{lemma}

\begin{proof}
Augmentation changes the empirical cdf by at most $(B_n+1)^{-1}$.
The conditional DKW inequality \citep{Massart1990} gives, for $x>0$,
\[
 \PP_P\!\left(\|K-\wh F^\ast\|_\infty>x+(B_n+1)^{-1}\,\middle|\,\mathscr F_n\right)
 \leq 2e^{-2B_nx^2}.
\]
The triangle inequality and a diagonal argument give \eqref{eq:supp-monte-carlo-cdf-transfer}.
On $A$, inverting $F-\varepsilon_n\leq K\leq F+\varepsilon_n$ gives
\eqref{eq:supp-monte-carlo-quantile-transfer}. Hence
\[
 \{Y>q_{p^+}\}\cap A\subseteq\{Y>\wh q_p\}
 \subseteq\{Y>q_{p^-}\}\cup A^c.
\]
Taking probabilities gives
\[
 1-F_Y(q_{p^+})-\PP_P(A^c)\leq \PP_P(Y>\wh q_p)
 \leq 1-F_Y(q_{p^-})+\PP_P(A^c).
\]
These bounds hold for any random cdf $K$ and any tolerance $\varepsilon_n\geq0$.
Using $\PP_P(A^c)\leq\varepsilon_n$ from \eqref{eq:supp-monte-carlo-cdf-transfer} and
$|F_Y(t)-H(t)|\leq\|F_Y-H\|_\infty$ gives \eqref{eq:supp-monte-carlo-local-rejection-transfer}.
For continuous $F$, take $H=F$ and $p=1-\alpha$.
Since $F(q_s)=s$ for $s\in[0,1]$, the maximum in
\eqref{eq:supp-monte-carlo-local-rejection-transfer} is at most $\varepsilon_n$, giving
\eqref{eq:supp-monte-carlo-rejection-transfer}.
\end{proof}

\Needspace{4\baselineskip}
\begin{lemma}
\label{lem:supp-gaussian-quadratic-anticoncentration}
Let $Y$ and $\widetilde Y$ be $L^2$ limits of polynomials of degree at most
two in finitely many coordinates of a common sequence of independent
standard normal variables. If $\Var_G(Y)>0$, then $F_Y$ is continuous and, for every $\varepsilon>0$,
\[
 d_{\mathrm K}(\widetilde Y,Y)\lesssim\left(\frac{\E_G|\widetilde Y-Y|^2}{\Var_G(Y)}\right)^{1/4},\qquad
 \sup_t\PP_G\!\left(|Y-t|\leq\varepsilon\sqrt{\Var_G(Y)}\right)\lesssim\sqrt{\varepsilon},
\]
with universal implied constants.
\end{lemma}

\begin{proof}
The countable product Gaussian law is log-concave. The first bound follows from
\citet[Corollary~3.6]{Kosov2021} with $d=2$, $f=\widetilde Y$ and $g=Y$,
since total variation controls Kolmogorov distance. For $a<b$,
\[
 F_Y(b)-F_Y(a)=F_Y(b)-F_{Y+b-a}(b)\leq d_{\mathrm K}(Y+b-a,Y)\lesssim\left(\frac{(b-a)^2}{\Var_G(Y)}\right)^{1/4}.
\]
Thus $F_Y$ is continuous. Now take $a=t-\varepsilon\sqrt{\Var_G(Y)}$ and $b=t+\varepsilon\sqrt{\Var_G(Y)}$.
\end{proof}

\subsection{Gaussian quadratic comparison and multiplier bootstrap}
\label{subsec:supp-gaussian-pair-comparison}

Let $(\mathcal C_n)_{n\geq2}$ be a deterministic sequence of classes.
For each $n\geq2$ and $P\in\mathcal C_n$, let $W_i=W_{n,P,i}$, $i=1,\ldots,n$,
be i.i.d.\ square-integrable random elements of a separable real Hilbert space $\mathcal H$.
This setting includes scores in $\mathbb R^{d_n}$ for any sequence of dimensions $(d_n)$,
since appending zeros gives an isometric embedding into $\ell^2$.
We suppress the indices $n,P$ on the scores and all derived quantities unless needed.
All stochastic orders in this subsection are uniform over $P\in\mathcal C_n$ unless otherwise specified.
Set
\begin{equation}
\begin{aligned}
 \eta&\coloneqq \EP[W_1],
 &\mathsf M&\coloneqq \EP[W_1\otimes W_1],\\
 \mathsf C&\coloneqq \mathsf M-\eta\otimes\eta,
 &\sigma&\coloneqq \HSnorm{\mathsf M}>0,
 \qquad
 \Delta\coloneqq \frac{\sqrt{N}\|\eta\|^2}{\sigma}.
\end{aligned}
\label{eq:supp-square-integrable-pair-moments}
\end{equation}
Write $s\coloneqq\HSnorminline{\mathsf C}$.
Since $0\preceq\mathsf C\preceq\mathsf M$ and
$\mathsf M-\mathsf C=\eta\otimes\eta$, the triangle inequality gives
\begin{equation}
 0\leq1-\frac{s}{\sigma}
 \leq\frac{\|\eta\|^2}{\sigma}=\frac{\Delta}{\sqrt N}.
 \label{eq:supp-local-scale-equivalence}
\end{equation}
For $i\ne j$, put $h_{ij}\coloneqq \langle W_i,W_j\rangle$ and
\begin{equation}
 D^{\circ}\coloneqq \frac1{N}\sum_{i\ne j}h_{ij},
 \qquad V^{\circ}\coloneqq \sum_{i\ne j}h_{ij}^2.
\label{eq:supp-square-integrable-oracle-pairs}
\end{equation}
Let $\mathscr F_n\supseteq\sigma(W_1,\ldots,W_n)$ be a $\sigma$-field,
and let $\xi_1,\ldots,\xi_n\overset{\mathrm{i.i.d.}}{\sim}N(0,1)$
be independent of $\mathscr F_n$.
Here $\PP_P^\ast$ and $\EP^\ast$ condition on $\mathscr F_n$.
On $\{V^{\circ}>0\}$, define
\begin{equation}
 T^{\circ}\coloneqq \frac{ND^{\circ}}{\sqrt{2V^{\circ}}},
 \qquad
 T^{\circ\ast}\coloneqq \frac{\sum_{i\ne j}\xi_i\xi_jh_{ij}}{\sqrt{2V^{\circ}}}.
 \label{eq:supp-pair-studentized-statistics}
\end{equation}
Set both statistics to zero when $V^{\circ}=0$.
We call the law of $T^{\circ}$ under $P$ the sampling law and the law
of $T^{\circ\ast}$ given $\mathscr F_n$ the conditional multiplier law.

For a nonnegative trace-class operator ${\mathsf A}$, let ${G}_{\mathsf A}$ be a
centered Gaussian element with covariance ${\mathsf A}$. Define
\begin{equation}
 {Q}
 \coloneqq \frac{\|{G}_{\mathsf M}\|^2-\tr(\mathsf M)}
 {\sqrt2\,\sigma},\qquad
 {Q}^{\mathrm{loc}}
 \coloneqq \frac{\|{G}_{\mathsf C}+\sqrt{n-1}\eta\|^2
 -\tr(\mathsf C)}{\sqrt2\,\sigma}.
\label{eq:supp-pair-gaussian-comparison-laws}
\end{equation}
We call $Q$ the central form and $Q^{\mathrm{loc}}$ the local form.
The corresponding central and local comparison laws coincide when $\eta=0$.

Define the squared studentizer ratio and the statistic with population normalization by
\[
 R\coloneqq\frac{V^{\circ}}{N\sigma^2},\qquad
 S^{\circ}\coloneqq\frac{\sqrt N D^{\circ}}{\sqrt2\,\sigma}
 =\sqrt{R}\,T^{\circ}.
\]
The identity holds also when $V^{\circ}=0$.

\begin{lemma}
\label{lem:supp-full-pair-moments}
For the quantities in \eqref{eq:supp-square-integrable-oracle-pairs},
\begin{equation}
\begin{aligned}
 \EP[D^\circ]&=\|\eta\|^2,\qquad \EP[V^\circ]=N\sigma^2,\\
 \Var_P(D^\circ)&=\frac4n\langle\eta,\mathsf C\eta\rangle+\frac2N\HSnorm{\mathsf C}^2\leq\frac{4\sigma\|\eta\|^2}{n}+\frac{2\sigma^2}{N}.
\end{aligned}
\label{eq:supp-full-pair-moments}
\end{equation}
In particular, $\EP[R]=1$, $\EP[S^\circ]=\Delta/\sqrt2$ and $\Var_P(S^\circ)\leq1+2\Delta$.
\end{lemma}

Let $Y,Y'$ be independent copies of a square-integrable random element in
$\mathcal H$. For \mbox{$\sigma_Y\coloneqq\HSnorminline{\E[Y\otimes Y]}>0$}, set
\[
 \psi_c(x)\coloneqq x^2\min\{1,x^2/c^2\}\quad(c>0),\qquad
 H\coloneqq\frac{\langle Y,Y'\rangle}{\sigma_Y},\qquad
 \ell_n(Y)\coloneqq\{\E[\psi_n(H)]\}^{1/2}.
\]
Write $\ell\coloneqq\ell_n(W_1)$.
The uniform Lindeberg condition is
\begin{equation}
 \sup_{P\in\mathcal C_n}
 \frac{\EP[h_{12}^2\,\mathds 1\{|h_{12}|>\varepsilon n\sigma\}]}
      {\sigma^2}\to0
 \qquad\text{for every }\varepsilon>0.
 \label{eq:supp-pair-fourth-moment}
\end{equation}
Since $\E[H^2]=1$, we have $0<\ell_n(Y)\leq1$ and, for $0<\varepsilon\leq1$,
\[
 \varepsilon^2\E[H^2\,\mathds 1\{|H|>\varepsilon n\}]
 \leq\ell_n(Y)^2\leq\varepsilon^2+\E[H^2\,\mathds 1\{|H|>\varepsilon n\}].
\]
Thus \eqref{eq:supp-pair-fourth-moment} is equivalent to
$\sup_{P\in\mathcal C_n}\ell\to0$.

Here $C$ is universal and $C_K$ depends only on $K$.

\begin{theorem}
\label{thm:supp-spectral-compactification}
\begin{enumerate}[romanparts]
\item\label{item:supp-pair-studentization} \textup{Studentization.}
The following conditions are equivalent.
\begin{enumerate}[alphaparts,nosep]
\item\label{item:supp-studentizer-lindeberg}
The uniform Lindeberg condition \eqref{eq:supp-pair-fourth-moment} holds.
\item\label{item:supp-studentizer-probability}
$R\to1$ in probability uniformly over $P\in\mathcal C_n$.
\item\label{item:supp-studentizer-l1}
$\sup_{P\in\mathcal C_n}\EP[|R-1|]\to0$.
\end{enumerate}
Moreover,
\begin{equation}
 \EP|R-1|\leq C\ell^{1/2},\qquad \EP[1\wedge(R-1)^2]\leq C\ell.
 \label{eq:supp-pair-studentizer-consistency}
\end{equation}
\item\label{item:supp-pair-multiplier} \textup{Conditional multiplier law.}
Without any restriction on $\Delta$,
\begin{equation}
 \big\|d_{\mathrm K}^{\ast}(T^{\circ\ast},Q)\big\|_{L^2(P)}\leq C\ell^{1/4}.
 \label{eq:supp-pair-multiplier-comparison}
\end{equation}
\item\label{item:supp-pair-sampling} \textup{Sampling law.}
Let $Z$ denote either $S^\circ$ or $T^\circ$. If $\eta=0$, then for every $n\geq2$,
\[
 d_{\mathrm K}(Z,Q)\leq C\ell^{1/4}.
\]
The uniform local bounds use the bounded-separation condition
\begin{equation}
 \limsup_{n\to\infty}\sup_{P\in\mathcal C_n}\Delta<\infty.
 \label{eq:supp-pair-bounded-signal}
\end{equation}
For each fixed $K>0$, if $\Delta\leq K$ and $\sqrt N\geq2K$, then
\begin{align}
 d_{\mathrm K}(Z,Q^{\mathrm{loc}})&\leq C_K\ell^{1/8},
 \label{eq:supp-pair-observed-comparison}\\
 \sup_t\PP_G(t<Q^{\mathrm{loc}}\leq t+\varepsilon)&\leq C\sqrt\varepsilon
 \qquad(\varepsilon>0).
 \label{eq:supp-pair-local-anticoncentration}
\end{align}
Under \eqref{eq:supp-pair-bounded-signal}, both bounds hold uniformly for all
sufficiently large $n$ whenever $K$ exceeds the limit superior in
\eqref{eq:supp-pair-bounded-signal}.
\end{enumerate}
\end{theorem}

Under \eqref{eq:supp-pair-fourth-moment}, the error in approximating the
conditional multiplier law vanishes uniformly in $L^2(P)$.
If \eqref{eq:supp-pair-bounded-signal} also holds, the error in approximating
the sampling law vanishes uniformly. Under the null, the triangle inequality gives
\[
 \big\|d_{\mathrm K}^{\ast}(T^{\circ\ast},T^{\circ})\big\|_{L^2(P)}\leq C\ell^{1/4}.
\]
The equivalence in part~\textup{\ref*{item:supp-pair-studentization}} concerns the studentizer.
The sampling law of $T^\circ$ and the conditional multiplier law of $T^{\circ\ast}$
can both approximate the law of $Q$ even when $R$ fails to converge to one
in probability (see \Cref{ex:supp-inconsistent-studentizer}).

\begin{remark}
\label{rem:supp-pair-fourth-moment-sufficient}
For $n\geq2$, $2x^2-1\leq n^2\psi_n(x)=x^4\wedge n^2x^2\leq x^4$.
Since $\E[H^2]=1$, Cauchy--Schwarz and independence give
\begin{equation}
 \frac1n\leq\ell
 \leq \frac{\{\EP[h_{12}^4]\}^{1/2}}{n\sigma^2}
 \leq \frac{\EP\|W_1\|^4}{n\sigma^2}.
 \label{eq:supp-lindeberg-fourth-ratio}
\end{equation}
Thus, if $\EP[h_{12}^4]/\sigma^4$ is uniformly bounded, then $\ell\asymp n^{-1}$.
The error in approximating the conditional multiplier law is then
$O(n^{-1/4})$ in $L^2(P)$. For the sampling law, the approximation error
is $O(n^{-1/4})$ under the null and $O_K(n^{-1/8})$ for $\Delta\leq K$.

For a fixed square-integrable score law with $\sigma>0$, dominated convergence gives
$\ell\to0$ even if $\EP[h_{12}^4]=\infty$.

For the oracle scores $W_i=W_{\gamma_n,P}(O_i)$,
\eqref{eq:supp-pair-fourth-moment} coincides with \eqref{eq:pair-fourth-moment}.
For bounded kernels, \eqref{eq:supp-lindeberg-fourth-ratio} and $\EP[h_{12}^2]=\sigma^2$ give
\[
 \ell\leq\frac{\|h_{12}\|_\infty}{n\sigma}\leq\frac{M_\Psi^2}{n\gamma_n\sigma}.
\]
\end{remark}

The next theorem isolates the Gaussian comparison before studentization.

\begin{theorem}
\label{thm:supp-centered-pair-gaussian-comparison}
For $n\geq2$, let $X_1,\ldots,X_n$ be i.i.d.\ centered, square-integrable
random elements of a separable real Hilbert space $\mathcal H$.
Set $\mathsf A=\Cov_P(X_1)$, $s=\HSnorminline{\mathsf A}>0$ and $r=\ell_n(X_1)$.
For deterministic $\eta\in\mathcal H$ and $G_{\mathsf A}\sim N(0,\mathsf A)$, put
\begin{equation}
 U\coloneqq\frac{\sum_{i\ne j}\langle X_i+\eta,X_j+\eta\rangle}{\sqrt{2N}\,s},
 \qquad U^G\coloneqq\frac{\|G_{\mathsf A}+\sqrt{n-1}\,\eta\|^2-\tr(\mathsf A)}{\sqrt2\,s}.
 \label{eq:supp-hilbert-gaussian-comparison-variables}
\end{equation}
For each fixed $K>0$,
\begin{equation}
 d_{\mathrm K}(U,U^G)\leq
 \begin{cases}
 Cr^{1/4},&\eta=0,\\
 C_Kr^{1/8},&0<\sqrt N\|\eta\|^2\leq Ks.
 \end{cases}
 \label{eq:supp-lindeberg-fourth-conclusion}
\end{equation}
For every deterministic $\eta\in\mathcal H$ and $\varepsilon>0$,
$\sup_t\PP_G(|U^G-t|\leq\varepsilon)\leq C\sqrt\varepsilon$.
\end{theorem}

For bounded $\Delta$, studentization contributes at most $O_K(\ell^{1/4})$
to the Kolmogorov error (\Cref{lem:supp-sharp-studentization}\textup{\ref{item:supp-studentization-rate}}).
The worst-case local rate of order $u^{1/8}$ over $\ell\leq u$ is attained
even with population normalization (\Cref{ex:supp-sharp-sampling}).

\begin{proposition}
\label{prop:supp-sharp-rates}
Take the suprema over all square-integrable score laws on separable real Hilbert
spaces with $\sigma>0$, subject to the indicated restrictions. The laws may
depend on $n$ and $u$. The sampling bounds hold for each $Z\in\{S^\circ,T^\circ\}$.
\begin{enumerate}[romanparts]
\item\label{item:supp-sharp-null-rates}
For some universal $u_0>0$, uniformly over $2/n\leq u\leq u_0$,
\begin{equation}
 \begin{aligned}
 \sup_{\substack{\ell\leq u\\ \eta=0}}d_{\mathrm K}(Z,Q)
 &\asymp \sup_{\substack{\ell\leq u\\ \eta=0}}d_{\mathrm K}(S^\circ,T^\circ)
 \asymp u^{1/4},\\
 \sup_{\ell\leq u}\big\|d_{\mathrm K}^{\ast}(T^{\circ\ast},Q)\big\|_{L^2(P)}
 &\asymp \sup_{\substack{\ell\leq u\\ \eta=0}}\big\|d_{\mathrm K}^{\ast}(T^{\circ\ast},T^\circ)\big\|_{L^2(P)}
 \asymp u^{1/4}.
 \end{aligned}
 \label{eq:supp-sharp-null-rates}
\end{equation}
\item\label{item:supp-sharp-local-rates}
For each $K>0$, there is a $u_0(K)>0$ such that, uniformly over $2/n\leq u\leq u_0(K)$,
\begin{equation}
 \sup_{\ell\leq u,\,\Delta\leq K}d_{\mathrm K}(Z,Q^{\mathrm{loc}})
 \asymp_K u^{1/8}.
 \label{eq:supp-sharp-local-rates}
\end{equation}
\end{enumerate}
For the centered scores and deterministic shifts of \Cref{thm:supp-centered-pair-gaussian-comparison},
the suprema of $d_{\mathrm K}(U,U^G)$ over $r\leq u$ have orders $u^{1/4}$ and $u^{1/8}$
under the respective shift restrictions in \eqref{eq:supp-lindeberg-fourth-conclusion},
with the same ranges of $u$. Only the constants for $\eta\ne0$ may depend on $K$.
\end{proposition}

\Cref{ex:supp-sharp-multiplier} gives the lower bounds for studentization and
both multiplier comparisons. \Cref{ex:supp-sharp-sampling} gives the lower
bounds for the sampling laws and for \eqref{eq:supp-lindeberg-fourth-conclusion}.

\paragraph*{Spectral limits and quantiles}
We first compare the local and central laws as the standardized separation vanishes.

\begin{lemma}
\label{lem:supp-pair-vanishing-signal}
For the comparison laws in \eqref{eq:supp-pair-gaussian-comparison-laws},
\begin{equation}
 \sup_{P\in\mathcal C_n}\Delta\to0
 \quad\Longrightarrow\quad
 \sup_{P\in\mathcal C_n}d_{\mathrm K}(Q^{\mathrm{loc}},Q)\to0.
 \label{eq:supp-pair-vanishing-signal}
\end{equation}
\end{lemma}

List the positive eigenvalues of $\mathsf M$ in nonincreasing order with
multiplicities, appending zeros in finite rank. Along any sequence
$P_n\in\mathcal C_n$ or subsequence, write
\begin{equation}
 b_{n,j}\coloneqq \frac{\lambda_j(\mathsf M_{n,P_n})}{\sigma_{n,P_n}},
 \qquad j\geq1.
 \label{eq:supp-pair-spectral-profiles}
\end{equation}
For nonnegative $b=(b_j)_{j\geq1}\in\ell^2$ with $\|b\|_{\ell^2}\leq1$, define
\begin{equation}
 {Q}_b
 \coloneqq
 \sqrt{1-\|b\|_{\ell^2}^2}\,\zeta_0
 +\frac1{\sqrt2}\sum_{j\geq1}b_j(\zeta_j^2-1),
 \label{eq:supp-centered-spectral-limit}
\end{equation}
where $\zeta_j\overset{\mathrm{i.i.d.}}{\sim}N(0,1)$ for $j\geq0$. The series
converges in $L^2$ with $\Var_G({Q}_b)=1$.

\begin{proposition}
\label{prop:supp-spectral-limits}
\label{lem:supp-gaussian-quadratic-strict-interior}
\label{lem:supp-centered-spectral-limit}
\begin{enumerate}[romanparts]
\item\label{item:supp-spectral-support}
For every nonnegative $b\in\ell^2$ with $\|b\|_{\ell^2}\leq1$,
the support of $Q_b$ is an interval unbounded above. Its cdf is continuous
on $\mathbb R$ and strictly increasing on the interior of the support.
For $0<p<1$, the $p$-quantile of $Q_b$ is unique and lies in that interior.
\item\label{item:supp-spectral-convergence}
Along any sequence or subsequence as in \eqref{eq:supp-pair-spectral-profiles},
if $b_{n,j}\to b_j$ for every $j\geq1$, then
\[
 \|b\|_{\ell^2}\leq1,\qquad Q_{n,P_n}\xrightarrow{d}Q_b.
\]
\end{enumerate}
\end{proposition}

In particular, parts~\textup{\ref*{item:supp-spectral-support}} and
\textup{\ref*{item:supp-spectral-convergence}} imply
$d_{\mathrm K}(Q_{n,P_n},Q_b)\to0$.

\paragraph*{Normal approximation}
Let $Z\sim N(0,1)$ have cdf $\Phi$ and density $\phi$.
With $b_j=\lambda_j(\mathsf M)/\sigma$, write
\[
 \kappa\coloneqq\frac{\opnorm{\mathsf M}}{\sigma}=b_1,\qquad
 S_r\coloneqq\frac{\tr(\mathsf M^r)}{\sigma^r}=\sum_{j\geq1}b_j^r,
 \quad r=3,4,5.
\]

\begin{theorem}
\label{lem:supp-diffuse-gaussian-comparison}
\begin{enumerate}[romanparts]
\item\label{item:supp-central-normal-bounds}
The central form in \eqref{eq:supp-pair-gaussian-comparison-laws} satisfies
\begin{equation}
 \kappa^3\leq S_3\leq\kappa,\qquad
 \frac{S_3}{192}\leq d_{\mathrm K}(Q,Z)\leq C S_3,
 \label{eq:supp-diffuse-gaussian-berry-esseen}
\end{equation}
where $C$ is universal.
\item\label{item:supp-local-normal-equivalence}
Under \eqref{eq:supp-pair-bounded-signal}, the following conditions are equivalent.
\begin{gather}
 \sup_{P\in\mathcal C_n}\kappa\to0,
 \label{eq:supp-pair-spectral-diffuseness}\\
 \sup_{P\in\mathcal C_n}d_{\mathrm K}\!\left(Q^{\mathrm{loc}}-\Delta/\sqrt2,Z\right)\to0.
 \label{eq:supp-diffuse-local-normal-limit}
\end{gather}
\end{enumerate}
\end{theorem}

Under \eqref{eq:supp-pair-fourth-moment}, the reverse triangle inequality and
\Cref{thm:supp-spectral-compactification,lem:supp-diffuse-gaussian-comparison} give
\[
 \eqref{eq:supp-pair-spectral-diffuseness}\quad\Longleftrightarrow\quad
 \sup_{P\in\mathcal C_n}\big\|d_{\mathrm K}^{\ast}(T^{\circ\ast},Z)\big\|_{L^2(P)}\to0.
\]
If \eqref{eq:supp-pair-bounded-signal} also holds, they give
\[
 \eqref{eq:supp-pair-spectral-diffuseness}\quad\Longleftrightarrow\quad
 \sup_{P\in\mathcal C_n}d_{\mathrm K}\!\left(T^\circ-\Delta/\sqrt2,Z\right)\to0.
\]
Under the null, the latter convergence is a uniform central limit theorem (CLT).

\begin{proposition}
\label{cor:supp-gaussian-quadratic-expansion}
Let $F_Q(x)=\PP_G(Q\leq x)$. In part~\textup{\ref*{item:supp-gaussian-quadratic-cdf}},
$Q=\sum_j b_j(Z_j^2-1)/\sqrt2$ may have any real weights with $\sum_j b_j^2=1$,
where $Z_j\overset{\mathrm{i.i.d.}}{\sim}N(0,1)$ and $S_r=\sum_j b_j^r$ for integers $r\geq2$.
The constant $C$ is universal.
\begin{enumerate}[romanparts]
\item\label{item:supp-gaussian-quadratic-cdf}
$\displaystyle\sup_{x\in\mathbb R}\left|F_Q(x)-\Phi(x)
 -\frac{\sqrt2}{3}S_3(1-x^2)\phi(x)\right|\leq C S_4.$
\item\label{item:supp-gaussian-quadratic-distance}
For $b_j\geq0$, $\displaystyle\left|d_{\mathrm K}(Q,Z)-\frac{S_3}{3\sqrt\pi}\right|\leq C S_5.$
\end{enumerate}
The order $S_5$ in part~\textup{\ref*{item:supp-gaussian-quadratic-distance}} is sharp.
If the $m$ nonzero weights equal $m^{-1/2}$, then
\[
 d_{\mathrm K}(Q,Z)-\frac{S_3}{3\sqrt\pi}\asymp S_5=m^{-3/2}\qquad(m\to\infty).
\]
\end{proposition}

Since $S_5=\sum_j b_j^5\leq\kappa^2 S_3$,
part~\textup{\ref*{item:supp-gaussian-quadratic-distance}} gives, under
\eqref{eq:supp-pair-spectral-diffuseness},
\[
 d_{\mathrm K}(Q,Z)=\frac{S_3}{3\sqrt\pi}
 \{1+O(\kappa^2)\}\quad\text{uniformly over }P\in\mathcal C_n.
\]

Under the null, if $\ell^{1/4}=o(S_3)$ uniformly over $P\in\mathcal C_n$, then
\[
 \big\|d_{\mathrm K}^{\ast}(T^{\circ\ast},T^\circ)\big\|_{L^2(P)}
 =o\big(d_{\mathrm K}(T^\circ,Z)\big)
\]
uniformly over the same class. Indeed, \Cref{thm:supp-spectral-compactification,lem:supp-diffuse-gaussian-comparison}
and the triangle inequality bound the left side by $C\ell^{1/4}$ and
$d_{\mathrm K}(T^\circ,Z)$ from below by $S_3/192-C\ell^{1/4}$.
\Cref{prop:oracle-ridge-accuracy}\textup{\ref{item:supp-oracle-ridge-accuracy}}
proves this comparison at the minimax ridge
without requiring $\ell^{1/4}=o(S_3)$.

\paragraph*{Related work on U-statistics and Gaussian quadratic forms}
For centered inner-product kernels with all pairs retained, the sufficient
conditions for the CLT of \citet{LoweandTerveer2021} include a pairwise
Lindeberg condition as in \eqref{eq:supp-pair-fourth-moment} and a
contraction condition equivalent to $S_4\to0$.
\citet[Corollary~2.6]{Xuetal2015L2} approximate sums of inner products of
centered high-dimensional vectors by Gaussian quadratic forms under
growth conditions on normalized $(2+\delta)$-moments.
\citet[Theorem~2]{Huangetal2023} allow more general kernels, and
\citet[Proposition~8]{HuangAusternOrbanz2025} treat higher-order
U-statistics with a dominant Hoeffding component. Both use $L^\nu$
approximations for some $\nu>2$.
For centered, square-integrable Hilbert-space scores and the shifts in
\eqref{eq:supp-lindeberg-fourth-conclusion},
\Cref{thm:supp-centered-pair-gaussian-comparison} bounds the Kolmogorov
error in terms of $r=\ell_n(X_1)$ without requiring spectral diffuseness
or convergence of the normalized spectrum.

\citet[Theorem~3.1]{DehlingandMikosch1994} established conditional weak
convergence of a weighted bootstrap for a fixed square-integrable
degenerate kernel. For maxima of canonical U-statistics with positive
semidefinite kernels, \citet[Section~4]{CaiandHu2026} use centered Gram
matrices for multiplier calibration. Their observed statistics use all
pairs in the numerators and disjoint pairs to estimate the scales.
For a single inner-product kernel, our observed and multiplier statistics
share the same off-diagonal entries and the same scale estimate based
on all pairs. \Cref{thm:supp-spectral-compactification} characterizes
uniform relative consistency of this estimate by
\eqref{eq:supp-pair-fourth-moment} and bounds
$\|d_{\mathrm K}^{\ast}(T^{\circ\ast},Q)\|_{L^2(P)}$ by
$C\ell^{1/4}$ for all $\Delta$.

In a two-sample mean problem, \citet{WangandXu2022} approximate power
by shifting the Gaussian quadratic reference for the null law when the
standardized linear term is negligible.
\citet[Theorem~3.1]{Wang2026Noncentral} characterizes when this shift
approximates the noncentral Gaussian reference in Kolmogorov distance.
Under moment conditions, Corollary~A.5 of the same paper compares the
scaled squared norm of the sample mean difference with a noncentral
Gaussian quadratic form.
Under \eqrefs{eq:supp-pair-fourth-moment,eq:supp-pair-bounded-signal},
\Cref{thm:supp-spectral-compactification}\textup{\ref{item:supp-pair-sampling}}
approximates the sampling law of $T^\circ$ uniformly by the law of
$Q^{\mathrm{loc}}$. The variance of its linear term,
\[
 \Var_G\!\left(\frac{\sqrt{2(n-1)}}{\sigma}
 \langle G_{\mathsf C},\eta\rangle\right)
 =\frac{2(n-1)}{\sigma^2}\langle\eta,\mathsf C\eta\rangle,
\]
can depend on the signal direction and need not vanish for bounded $\Delta$.

\citet[Theorem~1]{HuangandOrbanz2024} give examples of slow approximation
by a centered chi-square variable plus an independent Gaussian term.
For a fixed law and a fixed kernel of Hoeffding rank two with finite third
absolute moment, \citet[Theorem~2.1 and Theorem~2.2]{Liuetal2026Degenerate}
obtain a bound of order $n^{-\min\{q,3\}/6}$, sharp in general for each
spectral rank $q$ of the second Hoeffding projection.
In \Cref{prop:supp-sharp-rates}, the score law and spectrum may vary with
$n$ and $u$. Over the classes $\ell\leq u$ and ranges of $u$ in
\eqrefs{eq:supp-sharp-null-rates,eq:supp-sharp-local-rates},
the worst-case sampling errors have orders $u^{1/4}$ for $Q$ under the
null and $u^{1/8}$ for $Q^{\mathrm{loc}}$ under $\Delta\leq K$ for fixed $K>0$.
\citet[Proposition~3.2]{Wang2026Noncentral} uses a shrinking eigenvalue
to bound the error of the shifted central law from below.
In \Cref{ex:supp-sharp-sampling}, rare observations in a direction with
a shrinking eigenvalue yield the $u^{1/8}$ lower bound for the sampling
approximation by $Q^{\mathrm{loc}}$ even with population normalization.

The limit in \Cref{prop:supp-spectral-limits}\textup{\ref{item:supp-spectral-convergence}}
has the form described by \citet[Theorem~3.1]{NourdinandPoly2012}
and obtained for a two-sample statistic by \citet{WangandXu2022}.
The limiting coefficients determine the quadratic component and leave
variance $1-\|b\|_{\ell^2}^2$ for the independent Gaussian component.
\citet{Xuetal2015L2} identify spectral diffuseness as the criterion for
asymptotic normality of the central form.
Under \eqref{eq:supp-pair-bounded-signal},
\Cref{lem:supp-diffuse-gaussian-comparison}\textup{\ref{item:supp-local-normal-equivalence}}
gives the same criterion for uniform normal approximation of
$Q^{\mathrm{loc}}-\Delta/\sqrt2$.

For $Q$, the two-sided order $S_3$ in \eqref{eq:supp-diffuse-gaussian-berry-esseen}
also follows from \citet[Theorem~2.1(a)]{Bobkov2023} by truncation and
renormalization. We use the Edgeworth expansion for weighted sums
\citep[Section~5.2]{Bobkov2020} to obtain
$d_{\mathrm K}(Q,Z)=S_3/(3\sqrt\pi)+O(S_5)$ for nonnegative weights,
with a sharp remainder (\Cref{cor:supp-gaussian-quadratic-expansion}).
The odd second correction vanishes at zero, where the first correction
attains its maximum absolute value. Balancing the $O(S_4)$ slope of the second
correction against the quadratic decrease of the first contributes at most
$O(S_4^2/S_3)$, and $S_4^2\leq S_3 S_5$.

\paragraph*{Proof strategy for \Cref{thm:supp-centered-pair-gaussian-comparison}}
Gaussian replacement arguments with smoothed indicators use bounds on their
derivatives to control Taylor remainders
\citep{Xuetal2015L2,Huangetal2023,HuangAusternOrbanz2025}.
For example, the bound in \citet[equation~(61)]{Wang2026Noncentral} involves
$\|f'''\|_\infty$, which scales as $\varepsilon^{-3}$ for a smooth cutoff
of width $\varepsilon$.
For high-dimensional rectangles, \citeauthor{Chernozhukovetal2022CLT}
use a multiplier bootstrap with third-moment matching
\citeyearpar[Section~4]{Chernozhukovetal2022CLT} and bound derivatives of
smoothed indicators in expectation using boundary probabilities
\citeyearpar[Lemma~A.1]{Chernozhukovetal2026Sharp}.

We apply Lindeberg replacement to characteristic functions. At each step,
integrating over the Gaussian increments already introduced preserves the
spectral decay in the Taylor remainder. After cancellation through second
order, we split the increments at a frequency-dependent threshold
(\Cref{lem:supp-one-step-gaussian-replacement}). For small increments,
we isolate the cubic term at the expansion point to retain its Gaussian
damping factor and bound the fourth-order remainder. For large increments,
a second-order bound suffices. This truncation requires only second moments.

Let $\lambda_1\geq\lambda_2\geq\cdots$ be the eigenvalues of $\mathsf A/s$.
The same spectral integral controls the smoothing and replacement errors.
For $\sqrt N\|\eta\|^2\leq Ks$ and frequency cutoff $1\leq L\leq r^{-1/4}$,
\Cref{lem:supp-shifted-characteristic-functions} and the proof of
\Cref{lem:supp-sharp-shift}\textup{\ref{item:supp-shift-comparison}} give
\[
 d_{\mathrm K}(U,U^G)
 \lesssim_K \big(L^{-1}+\sqrt r\,L\big)
 \int_0^L\prod_j(1+2t^2\lambda_j^2)^{-1/4}\,\mathrm dt.
\]
The integral is $O(\sqrt L)$ in general and $O(1)$ when $\lambda_1\leq1/2$.
Taking $L=r^{-1/4}$ balances the two terms and gives $O_K(r^{1/8})$
and $O_K(r^{1/4})$, respectively.

For $\eta=0$ and $\lambda_1>1/2$, we obtain the $r^{1/4}$ rate by applying
Stein's method to the standardized sum along a leading eigenvector before
squaring it. With $c=\lambda_1/\sqrt2$, the inequality $c(x^2-1)+y\leq t$
restricts the leading coordinate $x$ to an interval that shrinks to a point
as the residual $y$ increases to $t+c$. Our bounds on the $y$-derivatives
of the Stein solution retain the dependence on $|t+c-y|$. We use the conditional interval
bounds in \Cref{lem:supp-sharp-interval} to control the resulting weighted
expectations. We then compare the residual and its Gaussian counterpart
after convolution with the law of $c(Z^2-1)$ for an independent $Z\sim N(0,1)$.

Under local alternatives, a shift along an eigendirection with normalized
eigenvalue $\lambda$ can induce a linear coefficient of order $\sqrt\lambda$
in $U^G$, whereas the quadratic coefficient is of order $\lambda$.
\Cref{ex:supp-sharp-sampling} attains the slower worst-case rate in
\Cref{prop:supp-sharp-rates} even when $X_i\overset d=-X_i$.

\subsection{Proofs of the Gaussian quadratic comparison results}
\label{subsec:supp-gaussian-pair-proofs}

We compare squared eigenvalues for the multiplier law and replace one observation
at a time by a Gaussian increment for the sampling law. The conditional interval
bound in \Cref{lem:supp-sharp-interval} controls the leading coordinate,
studentization and the approximation at the minimax ridge.

\subsubsection{Pair moments and relative consistency}
\label{subsec:supp-studentization-multiplier-proofs}

The row sums of squared inner products control both the relative error of
the studentizer and the diagonal terms in \Cref{lem:supp-empirical-squared-spectrum}.
The scores need not be centered.

For $c>0$ and $u\geq0$,
\[
 \tfrac12\psi_c(\sqrt u)\leq\frac{u^2}{c^2+u}
 \leq\psi_c(\sqrt u)=u(1\wedge u/c^2).
\]
Since $u\mapsto u^2/(c^2+u)$ is convex, conditional Jensen's inequality gives
\begin{equation}
 \psi_c\!\left(\sqrt{\E[U\mid\mathscr G]}\right)
 \leq2\E[\psi_c(\sqrt U)\mid\mathscr G]\quad\text{a.s.}
 \label{eq:supp-conditional-truncation}
\end{equation}
for any nonnegative integrable $U$ and any $\sigma$-field $\mathscr G$.

For the next two lemmas, put $F(u)\coloneqq\psi_1(\sqrt u)=u(1\wedge u)$ for $u\geq0$.
If $U_1,\ldots,U_m$ are independent, nonnegative and integrable, then for $T=\sum_j U_j$,
\begin{equation}
 \max\Big\{\tfrac12 F(\E T),\sum_j\E[F(U_j)]\Big\}
 \leq\E[F(T)]\leq F(\E T)+\sum_j\E[F(U_j)].
 \label{eq:supp-nonnegative-truncated-sum}
\end{equation}
The lower bounds follow from \eqref{eq:supp-conditional-truncation} and $F(T)=\sum_jU_j(1\wedge T)\geq\sum_j F(U_j)$.
For the upper bound, use $1\wedge(a+b)\leq(1\wedge a)+(1\wedge b)$ for $a,b\geq0$, independence and Jensen's inequality for $x\mapsto1\wedge x$ to obtain
\[
 \E[F(T)]-\sum_j\E[F(U_j)]
 \leq\sum_j\E[U_j]\,\E[1\wedge(T-U_j)]\leq(\E T)(1\wedge\E T).
\]
The same proof applies with all expectations conditional on $\mathscr G$ if the $U_j$ are conditionally independent given $\mathscr G$.

\Needspace{3\baselineskip}
\begin{lemma}
\label{lem:supp-replacement-moments}
Let $W,W'$ be independent copies of a square-integrable random element in a
separable real Hilbert space $\mathcal H$. Let $\mathsf M\coloneqq\E[W\otimes W]$,
$\sigma\coloneqq\HSnorminline{\mathsf M}>0$ and $n\geq2$. Set
\[
 H\coloneqq\frac{\langle W,W'\rangle}{\sigma},\qquad
 q\coloneqq\E[H^2\mid W]=\frac{\langle W,\mathsf M W\rangle}{\sigma^2},\qquad
 \ell\coloneqq\ell_n(W).
\]
\begin{enumerate}[romanparts]
\item\label{item:supp-weighted-moments} \textup{Weighted second moments.}
For $0\leq w=w(W)\leq1$, write $\mathsf M_w\coloneqq\E[wW\otimes W]$. Then
\[
 \frac1n\leq\ell,\qquad
 \frac{\HSnorm{\mathsf M_w}^2}{\sigma^2}\leq\ell^2+n\ell\,\E[w^2].
\]
For any nonnegative self-adjoint $\mathsf D$ with $\HSnorminline{\mathsf D}=1$,
take $q_{\mathsf D}=\langle W,\mathsf D W\rangle/\sigma$ and
$w=\min\{1,q_{\mathsf D}/n\}$. Then
\begin{equation}
 n\E\!\left[\psi_1\!\left(\frac{\|\mathsf D^{1/2}W\|}{\sqrt{n\sigma}}\right)\right]
 =\E[q_{\mathsf D}w]\leq\frac{\HSnorm{\mathsf M_w}}{\sigma}\leq\sqrt3\,\ell.
 \label{eq:supp-weighted-second-moment-bound}
\end{equation}
In particular, $q_{\mathsf D}=q$ for $\mathsf D=\mathsf M/\sigma$.

\item\label{item:supp-row-sums} \textup{Row sums and relative consistency.}
For independent copies $W_1,\ldots,W_n$ of $W$, put
$H_{ij}=\langle W_i,W_j\rangle/\sigma$ and
\[
 R_i\coloneqq\frac1N\sum_{j\ne i}H_{ij}^2,\qquad
 R=\sum_iR_i,\qquad
 \tau_n(W)\coloneqq\max\big\{\ell^2,\E[q(1\wedge q/n)]\big\}.
\]
Then $1/n\leq\tau_n(W)\leq\min\{1,\sqrt3\,\ell\}$ and, with universal constants,
\[
 \E\sum_i R_i(1\wedge R_i)
 \asymp\tau_n(W)
 \asymp\frac1n+\E[(\sqrt R-1)^2].
\]
\end{enumerate}
\end{lemma}

\begin{proof}
\emph{Part~\textup{\ref*{item:supp-weighted-moments}}.}
For $u\geq0$ and $c^2\geq2$, we have $c^2\psi_c(\sqrt u)=u^2\wedge c^2u\geq2u-1$ since $(u-1)^2\geq0$ and $c^2u\geq2u$. Thus
\[
 n^2\ell^2\geq2\E[H^2]-1=1,\qquad n\E[q(1\wedge q/n)]\geq2\E[q]-1=1.
\]
Write $w'=w(W')$. Since $H^2\leq\psi_n(H)+n\sqrt{\psi_n(H)}$ and
$0\leq ww'\leq1$, independence and Cauchy--Schwarz give
\[
 \frac{\HSnorm{\mathsf M_w}^2}{\sigma^2}
 =\E[H^2ww']
 \leq\ell^2+n\ell\{\E[w^2(w')^2]\}^{1/2}
 =\ell^2+n\ell\,\E[w^2].
\]
For $w=1\wedge(q_{\mathsf D}/n)$, we have $nw\leq q_{\mathsf D}$, so
\[
 n\E[w^2]\leq\E[q_{\mathsf D}w]
 =\frac{\langle\mathsf D,\mathsf M_w\rangle_{\mathrm{HS}}}{\sigma}
 \leq\frac{\HSnorm{\mathsf M_w}}{\sigma}.
\]
Substitution and $2xy\leq x^2+y^2$ give
\[
 \frac{\HSnorm{\mathsf M_w}^2}{\sigma^2}\leq\ell^2+\ell\frac{\HSnorm{\mathsf M_w}}{\sigma}\leq\frac32\ell^2+\frac12\frac{\HSnorm{\mathsf M_w}^2}{\sigma^2}.
\]
Rearranging and using $n\psi_1(\sqrt{q_{\mathsf D}/n})=q_{\mathsf D}w$ gives \eqref{eq:supp-weighted-second-moment-bound}.

\emph{Part~\textup{\ref*{item:supp-row-sums}}.}
The lower bound on $\tau_n(W)$ follows from the second inequality at the
start of the proof of part~\textup{\ref*{item:supp-weighted-moments}}.
For the upper bound, apply \eqref{eq:supp-weighted-second-moment-bound}
with $\mathsf D=\mathsf M/\sigma$ and use $\ell\leq1$ and $\E q=1$.
Given $W_1$, the summands $H_{1j}^2/N$ of $R_1$ are independent with $\E[R_1\mid W_1]=q_1/n$ for $q_1=\E[H_{12}^2\mid W_1]$.
By exchangeability and \eqref{eq:supp-nonnegative-truncated-sum} conditional on $W_1$,
\[
 \begin{aligned}
 J&\coloneqq\E\sum_i F(R_i)=\E[H_{12}^2(1\wedge R_1)]=n\E[F(R_1)]\\
 &\asymp n\E[F(q_1/n)]+N\E[F(H^2/N)]
 =\E[q(1\wedge q/n)]+\E[\psi_{\sqrt N}(H)]\asymp\tau_n(W),
 \end{aligned}
\]
since $n^2/2\leq N\leq n^2$ implies $\psi_n\leq\psi_{\sqrt N}\leq2\psi_n$.

To compare $\E[(\sqrt R-1)^2]$ with $J$ via $\Cov(R,f(R))$, set $f(x)=x\wedge3$ and
\[
 R_-\coloneqq\frac1N\sum_{\substack{i\ne j\\i,j\geq3}}H_{ij}^2,\qquad R_-\indep H_{12},\qquad R_1\leq R-R_-\leq2(R_1+R_2).
\]
For $x\geq0$, $\mathds 1\{x>2\}\leq(x-1)(f(x)-1)$ since the factors have the same sign and both exceed one when $x>2$. As $\E R=1$,
\[
 \PP(R_->2)\leq\PP(R>2)\leq\E[(R-1)(f(R)-1)]=\Cov(R,f(R))\asymp\E[(\sqrt R-1)^2].
\]
For the last comparison, $(x-1)(f(x)-1)$ equals $(\sqrt x+1)^2(\sqrt x-1)^2$ for $0\leq x\leq3$ and $2(x-1)\asymp x\asymp(\sqrt x-1)^2$ for $x>3$.
Since $f(R)-f(R_-)=(R-R_-)\wedge(3-R_-)_+$ and $3-R_-\geq1$ on $\{R_-\leq2\}$,
\[
 (1\wedge R_1)-\mathds 1\{R_->2\}\leq f(R)-f(R_-)\leq3\sum_{i=1}^2(1\wedge R_i).
\]
Multiply by $H_{12}^2$ and take expectations. By exchangeability and $H_{12}\indep R_-$,
\[
 \begin{aligned}
 J-\PP(R_->2)&\leq\E[H_{12}^2\{f(R)-f(R_-)\}]=\E[Rf(R)]-\E[f(R_-)]\\
 &=\Cov(R,f(R))+\E[f(R)-f(R_-)]\leq6J.
 \end{aligned}
\]
Since $0\leq\E[f(R)-f(R_-)]\leq2\E[R_1+R_2]=4/n$ and $\PP(R_->2)\leq\Cov(R,f(R))$,
\[
 \Cov(R,f(R))\leq6J,\qquad J\leq2\Cov(R,f(R))+4/n.
\]
The result follows from $1/n\leq\tau_n(W)\asymp J$.
\end{proof}

\begin{proof}[Proof of \Cref{lem:supp-full-pair-moments}]
Independence gives $\EP[h_{12}]=\|\eta\|^2$ and $\EP[h_{12}^2]=\tr(\mathsf M^2)=\sigma^2$.
Summing over ordered pairs gives the Hoeffding decomposition
\[
 D^\circ-\|\eta\|^2=\frac2n\sum_i\langle W_i-\eta,\eta\rangle+\frac2N\sum_{i<j}\langle W_i-\eta,W_j-\eta\rangle.
\]
Each cross product has mean zero since some centered observation occurs only once. Hence
\[
 \begin{aligned}
 \Var_P(D^\circ)&=\frac4n\EP[\langle W_1-\eta,\eta\rangle^2]+\frac2N\EP[\langle W_1-\eta,W_2-\eta\rangle^2]\\
 &=\frac4n\langle\eta,\mathsf C\eta\rangle+\frac2N\HSnorm{\mathsf C}^2\leq\frac{4\sigma\|\eta\|^2}{n}+\frac{2\sigma^2}{N},
 \end{aligned}
\]
where the inequality follows from
$\opnorm{\mathsf C}\leq\HSnorminline{\mathsf C}\leq\sigma$.
The normalized means follow by definition, and $\Var_P(S^\circ)\leq1+2(\sqrt N/n)\Delta\leq1+2\Delta$.
\end{proof}

\begin{proof}[Proof of \Cref{thm:supp-spectral-compactification}\textup{\ref{item:supp-pair-studentization}}]
Since $\EP[R]=1$ by \Cref{lem:supp-full-pair-moments}, the positive and negative parts of $R-1$ have equal means.
Thus $\EP[|R-1|]=2\EP[(1-R)_+]$, with $(1-R)_+^2\leq1\wedge(R-1)^2$.
For $x\geq0$, \mbox{$1\wedge|x-1|=|(x\wedge2)-1|\leq(1+\sqrt2)|\sqrt x-1|$}.
Hence Cauchy--Schwarz and \Cref{lem:supp-replacement-moments}\textup{\ref{item:supp-row-sums}} give
\begin{equation}
 \tfrac14\{\EP[|R-1|]\}^2\leq\EP[1\wedge(R-1)^2]\lesssim\EP[(\sqrt R-1)^2]\lesssim\tau_n(W_1)\lesssim\ell.
 \label{eq:supp-studentizer-l1}
\end{equation}
This proves \eqref{eq:supp-pair-studentizer-consistency}.
Recall that \textup{\ref{item:supp-studentizer-lindeberg}} is equivalent to $\sup_{P\in\mathcal C_n}\ell\to0$. For $0<\delta\leq1$,
\[
 \delta^2\PP_P(|R-1|>\delta)\leq\EP[1\wedge(R-1)^2]\leq\delta^2+\PP_P(|R-1|>\delta).
\]
Together with \eqref{eq:supp-studentizer-l1}, the left inequality gives
\textup{\ref{item:supp-studentizer-lindeberg}}~$\Rightarrow$~\textup{\ref{item:supp-studentizer-probability}} and the right gives
\textup{\ref{item:supp-studentizer-probability}}~$\Rightarrow$~\textup{\ref{item:supp-studentizer-l1}}.
Finally, \Cref{lem:supp-replacement-moments}\textup{\ref{item:supp-row-sums}} and $(\sqrt x-1)^2\leq|x-1|$ for $x\geq0$ give
\[
 \ell^2\leq\tau_n(W_1)\lesssim\frac1n+\EP[(\sqrt R-1)^2]\leq\frac1n+\EP[|R-1|],
\]
which proves \textup{\ref{item:supp-studentizer-l1}}~$\Rightarrow$~\textup{\ref{item:supp-studentizer-lindeberg}}.
\end{proof}

\subsubsection{Truncation and smoothing}

\begin{lemma}
\label{lem:supp-truncated-moments}
Let $c>0$.
\begin{enumerate}[romanparts]
\item\label{item:supp-truncated-scaling}
\textup{Scaling and addition.} For all $x,y,t\in\mathbb R$,
\[
 \psi_c(tx)\leq(t^2\vee t^4)\psi_c(x),\qquad
 \psi_c(x+y)\leq16\{\psi_c(x)+\psi_c(y)\}.
\]

\item\label{item:supp-truncated-conditional}
\textup{Conditional moments and Gaussian comparison.}
For any real $Z\in L^2$ and any $\sigma$-field $\mathscr G$,
\begin{equation}
 \E[\psi_c(\E[Z\mid\mathscr G])]
 \leq\E\!\left[\psi_c\!\left(\sqrt{\E[Z^2\mid\mathscr G]}\right)\right]
 \leq2\E[\psi_c(Z)].
 \label{eq:supp-sharp-jensen}
\end{equation}
The bound between the outer terms also holds for integrable $Z$.
If $\E[V^2]=v\coloneqq\E[Z^2]$ and $\E[V^4]\leq3v^2$ (as for $V\sim N(0,v)$), then
\begin{equation}
 \E[\psi_c(V)]\leq v\wedge(3v^2/c^2)\leq3\psi_c(\sqrt v)\leq6\E[\psi_c(Z)].
 \label{eq:supp-gaussian-truncated-projection}
\end{equation}

\item\label{item:supp-truncated-sums}
\textup{Independent sums.} Let $Z_1,\ldots,Z_m$ be independent centered
square-integrable real random variables and put $v=\sum_{j=1}^m\E[Z_j^2]$.
Then
\[
 \E\!\left[\psi_c\!\left(\sum_j Z_j\right)\right]
 \leq6v(1\wedge v/c^2)+2\sum_j\E[\psi_c(Z_j)].
\]
\end{enumerate}
\end{lemma}

\begin{proof}
\emph{Part~\textup{\ref*{item:supp-truncated-scaling}}.}
The identity $\psi_c(x)=x^2\wedge(x^4/c^2)$ gives the scaling bound and monotonicity in $|x|$.
For the sum, use $|x+y|\leq2\max\{|x|,|y|\}$ and scale by $2$.

\emph{Part~\textup{\ref*{item:supp-truncated-conditional}}.}
For \eqref{eq:supp-sharp-jensen}, use conditional Cauchy--Schwarz and monotonicity, then take expectations in \eqref{eq:supp-conditional-truncation} with $U=Z^2$.
For $Z\in L^1\setminus L^2$, $\E[\psi_c(Z)]=\infty$ since $Z^2\leq c^2+\psi_c(Z)$.
For \eqref{eq:supp-gaussian-truncated-projection}, use $\psi_c(V)\leq V^2\wedge(V^4/c^2)$ and apply \eqref{eq:supp-sharp-jensen} with the trivial $\sigma$-field.

\emph{Part~\textup{\ref*{item:supp-truncated-sums}}.}
Since $\psi_c(x)=c^2\psi_1(x/c)$, it suffices to take $c=1$.
Put $S=\sum_jZ_j$ and $T=\sum_j Z_j^2$. Independence and centering give
\[
 \E[S^2]=\E T=v,\qquad
 \E[(S^2-T)^2]=4\E\Big[\Big(\sum_{j<k}Z_jZ_k\Big)^2\Big]
 =4\sum_{j<k}\E[Z_j^2]\E[Z_k^2]\leq2v^2.
\]
Since $\sqrt{F(x)}=x\wedge\sqrt x$ is $1$-Lipschitz on $[0,\infty)$, $F(S^2)\leq2F(T)+2(S^2-T)^2$.
Thus \eqref{eq:supp-nonnegative-truncated-sum} with $U_j=Z_j^2$ gives
\[
 \E[\psi_1(S)]\leq v\wedge\{2\E[F(T)]+4v^2\}
 \leq2\E[F(T)]+4F(v)\leq6F(v)+2\sum_j\E[\psi_1(Z_j)].
\]
\end{proof}

In the setting of \Cref{lem:supp-replacement-moments} with $\sigma=1$, let $v$ be a unit vector and $\chi(W)$ a measurable weight in $[0,1]$.
Put $a=\langle W,v\rangle$, $Y=\chi(W)(W-av)$, $\mathsf B=\E[Y\otimes Y]$ and $\delta=\HSnorminline{\mathsf B}$.
If $\delta>0$, then
\begin{equation}
 \delta^2\tau_n(Y)\lesssim\ell_n(W),\qquad
 \delta\ell_n(Y)\lesssim\sqrt{\ell_n(W)}.
 \label{eq:supp-projected-truncated-moments}
\end{equation}

\begin{proof}
Since $0\preceq\mathsf B\preceq(I-v\otimes v)\mathsf M(I-v\otimes v)$, we have $\delta\leq1$.
Since $\mathsf Bv=0$, $q_Y=\langle Y,\mathsf B Y\rangle/\delta^2$ satisfies $\delta q_Y\leq q_{\mathsf D}$ for $\mathsf D=\mathsf B/\delta$.
By \Cref{lem:supp-replacement-moments}\textup{\ref{item:supp-weighted-moments}},
\[
 \delta^2\E[q_Y(1\wedge q_Y/n)]\leq\E[q_{\mathsf D}(1\wedge q_{\mathsf D}/n)]\lesssim\ell.
\]
Use primes for independent copies and put $T=\langle Y,Y'\rangle$, $w=1\wedge(a^2/n)$ and $A=\{w<1,\,w'<1\}$.
By \Cref{lem:supp-replacement-moments}\textup{\ref{item:supp-weighted-moments}} with $\mathsf D=v\otimes v$,
\[
 \E[a^2w]\leq\HSnorm{\mathsf M_w}\lesssim\ell,\qquad
 \E[wT^2]=\E[w\langle Y,\mathsf B Y\rangle]\leq\langle\mathsf M_w,\mathsf B\rangle_{\mathrm{HS}}\lesssim\delta\ell.
\]
On $A$, $\psi_n(aa')=a^2w(a')^2w'$. Since $|T|\leq|H-aa'|$, \Cref{lem:supp-truncated-moments}\textup{\ref{item:supp-truncated-scaling}} gives
\[
 \E[\mathds 1_A\psi_n(T)]\lesssim\E[\psi_n(H)]+(\E[a^2w])^2\lesssim\ell^2.
\]
Now $\delta^2\psi_n(T/\delta)\leq T^2\wedge\{\psi_n(T)/\delta^2\}\leq |T|\sqrt{\psi_n(T)}/\delta$.
Using $\mathds 1_{A^c}\leq w+w'$, Cauchy--Schwarz and $\E[T^2]=\delta^2$, we obtain
\[
 \delta^2\ell_n(Y)^2\leq2\E[wT^2]+\delta^{-1}\E[\mathds 1_A|T|\sqrt{\psi_n(T)}]
 \leq2\E[wT^2]+\{\E[\mathds 1_A\psi_n(T)]\}^{1/2}\lesssim\ell.
\]
The two bounds give \eqref{eq:supp-projected-truncated-moments} by the definition of $\tau_n(Y)$.
\end{proof}

For a random element $Y$ in a separable real Hilbert space $\mathcal H$, write
\[
 \varphi_Y(x)\coloneqq\E[e^{\mathrm i\langle x,Y\rangle}],\qquad
 \varphi_{\langle x,Y\rangle}(t)=\varphi_Y(tx),\qquad x\in\mathcal H,\quad t\in\mathbb R.
\]
Thus $\varphi_{G_{\mathsf A}}(x)=e^{-\|\mathsf A^{1/2}x\|^2/2}$.
For real $Y$, put $\omega_Y(h)\coloneqq\sup_{z\in\mathbb R}\PP(z<Y\leq z+h)$, $h>0$.

\begin{lemma}
\label{lem:supp-smoothing}
For real-valued $X,Y$ and $L>0$,
\begin{equation}
\begin{aligned}
 d_{\mathrm K}(X,Y)
 &\leq C\left\{\omega_Y(1/L)
 +\int_0^L|\varphi_X(t)-\varphi_Y(t)|\,\frac{\mathrm d t}{t}\right\},\\
 \omega_Y(1/L)
 &\leq\frac{C}{L}\int_0^L|\varphi_Y(t)|\,\mathrm d t,
\end{aligned}
 \label{eq:supp-sharp-smoothing}
\end{equation}
where $C$ is universal. The first integral may be infinite.
\end{lemma}

\begin{proof}
For $h>0$, monotonicity of the cdf $F_Y$ gives
\[
 \sup_{x\in\mathbb R,\,|u|\leq h}|F_Y(x+u)-F_Y(x)|
 =\sup_{x\in\mathbb R}\{F_Y(x+h)-F_Y(x)\}
 =\omega_Y(h).
\]
The first bound follows from \citet[Corollary~2.3, (2.6)]{Bobkov2016}
with $T=L$, and the second from the concentration bound immediately
after (2.5) in the same paper with $h=1/L$.
Since $\varphi_Z(-t)=\overline{\varphi_Z(t)}$, both $|\varphi_X(t)-\varphi_Y(t)|/|t|$ and $|\varphi_Y(t)|$ are even for $t\ne0$.
\end{proof}

\subsubsection{Conditional multiplier approximation}
\label{subsec:supp-sharp-mult-proof}

We prove \Cref{thm:supp-spectral-compactification}\textup{\ref{item:supp-pair-multiplier}} by comparing
the spectra of the sample and population quadratic forms.
Fix $n\geq2$ and $P\in\mathcal C_n$. Replacing $W_i$ by $W_i/\sqrt\sigma$
leaves $\ell,\tau_n(W_1),R,T^{\circ\ast}$ and the law of $Q$ unchanged. Thus we may assume
\[
 \mathsf M=\E[W\otimes W],\qquad
 \sigma=\HSnorm{\mathsf M}=1,
\]
where $W$ denotes a generic rescaled score.
All implicit constants are universal. Write
\[
 B_{ij}=\frac{\langle W_i,W_j\rangle}{n}\mathds 1\{i\ne j\},\qquad
 \HSnorm{B}^2=(1-1/n)R.
\]
Let $\lambda$ list the eigenvalues of $\mathsf M$, with $\lambda_1=\max_j\lambda_j$.
On $\{B\ne0\}$, let $\widehat\lambda$ list those of $B/\HSnorminline{B}$.
Match positive and negative eigenvalues separately in nonincreasing order
of magnitude, counting multiplicities and padding each finite list with zeros.
On $\{B=0\}$, set $\widehat\lambda=\lambda$ for spectral comparisons only.
Since $\mathsf M\succeq0$ and $\HSnorminline{\mathsf M}=1$,
\[
 \|\widehat\lambda\|_2=\|\lambda\|_2=1,\qquad
 \widehat\lambda_j<0\implies\lambda_j=0.
\]

For $c\in\ell^2$, define $\mathcal Q(c)=\sum_j c_j(Z_j^2-1)$ in $L^2$,
where the $Z_j$ are i.i.d.\ standard normals independent of $\mathscr F_n$.
For a self-adjoint HS operator, use its eigenvalues as coefficients.
In each comparison, hold the coefficients fixed and integrate only over the $Z_j$.
Conditionally on $\mathscr F_n$, $\xi=(\xi_1,\ldots,\xi_n)^\top\sim N(0,I_n)$.
Since $\tr B=0$, diagonalization in
\eqrefs{eq:supp-pair-studentized-statistics,eq:supp-pair-gaussian-comparison-laws}
gives
\[
 \sqrt2\,T^{\circ\ast}
 =\frac{\xi^\top B\xi}{\HSnorm{B}}
 \overset{d\mid\mathscr F_n}{=}\mathcal Q(\widehat\lambda)
 \quad\text{on }\{B\ne0\},
 \qquad
 \sqrt2\,Q\overset{d}{=}\mathcal Q(\lambda).
\]
We first compare the squared coefficients. Since each sequence of squares
sums to one, the interpolation in \Cref{lem:supp-gaussian-squared-spectrum}
keeps the variance of the quadratic form equal to two.

\begin{lemma}
\label{lem:supp-empirical-squared-spectrum}
For the matching above and $\tau=\tau_n(W)$ from \Cref{lem:supp-replacement-moments}\textup{\ref{item:supp-row-sums}},
\begin{equation}
 \mathcal D^2\coloneqq\sum_j(\widehat\lambda_j^2-\lambda_j^2)^2,\qquad
 \E\big[\mathcal D^2+(\HSnorm{B}-1)^2\big]\lesssim\tau\lesssim\ell.
 \label{eq:supp-sharp-mult-squares}
\end{equation}
\end{lemma}

\begin{proof}
\emph{Truncation and normalization.}
Put $q(x)=\langle x,\mathsf Mx\rangle$, $Y=W\mathds 1\{q(W)\leq n\}$,
$\mathsf L=\E[Y\otimes Y]$ and $\mathsf D=\mathsf M-\mathsf L$.
Since $0\preceq\mathsf D\preceq\mathsf M$,
$\HSnorminline{\mathsf D}^2\leq\tr(\mathsf M\mathsf D)
=\E[q(W)\mathds 1\{q(W)>n\}]$. Thus \Cref{lem:supp-replacement-moments}\textup{\ref{item:supp-row-sums}} gives
\begin{equation}
 \HSnorm{\mathsf D}^2+\frac{\E[q(Y)^2]}n+\frac1n
 \leq\E[q(W)(1\wedge q(W)/n)]+\frac1n\leq2\tau .
 \label{eq:supp-sharp-mult-truncation}
\end{equation}
With $b=\sqrt{1-1/n}$, the same lemma, $\HSnorminline{B}=b\sqrt R$ and $\E R=1$ give
\begin{equation}
 \E[(\HSnorm{B}-1)^2]=b\E[(\sqrt R-1)^2]+(1-b)^2\lesssim\tau .
 \label{eq:supp-multiplier-normalization-error}
\end{equation}
Let $\mathcal G=\{\max_i q(W_i)\leq n,\,|\HSnorminline{B}^2-1|\leq1/2\}$.
Since $n\PP(q(W)>n)\leq\tau$ and $1\wedge(x^2-1)^2\leq9(x-1)^2$ for $x\geq0$,
the union bound and \eqref{eq:supp-multiplier-normalization-error} yield
\begin{equation}
 \PP(\mathcal G^c)+\E\big[\mathds 1_{\mathcal G}(\HSnorm{B}^2-1)^2\big]
 \leq\tau+36\E[(\HSnorm{B}-1)^2]\lesssim\tau .
 \label{eq:supp-sharp-mult-event}
\end{equation}

\emph{Signed squares.}
Define $A$ on $\mathbb R^n$ and $T_0:\mathbb R^n\to\mathcal H$ by
\[
 A_{ij}=\frac{\langle Y_i,Y_j\rangle}n\mathds 1\{i\ne j\},
 \qquad T_0e_i=\frac{\mathsf M^{1/2}Y_i}{\sqrt n}.
\]
Since $\widehat\lambda_j<0$ implies $\lambda_j=0$,
$\mathcal D^2=\sum_j(\widehat\lambda_j|\widehat\lambda_j|-\lambda_j^2)^2$.
The map $t\mapsto t|t|$ preserves sign and order. On $\mathcal G$, $A=B\ne0$,
so for $|A|=(A^2)^{1/2}$,
\begin{equation}
 \HSnorm{\frac{A|A|}{\HSnorm{B}^2}-A|A|}
 =\big|1-\HSnorm{B}^2\big|\,\|\widehat\lambda\|_4^2
 \leq\big|1-\HSnorm{B}^2\big|.
 \label{eq:supp-signed-square-normalization}
\end{equation}
The nonzero eigenvalues of $T_0^*T_0$ and $T_0T_0^*$ agree with multiplicities
\citep[pp.~504--505]{SteinwartandChristmann2008}. Insert this sequence,
padded with zeros, in the $\ell^2$ triangle inequality. Apply the
Hoffman--Wielandt inequality for the matching above
\citep[equation~(27) with $p=2$]{bhatiaelsner1994hoffman} on the
complexifications of $\mathbb R^n$ and $\mathcal H$. By
\eqref{eq:supp-signed-square-normalization}, on $\mathcal G$,
\[
 \mathcal D\leq\big|1-\HSnorm{B}^2\big|
 +\HSnorm{A|A|-T_0^*T_0}+\HSnorm{T_0T_0^*-\mathsf M^2}.
\]
Choose an orthonormal eigenbasis $(x_j)_j$ of $A$ with $Ax_j=\alpha_jx_j$.
Expanding in this basis gives
\[
 \HSnorm{A|A|-T_0^*T_0}^2-\HSnorm{A^2-T_0^*T_0}^2=4\sum_{\alpha_j<0}\alpha_j^2\|T_0x_j\|^2\leq4\HSnorm{T_0A-\mathsf M T_0}^2,
\]
where the inequality follows from
$\|(\alpha_j I-\mathsf M)T_0x_j\|\geq|\alpha_j|\|T_0x_j\|$
for $\alpha_j<0$ because $\mathsf M\succeq0$.
By \eqref{eq:supp-sharp-mult-event} and $\mathcal D\leq2$ on $\mathcal G^c$,
it remains to prove
\begin{equation}
 \E\HSnorm{T_0T_0^*-\mathsf M^2}^2
 +\E\HSnorm{T_0A-\mathsf M T_0}^2
 +\E\big[\mathds 1_{\mathcal G}\HSnorm{A^2-T_0^*T_0}^2\big]
 \lesssim\tau .
 \label{eq:supp-sharp-mult-operators}
\end{equation}

\emph{A common second-moment bound.}
For deterministic $I\subseteq\{1,\ldots,n\}$ with $|I|\leq2$, put
$\mathsf F_I=n^{-1}\sum_{k\notin I}Y_k^{\otimes2}-\mathsf M$.
For $\mathsf S,\mathsf T\in\{\mathsf L,\mathsf M\}$,
\begin{equation}
 \E\HSnorm{\mathsf S^{1/2}\mathsf F_I\mathsf T^{1/2}}^2\leq\E\HSnorm{\mathsf M^{1/2}\mathsf F_I\mathsf M^{1/2}}^2\leq\frac{\E[q(Y)^2]}n+\HSnorm{\mathsf D+\tfrac{|I|}n\mathsf L}^2\lesssim\tau.
 \label{eq:supp-sharp-mult-weighted-moment}
\end{equation}
Indeed, $\tr(\mathsf S\mathsf F_I\mathsf T\mathsf F_I)$ is increasing in each
of $\mathsf S,\mathsf T$ separately. For the variance, apply
\Cref{lem:supp-empirical-gram-operator-bound}\textup{\ref{item:supp-empirical-second-moment}} to $\mathsf M^{1/2}Y$,
using $\|\mathsf M^{1/2}Y\|^4=q(Y)^2\leq n^2$.
For the bias, $\opnorm{\mathsf M}\leq1$ and
$-\E\mathsf F_I=\mathsf D+(|I|/n)\mathsf L$ is a convex combination of
$\mathsf D$ and $\mathsf M$ with squared HS norm at most
$\HSnorminline{\mathsf D}^2+2/n$. Now use \eqref{eq:supp-sharp-mult-truncation}.

Direct multiplication gives
\[
 \begin{aligned}
 T_0T_0^*-\mathsf M^2&=\mathsf M^{1/2}\mathsf F_{\varnothing}\mathsf M^{1/2},\\
 (T_0A-\mathsf M T_0)e_i&=n^{-1/2}\mathsf M^{1/2}\mathsf F_{\{i\}}Y_i,\\
 (A^2-T_0^*T_0)_{ij}&=n^{-1}\langle Y_i,\mathsf F_{\{i,j\}}Y_j\rangle
 \quad(i\ne j).
 \end{aligned}
\]
Drop $\mathds 1_{\mathcal G}$ in the off-diagonal sum in
\eqref{eq:supp-sharp-mult-operators}. Conditional on $\mathsf F_I$, the omitted
$Y_i$ are independent with second-moment operator $\mathsf L$.
Integrate them out in turn. By exchangeability, summing the expected
squares in each line gives the left side of
\eqref{eq:supp-sharp-mult-weighted-moment} for
\[
 (I,\mathsf S,\mathsf T)=(\varnothing,\mathsf M,\mathsf M),\quad
 (\{1\},\mathsf M,\mathsf L),\quad(\{1,2\},\mathsf L,\mathsf L),
\]
respectively, with factors $1$, $1$ and $N/n^2$.

On $\mathcal G$, symmetry and the zero diagonal of $A=B$ give
$(A^2)_{ii}=(1-1/n)R_i\leq\HSnorminline{B}^2/2\leq3/4$.
Since $(T_0^*T_0)_{ii}=q(Y_i)/n$, \Cref{lem:supp-replacement-moments}\textup{\ref{item:supp-row-sums}}
and \eqref{eq:supp-sharp-mult-truncation} yield
\[
 \E\Big[\mathds 1_{\mathcal G}\sum_i|(A^2-T_0^*T_0)_{ii}|^2\Big]
 \leq\E\sum_i R_i(1\wedge R_i)+\frac{\E[q(Y)^2]}n\lesssim\tau .
\]
This proves \eqref{eq:supp-sharp-mult-operators} and hence
\eqref{eq:supp-sharp-mult-squares}.
\end{proof}

\paragraph*{Comparison of Gaussian quadratic forms}
For $c,d\in\ell^2$, coupling the two forms through the same Gaussian sequence gives
\[
 \Var_G(\mathcal Q(c))=2\|c\|_2^2,\qquad
 \E_G|\mathcal Q(c)-\mathcal Q(d)|^2=2\|c-d\|_2^2.
\]
Thus, for $c\ne0$, \Cref{lem:supp-gaussian-quadratic-anticoncentration} gives
\begin{equation}
 d_{\mathrm K}(\mathcal Q(c),\mathcal Q(d))
 \lesssim\left(\frac{\|c-d\|_2}{\|c\|_2}\right)^{1/2}.
 \label{eq:supp-sharp-mult-linear}
\end{equation}
By the Hoffman--Wielandt inequality, \eqref{eq:supp-sharp-mult-linear}
also holds for self-adjoint HS operators on the same space, with the HS norm
in place of the $\ell^2$ norm.

\paragraph*{Characteristic functions of Gaussian quadratic forms}
For $Z\sim N(0,1)$, define the log-characteristic function of $Z^2-1$ by
\[
 \Lambda(x)\coloneqq-\mathrm i x-\tfrac12\log(1-2\mathrm i x),
 \qquad x\in\mathbb R,
\]
where the logarithm is principal. Thus $\varphi_{Z^2-1}(x)=\exp(\Lambda(x))$
and $\Lambda(0)=0$. More generally, for $x,y\in\mathbb R$, Gaussian integration gives
\begin{equation}
 \E_G[\exp(\mathrm i x(Z^2-1)+\mathrm i yZ)]
 =\exp\left(\Lambda(x)-\frac{y^2}{2(1-2\mathrm i x)}\right).
 \label{eq:supp-gaussian-square-integral}
\end{equation}
Differentiation and integration give
\begin{equation}
 \Lambda'(x)=-\mathrm i-\tfrac12\cdot\frac{-2\mathrm i}{1-2\mathrm i x}
 =-\frac{2x}{1-2\mathrm i x},\qquad
 |\Lambda(x)|\leq x^2.
 \label{eq:supp-gaussian-square-derivative}
\end{equation}
For fixed $c\in\ell^2$, $\sum_j|\Lambda(tc_j)|\leq t^2\|c\|_2^2$, so independence
and $L^2$ convergence give
\begin{equation}
 \varphi_c(t)\coloneqq\varphi_{\mathcal Q(c)}(t)=\exp\left(\sum_j\Lambda(tc_j)\right),\qquad |\varphi_c(t)|=\prod_j(1+4t^2c_j^2)^{-1/4}.
 \label{eq:supp-gaussian-quadratic-cf}
\end{equation}
For $u\in\mathbb R$ and $L>0$, set
\begin{equation}
 \mathcal B_c(u)\coloneqq|\varphi_c(u/\sqrt2)|=\prod_j(1+2u^2c_j^2)^{-1/4},\qquad
 I_c(L)\coloneqq\int_0^L\mathcal B_c(u)\,\mathrm du.
 \label{eq:supp-spectral-integral}
\end{equation}
If $\|c\|_2=1$, $b\geq1$ and $b\max_j c_j^2\leq1$, concavity of the logarithm gives
\begin{equation}
 \prod_j(1+2u^2c_j^2)\geq\prod_j(1+2u^2/b)^{bc_j^2}=(1+2u^2/b)^b,\qquad
 \mathcal B_c(u)\leq(1+2u^2/b)^{-b/4}.
 \label{eq:supp-sharp-product}
\end{equation}

When $\lambda_1>1/2$, we separate the leading eigendirection to obtain
two forms with a common Gaussian square. Write $a_0\oplus c=(a_0,c_1,c_2,\ldots)$.

\begin{lemma}
\label{lem:supp-gaussian-squared-spectrum}
Let $\widehat\lambda,\lambda\in\ell^2$ satisfy
\[
 \|\widehat\lambda\|_2=\|\lambda\|_2=1,\qquad
 \lambda_1=\max_j\lambda_j,\qquad
 \lambda_j\geq0,\qquad
 \widehat\lambda_j<0\implies\lambda_j=0.
\]
Define $\mathcal D$ as in \Cref{lem:supp-empirical-squared-spectrum}.
The following bounds hold with universal constants.
\begin{enumerate}[romanparts]
\item\label{item:supp-squared-small-leading}
If $\lambda_1\leq1/2$, then
\[
 d_{\mathrm K}(\mathcal Q(\widehat\lambda),\mathcal Q(\lambda))
 \lesssim\sqrt{\mathcal D}.
\]
\item\label{item:supp-squared-common}
For every $a_0>1/2$ and $\beta>0$,
\begin{equation}
 d_{\mathrm K}\big(\mathcal Q(a_0\oplus\beta \widehat\lambda),
                    \mathcal Q(a_0\oplus\beta\lambda)\big)
 \lesssim\sqrt{\beta\mathcal D}.
 \label{eq:supp-sharp-mult-common}
\end{equation}
\item\label{item:supp-squared-diffuse}
If $\lambda_1\leq1/4$, then
\[
 d_{\mathrm K}(\mathcal Q(\widehat\lambda),\mathcal Q(\lambda))
 \lesssim\mathcal D.
\]
\end{enumerate}
\end{lemma}

\begin{proof}
For $0\leq s\leq1$, set
\[
 \delta_j=\widehat\lambda_j^2-\lambda_j^2,\qquad
 u_{j,s}=(1-2\mathds 1\{\widehat\lambda_j<0\})\sqrt{\lambda_j^2+s\delta_j}.
\]
Since $\widehat\lambda_j<0$ implies $\lambda_j=0$, $u_0=\lambda$ and
$u_1=\widehat\lambda$. The unit norms give
\begin{equation}
 \sum_j u_{j,s}^2=1,\qquad \sum_j\delta_j=0,\qquad
 \sum_j|\delta_j|\leq2,\qquad \sum_j\delta_j^2=\mathcal D^2.
 \label{eq:supp-sharp-mult-interpolation}
\end{equation}
For $\epsilon=\pm1$, \eqref{eq:supp-gaussian-square-derivative} gives
\[
 \frac{\mathrm d}{\mathrm d x}\Lambda(\epsilon t\sqrt x)
 =-\frac{t^2}{1-2\mathrm i\epsilon t\sqrt x},\qquad x\geq0,
\]
with the right derivative at zero. Thus $\Lambda(tu_{j,s})$ and its
$s$-derivative are bounded in modulus by $t^2(\lambda_j^2+\widehat\lambda_j^2)$
and $t^2|\delta_j|$, respectively. We may differentiate the series in
\eqref{eq:supp-gaussian-quadratic-cf} termwise up to the endpoints.
Writing $J=\sum_j4t^2u_{j,s}^2/(1+4t^2u_{j,s}^2)\leq4t^2$,
we use $\sum_j\delta_j=0$ and Cauchy--Schwarz to obtain
\begin{equation}
 |\partial_s\varphi_{u_s}(t)|
 =t^2|\varphi_{u_s}(t)|\left|\sum_j\delta_j
 \frac{2\mathrm i t u_{j,s}}{1-2\mathrm i t u_{j,s}}\right|
 \leq\mathcal D t^2\sqrt J\,|\varphi_{u_s}(t)|.
 \label{eq:supp-sharp-mult-derivative}
\end{equation}
If $b\geq1$ and $b\max_j u_{j,s}^2\leq1$ throughout $[0,1]$, then
\eqrefs{eq:supp-gaussian-quadratic-cf,eq:supp-sharp-product} give
\[
 |\varphi_{u_s}(t)|^4
 =\mathcal B_{u_s}(t)^4
 \prod_j\left(1-\frac{2t^2u_{j,s}^2}{1+4t^2u_{j,s}^2}\right)
 \leq\frac{e^{-J/2}}{(1+2t^2/b)^b}.
\]
Since $\sqrt J e^{-J/8}\leq2$, the endpoint bounds and the integral of
\eqref{eq:supp-sharp-mult-derivative} together give
\begin{equation}
 |\varphi_{\widehat\lambda}(t)-\varphi_\lambda(t)|
 \leq\frac{2\min\{1,\mathcal D t^2\}}{(1+2t^2/b)^{b/4}}.
 \label{eq:supp-sharp-mult-cf-difference}
\end{equation}

In \textup{\ref{item:supp-squared-small-leading}} and \textup{\ref{item:supp-squared-diffuse}},
take $(a_0,\beta)=(0,1)$ and assume $\mathcal D\leq1/16$, since otherwise
$d_{\mathrm K}\leq1$ suffices. As $\max_j u_{j,s}^2\leq\min\{1,\lambda_1^2+\mathcal D\}$,
we may take $b=2,1,8$ in \textup{\ref{item:supp-squared-small-leading}},
\textup{\ref{item:supp-squared-common}} and \textup{\ref{item:supp-squared-diffuse}}, respectively.
Divide both forms by $\beta$. The comparison variable
$\mathcal Q((a_0/\beta)\oplus\lambda)$ has variance at least two, so
\Cref{lem:supp-gaussian-quadratic-anticoncentration} bounds its concentration
at $1/L$ by $CL^{-1/2}$. By independence, \eqref{eq:supp-sharp-mult-cf-difference}
and \Cref{lem:supp-smoothing} as $L\to\infty$ give
\begin{equation}
 d_{\mathrm K}\big(\mathcal Q(a_0\oplus\beta\widehat\lambda),
                   \mathcal Q(a_0\oplus\beta\lambda)\big)
 \lesssim\int_0^\infty
 \frac{\min\{1,\mathcal D t^2\}\,\mathrm d t}
 {t(1+4a_0^2t^2/\beta^2)^{1/4}(1+2t^2/b)^{b/4}}.
 \label{eq:supp-sharp-mult-decay}
\end{equation}
In \textup{\ref{item:supp-squared-small-leading}} and \textup{\ref{item:supp-squared-common}},
the denominator is at least $t^2/\sqrt\beta$, so splitting at
$t=\mathcal D^{-1/2}$ bounds the integral by $2\sqrt{\beta\mathcal D}$
when $\mathcal D>0$. It vanishes when $\mathcal D=0$.
In \textup{\ref{item:supp-squared-diffuse}}, the integral is at most
$\mathcal D\int_0^\infty t(1+t^2/4)^{-2}\,\mathrm d t=2\mathcal D$.
\end{proof}

\begin{proof}[Proof of \Cref{thm:supp-spectral-compactification}\textup{\ref{item:supp-pair-multiplier}}]
Conditional diagonalization on $\{B\ne0\}$ and \Cref{lem:supp-empirical-squared-spectrum} give
\[
 \E[d_{\mathrm K}^{\ast}(T^{\circ\ast},Q)^2]
 \leq\underbrace{\PP(B=0)}_{\leq\,\E[(\HSnorminline{B}-1)^2]\lesssim\ell}
 +\E[d_{\mathrm K}(\mathcal Q(\widehat\lambda),\mathcal Q(\lambda))^2].
\]
If $\lambda_1\leq1/2$, \Cref{lem:supp-gaussian-squared-spectrum}\textup{\ref{item:supp-squared-small-leading}} and \Cref{lem:supp-empirical-squared-spectrum} give
\[
 \E[d_{\mathrm K}(\mathcal Q(\widehat\lambda),\mathcal Q(\lambda))^2]
 \lesssim\E[\mathcal D]\leq\{\E[\mathcal D^2]\}^{1/2}\lesssim\sqrt\ell .
\]
This proves \eqref{eq:supp-pair-multiplier-comparison} in this case.

Suppose $\lambda_1>1/2$.
As in \Cref{lem:supp-empirical-squared-spectrum}, let $q(x)=\langle x,\mathsf Mx\rangle$ and
$Y=W\mathds 1\{q(W)\leq n\}$. Fix a unit vector $e$ with $\mathsf Me=\lambda_1 e$ and write
\[
 Y=ae+U,\qquad U\perp e,\qquad
 v=\frac{(a_1,\ldots,a_n)^\top}{\sqrt n},\qquad
 \mathsf M_U=\E[U\otimes U].
\]
The truncated matrix in \Cref{lem:supp-empirical-squared-spectrum} decomposes as
\[
 A=vv^\top-\operatorname{diag}(v_i^2)
 +\underbrace{\left(\frac{\langle U_i,U_j\rangle}{n}
        \mathds 1\{i\ne j\}\right)_{i,j=1}^n}_{\eqqcolon\,F}.
\]
To apply \Cref{lem:supp-gaussian-squared-spectrum}\textup{\ref{item:supp-squared-common}}, we first show that
\begin{equation}
 \E[d_{\mathrm K}(\mathcal Q(\widehat\lambda),\mathcal Q(\lambda))^2]
 \lesssim\sqrt\ell+
 \E[d_{\mathrm K}(\mathcal Q(\lambda_1\oplus F),\mathcal Q(\lambda_1\oplus\mathsf M_U))^2].
 \label{eq:supp-sharp-mult-split}
\end{equation}

On $\mathcal G$, $A=B$ and $\mathcal Q(A)\overset{d}{=}\mathcal Q(\HSnorminline{B}\widehat\lambda)$.
Since $\|\widehat\lambda\|_2=1$, \eqref{eq:supp-sharp-mult-linear} on $\mathcal G$ and
$d_{\mathrm K}\leq1$ on $\mathcal G^c$ give, by Cauchy--Schwarz and
\eqrefs{eq:supp-multiplier-normalization-error,eq:supp-sharp-mult-event},
\[
 \E[d_{\mathrm K}(\mathcal Q(\widehat\lambda),\mathcal Q(A))^2]
 \lesssim\PP(\mathcal G^c)+\E\big|1-\HSnorm{B}\big|
 \lesssim\tau_n(W)+\sqrt{\tau_n(W)}\lesssim\sqrt\ell .
\]

With $T_0e_i=\mathsf M^{1/2}Y_i/\sqrt n$ as in \Cref{lem:supp-empirical-squared-spectrum},
we have $T_0^*e=\sqrt{\lambda_1}\,v$. Hence
\[
 \lambda_1(\|v\|^2-\lambda_1)=\langle e,(T_0T_0^*-\mathsf M^2)e\rangle,\qquad
 \sqrt{\lambda_1}(A-\lambda_1 I)v=(T_0A-\mathsf M T_0)^*e.
\]
Also, $\lambda_1a^2\leq q(Y)$ and \eqref{eq:supp-sharp-mult-truncation} give
\[
 \E\sum_i v_i^4=\frac{\E[a^4]}n\leq\frac{4\E[q(Y)^2]}n\lesssim\ell .
\]
Combining these estimates with the first two terms of \eqref{eq:supp-sharp-mult-operators} gives
\begin{equation}
 \E\left[(\|v\|^2-\lambda_1)^2+\|(A-\lambda_1 I)v\|^2+\sum_i v_i^4\right]\lesssim\ell .
 \label{eq:supp-sharp-mult-leading}
\end{equation}

For $\|v\|>1/2$, let $\Pi=I-vv^\top/\|v\|^2$ project onto $v^\perp$.
By symmetry of $A$,
\[
 \begin{aligned}
 &\HSnorm{A-\lambda_1(I-\Pi)-\Pi A\Pi}
 =\HSnorm{(A-\lambda_1 I)-\Pi(A-\lambda_1 I)\Pi}\\
 &\leq2\HSnorm{(A-\lambda_1 I)(I-\Pi)}
 =\frac{2\|(A-\lambda_1 I)v\|}{\|v\|}
 \leq4\|(A-\lambda_1 I)v\|.
 \end{aligned}
\]
The orthogonal decomposition $\mathbb R^n=\operatorname{span}(v)\oplus v^\perp$ gives
\[
 \mathcal Q\bigl(\lambda_1(I-\Pi)+\Pi A\Pi\bigr)
 \overset d=\mathcal Q(\lambda_1\oplus\Pi A\Pi).
\]
Both operators have HS norm at least $\lambda_1>1/2$.
Since $F=A-\|v\|^2(I-\Pi)+\operatorname{diag}(v_i^2)$,
two applications of \eqref{eq:supp-sharp-mult-linear} give
\[
 \begin{aligned}
 d_{\mathrm K}(\mathcal Q(A),\mathcal Q(\lambda_1\oplus F))^2
 &\lesssim\HSnorm{A-\lambda_1(I-\Pi)-\Pi A\Pi}+\HSnorm{F-\Pi A\Pi}\\
 &\leq2\HSnorm{A-\lambda_1(I-\Pi)-\Pi A\Pi}+\big|\|v\|^2-\lambda_1\big|+\Big(\sum_i v_i^4\Big)^{1/2}\\
 &\lesssim\big|\|v\|^2-\lambda_1\big|+\|(A-\lambda_1 I)v\|+\Big(\sum_i v_i^4\Big)^{1/2}.
 \end{aligned}
\]
For $\|v\|\leq1/2$, use $d_{\mathrm K}^2\leq1\leq4|\|v\|^2-\lambda_1|$.
By \eqref{eq:supp-sharp-mult-leading} and Cauchy--Schwarz,
\[
 \E[d_{\mathrm K}(\mathcal Q(A),\mathcal Q(\lambda_1\oplus F))^2]\lesssim\sqrt\ell .
\]

Regard $\mathsf M_U$ as an operator on $e^\perp$.
Since $U=(I-e\otimes e)Y$, compression gives $\mathsf M_U\preceq\mathsf M|_{e^\perp}$.
By \eqrefs{eq:supp-sharp-mult-linear,eq:supp-sharp-mult-truncation},
\[
 d_{\mathrm K}(\mathcal Q(\lambda),\mathcal Q(\lambda_1\oplus\mathsf M_U))^2
 \lesssim\HSnorm{\mathsf M|_{e^\perp}-\mathsf M_U}
 \leq\HSnorm{\mathsf M-\E[Y\otimes Y]}\lesssim\sqrt\ell .
\]
Applying the triangle inequality through $\mathcal Q(A)$, $\mathcal Q(\lambda_1\oplus F)$
and $\mathcal Q(\lambda_1\oplus\mathsf M_U)$ gives \eqref{eq:supp-sharp-mult-split}.

Put $\beta=\HSnorminline{\mathsf M_U}\leq\sqrt{1-\lambda_1^2}\leq1$.
If $\beta=0$, then $U=0$ a.s.\ and the two forms on the right of \eqref{eq:supp-sharp-mult-split} coincide.
Suppose $\beta>0$.

For any square-integrable score $W$ with $\HSnorminline{\mathsf M}=1$ and any $a_0>1/2$,
insert $\mathcal Q(a_0\oplus\beta\widehat\lambda)$ between the two forms below.
Since $\mathcal Q(B)\overset{d}{=}\mathcal Q(\HSnorminline{B}\widehat\lambda)$ even when $B=0$,
applying \eqref{eq:supp-sharp-mult-linear} and \Cref{lem:supp-gaussian-squared-spectrum}\textup{\ref{item:supp-squared-common}}, followed by Cauchy--Schwarz, gives
\begin{equation}
 \begin{aligned}
 \E[d_{\mathrm K}(\mathcal Q(a_0\oplus\beta B),\mathcal Q(a_0\oplus\beta\mathsf M))^2]
 &\lesssim\frac{\beta\,\E\big|\HSnorm{B}-1\big|}{\sqrt{a_0^2+\beta^2}}+\beta\E[\mathcal D]\\
 &\lesssim\beta\big\{\E[(\HSnorm{B}-1)^2+\mathcal D^2]\big\}^{1/2}
 \lesssim\beta\sqrt{\tau_n(W)}
 \end{aligned}
 \label{eq:supp-sharp-mult-common-bound}
\end{equation}
by \Cref{lem:supp-empirical-squared-spectrum}.

For $U_i/\sqrt\beta$ the second-moment operator and sample matrix are $\mathsf M_U/\beta$ and $F/\beta$, and $\tau_n(U/\sqrt\beta)=\tau_n(U)$.
Apply \eqref{eq:supp-sharp-mult-common-bound} with $a_0=\lambda_1$, then \eqref{eq:supp-projected-truncated-moments} with $v=e$ and $\chi(W)=\mathds 1\{q(W)\leq n\}$ to obtain
\[
 \E[d_{\mathrm K}(\mathcal Q(\lambda_1\oplus F),\mathcal Q(\lambda_1\oplus\mathsf M_U))^2]
 \lesssim\beta\sqrt{\tau_n(U)}\lesssim\sqrt\ell.
\]
Thus \eqref{eq:supp-sharp-mult-split} and the opening bound give
$\E[d_{\mathrm K}^{\ast}(T^{\circ\ast},Q)^2]\lesssim\sqrt\ell$.
Taking square roots proves \eqref{eq:supp-pair-multiplier-comparison}.
\end{proof}

\subsubsection{Conditional interval bounds and Gaussian replacement}
\label{subsec:supp-shifted-comparison-proofs}

\begin{lemma}
\label{lem:supp-gaussian-replacement-sum}
In the setting of \Cref{lem:supp-replacement-moments}, suppose $\E W=0$.
Let $Y_0,\ldots,Y_m$ be independent. Each $Y_j$ has the same law as
$W$, $(W-W')/\sqrt2$ or $G_{\mathsf M}$.
For $S_m=\sum_{j=1}^mY_j$ and $m\geq1$, we have $\E[\langle Y_0,S_m\rangle^2]=m\sigma^2$ and, uniformly in $c>0$,
\begin{equation}
 \E\!\left[\psi_c\!\left(\frac{\langle Y_0,S_m\rangle}{\sigma}\right)\right]
 \lesssim m\E[q(1\wedge mq/c^2)]+m\E[\psi_c(H)].
 \label{eq:supp-replacement-truncated-increment}
\end{equation}
In particular, if $\E[H^4]<\infty$, then
\begin{equation}
 \E\!\left[\left(\frac{\langle Y_0,S_m\rangle}{\sigma}\right)^4\right]
 \lesssim m^2\E[q^2]+m\E[H^4].
 \label{eq:supp-replacement-fourth-increment}
\end{equation}
\end{lemma}

\begin{proof}
Each $Y_j$ is centered with covariance $\mathsf M$, so independence gives
$\E[\langle Y_0,S_m\rangle^2]=m\tr(\mathsf M^2)=m\sigma^2$.
For fixed $x\in\mathcal H$ and every $j$,
\[
 \E[\psi_c(\langle Y_j,x\rangle)]\leq8\E[\psi_c(\langle W,x\rangle)].
\]
For Gaussian $Y_j$ use \Cref{lem:supp-truncated-moments}\textup{\ref{item:supp-truncated-conditional}} with $v=\langle x,\mathsf M x\rangle$.
For the symmetrized law use $|a-b|/\sqrt2\leq\sqrt2\max\{|a|,|b|\}$ and \Cref{lem:supp-truncated-moments}\textup{\ref{item:supp-truncated-scaling}}.

Take $W\indep(Y_0,\ldots,Y_m)$ and apply the projection comparison first given $S_m$.
Given $W$, the variables $\langle W,Y_j\rangle/\sigma$, $1\leq j\leq m$, are independent and centered with total variance $mq$.
By \Cref{lem:supp-truncated-moments}\textup{\ref{item:supp-truncated-sums}} and the same comparison given $W$,
\[
 \begin{aligned}
 \E\!\left[\psi_c\!\left(\frac{\langle Y_0,S_m\rangle}{\sigma}\right)\right]
 &\lesssim\E\!\left[\psi_c\!\left(\frac{\langle W,S_m\rangle}{\sigma}\right)\right]\\
 &\lesssim m\E[q(1\wedge mq/c^2)]+\sum_{j=1}^m\E\!\left[\psi_c\!\left(\frac{\langle W,Y_j\rangle}{\sigma}\right)\right]\\
 &\lesssim m\E[q(1\wedge mq/c^2)]+m\E[\psi_c(H)].
 \end{aligned}
\]
Multiply \eqref{eq:supp-replacement-truncated-increment} by $c^2$ and use monotone convergence as $c\to\infty$.
Since $c^2\psi_c(x)=c^2x^2\wedge x^4\uparrow x^4$ and $\E[q^2]\leq\E[H^4]$, this gives \eqref{eq:supp-replacement-fourth-increment}.
\end{proof}

Conditioning on part of the sample leaves a pair sum over the remaining observations,
a sum of functions of individual observations and a constant. The bounds below
are uniform over these functions and invariant under translations.

\begin{lemma}
\label{lem:supp-sharp-interval}
In the setting of \Cref{thm:supp-centered-pair-gaussian-comparison},
write $H(x,y)=\langle x,y\rangle/s$.
For $n/6\leq m\leq n$ and measurable $g_i\colon\mathcal H\to\mathbb R$, set
\begin{equation}
 \widetilde U\coloneqq\sqrt{\frac{2}{N}}\sum_{1\leq i<j\leq m}H(X_i,X_j)
 +\sum_{i=1}^m g_i(X_i).
 \label{eq:supp-sharp-interval-split}
\end{equation}
For a universal $c>0$, the following bounds hold.
\begin{enumerate}[romanparts]
\item\label{item:supp-interval-characteristic-functions} For $t>0$,
\begin{equation}
 |\varphi_{\widetilde U}(t)|\lesssim
 \begin{cases}
 t^{-1/2}+(rt)^{1/2},&\text{in general},\\
 t^{-4}+(rt)^4,&\text{if }\opnorm{\mathsf A}\leq cs.
 \end{cases}
 \label{eq:supp-sharp-interval-phase}
\end{equation}
\item\label{item:supp-interval-probabilities} For $w\geq0$,
\begin{equation}
 \sup_{z\in\mathbb R}\PP(|\widetilde U-z|\leq w)\lesssim
 \begin{cases}
 \sqrt w+r^{1/4},&\text{in general},\\
 w+r^{4/5},&\text{if }\opnorm{\mathsf A}\leq cs.
 \end{cases}
 \label{eq:supp-sharp-interval}
\end{equation}
\end{enumerate}
Both bounds hold conditionally on any $\sigma$-field $\mathscr G$ independent of
$(X_1,\ldots,X_m)$, with $g_i,z,w$ chosen measurably given $\mathscr G$.
\end{lemma}

\begin{proof}
\emph{Part~\textup{\ref*{item:supp-interval-characteristic-functions}}.}
Conditioning on the external information fixes the $g_i$ and preserves the joint law of $(X_1,\ldots,X_m)$.
To prove \eqref{eq:supp-sharp-interval-phase}, we use Theorem~6.2 of \citet{BentkusandGotze1999} with $d=1$ in general and $d=8$ when $\opnorm{\mathsf A}\leq s/24$.

Set $a=\sqrt{2/N}$. Take blocks of size $k=\lceil Mnr\rceil$ with $M=M(d)\geq1$ to be chosen below.
Since $nr\geq1$ by \Cref{lem:supp-replacement-moments}\textup{\ref{item:supp-weighted-moments}} and $a\asymp n^{-1}$,
\[
 Mnr\leq k\leq Mnr+1\leq(M+1)nr,\qquad ak\asymp_d r,\qquad \frac{nr}{k}\leq\frac1M.
\]
The last bound controls the Gaussian replacement error below.

If $2kd^2>m$, then $n/6\leq m<2kd^2\leq2d^2(M+1)nr$, so $r\gtrsim_d1$. Hence
\[
 |\varphi_{\widetilde U}(t)|\leq1\lesssim_d r^{d/4}\leq\tfrac12\{t^{-d/2}+(rt)^{d/2}\}.
\]

Now assume $2kd^2\leq m$. To check the nondegeneracy condition in
(3.2) and (3.3) of \citet{BentkusandGotze1999},
let $X,X'$ be independent copies of $X_1$ and put
\[
 Z=\frac{X-X'}{\sqrt2},\qquad B_i=\frac1{\sqrt k}\sum_{\ell=1}^k Z_{i\ell},\qquad B'_j=\frac1{\sqrt k}\sum_{\ell=1}^k Z'_{j\ell},
\]
where the $Z_{i\ell},Z'_{j\ell}$ are independent copies of $Z$.
By exchangeability and independence, \mbox{$Z\overset{d}{=}-Z$} and $\Cov_P(Z)=\tfrac12\{\Cov_P(X)+\Cov_P(X')\}=\mathsf A$.
The required condition is that, for some $p_d>0$ depending only on $d$,
\begin{equation}
 \PP\left(\max_{i,j\leq d}|H(B_i,B'_j)-\delta_{ij}|\leq\frac1{2d}\right)\geq p_d.
 \label{eq:supp-sharp-interval-truncation}
\end{equation}
Put $u=\lfloor m/2\rfloor$, so $u\asymp n$ and $au\asymp1$.
Split the second sum in \eqref{eq:supp-sharp-interval-split} at $u$. In the notation of \citet[equation~(1.13)]{BentkusandGotze1999}, $\widetilde U/a=T_*$ with
\[
 \phi=H,\qquad f_1=\frac1a\sum_{i=1}^u g_i(X_i),\qquad f_2=\frac1a\sum_{i=u+1}^m g_i(X_i).
\]
Their parameters $N,M,m,s,p$ correspond to $m,u,k,d,p_d$, respectively.
Under \eqref{eq:supp-sharp-interval-truncation}, their Theorem~6.2 and (2.14) give
\[
 |\varphi_{\widetilde U}(t)|=|\varphi_{\widetilde U/a}(at)|\lesssim_d(atp_du)^{-d/2}+(atk)^{d/2}\lesssim_d t^{-d/2}+(rt)^{d/2}.
\]

To establish \eqref{eq:supp-sharp-interval-truncation}, we adapt the smoothing argument of \citet[Lemmas~5.2 and~5.4]{BentkusandGotze1999} to truncated moments.
For independent \mbox{$G_i,G'_j\sim N(0,\mathsf A)$}, write \mbox{$\mathbf H_B=(H(B_i,B'_j))_{ij}$} and \mbox{$\mathbf H_G=(H(G_i,G'_j))_{ij}$}.
Fix $f=f_d\in C_c^\infty(\mathbb R^{d\times d})$ with
\[
 0\leq f\leq1,\qquad f(I_d)=1,\qquad \operatorname{supp} f\subseteq\{x:\|x-I_d\|_{\mathrm F}<1/(2d)\}.
\]
By the support of $f$ and $\max_{i,j}|x_{ij}|\leq\|x\|_{\mathrm F}$, $f(\mathbf H_B)$ is bounded by the indicator of the event in \eqref{eq:supp-sharp-interval-truncation}.
It suffices to show that, for some $p_d,C_d>0$ depending only on $d$,
\begin{equation}
 \E[f(\mathbf H_G)]\geq2p_d,\qquad |\E[f(\mathbf H_B)]-\E[f(\mathbf H_G)]|\leq C_d\frac{nr}{k}.
 \label{eq:supp-sharp-interval-comparison}
\end{equation}
For \mbox{$M\geq\max\{1,C_d/p_d\}$}, \eqref{eq:supp-sharp-interval-comparison} and $nr/k\leq1/M$ give \mbox{$\E[f(\mathbf H_B)]\geq2p_d-C_d/M\geq p_d$}.

For the first bound in \eqref{eq:supp-sharp-interval-comparison}, condition on $G_1,\ldots,G_d$.
The columns of $\mathbf H_G$ are then independent $N(0,V)$ vectors. Gaussian moments give
\[
 V_{ij}=\frac{\langle G_i,\mathsf A G_j\rangle}{s^2},\qquad \E V=I_d,\qquad \E\|V-I_d\|_{\mathrm F}^2=d(d+1)\frac{\tr(\mathsf A^4)}{s^4}\leq d(d+1)\frac{\opnorm{\mathsf A}^2}{s^2}.
\]
For $d=1$, $\E[V^2]\leq3$. For $d=8$, $\E\|V-I_d\|_{\mathrm F}^2\leq1/8$.
The Paley--Zygmund inequality for $d=1$ and Markov's inequality in both cases \citep[Lemma~5.1]{Kallenberg2021} give
\[
 \PP\left(\tfrac12 I_d\preceq V\preceq24I_d\right)\geq
 \begin{cases}
 (4\E[V^2])^{-1}-1/24\geq1/24,&d=1,\\
 1-4\E\|V-I_d\|_{\mathrm F}^2\geq1/2,&d=8.
 \end{cases}
\]
On this event, continuity and compactness give a positive lower bound depending only on $d$ for the conditional Gaussian density of $\mathbf H_G$ on $\operatorname{supp} f$. Since $f$ is continuous and $f(I_d)=1$,
\[
 \E[f(\mathbf H_G)]\gtrsim_d\PP\left(\tfrac12 I_d\preceq V\preceq24I_d\right)\int f(x)\,dx\gtrsim_d1,
\]
proving the first bound in \eqref{eq:supp-sharp-interval-comparison}.

For the second bound in \eqref{eq:supp-sharp-interval-comparison}, replace each of the $2dk$ summands in turn by an independent $G\sim N(0,\mathsf A)$.
Fix the others and view $f$ as a function of the affected row or column.
With $R$ the sum of the other $k-1$ terms in the block and $S_j$ the opposite block sums,
\[
 H\!\left(\frac{R+Y}{\sqrt k},\frac{S_j}{\sqrt k}\right)
 =\underbrace{\frac{H(R,S_j)}k}_{\eqqcolon\,x_j}
 +\underbrace{\frac{H(Y,S_j)}k}_{\eqqcolon\,h_j(Y)},\qquad Y=Z,G.
\]
Taylor's formula with second- and fourth-order remainders gives
\[
 \begin{aligned}
 \left|\frac{f(x+h)+f(x-h)}2-f(x)-\tfrac12D^2f(x)[h,h]\right|
 &\leq\|D^2f\|_\infty\|h\|^2\wedge\frac{\|D^4f\|_\infty}{24}\|h\|^4\\
 &\lesssim_d\underbrace{\|h\|^2\wedge\|h\|^4}_{=\psi_1(\|h\|)}\lesssim_d\sum_{j=1}^d\psi_1(h_j).
 \end{aligned}
\]
Conditionally on the other summands, with $\E_Y$ denoting expectation over $Y$,
\[
 h(Y)\overset{d}{=}-h(Y),\qquad \E_Y[h_i(Y)h_j(Y)]=\frac{\langle S_i,\mathsf A S_j\rangle}{k^2s^2},\qquad Y=Z,G.
\]
Thus the quadratic terms cancel in conditional expectation. Averaging gives
\[
 \left|\E[f(x+h(Z))-f(x+h(G))]\right|\lesssim_d\sum_{j=1}^d\E[\psi_1(h_j(Z))+\psi_1(h_j(G))].
\]
For either $Y$, apply the truncated moment bound in \Cref{lem:supp-gaussian-replacement-sum} to the $k$ summands in $S_j$ with $W=X_1$ and $c=k$.
Writing $q=\E[H(X,X')^2\mid X]$ and using $\psi_1(x/k)=\psi_k(x)/k^2$ gives
\[
 k^2\E[\psi_1(h_j(Y))]\lesssim
 k\E[q(1\wedge q/k)]+k\E[\psi_k(H(X,X'))]
 \leq n\tau_n(X_1)+\frac{n^2r^2}k\lesssim nr.
\]
Here $nr\leq k\leq n$, $c^2\psi_c(x)$ is nondecreasing in $c$ and $\tau_n(X_1)\lesssim r$ by \Cref{lem:supp-replacement-moments}\textup{\ref{item:supp-row-sums}}.
Summing over the $2dk$ replacements gives
\[
 \left|\E[f(\mathbf H_B)]-\E[f(\mathbf H_G)]\right|\lesssim_d 2dk\,\frac{nr}{k^2}\lesssim_d\frac{nr}k.
\]

\emph{Part~\textup{\ref*{item:supp-interval-probabilities}}.}
For $L^{-1}>2w$, $[z-w,z+w]\subseteq(z+w-L^{-1},z+w]$.
The concentration bound in \Cref{lem:supp-smoothing} and \eqref{eq:supp-sharp-interval-phase} give
\[
 \sup_z\PP(|\widetilde U-z|\leq w)\leq\omega_{\widetilde U}(1/L)\lesssim\frac1L\int_0^L|\varphi_{\widetilde U}(t)|\,\mathrm dt\lesssim
 \begin{cases}
 L^{-1/2}+\sqrt{rL},&\text{in general},\\
 L^{-1}+(rL)^4,&\text{if }\opnorm{\mathsf A}\leq s/24.
 \end{cases}
\]
For $\opnorm{\mathsf A}\leq s/24$, we used $|\varphi_{\widetilde U}|\leq1$ near zero and $\int_0^L(1\wedge t^{-4})\,\mathrm dt\leq1+\int_1^\infty t^{-4}\,\mathrm dt=4/3$.
Balancing the two terms in each bound gives $L^{-1}=\sqrt r$ and $L^{-1}=r^{4/5}$, respectively. Adding $2w$ to each value of $L^{-1}$ ensures $L^{-1}>2w$ and yields \eqref{eq:supp-sharp-interval}.
\end{proof}

We first bound the Gaussian factor that controls the accumulated replacement error.
\begin{lemma}
\label{lem:supp-gaussian-kernel-comparison}
Let $Y_1,\ldots,Y_m$ be centered square-integrable random elements of a separable real Hilbert space $\mathcal H$
with $Y_j\indep(Y_i)_{i<j}$ for $2\leq j\leq m$.
Put $S=\sum_j Y_j$ and let $Z\sim N(0,\Cov(S))$.
For fixed $b\in\mathcal H$ and a nonnegative self-adjoint trace-class operator $\mathsf D$,
\[
 \E e^{-\|\mathsf D^{1/2}(S+b)\|^2/2}
 \leq \E e^{-\|\mathsf D^{1/2}Z\|^2/2}
 +12\sum_j\E[\psi_1(\|\mathsf D^{1/2}Y_j\|)].
\]
\end{lemma}

\begin{proof}
For centered real $W\in L^2$, \citet[Lemma~4.2]{Bobkov2023} gives
\[
 |\varphi_W(1)|\leq\tfrac12(1+|\varphi_W(1)|^2)
 \leq1-\tfrac12\E[W^2]+4\E[\psi_1(W)]
 \leq e^{-\E[W^2]/2}+4\E[\psi_1(W)].
\]
Fix $x\in\mathcal H$. By independence and centering, $\varphi_Z(x)=\prod_j e^{-\E[\langle x,Y_j\rangle^2]/2}$.
Applying the bound to $W=\langle x,Y_j\rangle$ and telescoping with all factors in $[0,1]$ gives
\[
 \prod_j|\varphi_{Y_j}(x)|-\varphi_Z(x)
 \leq\sum_j\bigl(|\varphi_{Y_j}(x)|-e^{-\E[\langle x,Y_j\rangle^2]/2}\bigr)_+
 \leq4\sum_j\E[\psi_1(\langle x,Y_j\rangle)].
\]
Take $\xi\sim N(0,\mathsf D)$ with $\xi\indep(Y_1,\ldots,Y_m,Z)$.
For $\mathcal H$-valued $V\indep\xi$, Fubini's theorem gives
${\E_\xi\varphi_V(\xi)=\E\varphi_\xi(V)=\E e^{-\|\mathsf D^{1/2}V\|^2/2}}$.
Using this for $S+b$ and $Z$ with $|\varphi_{S+b}|=|\varphi_S|$ yields
\[
 \E e^{-\|\mathsf D^{1/2}(S+b)\|^2/2}
 =\E_\xi\varphi_{S+b}(\xi)
 \leq\E_\xi\prod_j|\varphi_{Y_j}(\xi)|
 \leq\E e^{-\|\mathsf D^{1/2}Z\|^2/2}+4\sum_j\E[\psi_1(\langle\xi,Y_j\rangle)].
\]
The claim follows from $\E_\xi[\psi_1(\langle\xi,y\rangle)]\leq3\psi_1(\|\mathsf D^{1/2}y\|)$ by \Cref{lem:supp-truncated-moments}\textup{\ref{item:supp-truncated-conditional}}.
\end{proof}

Let $G_{\mathsf A}\sim N(0,\mathsf A)$ on $\mathcal H$, where $\mathsf A$ is trace class with eigenvalues $\lambda=(\lambda_j)_j$.
Fix $t>0$. We suppress the dependence of $K_p$, $\mathsf R_p$ and $\rho_p$ on $t$ and $\mathsf A$.
We extend inner products bilinearly and use Hermitian norms and adjoints.
For $p\geq0$, put
\[
 \omega\coloneqq\sqrt2t,\qquad \mathsf R_p\coloneqq(I-\mathrm i\omega p\mathsf A)^{-1}.
\]
For $x\in\mathcal H$, define the shifted Gaussian integral
\[
 K_p(x)\coloneqq\E_G\exp\left(\frac{\mathrm i\omega}{2} \bigl(\|x+\sqrt p\,G_{\mathsf A}\|^2-p\tr(\mathsf A)\bigr)\right).
\]
In an orthonormal eigenbasis $(e_j)_j$ of $\mathsf A$ including a basis of $\ker\mathsf A$, write
\[
 x_j\coloneqq\langle x,e_j\rangle,\qquad G_{\mathsf A}\overset{d}{=}\sum_j\sqrt{\lambda_j}Z_je_j,\qquad Z_j\overset{\mathrm{i.i.d.}}{\sim}N(0,1).
\]
Expanding
\[
 (x_j+\sqrt{p\lambda_j}Z_j)^2-p\lambda_j =p\lambda_j(Z_j^2-1)+2\sqrt{p\lambda_j}x_jZ_j+x_j^2
\]
and applying \eqref{eq:supp-gaussian-square-integral} gives
\[
 \E_G\exp\left(\frac{\mathrm i\omega}{2}\bigl[(x_j+\sqrt{p\lambda_j}Z_j)^2-p\lambda_j\bigr]\right) =e^{\Lambda(\omega p\lambda_j/2)} \exp\left(\frac{\mathrm i\omega x_j^2}{2(1-\mathrm i\omega p\lambda_j)}\right).
\]
For each finite coordinate projection, independence gives the product of these factors.
Since the integrands have modulus one, bounded convergence and \eqref{eq:supp-gaussian-quadratic-cf} give
\begin{equation}
 K_p(x)=\varphi_\lambda(tp/\sqrt2)\exp\left(\frac{\mathrm i\omega}{2} \sum_j\frac{x_j^2}{1-\mathrm i\omega p\lambda_j}\right)=K_p(0)\exp\left(\frac{\mathrm i\omega}{2}\langle x,\mathsf R_p x\rangle\right),
 \label{eq:supp-shifted-gaussian-integral}
\end{equation}
where $K_p(0)=\varphi_\lambda(tp/\sqrt2)$ and $\mathsf R_p e_j=(1-\mathrm i\omega p\lambda_j)^{-1}e_j$.
Since $\frac{1}{1-\mathrm i a}=\frac{1+\mathrm i a}{1+a^2}$ for real $a$,
\[
 \operatorname{Im}\langle x,\mathsf R_p x\rangle =\omega p\sum_j\frac{\lambda_j x_j^2}{1+\omega^2p^2\lambda_j^2} =\omega p\|\mathsf A^{1/2}\mathsf R_p x\|^2.
\]
Applying $|e^{\mathrm i z}|=e^{-\operatorname{Im}z}$, $z\in\mathbb C$, to \eqref{eq:supp-shifted-gaussian-integral} yields
\begin{equation}
 |K_p(x)|=\mathcal B_\lambda(tp)e^{-\rho_p(x)^2/2},\qquad \rho_p(x)\coloneqq\omega\sqrt p\,\|\mathsf A^{1/2}\mathsf R_p x\|.
 \label{eq:supp-shifted-gaussian-modulus}
\end{equation}

Each replacement increases the covariance of the Gaussian sum from $p\mathsf A$ to $(p+1/n)\mathsf A$.
We replace the new increment's squared norm by its expectation in the diagonal correction.

\Needspace{3\baselineskip}
\begin{lemma}
\label{lem:supp-one-step-gaussian-replacement}
Let $n\geq2$ and let $Y$ be centered and square-integrable with $\Cov(Y)=\mathsf A/n$ and $\HSnorminline{\mathsf A}=1$.
Fix $t>0$, $p\geq0$ and $d\in\mathcal H$. For $v\in\mathcal H$ and $u\in\mathbb R$, set
\[
 h_v(u)\coloneqq e^{-\mathrm i\omega u^2\|v\|^2/2}K_p(d+uv).
\]
Put $z_v\coloneqq\mathrm i\omega\langle v,\mathsf R_p d\rangle$ and define $\xi_v\geq0$ by
\[
 \xi_v^2\coloneqq t^2\E_G[\langle v,d+\sqrt p\,G_{\mathsf A}\rangle^2]
 =t^2\{\langle v,d\rangle^2+p\|\mathsf A^{1/2}v\|^2\}.
\]
Then
\begin{equation}
 \frac{|\E[h_Y(1)]-K_{p+1/n}(d)|}{\mathcal B_\lambda(tp)}
 \lesssim \frac{t^2}{n^2}+\E[\psi_1(\xi_Y)]
 +e^{-\rho_p(d)^2/4}\{\E[|z_Y|^2]\E[\psi_1(\xi_Y)]\}^{1/2}.
 \label{eq:supp-one-step-gaussian-replacement}
\end{equation}
\end{lemma}

\begin{proof}
Put $D_v\coloneqq h_v(1)-h_v(0)-h_v'(0)-\tfrac12 h_v''(0)$. We first show that
\begin{equation}
 \begin{aligned}
 \E[h_Y(1)]-K_{p+1/n}(d)
 &=\E D_Y-\int_p^{p+1/n}\left(p+\frac1n-q\right)\partial_q^2K_q(d)\,\mathrm dq,\\
 |\E[h_Y(1)]-K_{p+1/n}(d)|
 &\leq\E|D_Y|+\frac1{2n^2}\sup_{p\leq q\leq p+1/n}|\partial_q^2K_q(d)|.
 \end{aligned}
 \label{eq:supp-one-step-decomposition}
\end{equation}
Indeed, \eqref{eq:supp-shifted-gaussian-integral} and $\mathsf R_p-I=\mathrm i\omega p\mathsf A\mathsf R_p$ give
\begin{equation}
 h_v(u)=K_p(d)\exp(uz_v+u^2w_v),\qquad
 w_v\coloneqq-t^2p\langle v,\mathsf A\mathsf R_pv\rangle.
 \label{eq:supp-interpolation-expansion}
\end{equation}
To differentiate \eqref{eq:supp-shifted-gaussian-integral}, use \eqrefs{eq:supp-gaussian-square-derivative,eq:supp-gaussian-quadratic-cf} and $\partial_q\mathsf R_q=\mathrm i\omega\mathsf A\mathsf R_q^2$. For $q\geq0$,
\[
 \begin{aligned}
 \frac{\partial_qK_q(0)}{K_q(0)}
 &=\sum_j\frac{\omega\lambda_j}{2}\Lambda'(\omega q\lambda_j/2)
 =-t^2q\tr(\mathsf A^2\mathsf R_q),\\
 g(q)\coloneqq\frac{\partial_q K_q(d)}{K_q(d)}
 &=-t^2\{q\tr(\mathsf A^2\mathsf R_q)+\langle d,\mathsf A\mathsf R_q^2d\rangle\}.
 \end{aligned}
\]
Since $\sum_j\lambda_j^2=1$ and $\sum_j\lambda_jd_j^2<\infty$, the first two derivatives can be taken termwise by local uniform convergence. We use right derivatives at zero.
Using $\E Y=0$ and $\Cov(Y)=\mathsf A/n$ in \eqref{eq:supp-interpolation-expansion} gives
\begin{equation}
 \begin{aligned}
 \E[h_Y'(0)]&=K_p(d)\E z_Y=0,\\
 \tfrac12\E[h_Y''(0)]&=\tfrac12 K_p(d)\E[z_Y^2+2w_Y]
 =-\frac{t^2}{n}K_p(d)\{\langle d,\mathsf A\mathsf R_p^2d\rangle+p\tr(\mathsf A^2\mathsf R_p)\}
 =\frac1n\partial_p K_p(d).
 \end{aligned}
 \label{eq:supp-interpolation-cancellation}
\end{equation}
Thus $\E[h_Y(1)]=K_p(d)+n^{-1}\partial_p K_p(d)+\E D_Y$. Taylor's formula with integral remainder now gives \eqref{eq:supp-one-step-decomposition}.

To bound the first term $\E|D_Y|$ in \eqref{eq:supp-one-step-decomposition}, write $\rho=\rho_p(d)$.
Since $\mathsf R_p-I=\mathrm i\omega p\mathsf A\mathsf R_p$ and $\opnorm{\mathsf R_p}\leq1$,
\[
 \begin{aligned}
 |z_v|&\leq\omega\bigl(|\langle v,d\rangle|+\sqrt p\,\|\mathsf A^{1/2}v\|\rho\bigr)
 \leq\sqrt{2(1+\rho^2)}\,\xi_v,\\
 |w_v|&\leq t^2p\|\mathsf A^{1/2}v\|^2\leq\xi_v^2.
 \end{aligned}
\]
Multiplying the two absolutely convergent exponential series in \eqref{eq:supp-interpolation-expansion} gives
\[
 \frac{h_v(u)}{K_p(d)}
 =e^{uz_v}e^{u^2w_v}
 =\sum_{j,k\geq0}\frac{z_v^jw_v^k}{j!k!}\,u^{j+2k}.
\]
In $D_v$ we subtract the terms of degree at most two and set $u=1$.
The cubic terms correspond to $(j,k)=(1,1)$ and $(3,0)$.
Since $\xi_v^{j+2k}\leq\xi_v^4$ for $\xi_v\leq1$ and $j+2k\geq4$,
\begin{equation}
 \left|\frac{D_v}{K_p(d)}-z_v\left(w_v+\frac{z_v^2}{6}\right)\right|
 \leq\sum_{\substack{j,k\geq0\\j+2k\geq4}}\frac{|z_v|^j|w_v|^k}{j!k!}
 \leq\xi_v^4 e^{1+\sqrt{2(1+\rho^2)}}.
 \label{eq:supp-interpolation-derivatives}
\end{equation}
In \eqref{eq:supp-shifted-gaussian-modulus}, $e^{-\rho^2/2}$ absorbs both $1+\rho^2$ and $e^{1+\sqrt{2(1+\rho^2)}}$ while retaining $e^{-\rho^2/4}$.
For $\xi_v>1$,
\[
 \frac{|D_v|}{\mathcal B_\lambda(tp)}
 \leq1+e^{-\rho^2/2}\bigl(1+|z_v|+|w_v|+\tfrac12|z_v|^2\bigr)
 \lesssim\xi_v^2.
\]
Thus, with $\psi_1(x)=x^4\wedge x^2$,
\begin{equation}
 \frac{|D_v|}{\mathcal B_\lambda(tp)}
 \lesssim\psi_1(\xi_v)+e^{-\rho^2/4}|z_v|\sqrt{\psi_1(\xi_v)}.
 \label{eq:supp-interpolation-first-remainder}
\end{equation}
Applying Cauchy--Schwarz to \eqref{eq:supp-interpolation-first-remainder} yields
\begin{equation}
 \frac{\E|D_Y|}{\mathcal B_\lambda(tp)}
 \lesssim \E\psi_1(\xi_Y)+e^{-\rho_p(d)^2/4}
 \{\E|z_Y|^2\,\E\psi_1(\xi_Y)\}^{1/2}.
 \label{eq:supp-one-step-moment-error}
\end{equation}

For the second term in \eqref{eq:supp-one-step-decomposition}, differentiate $g$ using $\mathsf R_q+q\partial_q\mathsf R_q=\mathsf R_q^2$ to obtain
\[
 g'(q)=-t^2\{\tr(\mathsf A^2\mathsf R_q^2)+2\mathrm i\omega\langle d,\mathsf A^2\mathsf R_q^3d\rangle\}.
\]
Put $m\coloneqq\E[\xi_Y^2]=t^2\{p+\langle d,\mathsf A d\rangle\}/n$, since $\tr(\mathsf A^2)=1$.
For $p\leq q\leq p+1/n$, we use $\opnorm{\mathsf R_q}\leq1$ and $\mathsf A^2\preceq\mathsf A$ to bound
\[
 \begin{aligned}
 \frac{|g(q)|}{n}&\leq\frac{t^2}{n}\{q+\langle d,\mathsf A d\rangle\}\leq m+\frac{t^2}{n^2},\\
 \frac{|g'(q)|}{n^2}&\lesssim\frac{t^2}{n^2}\{1+t\langle d,\mathsf A d\rangle\}\leq\frac{t^2}{n^2}+\frac tn m.
 \end{aligned}
\]
By \eqref{eq:supp-shifted-gaussian-modulus}, $|K_q(d)|\leq\mathcal B_\lambda(tq)\leq\mathcal B_\lambda(tp)$. Hence $\partial_q^2 K_q(d)=K_q(d)\{g'(q)+g(q)^2\}$ yields
\begin{equation}
 \frac{|\partial_q^2K_q(d)|}{n^2\mathcal B_\lambda(tp)}
 \leq\frac{|g'(q)|+|g(q)|^2}{n^2}
 \lesssim\frac{t^2}{n^2}+\frac{t^4}{n^4}+m^2.
 \label{eq:supp-interpolation-second-remainder}
\end{equation}
The left side of \eqref{eq:supp-one-step-gaussian-replacement} is at most two by \eqref{eq:supp-shifted-gaussian-modulus}. Since $m\wedge m^2=\psi_1(\sqrt m)$, \eqref{eq:supp-sharp-jensen} gives
\[
 2\wedge\left(\frac{t^2}{n^2}+\frac{t^4}{n^4}+m^2\right)
 \lesssim\frac{t^2}{n^2}+(m\wedge m^2)
 \leq\frac{t^2}{n^2}+2\E[\psi_1(\xi_Y)].
\]
Substituting \eqrefs{eq:supp-one-step-moment-error,eq:supp-interpolation-second-remainder} into \eqref{eq:supp-one-step-decomposition} proves the claim.
\end{proof}

\begin{lemma}
\label{lem:supp-shifted-characteristic-functions}
In the setting of \Cref{thm:supp-centered-pair-gaussian-comparison}, let $\lambda$ list the eigenvalues of $\mathsf A/s$, with $I_\lambda$ as in \eqref{eq:supp-spectral-integral}.
Suppose $\sqrt N\|\eta\|^2\leq Ks$ for a fixed $K\geq0$.
If $\eta=0$, one may also take $r=\tau_n(X_1)$. For $1\leq L\leq r^{-1/4}$,
\begin{equation}
 \sup_{0<t\leq L}\frac{|\varphi_U(t)-\varphi_{U^G}(t)|}{t}
 \lesssim_K\sqrt r\,I_\lambda(L).
 \label{eq:supp-lindeberg-smooth-target}
\end{equation}
\end{lemma}

\begin{proof}
Rescale $X_i,G_{\mathsf A},\eta$ by $s^{-1/2}$ so that $s=1$. Fix $0<t\leq L\leq r^{-1/4}$ with $L\geq1$ and put $\beta\coloneqq\sqrt r(t\vee t^2)$.
By \Cref{lem:supp-replacement-moments} and $t\vee t^2\leq L^2$,
\begin{equation}
 n^{-1}\leq r\leq1,\qquad \tau_n(X_1)\leq\sqrt3\,r,\qquad
 \frac{t^2}n\leq\beta^2=r(t^2\vee t^4)\leq1.
 \label{eq:supp-lindeberg-gaussian-fourth}
\end{equation}

\emph{Gaussian replacement.}
Take $G_{\mathsf A}\indep(X_1,\ldots,X_n)$ and set $b\coloneqq\sqrt{n-1}\eta$, so $\|b\|^2\leq\sqrt N\|\eta\|^2\leq K$.
For $0\leq k\leq n$, put $p\coloneqq k/n$ and
\[
 d_k\coloneqq b+\frac1{\sqrt n}\sum_{j>k}X_j,\qquad
 T_k\coloneqq\frac{\|d_k+\sqrt p\,G_{\mathsf A}\|^2-n^{-1}\sum_{j>k}\|X_j\|^2-p\tr(\mathsf A)}{\sqrt2}.
\]
By \eqref{eq:supp-hilbert-gaussian-comparison-variables}, $T_n=U^G$. The linear terms $\sqrt2\langle d_0-b,b\rangle$ cancel in $U-T_0$, giving
\[
 U-T_0=\left(1-\frac{\sqrt N}n\right)
 \left(\frac{\sum_{i\ne j}\langle X_i,X_j\rangle}{\sqrt{2N}}+\sqrt{\frac N2}\|\eta\|^2\right).
\]
Applying \Cref{lem:supp-full-pair-moments} with $W_i=X_i$
and using $1-\sqrt N/n\leq1/n$ gives
\[
 \E[(U-T_0)^2]
 =\left(1-\frac{\sqrt N}n\right)^2
 \left(\tr(\mathsf A^2)+\frac N2\|\eta\|^4\right)
 \leq\frac{1+K^2/2}{n^2}.
\]
Since $|\varphi_U(t)-\varphi_{T_0}(t)|\leq t\{\E[(U-T_0)^2]\}^{1/2}$, telescoping gives
\begin{equation}
 |\varphi_U(t)-\varphi_{U^G}(t)|
 \leq C_K\frac tn+\sum_{k=0}^{n-1}|\varphi_{T_k}(t)-\varphi_{T_{k+1}}(t)|.
 \label{eq:supp-interpolation-endpoints}
\end{equation}
Fix $k<n$. In the notation of \Cref{lem:supp-one-step-gaussian-replacement}, put $Y\coloneqq X_{k+1}/\sqrt n$ and $d\coloneqq d_{k+1}$, so $d_k=d+Y$.
Let $\mathscr F\coloneqq\sigma(X_j:j>k+1)$. Conditioning on $\mathscr F$ and integrating first over $G_{\mathsf A}$ gives
\[
 \begin{aligned}
 \E[e^{\mathrm itT_k}\mid\mathscr F]
 &=\exp\left(-\frac{\mathrm i\omega}{2n}\sum_{j>k+1}\|X_j\|^2\right)\E_Y[h_Y(1)],\\
 \E[e^{\mathrm itT_{k+1}}\mid\mathscr F]
 &=\exp\left(-\frac{\mathrm i\omega}{2n}\sum_{j>k+1}\|X_j\|^2\right)K_{p+1/n}(d_{k+1}).
 \end{aligned}
\]
The triangle inequality and the identity $|e^{\mathrm i u}|=1$ for real $u$ give
\begin{equation}
 |\varphi_{T_k}(t)-\varphi_{T_{k+1}}(t)|
 \leq\E\left|\E[e^{\mathrm itT_k}-e^{\mathrm itT_{k+1}}\mid\mathscr F]\right|
 =\E\left|\E_Y[h_Y(1)]-K_{p+1/n}(d_{k+1})\right|.
 \label{eq:supp-replacement-conditional-step}
\end{equation}
Put $S\coloneqq\sum_{j>k+1}X_j+\sqrt k\,G_{\mathsf A}$. Since $d_{k+1}+\sqrt p\,G_{\mathsf A}=b+S/\sqrt n$ and $Y=X_{k+1}/\sqrt n$,
\[
 \frac{\xi_Y^2}{t^2}
 =\E_G\left[\left\langle Y,b+\frac{S}{\sqrt n}\right\rangle^2\right]
 =\E_G\left[\left(\langle Y,b\rangle+\frac{\langle X_{k+1},S\rangle}{n}\right)^2\right].
\]
The Gaussian term in $S$ has the law of a sum of $k$ independent copies of $G_{\mathsf A}$.
Since $S$ is centered and independent of $X_{k+1}$, \Cref{lem:supp-gaussian-replacement-sum} with $m=n-1$ gives
\[
 \frac{\E[\xi_Y^2]}{t^2}
 =\E[\langle Y,b\rangle^2]+\frac{\E[\langle X_{k+1},S\rangle^2]}{n^2}
 =\frac{\|\mathsf A^{1/2}b\|^2}{n}+\frac{n-1}{n^2}.
\]
For $k=0$, $p=0$, $|z_Y|^2=2t^2\langle Y,d_1\rangle^2=2\xi_Y^2$ and $\psi_1(\xi_Y)\leq \xi_Y^2$. By \Cref{lem:supp-one-step-gaussian-replacement} and \eqref{eq:supp-replacement-conditional-step},
\[
 |\varphi_{T_0}(t)-\varphi_{T_1}(t)|
 \lesssim\frac{t^2}{n^2}+\E[\xi_Y^2]
 =\frac{t^2}n\left(1+\|\mathsf A^{1/2}b\|^2\right)
 \lesssim_K\frac{t^2}n.
\]

\emph{Truncated moments.}
Apply \Cref{lem:supp-truncated-moments}\textup{\ref{item:supp-truncated-conditional}} with conditioning on $X_1,\ldots,X_n$, then use part~\textup{\ref{item:supp-truncated-scaling}} and $\psi_1(u/n)=\psi_n(u)/n^2$ to obtain
\[
 n\E[\psi_1(\xi_Y/t)]
 \leq 2n\E\Bigl[\psi_1\Bigl(\langle Y,b\rangle+\frac{\langle X_{k+1},S\rangle}{n}\Bigr)\Bigr]
 \lesssim n\E[\psi_1(\langle Y,b\rangle)]+\frac1n\E[\psi_n(\langle X_{k+1},S\rangle)].
\]
With $q=\|\mathsf A^{1/2}X_1\|^2$, the truncated moment bound in \Cref{lem:supp-gaussian-replacement-sum} for $m=n-1$ and $c=n$ gives
\[
 \frac1n\E[\psi_n(\langle X_{k+1},S\rangle)]
 \lesssim \E[q(1\wedge q/n)]+\ell_n(X_1)^2
 \lesssim\tau_n(X_1).
\]
For $b\ne0$, apply \Cref{lem:supp-replacement-moments}\textup{\ref{item:supp-weighted-moments}} with the orthogonal projection $b\otimes b/\|b\|^2$. By \Cref{lem:supp-truncated-moments}\textup{\ref{item:supp-truncated-scaling}} and $\|b\|^2\leq K$,
\[
 n\E[\psi_1(\langle Y,b\rangle)]
 \leq\sqrt3(\|b\|^2\vee\|b\|^4)\ell_n(X_1)
 \lesssim_K\|b\|^2\ell_n(X_1).
\]
This bound also holds for $b=0$. Scaling by $t$ and using \eqref{eq:supp-lindeberg-gaussian-fourth} give
\begin{equation}
 n\E[\psi_1(\xi_Y)]
 \lesssim_K(t^2\vee t^4)\{\tau_n(X_1)+\|b\|^2\ell_n(X_1)\}\lesssim_K\beta^2.
 \label{eq:supp-lindeberg-scaled-moment}
\end{equation}
When $\eta=0$, the shift term vanishes, so we may take $r=\tau_n(X_1)$.

For $1\leq k<n$, $p>0$. Since $Y\indep d$, $\E Y=0$ and $\Cov(Y)=\mathsf A/n$, \eqref{eq:supp-shifted-gaussian-modulus} gives
\[
 n\E_Y|z_Y|^2
 =n\omega^2\E_Y|\langle Y,\mathsf R_p d\rangle|^2
 =\omega^2\|\mathsf A^{1/2}\mathsf R_p d\|^2
 =\frac{\rho_p(d)^2}{p}.
\]
We apply \Cref{lem:supp-one-step-gaussian-replacement} in \eqref{eq:supp-replacement-conditional-step}. For the mixed term, we use $\E[\E_Y\psi_1(\xi_Y)]=\E\psi_1(\xi_Y)$ and Cauchy--Schwarz in $d$ to obtain
\[
 \begin{aligned}
 n\E\left[e^{-\rho_p(d)^2/4}
 \{\E_Y|z_Y|^2\,\E_Y\psi_1(\xi_Y)\}^{1/2}\right]
 &=\E\left[\frac{\rho_p(d)e^{-\rho_p(d)^2/4}}{\sqrt p}
 \{n\E_Y\psi_1(\xi_Y)\}^{1/2}\right]\\
 &\leq\left\{\frac1p\E[\rho_p(d)^2e^{-\rho_p(d)^2/2}]\right\}^{1/2}
 \{n\E\psi_1(\xi_Y)\}^{1/2}.
 \end{aligned}
\]
By \eqrefs{eq:supp-lindeberg-gaussian-fourth,eq:supp-lindeberg-scaled-moment} and $u^2e^{-u^2/2}\lesssim e^{-u^2/4}$,
\begin{equation}
 \begin{aligned}
 \frac{n|\varphi_{T_k}(t)-\varphi_{T_{k+1}}(t)|}{\mathcal B_\lambda(tp)}
 &\lesssim_K\beta^2+\frac{\beta}{\sqrt p}\left\{\E[\rho_p(d)^2e^{-\rho_p(d)^2/2}]\right\}^{1/2}\\
 &\lesssim_K\beta\left\{\beta+\left(p^{-1}\E e^{-\rho_p(d)^2/4}\right)^{1/2}\right\}.
 \end{aligned}
 \label{eq:supp-replacement-increment}
\end{equation}

\emph{Spectral decay.}
For \eqref{eq:supp-replacement-increment}, we need a bound on $\mathcal B_\lambda(tp)^2\E e^{-\rho_p(d)^2/4}$.
Since $\mathsf R_p^*\mathsf R_p=(I+2t^2p^2\mathsf A^2)^{-1}$, put
\[
 \mathsf D\coloneqq t^2p\mathsf A\mathsf R_p^*\mathsf R_p
 =t^2p\mathsf A(I+2t^2p^2\mathsf A^2)^{-1}.
\]
Then
\[
 \frac{\rho_p(d)^2}{4}
 =\frac{t^2p}{2}\|\mathsf A^{1/2}\mathsf R_p d\|^2
 =\frac12\|\mathsf D^{1/2}d\|^2,
 \qquad 0\preceq\mathsf D\preceq t^2p\mathsf A.
\]
Since $\Cov(d-b)=(1-p-1/n)\mathsf A$, take $Z\sim N(0,(1-p-1/n)\mathsf A)$. For $k<n-1$, applying \Cref{lem:supp-gaussian-kernel-comparison} to $d-b$ with shift $b$ gives
\begin{equation}
 \E e^{-\rho_p(d)^2/4}
 \leq \E e^{-\|\mathsf D^{1/2}Z\|^2/2}
 +12\sum_{j>k+1}\E[\psi_1(\|\mathsf D^{1/2}X_j/\sqrt n\|)].
 \label{eq:supp-replacement-kernel-comparison}
\end{equation}
For $k=n-1$, the same bound holds since $Z=0$ a.s.\ and the sum is empty.

By \Cref{lem:supp-truncated-moments}\textup{\ref{item:supp-truncated-scaling}} and \eqref{eq:supp-lindeberg-gaussian-fourth},
\begin{equation}
 \begin{aligned}
 12\sum_{j>k+1}\E[\psi_1(\|\mathsf D^{1/2}X_j/\sqrt n\|)]
 &\leq12p(t^2\vee t^4)n\E[\psi_1(\|\mathsf A^{1/2}Y\|)]\\
 &=12p(t^2\vee t^4)\E[q(1\wedge q/n)]\\
 &\leq12p(t^2\vee t^4)\tau_n(X_1)\lesssim p\beta^2.
 \end{aligned}
 \label{eq:supp-replacement-truncation-error}
\end{equation}
For the Gaussian term, the eigenvalues of $\mathsf D$ are $t^2p\lambda_j/(1+2t^2p^2\lambda_j^2)$. Gaussian integration gives
\begin{equation}
 \begin{aligned}
 \mathcal B_\lambda(tp)^2\E e^{-\|\mathsf D^{1/2}Z\|^2/2}
 &=\mathcal B_\lambda(tp)^2\prod_j\left(1+\frac{t^2p(1-p-1/n)\lambda_j^2}{1+2t^2p^2\lambda_j^2}\right)^{-1/2}\\
 &=\prod_j[1+t^2p(1+p-1/n)\lambda_j^2]^{-1/2}\\
 &=\mathcal B_\lambda\left(t\sqrt{\frac{p(1+p-1/n)}2}\right)^2
 \leq\mathcal B_\lambda(t\sqrt{p/2})^2,
 \end{aligned}
 \label{eq:supp-replacement-gaussian-decay}
\end{equation}
where the last inequality follows because $p\geq1/n$ and $\mathcal B_\lambda$
is nonincreasing on $[0,\infty)$.
Combining \eqrefs{eq:supp-replacement-kernel-comparison,eq:supp-replacement-truncation-error,eq:supp-replacement-gaussian-decay}, taking square roots and dividing by $\sqrt p$, we obtain
\[
 \mathcal B_\lambda(tp)\left(p^{-1}\E e^{-\rho_p(d)^2/4}\right)^{1/2}
 \leq\frac{\mathcal B_\lambda(t\sqrt{p/2})}{\sqrt p}+C\beta\mathcal B_\lambda(tp).
\]
Substitute this bound into \eqref{eq:supp-replacement-increment} and use $\beta\leq1$ to obtain
\begin{equation}
 |\varphi_{T_k}(t)-\varphi_{T_{k+1}}(t)|
 \lesssim_K\frac\beta n\left\{\mathcal B_\lambda(tp)+\frac{\mathcal B_\lambda(t\sqrt{p/2})}{\sqrt p}\right\}.
 \label{eq:supp-replacement-spectral-decay}
\end{equation}
Both summands decrease in $p$, so their right Riemann sums are bounded by the corresponding integrals. In the second integral, $u=t\sqrt{p/2}$ gives $\mathrm dp/\sqrt p=2\sqrt2\,\mathrm du/t$. Thus
\[
\begin{aligned}
 \sum_{k=1}^{n-1}|\varphi_{T_k}(t)-\varphi_{T_{k+1}}(t)|
 &\lesssim_K\beta\int_0^1\left\{\mathcal B_\lambda(tp)+\frac{\mathcal B_\lambda(t\sqrt{p/2})}{\sqrt p}\right\}\,\mathrm dp\\
 &=\frac{\beta}{t}\{I_\lambda(t)+2\sqrt2\,I_\lambda(t/\sqrt2)\}
 \leq\frac{4\beta}{t}I_\lambda(t).
\end{aligned}
\]
Since $\log(1+u)\leq u$ for $u\geq0$ and $\sum_j\lambda_j^2=1$, $\mathcal B_\lambda(u)\geq e^{-u^2/2}$ and hence $I_\lambda(L)\gtrsim1$.
Substituting this sum and the $k=0$ bound into \eqref{eq:supp-interpolation-endpoints} gives
\[
 \frac{|\varphi_U(t)-\varphi_{U^G}(t)|}{t}
 \lesssim_K\frac{1+t}n+\sqrt r(1\vee t^{-1})I_\lambda(t)\lesssim_K\sqrt r\,I_\lambda(L),
\]
where $I_\lambda(t)\leq t\wedge I_\lambda(L)$ and $(1+t)/n\leq2n^{-3/4}\leq2\sqrt r$. Taking the supremum over $0<t\leq L$ proves \eqref{eq:supp-lindeberg-smooth-target}.
\end{proof}

The same spectral integral controls the concentration of $U^G$ and the smoothing error, with or without an independent Gaussian square.
Part~\textup{\ref*{item:supp-shift-convolution}} below supplies the convolution bound for \Cref{lem:supp-sharp-residual-comparison}.

\begin{lemma}
\label{lem:supp-sharp-shift}
In the setting of \Cref{thm:supp-centered-pair-gaussian-comparison}, write $s=\HSnorminline{\mathsf A}$ and $r=\ell_n(X_1)$.
\begin{enumerate}[romanparts,beginpenalty=10000]
\item\label{item:supp-shift-anticoncentration} \textup{Anti-concentration.}
For every deterministic $\eta\in\mathcal H$ and every $\varepsilon>0$,
\begin{equation}
 \sup_{x\in\mathbb R}\PP_G(|U^G-x|\leq\varepsilon)\leq C\sqrt\varepsilon.
 \label{eq:supp-lindeberg-gaussian-anticoncentration}
\end{equation}
\item\label{item:supp-shift-comparison} \textup{Gaussian comparison.}
For each fixed $K\geq0$, if $\sqrt N\|\eta\|^2\leq Ks$, then
\begin{equation}
 d_{\mathrm K}(U,U^G)\leq C_K r^{1/8},
 \qquad
 d_{\mathrm K}(U,U^G)\leq C_K r^{1/4}
 \quad\text{if }\opnorm{\mathsf A}\leq s/2.
 \label{eq:supp-sharp-shift}
\end{equation}
\item\label{item:supp-shift-convolution} \textup{Convolution with a Gaussian square.}
Suppose $\eta=0$ and let
\[
 G_0=Z^2-1,\qquad Z\sim N(0,1),\qquad Z\indep(X_1,\ldots,X_n,G_{\mathsf A}).
\]
For every $v>0$, $vG_0+U^G$ has a density $f_{vG_0+U^G}$ and
\begin{equation}
 \|f_{vG_0+U^G}\|_\infty\leq Cv^{-1/2},
 \qquad
 d_{\mathrm K}(vG_0+U,vG_0+U^G)\leq Cv^{-1/2}\tau_n(X_1)^{1/4}.
 \label{eq:supp-sharp-convolution}
\end{equation}
\end{enumerate}
Here $C$ is universal and $C_K$ depends only on $K$.
\end{lemma}

\begin{proof}
\emph{Part~\textup{\ref*{item:supp-shift-anticoncentration}}.}
Let $\lambda_1\geq\lambda_2\geq\cdots$ be the eigenvalues of $\mathsf A/s$. Applying \eqref{eq:supp-shifted-gaussian-modulus} to $G_{\mathsf A}/\sqrt s$ gives
\[
 |\varphi_{U^G}(t)|=\left|K_1\left(\sqrt{(n-1)/s}\,\eta\right)\right|\leq\mathcal B_\lambda(t).
\]
Hence \Cref{lem:supp-smoothing} gives, for $L>0$,
\begin{equation}
 \omega_{U^G}(1/L)
 \lesssim\frac1L\int_0^L|\varphi_{U^G}(t)|\,\mathrm dt
 \leq\frac{I_\lambda(L)}L.
 \label{eq:supp-lindeberg-spectral-concentration}
\end{equation}
Applying \eqref{eq:supp-sharp-product} with $b=1$ in general and $b=4$ when $\lambda_1\leq1/2$ gives
\begin{equation}
 I_\lambda(L)\leq
 \begin{cases}
 \displaystyle\int_0^L(1+2u^2)^{-1/4}\,\mathrm du\lesssim\sqrt L,&\text{in general},\\[6pt]
 \displaystyle\int_0^L(1+u^2/2)^{-1}\,\mathrm du\lesssim1,&\lambda_1\leq1/2.
 \end{cases}
 \label{eq:supp-lindeberg-smoothing-functions}
\end{equation}
Since $[x-\varepsilon,x+\varepsilon]\subset(x-2\varepsilon,x+\varepsilon]$, \eqrefs{eq:supp-lindeberg-spectral-concentration,eq:supp-lindeberg-smoothing-functions} with $L=1/(3\varepsilon)$ give \eqref{eq:supp-lindeberg-gaussian-anticoncentration}.

\emph{Part~\textup{\ref*{item:supp-shift-comparison}}.}
For both remaining parts, let $D\indep(U,U^G)$ be real-valued. Suppose $\sqrt N\|\eta\|^2\leq Ks$ and take $r=\ell_n(X_1)$ or, when $\eta=0$, $r=\tau_n(X_1)$.
Independence gives $\varphi_{U+D}-\varphi_{U^G+D}=\varphi_D(\varphi_U-\varphi_{U^G})$.
For $1\leq L\leq r^{-1/4}$, \Cref{lem:supp-smoothing,lem:supp-shifted-characteristic-functions} give
\begin{equation}
\begin{aligned}
 d_{\mathrm K}(U+D,U^G+D)
 &\lesssim\omega_{U^G+D}(1/L)+\int_0^L|\varphi_D(t)|\,\frac{|\varphi_U(t)-\varphi_{U^G}(t)|}{t}\,\mathrm dt\\
 &\lesssim_K\omega_{U^G+D}(1/L)+\sqrt r\,I_\lambda(L)\int_0^L|\varphi_D(t)|\,\mathrm dt.
\end{aligned}
 \label{eq:supp-lindeberg-kolmogorov-fourth}
\end{equation}
For $D=0$, $\varphi_D\equiv1$, so \eqrefs{eq:supp-lindeberg-spectral-concentration,eq:supp-lindeberg-kolmogorov-fourth} give
\[
 d_{\mathrm K}(U,U^G)
 \lesssim_K\frac{I_\lambda(L)}L+\sqrt r\,L I_\lambda(L)
 =\frac{I_\lambda(L)}L(1+\sqrt r\,L^2).
\]
Taking $L=r^{-1/4}$ balances the two terms. By \eqref{eq:supp-lindeberg-smoothing-functions},
\begin{equation}
 d_{\mathrm K}(U,U^G)\lesssim_K\frac{I_\lambda(L)}L
 \lesssim_K
 \begin{cases}
 L^{-1/2}=r^{1/8},&\text{in general},\\
 L^{-1}=r^{1/4},&\lambda_1\leq1/2.
 \end{cases}
 \label{eq:supp-lindeberg-fourth-optimization}
\end{equation}

\emph{Part~\textup{\ref*{item:supp-shift-convolution}}.}
For $\eta=0$, put
\[
 \widetilde G\coloneqq
 \left(\sqrt v\,Z,\frac{G_{\mathsf A}}{2^{1/4}\sqrt s}\right)
 \sim N\left(0,v\oplus\frac{\mathsf A}{\sqrt2\,s}\right).
\]
Then $vG_0+U^G=\|\widetilde G\|^2-\E\|\widetilde G\|^2$.
Let $\mu_1\geq\mu_2\geq\cdots$ be the eigenvalues of $\Cov(\widetilde G)$.
These are $v$ and $(\lambda_j/\sqrt2)_j$, arranged in decreasing order. Since $\sum_j\lambda_j^2=1$,
\[
 \sum_{j\geq1}\mu_j^2=v^2+\frac12,\qquad
 \sum_{j\geq2}\mu_j^2=v^2+\frac12-\max\{v^2,\lambda_1^2/2\}\geq v^2\wedge\frac12.
\]
Centering only translates the density. Thus \citet[equation~(2.1) and Theorem~2.6]{Gotzeetal2019} give
\[
 \|f_{vG_0+U^G}\|_\infty
 \lesssim\biggl[\Bigl(\sum_{j\geq1}\mu_j^2\Bigr)\Bigl(\sum_{j\geq2}\mu_j^2\Bigr)\biggr]^{-1/4}
 \leq\bigl[(v^2+\tfrac12)(v^2\wedge\tfrac12)\bigr]^{-1/4}
 \leq(v^2/2)^{-1/4}\lesssim v^{-1/2}.
\]
By \eqref{eq:supp-gaussian-quadratic-cf}, $|\varphi_{vG_0}(t)|=(1+4v^2t^2)^{-1/4}\leq(2vt)^{-1/2}$ for $t>0$. Thus
\[
 \omega_{vG_0+U^G}(1/L)
 \leq\frac{\|f_{vG_0+U^G}\|_\infty}{L}\lesssim\frac1{L\sqrt v},
 \quad
 \int_0^L|\varphi_{vG_0}(t)|\,\mathrm dt
 \leq\int_0^L(2vt)^{-1/2}\,\mathrm dt=\sqrt{\frac{2L}{v}}.
\]
With $D=vG_0$, $K=0$, $r=\tau_n(X_1)$ and $L=r^{-1/4}$, \eqrefs{eq:supp-lindeberg-smoothing-functions,eq:supp-lindeberg-kolmogorov-fourth} give
\[
 d_{\mathrm K}(vG_0+U,vG_0+U^G)
 \lesssim\frac1{L\sqrt v}+\sqrt r\,I_\lambda(L)\sqrt{\frac Lv}
 \lesssim\frac{1+\sqrt r\,L^2}{L\sqrt v}\lesssim v^{-1/2}\tau_n(X_1)^{1/4}.
\]
\end{proof}

\subsubsection{Gaussian comparison for centered scores}
\label{subsec:supp-sharp-centered-comparison}

\begin{proof}[Proof of \Cref{thm:supp-centered-pair-gaussian-comparison}]
\Cref{lem:supp-sharp-shift}\textup{\ref{item:supp-shift-anticoncentration}} gives the interval bound for every $\eta$.
Part~\textup{\ref*{item:supp-shift-comparison}} gives \eqref{eq:supp-lindeberg-fourth-conclusion}
for $0<\sqrt N\|\eta\|^2\leq Ks$ and, with $K=0$, for $\eta=0$ and $\opnorm{\mathsf A}\leq s/2$.
By scale invariance and $d_{\mathrm K}\leq1$, it remains to show
\[
 d_{\mathrm K}(U,U^G)\lesssim r^{1/4}\quad\text{for}\quad
 \eta=0,\quad\HSnorm{\mathsf A}=1,\quad \lambda_1\coloneqq\opnorm{\mathsf A}>1/2,\quad r=\ell_n(X_1)\leq1/8 .
\]
By \Cref{lem:supp-replacement-moments}\textup{\ref{item:supp-weighted-moments}}, $1/n\leq r\leq1/8$, so $n\geq8$.

\emph{Step 1. Leading-coordinate decomposition.}
Fix a unit vector $v$ with $\mathsf A v=\lambda_1 v$ and write
\[
 X_i=\sqrt{n\lambda_1}\,u_i v+Y_i,\qquad
 u_i\coloneqq\frac{\langle X_i,v\rangle}{\sqrt{n\lambda_1}},\qquad
 Y_i\coloneqq X_i-\langle X_i,v\rangle v,\quad i=1,\ldots,n.
\]
Then $Y_i\perp v$ and, since $\E X_i=0$,
\[
 \E[u_i]=0,\qquad
 \E[u_i^2]=\frac{\langle\mathsf A v,v\rangle}{n\lambda_1}=\frac1n,\qquad
 \E[u_iY_i]=\frac{\mathsf A v-\lambda_1 v}{\sqrt{n\lambda_1}}=0.
\]
By independence, $L\coloneqq\sum_i u_i$ has mean zero and variance one. Moreover,
\[
 \mathsf B\coloneqq\E[Y_i\otimes Y_i]=\mathsf A-\lambda_1 v\otimes v,\qquad
 \delta\coloneqq\HSnorm{\mathsf B}=\sqrt{1-\lambda_1^2}.
\]
With $c\coloneqq\lambda_1/\sqrt2$, substituting $\langle X_i,X_j\rangle=n\lambda_1 u_i u_j+\langle Y_i,Y_j\rangle$ in~\eqref{eq:supp-hilbert-gaussian-comparison-variables} gives
\[
 U=c\sqrt{\frac n{n-1}}\Biggl\{\Bigl(\underbrace{\sum_i u_i}_{=\,L}\Bigr)^2-\sum_i u_i^2\Biggr\}
 +\underbrace{\frac{\sum_{i\ne j}\langle Y_i,Y_j\rangle}{\sqrt{2N}}}_{\eqqcolon\,V},\qquad
 U^G\overset d=cG_0+\underbrace{\frac{\|G_{\mathsf B}\|^2-\tr(\mathsf B)}{\sqrt2}}_{\eqqcolon\,Q_{\mathsf B}}.
\]
Here $G_0=Z^2-1$ as in \Cref{lem:supp-sharp-shift}\textup{\ref{item:supp-shift-convolution}}, with
$Z\sim N(0,1)$ and $G_{\mathsf B}\sim N(0,\mathsf B)$ independent of each other and of the sample.
Both $V$ and $Q_{\mathsf B}$ have mean zero and variance $\delta^2$.
For \mbox{$\delta>0$}, this follows from \Cref{lem:supp-full-pair-moments} with $W_i=Y_i$
and the identity $\Var(\|G_{\mathsf B}\|^2)=2\tr(\mathsf B^2)$, respectively.
If $\delta=0$, both vanish a.s.
The arrows indicate comparisons of laws.
\[
 U \xrightarrow[\text{\Cref{lem:supp-sharp-diagonal-removal}}]{\text{diagonal correction}} c(L^2-1)+V
 \xrightarrow[\text{Stein's method}]{L\mapsto Z} cG_0+V
 \xrightarrow[\text{\Cref{lem:supp-sharp-residual-comparison}}]{V\mapsto Q_{\mathsf B}} cG_0+Q_{\mathsf B}\overset d=U^G.
\]

\emph{Step 2. Reduction to a smooth comparison.}
Although $L$ has mean zero and variance one, it need not be independent of $V$.
For $t\in\mathbb R$,
\[
 \PP\big(c(L^2-1)+V\leq t\big)=\E[g_t(L,V)],\qquad
 g_t(x,y)\coloneqq\mathds 1\{c(x^2-1)+y\leq t\}.
\]
Step~3 compares $\E[p_\pm(L,V)]$ and $\E[p_\pm(Z,V)]$ for smooth bounds $p_-\leq g_t\leq p_+$.

For now, take arbitrary smoothing widths $\rho>0$ in $x$ and $h>0$ in $y$.
We smooth $x$ before squaring since $|Z|$ has a bounded density whereas $Z^2$ does not.
Take i.i.d.\ $S_x,S_y$ with a fixed smooth density supported on $[-1,1]$ and
\mbox{$(S_x,S_y)\indep(X_1,\ldots,X_n,Z)$}.

With $\wt x\coloneqq|x+\rho S_x|$ and $\wt y\coloneqq y-hS_y$, define
\begin{equation}
 p_-(x,y)\coloneqq\E[g_t(\wt x+\rho,\wt y+h)],\qquad p_+(x,y)\coloneqq\E[g_t((\wt x-\rho)_+,\wt y-h)].
 \label{eq:supp-sharp-leading-tests}
\end{equation}
Since $|S_x|,|S_y|\leq1$ a.s., the triangle inequality gives
\[
 (|x|-2\rho)_+\leq(\wt x-\rho)_+\leq|x|\leq\wt x+\rho\leq|x|+2\rho,\quad y-2h\leq\wt y-h\leq y\leq\wt y+h\leq y+2h.
\]
As $g_t(x,y+z)=g_{t-z}(|x|,y)$ and $g_t$ is nonincreasing in each argument on $[0,\infty)\times\mathbb R$,
\begin{equation}
 g_{t-2h}(|x|+2\rho,y)\leq p_-(x,y)\leq g_t(x,y)\leq p_+(x,y)\leq g_{t+2h}((|x|-2\rho)_+,y).
 \label{eq:supp-sharp-leading-bounds}
\end{equation}

To balance the smoothing error $O(\rho)$ with the Taylor remainder term $O(\sqrt r/\rho)$ in Step~4
and ensure $h\geq\rho^2$ and $\delta\sqrt r/h\leq\rho$, take
\[
 \rho\coloneqq r^{1/4},\qquad h\coloneqq\rho(\delta\vee\rho).
\]

The inner bounds in \eqref{eq:supp-sharp-leading-bounds} at $(L,V)$ and \Cref{lem:supp-sharp-diagonal-removal} give
\[
 \E[p_-(L,V)]-C\rho\leq\PP(U\leq t)\leq\E[p_+(L,V)]+C\rho.
\]

We next show that
\[
 \max_\pm\big|\E[p_\pm(Z,V)]-\PP(U^G\leq t)\big|\lesssim\rho.
\]
For $z=\pm2h$, $\{x\geq0:g_{t+z}(x,V)=1\}$ is empty or $[0,a]$. In the latter case, $Z\indep V$ gives
\[
 \begin{aligned}
 \E[g_{t+z}(Z,V)-g_{t+z}(|Z|+2\rho,V)\mid V]&=\PP(a-2\rho<|Z|\leq a\mid V)\leq2\rho\|f_{|Z|}\|_\infty,\\
 \E[g_{t+z}((|Z|-2\rho)_+,V)-g_{t+z}(Z,V)\mid V]&=\PP(a<|Z|\leq a+2\rho\mid V)\leq2\rho\|f_{|Z|}\|_\infty.
 \end{aligned}
\]
The outer bounds in \eqref{eq:supp-sharp-leading-bounds} at $(Z,V)$ and \Cref{lem:supp-sharp-residual-comparison} with $z=\pm2h$ give
\[
 \begin{aligned}
 \E[p_-(Z,V)]&\geq\PP(cG_0+V\leq t-2h)-C\rho\geq\PP(U^G\leq t)-C'\rho,\\
 \E[p_+(Z,V)]&\leq\PP(cG_0+V\leq t+2h)+C\rho\leq\PP(U^G\leq t)+C'\rho.
 \end{aligned}
\]
This proves the claim since $p_-\leq p_+$. The bounds on $\PP(U\leq t)$ now yield
\begin{equation}
 \big|\PP(U\leq t)-\PP(U^G\leq t)\big|
 \leq C\rho+\max_\pm\big|\E[p_\pm(L,V)-p_\pm(Z,V)]\big|.
 \label{eq:supp-sharp-leading-reduction}
\end{equation}

\emph{Step 3. Stein's equation and Taylor expansion.}
Fix either sign in \eqref{eq:supp-sharp-leading-reduction} and write $p=p_\pm$.
Since $0\leq p\leq1$, \citet[Lemma~2.5]{Ross2011} gives, for each $y\in\mathbb R$,
a bounded solution $f(\cdot,y)$ of the normal Stein equation
\begin{equation}
 f_x(x,y)-xf(x,y)=p(x,y)-\E_Z p(Z,y).
 \label{eq:supp-sharp-leading-stein}
\end{equation}
Any two solutions differ by $C(y)e^{x^2/2}$, so the bounded solution is unique.
Since $Z\indep V$, $\E_Z p(Z,V)=\E[p(Z,V)\mid V]$.

By exchangeability of the $X_i$, $(u_i,L,V)\overset d=(u_1,L,V)$ for every $i$.
Thus \eqref{eq:supp-sharp-leading-stein} gives
\begingroup
\ifdim\linewidth<450pt\small\fi
\begin{equation}
 \E[p(L,V)-p(Z,V)]=\E[f_x(L,V)]-\E[Lf(L,V)]=\E[f_x(L,V)]-n\E[u_1f(L,V)].
 \label{eq:supp-sharp-leading-stein-identity}
\end{equation}
\endgroup
To isolate the contribution of $X_1$ to $V$, put
\[
 \Delta_1\coloneqq\sqrt{\frac2N}\sum_{j>1}\langle Y_1,Y_j\rangle,\qquad
 V_\theta\coloneqq V-(1-\theta)\Delta_1,\quad 0\leq\theta\leq1.
\]
Then
\[
 V_0=\sqrt{\frac2N}\sum_{2\leq i<j\leq n}\langle Y_i,Y_j\rangle,\qquad
 V_\theta=V_0+\theta\Delta_1,\qquad V_1=V.
\]
Let $\E_{X_1}[\cdot]\coloneqq\E[\cdot\mid X_2,\ldots,X_n]$. By centering and $\E[u_1Y_1]=0$,
\begin{equation}
 \E_{X_1}u_1=\E_{X_1}\Delta_1=0,\qquad
 \E_{X_1}[u_1\Delta_1]=0.
 \label{eq:supp-sharp-leading-orthogonal}
\end{equation}
Since $L-u_1$ and $V_0$ are fixed given $X_2,\ldots,X_n$,
\[
 \E[u_1f(L,V)]=\E\big[u_1\{f(L,V)-f(L-u_1,V_0)\}\big].
\]

To avoid mixed derivatives, write
\[
 f(L,V)-f(L-u_1,V_0)=\{f(L,V)-f(L-u_1,V)\}+\{f(L-u_1,V)-f(L-u_1,V_0)\}.
\]
Expand the first difference at $x=L$ to match $f_x(L,V)$ in \eqref{eq:supp-sharp-leading-stein-identity}
and the second at $y=V_0$ so that $f_y(L-u_1,V_0)$ is fixed given $X_2,\ldots,X_n$.
By \Cref{lem:supp-sharp-leading-derivatives} and Taylor's formula,
\[
 \begin{aligned}
 f(L,V)&=f(L-u_1,V_0)+u_1f_x(L,V)+\Delta_1 f_y(L-u_1,V_0)+R,\\
 R&=\int_0^1(1-\theta)\big\{-u_1^2 f_{xx}(L-\theta u_1,V)
 +\Delta_1^2 f_{yy}(L-u_1,V_\theta)\big\}\,\mathrm d\theta .
 \end{aligned}
\]
Since $u_1,\Delta_1\in L^2$ and $f,f_x,f_y$ are bounded for fixed $h>0$, the first line gives $u_1R\in L^1$.
Multiplying by $nu_1$ and taking expectations before truncation gives
\begingroup
\ifdim\linewidth<450pt
 \small\medmuskip=2mu\thinmuskip=2mu
\fi
\begin{align}
 n\E[u_1f(L,V)]&=n\E\big[f(L-u_1,V_0)\E_{X_1}[u_1]+f_y(L-u_1,V_0)\E_{X_1}[u_1\Delta_1]\big]+n\E[u_1^2f_x(L,V)+u_1R]\notag\\*
 &=n\E[u_1^2f_x(L,V)]+n\E[u_1R]\notag\\*
 &=\E\Big[f_x(L,V)\sum_i u_i^2\Big]+n\E[u_1R],
 \label{eq:supp-sharp-leading-taylor}
\end{align}
\endgroup
where the second equality follows from \eqref{eq:supp-sharp-leading-orthogonal} and the last from exchangeability.
Substituting \eqref{eq:supp-sharp-leading-taylor} into \eqref{eq:supp-sharp-leading-stein-identity} gives
\begin{equation}
 \E[p(L,V)-p(Z,V)]=\E\Big[\Big(1-\sum_i u_i^2\Big)f_x(L,V)\Big]-n\E[u_1R].
 \label{eq:supp-sharp-leading-error}
\end{equation}

\emph{Step 4. Remainder bound and conclusion.}
Put $w\coloneqq1\wedge|u_1|$ and $\kappa_t(y)\coloneqq h+|t+c-y|$. By \Cref{lem:supp-sharp-leading-derivatives},
\[
 |f|+|f_x|+\rho|f_{xx}|\lesssim1,\qquad |f_y|+h|f_{yy}|\lesssim \kappa_t(y)^{-1/2}.
\]
Using \Cref{lem:supp-sharp-local-increments}\textup{\ref{item:supp-sharp-increment-moments}} with $I=\{1,\ldots,n\}$ in \eqref{eq:supp-sharp-leading-error}, we obtain
\[
 \big|\E[p(L,V)-p(Z,V)]\big|
 \lesssim\E\Big|1-\sum_i u_i^2\Big|+n\E|u_1R|\lesssim\sqrt r+n\E|u_1R|.
\]
Since $\sqrt r=\rho^2\leq\rho$, it remains to show that $n\E|u_1R|\lesssim\rho$.

The integral representation of $R$ in Step~3 and $0\leq1-\theta\leq1$ give
\[
 \begin{aligned}
 |R|&\leq\int_0^1(1-\theta)
 \big\{u_1^2|f_{xx}(L-\theta u_1,V)|+\Delta_1^2|f_{yy}(L-u_1,V_\theta)|\big\}\,\mathrm d\theta\\
 &\lesssim\int_0^1\left(\frac{u_1^2}{\rho}+\frac{\Delta_1^2}{h\sqrt{\kappa_t(V_\theta)}}\right)\mathrm d\theta\\
 &=\frac{u_1^2}{\rho}+\frac{\Delta_1^2}{h}\int_0^1\frac{\mathrm d\theta}{\sqrt{\kappa_t(V_\theta)}}.
 \end{aligned}
\]
To avoid third moments, we also use a linear bound.
Since $\kappa_t(y)\geq h\geq\rho^2$ and $\rho\leq1$, the mean value theorem in each coordinate gives
\[
 \begin{aligned}
 |R|&\leq |f(L,V)-f(L-u_1,V_0)|+|u_1f_x(L,V)|+|\Delta_1 f_y(L-u_1,V_0)|\\
 &\leq2\|f_x\|_\infty|u_1|+2\|f_y\|_\infty|\Delta_1|
 \lesssim\frac{|u_1|+|\Delta_1|}{\rho}.
 \end{aligned}
\]
Apply the first bound to $w|R|$ and the second to $(|u_1|-w)|R|$. Since $0\leq|u_1|-w\leq|u_1|w$,
\[
 |u_1R|=w|R|+(|u_1|-w)|R|
 \lesssim\frac{|u_1|w(|u_1|+|\Delta_1|)}{\rho}
 +\frac{w\Delta_1^2}{h}\int_0^1\frac{\mathrm d\theta}{\sqrt{\kappa_t(V_\theta)}}.
\]
By Cauchy--Schwarz and \Cref{lem:supp-sharp-local-increments}\textup{\ref{item:supp-sharp-increment-moments}},
\[
 n\E\big[|u_1|w(|u_1|+|\Delta_1|)\big]
 \leq\big(n\E[u_1^2w^2]\big)^{1/2}\big(2n\E[u_1^2+\Delta_1^2]\big)^{1/2}\lesssim\sqrt r.
\]
Thus \Cref{lem:supp-sharp-local-increments}\textup{\ref{item:supp-sharp-local-integral}} gives, uniformly in $t$ and for either sign,
\[
 n\E|u_1R|\lesssim\frac{\sqrt r}{\rho}+\frac{\delta\sqrt r}{h}
 =\rho+\frac{\delta\rho}{\delta\vee\rho}\leq2\rho,
\]
where $\rho=r^{1/4}$ and $h=\rho(\delta\vee\rho)$. Hence
\[
 \sup_{t\in\mathbb R}\max_\pm\big|\E[p_\pm(L,V)-p_\pm(Z,V)]\big|\lesssim\sqrt r+\rho\lesssim\rho.
\]
Taking the supremum over $t$ in \eqref{eq:supp-sharp-leading-reduction} yields $d_{\mathrm K}(U,U^G)\lesssim\rho=r^{1/4}$.
\end{proof}

The next four lemmas use the assumptions and notation of the proof of \Cref{thm:supp-centered-pair-gaussian-comparison}.
\begin{lemma}
\label{lem:supp-sharp-residual-comparison}
\[
 \sup_{t\in\mathbb R,\,|z|\leq2h}
 \big|\PP(cG_0+V\leq t+z)-\PP(U^G\leq t)\big|\leq C\rho .
\]
\end{lemma}

\begin{proof}
For $|z|\leq2h$, the triangle inequality gives
\[
 \big|\PP(cG_0+V\leq t+z)-\PP(U^G\leq t)\big|
 \leq d_{\mathrm K}(cG_0+V,U^G)+\PP(|U^G-t|\leq2h).
\]
Recall that $\delta=\HSnorminline{\mathsf B}$.
If $\delta=0$, then $V=Q_{\mathsf B}=0$ a.s., so $cG_0+V=cG_0\overset{d}{=}U^G$.
For $\delta>0$, applying \Cref{lem:supp-sharp-shift}\textup{\ref{item:supp-shift-convolution}}
to the residual scores $Y_i$ with coefficient $c/\delta$ gives
\begin{equation}
 \begin{aligned}
 d_{\mathrm K}(cG_0+V,U^G)
 &=d_{\mathrm K}\left(\frac c\delta G_0+\frac V\delta,\frac c\delta G_0+\frac{Q_{\mathsf B}}\delta\right)
 \lesssim c^{-1/2}\{\delta^2\tau_n(Y_1)\}^{1/4}\lesssim\rho,\\
 \|f_{U^G}\|_\infty
 &=\delta^{-1}\|f_{U^G/\delta}\|_\infty\lesssim(c\delta)^{-1/2}\lesssim\delta^{-1/2},
 \end{aligned}
 \label{eq:supp-sharp-residual-coupling}
\end{equation}
where $c\asymp1$ and \eqref{eq:supp-projected-truncated-moments} with $W=X_1$ and $\chi=1$ gives $\delta^2\tau_n(Y_1)\lesssim r$.
For $\PP(|U^G-t|\leq2h)$, use \Cref{lem:supp-sharp-shift}\textup{\ref{item:supp-shift-anticoncentration}}
if $\delta\leq\rho$ and \eqref{eq:supp-sharp-residual-coupling} if $\delta>\rho$.
Since $h=\rho(\delta\vee\rho)$,
\[
 \sup_t\PP(|U^G-t|\leq2h)\leq
 \begin{cases}
 C\sqrt h=C\rho,&\delta\leq\rho,\\
 4h\|f_{U^G}\|_\infty\lesssim h/\sqrt\delta=\rho\sqrt\delta\leq\rho,&\delta>\rho .
 \end{cases}
\]
Thus both terms are $O(\rho)$ uniformly in $t$ and $|z|\leq2h$.
\end{proof}

\begin{lemma}
\label{lem:supp-sharp-local-increments}
Recall that $w=1\wedge|u_1|$.
\begin{enumerate}[romanparts,beginpenalty=10000]
\item\label{item:supp-sharp-increment-moments} For every fixed $I\subseteq\{1,\ldots,n\}$,
\begin{gather}
 n\E[u_1^2w^2]\lesssim r,
 \label{eq:supp-sharp-leading-moments}\\
 \E\Big|\sum_{i\in I}(u_i^2-1/n)\Big|\lesssim\sqrt r,
 \label{eq:supp-sharp-leading-sum}\\
 n\E[\Delta_1^2]=2\delta^2,\qquad n\E[w^2\Delta_1^2]\lesssim\delta r.
 \label{eq:supp-sharp-leading-mixed}
\end{gather}
\item\label{item:supp-sharp-local-integral} Uniformly in $t\in\mathbb R$,
\begin{equation}
 n\E\left[w\Delta_1^2\int_0^1\frac{\mathrm d\theta}{\sqrt{\kappa_t(V_\theta)}}\right]
 \lesssim\delta\sqrt r.
 \label{eq:supp-sharp-local-integral}
\end{equation}
\end{enumerate}
\end{lemma}

\begin{proof}
\emph{Part~\textup{\ref*{item:supp-sharp-increment-moments}}.}
Take $W=X_1$ and $\mathsf D=v\otimes v$ in \eqref{eq:supp-weighted-second-moment-bound}. Since $1/2<\lambda_1\leq1$,
\[
 q_{\mathsf D}=\langle X_1,v\rangle^2=n\lambda_1u_1^2,\qquad
 \lambda_1w^2=\lambda_1\wedge(q_{\mathsf D}/n)\leq1\wedge(q_{\mathsf D}/n).
\]
By monotonicity of the Hilbert--Schmidt norm on nonnegative operators and \eqref{eq:supp-weighted-second-moment-bound},
\[
 \lambda_1\HSnorm{\mathsf M_{w^2}}=\HSnorm{\mathsf M_{\lambda_1w^2}}
 \leq\HSnorm{\mathsf M_{1\wedge(q_{\mathsf D}/n)}}\leq\sqrt3\,r.
\]
Thus
\[
 n\E[u_1^2w^2]=\lambda_1^{-1}\langle\mathsf M_{w^2}v,v\rangle
 \leq\lambda_1^{-1}\HSnorm{\mathsf M_{w^2}}\lesssim r,
\]
proving \eqref{eq:supp-sharp-leading-moments}.

For \eqref{eq:supp-sharp-leading-sum}, put $w_i\coloneqq1\wedge|u_i|$ and $D_i\coloneqq u_i^2-w_i^2\geq0$.
Since $w_1=w$ and $w^4+D_1=u_1^2w^2$, \eqref{eq:supp-sharp-leading-moments} gives
$n\E[w^4]+n\E[D_1]=n\E[u_1^2w^2]\lesssim r$. As
\[
 u_i^2-1/n=(w_i^2-\E[w_i^2])+(D_i-\E[D_i]),\qquad
 \E|D_i-\E[D_i]|\leq2\E[D_i],
\]
Cauchy--Schwarz and independence give
\[
 \begin{aligned}
 \E\Big|\sum_{i\in I}(u_i^2-1/n)\Big|
 &\leq\E\Big|\sum_{i\in I}(w_i^2-\E[w_i^2])\Big|+2|I|\E[D_1]\\
 &\leq\sqrt{|I|\Var(w^2)}+2|I|\E[D_1]\\
 &\leq\sqrt{n\E[w^4]}+2n\E[D_1]\lesssim\sqrt r.
 \end{aligned}
\]

For \eqref{eq:supp-sharp-leading-mixed}, condition on $X_1$, so that $w$ and $Y_1$ are fixed.
The variables $\langle Y_1,Y_j\rangle$, $j>1$, are then independent and centered.
Since $\E[Y_j\otimes Y_j]=\mathsf B$,
\[
 n\E[\Delta_1^2\mid X_1]=\frac{2}{n-1}\sum_{j>1}\E[\langle Y_1,Y_j\rangle^2\mid X_1]=2\langle Y_1,\mathsf B Y_1\rangle=2\langle X_1,\mathsf B X_1\rangle,
\]
where the last equality follows from $\mathsf Bv=0$.
Using $\langle x,\mathsf Bx\rangle=\langle x\otimes x,\mathsf B\rangle_{\mathrm{HS}}$, we take expectations with weights $1$ and $w^2$ to obtain
\[
 \begin{aligned}
 n\E[\Delta_1^2]&=2\E[\langle Y_1,\mathsf B Y_1\rangle]=2\HSnorm{\mathsf B}^2=2\delta^2,\\
 n\E[w^2\Delta_1^2]&=2\E[w^2\langle X_1,\mathsf B X_1\rangle]=2\langle\mathsf M_{w^2},\mathsf B\rangle_{\mathrm{HS}}
 \leq2\HSnorm{\mathsf M_{w^2}}\HSnorm{\mathsf B}\lesssim\delta r.
 \end{aligned}
\]

\emph{Part~\textup{\ref*{item:supp-sharp-local-integral}}.}
If $\delta=0$, then $\Delta_1=0$ a.s. by \eqref{eq:supp-sharp-leading-mixed}. For $\delta>0$, we rewrite \eqref{eq:supp-sharp-local-integral} using
\[
 G(x)\coloneqq\int_0^x\frac{\mathrm dy}{\sqrt{\kappa_t(y)}},\qquad
 G(V)-G(V_0)=\Delta_1\int_0^1\frac{\mathrm d\theta}{\sqrt{\kappa_t(V_\theta)}}.
\]
The weight $w_i$ may depend on $Y_i$, so we separate the conditional mean. With $\E_{X_i}$ denoting expectation over $X_i$ alone, put
\[
 \Delta_i\coloneqq\sqrt{\frac2N}\sum_{j\ne i}\langle Y_i,Y_j\rangle,\qquad
 B_i\coloneqq\E_{X_i}[w_i\Delta_i],\qquad A_i\coloneqq w_i\Delta_i-B_i.
\]
Since $\E_{X_1}A_1=0$ and $V_0,B_1$ are fixed given $X_2,\ldots,X_n$, exchangeability gives
\begin{equation}
 \begin{aligned}
 n\E[w\Delta_1\{G(V)-G(V_0)\}]
 &=n\E[A_1G(V)]+n\E[B_1\{G(V)-G(V_0)\}]\\
 &=\E\Big[G(V)\sum_i A_i\Big]
 +\E\big[nB_1\,\E_{X_1}\{G(V)-G(V_0)\}\big].
 \end{aligned}
 \label{eq:supp-sharp-local-cauchy}
\end{equation}

For the first term, the kernel in
\[
 A_i=\sqrt{\frac2N}\sum_{j\ne i}\langle w_iY_i-\E[w_iY_i],Y_j\rangle
\]
is centered in each argument, so terms from distinct unordered pairs are orthogonal in $L^2$.
Grouping the two orders of each pair and using \eqref{eq:supp-sharp-leading-mixed} gives
\[
 \E\Big[\Big(\sum_i A_i\Big)^2\Big]
 \leq2\sum_i\E[A_i^2]\leq2n\E[w^2\Delta_1^2]\lesssim\delta r.
\]
Integrating on either side of $t+c$ gives $|G(x)|\leq4\sqrt{|x|}$, so $\E[G(V)^2]\leq16\E|V|\leq16\delta$.

For the second term, conditional Cauchy--Schwarz, $w\leq|u_1|$ and \eqref{eq:supp-sharp-leading-mixed} give
\[
 \E[(nB_1)^2]\leq n^2\E[w^2]\E[\Delta_1^2]\leq n\E[\Delta_1^2]=2\delta^2.
\]
Since $0<G'\leq h^{-1/2}$ and $G'$ is $(2h^{3/2})^{-1}$-Lipschitz,
\[
 |G(x+z)-G(x)-zG'(x)|
 \leq\frac{|z|}{\sqrt h}\left(1\wedge\frac{|z|}{4h}\right)
 \leq\sqrt{\frac{\psi_h(z)}h}.
\]
By $\E_{X_1}\Delta_1=0$ in \eqref{eq:supp-sharp-leading-orthogonal} and conditional Jensen's inequality,
\[
 \big\|\E_{X_1}[G(V)-G(V_0)]\big\|_{L^2}^2
 \leq\E\big|G(V)-G(V_0)-G'(V_0)\Delta_1\big|^2
 \leq\frac{\E[\psi_h(\Delta_1)]}{h}.
\]
Put $T=\delta^{-1}\langle Y_1,\sum_{j>1}Y_j\rangle$. Since $|\Delta_1|\leq2\delta|T|/n$, $h\geq\rho\delta$ and $\rho\leq1$,
\[
 \psi_h(\Delta_1)\leq\frac{4\delta^2T^2}{n^2}
 \left(1\wedge\frac{4T^2}{n^2\rho^2}\right)
 \leq\frac{16\delta^2}{n^2\rho^2}\psi_n(T).
\]
Applying \eqref{eq:supp-replacement-truncated-increment} with $W=Y_1$, $m=n-1$ and truncation level $n$ gives $\E[\psi_n(T)]\lesssim n\tau_n(Y_1)$.
Also, \eqref{eq:supp-projected-truncated-moments} with $W=X_1$ and $\chi=1$ gives $\delta^2\tau_n(Y_1)\lesssim r$. Thus $h\geq\rho^2$ and $\rho^4=r$ yield
\[
 \frac{\E[\psi_h(\Delta_1)]}{h}
 \lesssim\frac{\delta^2\tau_n(Y_1)}{nh\rho^2}
 \lesssim\frac{r}{n\rho^4}=\frac1n\leq r.
\]
Cauchy--Schwarz applied to the two terms in \eqref{eq:supp-sharp-local-cauchy} now gives, uniformly in $t$,
\[
 n\E\left[w\Delta_1^2\int_0^1\frac{\mathrm d\theta}{\sqrt{\kappa_t(V_\theta)}}\right]
 \lesssim\sqrt\delta\sqrt{\delta r}+\frac{\delta}{\sqrt n}\lesssim\delta\sqrt r.
\]
\end{proof}

\Needspace{3\baselineskip}
\begin{lemma}
\label{lem:supp-sharp-leading-derivatives}
For either $p=p_\pm$, the bounded solution $f$ of \eqref{eq:supp-sharp-leading-stein} satisfies, uniformly in $t,x,y$,
\begin{equation}
 |f|+|f_x|+\rho|f_{xx}|\lesssim1,\qquad
 |f_y|+h|f_{yy}|\lesssim \kappa_t(y)^{-1/2}.
 \label{eq:supp-sharp-leading-second}
\end{equation}
\end{lemma}

\begin{proof}
Let $g$ be the common density of $S_x,S_y$. For $a=t+c-y$ and $b(z)=c(|z|\mp\rho)_+^2$, put
\[
 q(z,y)\coloneqq\PP\big(b(z)\leq a+h(S_y\pm1)\big)=\int_{(b(z)-a)/h\mp1}^\infty g(s)\,\mathrm ds.
\]
By independence of $S_x,S_y$, conditioning on $S_x$ in \eqref{eq:supp-sharp-leading-tests} and setting $z=x+\rho s$ gives
\[
 p(x,y)=\E[q(x+\rho S_x,y)]=\int_{\mathbb R}q(x+\rho s,y)g(s)\,\mathrm ds=\int_{\mathbb R}q(z,y)\frac1\rho g\!\left(\frac{z-x}{\rho}\right)\,\mathrm dz.
\]
In the last integral, $x$ occurs only in the density and $y$ only in $q$.

Since $g$ is smooth with compact support, we may differentiate under the integral.
As $0\leq q\leq1$, we have $0\leq p\leq1$ and
\[
 |p_x(x,y)|=\frac1{\rho^2}\left|\int_{\mathbb R}q(z,y)g'\!\left(\frac{z-x}{\rho}\right)\,\mathrm dz\right|\leq\frac1{\rho^2}\int_{\mathbb R}\left|g'\!\left(\frac{z-x}{\rho}\right)\right|\,\mathrm dz=\frac{\|g'\|_{L^1}}{\rho}.
\]
For fixed $y$, applying Lemma~2.5 of \citet{Ross2011} to $p(\cdot,y)$ gives
$|f|+|f_x|\lesssim1$ and $|f_{xx}|\leq2\|p_x\|_\infty\lesssim\rho^{-1}$.

For $k=1,2$, the chain rule and the support of $g$ give
\[
 |\partial_y^k q(z,y)|=h^{-k}\left|g^{(k-1)}\!\left(\frac{b(z)-a}{h}\mp1\right)\right|\lesssim h^{-k}\mathds 1_J(z),\qquad J=\{z:|b(z)-a|\leq2h\}.
\]
If $a<-2h$, then $J$ is empty. If $|a|\leq2h$, then $|z|\leq\rho+2\sqrt{h/c}\lesssim\sqrt h$
on $J$ since $c\asymp1$ and $\rho\leq\sqrt h$.
If $a>2h$, solving for $|z|$ on each half-line gives
\[
 |J|\leq\frac{2}{\sqrt c}\big(\sqrt{a+2h}-\sqrt{a-2h}\big)=\frac{8h}{\sqrt c\,(\sqrt{a+2h}+\sqrt{a-2h})}\lesssim\frac h{\sqrt a}.
\]
Thus $|J|\lesssim h/\sqrt{\kappa_t(y)}$ in all cases, since $\kappa_t(y)=h+|a|$.

The $y$-derivatives of $q$ are bounded for fixed $h>0$, so we may differentiate under the integrals.
By Tonelli's theorem and translation invariance,
\[
 \|\partial_y^k p(\cdot,y)\|_{L^1}\leq\E\!\int_{\mathbb R}|\partial_y^k q(x+\rho S_x,y)|\,\mathrm dx=\|\partial_y^k q(\cdot,y)\|_{L^1}\lesssim h^{1-k}\kappa_t(y)^{-1/2}.
\]
Let $\phi$ and $\Phi$ denote the standard normal density and cdf. By \citet[Lemma~2.5]{Ross2011},
\[
 \phi(x)f(x,y)=\int_{-\infty}^x\!\{p(z,y)-\E_Z p(Z,y)\}\phi(z)\,\mathrm dz
 =-\int_x^\infty\!\{p(z,y)-\E_Z p(Z,y)\}\phi(z)\,\mathrm dz.
\]
These formulas show that $f$ is jointly measurable.
Since $\|\partial_y^k p\|_\infty\leq\|\partial_y^k q\|_\infty\lesssim h^{-k}$ for $k=1,2$,
dominated convergence permits differentiation under the integrals for fixed $h>0$.
Take $I_x=[x,\infty)$ for $x\geq0$ and $I_x=(-\infty,x]$ for $x<0$. Since $\phi(z)\leq\phi(x)$ on $I_x$,
$\Phi(-|x|)\lesssim\phi(x)$ and $\phi$ is bounded,
\[
 |\partial_y^k f(x,y)|\leq\int_{I_x}|\partial_y^k p(z,y)|\frac{\phi(z)}{\phi(x)}\,\mathrm dz+\frac{\Phi(-|x|)}{\phi(x)}\E_Z|\partial_y^k p(Z,y)|\lesssim\|\partial_y^k p(\cdot,y)\|_{L^1}.
\]
Taking $k=1,2$ gives $|f_y|+h|f_{yy}|\lesssim \kappa_t(y)^{-1/2}$.
\end{proof}

\Needspace{3\baselineskip}
\begin{lemma}
\label{lem:supp-sharp-diagonal-removal}
\[
 d_{\mathrm K}\big(U,c(L^2-1)+V\big)\lesssim\rho .
\]
\end{lemma}

\begin{proof}
Set $D=U-c(L^2-1)-V$. By $\sqrt{n/(n-1)}-1\leq1/n$, $\E L^2=1$ and \eqref{eq:supp-sharp-leading-sum},
\[
 \E|D|\leq\frac{1+\E L^2}{n}+\E\Big|\sum_i(u_i^2-1/n)\Big|
 \lesssim n^{-1}+\sqrt r\lesssim\rho^2.
\]
Partition $[n]$ into three fixed blocks of sizes differing by at most one.
Each term in the expansion of $D$ uses at most two blocks.
Given any two blocks, $U$ is a pair sum over at least $n/6$ remaining observations plus linear terms and a constant.
Thus \Cref{lem:supp-sharp-interval}\textup{\ref{item:supp-interval-probabilities}} and
\Cref{lem:supp-sharp-studentization}\textup{\ref{item:supp-studentization-general}} below with $p=1/2$ and linear width $|D|$ give
\[
 d_{\mathrm K}\big(U,c(L^2-1)+V\big)
 \leq\sup_t\PP(|U-t|\leq |D|)\lesssim\rho+\sqrt{\E|D|}\lesssim\rho.
\]
\end{proof}

\subsubsection{Studentization and the sampling law}

We first relate $S^\circ$ to the Gaussian comparison in
\Cref{thm:supp-centered-pair-gaussian-comparison}. We then bound the effect
of replacing the population scale by the empirical scale computed from
the same pairs.

For $\Delta\leq K$ and $\sqrt N\geq2K$,
\eqref{eq:supp-local-scale-equivalence} gives $s/\sigma\geq1/2$.
Take $X_i=W_i-\eta$ and $\mathsf A=\mathsf C$ in
\eqref{eq:supp-hilbert-gaussian-comparison-variables}.
Using the same $G_{\mathsf C}$ in both Gaussian forms gives
\begin{equation}
 S^\circ=\frac{s}{\sigma}U,\qquad
 Q^{\mathrm{loc}}=\frac{s}{\sigma}U^G,\qquad
 \frac{\sqrt N\|\eta\|^2}{s}=\frac{\sigma}{s}\Delta\leq2K.
 \label{eq:supp-local-compactification-identities}
\end{equation}
Put $H=h_{12}/\sigma$. Then
\[
 \frac{\langle X_1,X_2\rangle}{\sigma}
 =H-\EP[H\mid W_1]-\EP[H\mid W_2]+\EP[H].
\]
Since $\sigma/s\leq2$,
parts~\textup{\ref{item:supp-truncated-scaling}} and \textup{\ref{item:supp-truncated-conditional}}
of \Cref{lem:supp-truncated-moments} give
\begin{equation}
 r^2=\EP\!\left[\psi_n\!\left(\frac{\langle X_1,X_2\rangle}{s}\right)\right]
 \leq C\ell^2.
 \label{eq:supp-centered-local-fourth-moment}
\end{equation}

\begin{lemma}
\label{lem:supp-sharp-studentization}
\begin{enumerate}[romanparts]
\item\label{item:supp-studentization-general}
For independent $\sigma$-fields $\mathscr H,\mathscr B_1,\ldots,\mathscr B_m$, put
$\mathscr F_J=\mathscr H\vee\bigvee_{j\in J}\mathscr B_j$ for $J\subseteq[m]=\{1,\ldots,m\}$.
For $Y\in\sum_{J\subsetneq[m]}L^1(\mathscr F_J)$ and real $U$,
\[
 \max_{J\subsetneq[m]}|\E[e^{\mathrm i tU}\mid\mathscr F_J]|\leq D(t)
 \quad\Longrightarrow\quad
 |\E[Ye^{\mathrm i tU}]|\leq(2^m-1)D(t)\E|Y|.
\]
If $\PP(|U-x|\leq w\mid\mathscr F_J)\leq C_0(w^p+\delta)$ for all $J\subsetneq[m]$,
$x\in\mathbb R$ and nonnegative $\mathscr F_J$-measurable $w$, with
$1/2\leq p\leq1$ and $\delta\geq0$, then for $a>0$ and $r\in\{1,2\}$,
\begin{equation}
 \sup_x\PP(|U-x|\leq a|Y|^r)\lesssim_{m,C_0}\delta+a^p\|Y\|_{L^{1\vee rp}}^{rp}.
 \label{eq:supp-pair-random-width}
\end{equation}
\item\label{item:supp-studentization-rate}
In \Cref{thm:supp-spectral-compactification}, suppose $\Delta\leq K$ for fixed $K>0$.
For $n\geq6$, let three fixed blocks of sizes differing by at most one
generate $\mathscr B_1,\mathscr B_2,\mathscr B_3$. Under the interval bound
in \textup{\ref*{item:supp-studentization-general}} with $U=S^\circ$ and trivial $\mathscr H$,
\begin{equation}
 d_{\mathrm K}(S^\circ,T^\circ)
 \lesssim_{K,C_0}\delta+\big(\EP|R-1|^{2p}\big)^{1/2}.
 \label{eq:supp-pair-normalized-second-moment}
\end{equation}
For all $n\geq2$, even without the interval bound,
\begin{equation}
 d_{\mathrm K}(S^\circ,T^\circ)\leq C_K\ell^{1/4}.
 \label{eq:supp-sharp-studentization}
\end{equation}
\end{enumerate}
\end{lemma}

\begin{proof}
\emph{Part~\textup{\ref*{item:supp-studentization-general}}.}
By conditioning it suffices to check $|J|=m-1$. Put $P_JY=\E[Y\mid\mathscr F_J]$.
By independence, $P_J$ and $P_{J\cup\{j\}}$ agree on terms omitting block $j$.
Pairing terms in the Hoeffding formula \citep[equation~(13)]{Dobleretal2022} gives, over $J\subsetneq[m]$,
\[
 Y=\sum_J(-1)^{m-1-|J|}P_JY,\qquad |Y|\leq(2^m-1)\max_J|P_JY|.
\]
Conditioning on $\mathscr F_J$ and using
$\E|P_JY|^{rp}\leq\|P_JY\|_{L^{1\vee rp}}^{rp}\leq\|Y\|_{L^{1\vee rp}}^{rp}$ gives
\[
 \begin{aligned}
 |\E[Ye^{\mathrm i tU}]|&\leq D(t)\sum_J\E|P_JY|\leq(2^m-1)D(t)\E|Y|,\\
 \PP(|U-x|\leq a|Y|^r)&\leq C_0\sum_J\{\delta+(2^m-1)^{rp}a^p\E|P_JY|^{rp}\}
 \lesssim_{m,C_0}\delta+a^p\|Y\|_{L^{1\vee rp}}^{rp}.
 \end{aligned}
\]

\emph{Part~\textup{\ref*{item:supp-studentization-rate}}.}
For any $a>0$, on $\{R\geq1/2\}$,
\[
 |S^\circ-T^\circ|=\frac{|S^\circ||R-1|}{\sqrt R(1+\sqrt R)}
 \leq\max\{a(S^\circ)^2,a^{-1}(R-1)^2\}.
\]
Each term of $S^\circ$ and $R-1$ uses at most two blocks. By
\eqref{eq:supp-pair-random-width} with $r=2$ and \Cref{lem:supp-full-pair-moments},
\[
 d_{\mathrm K}(S^\circ,T^\circ)
 \lesssim_{K,C_0}\PP_P(R<1/2)+\delta+\inf_{a>0}\{a^p+a^{-p}\EP|R-1|^{2p}\}
 \lesssim\delta+\sqrt{\EP|R-1|^{2p}},
\]
where $\PP_P(R<1/2)\leq2^p\EP|R-1|^p\leq2(\EP|R-1|^{2p})^{1/2}$.

By \Cref{lem:supp-replacement-moments}\textup{\ref{item:supp-weighted-moments}},
$\ell\geq1/n$, so we may assume $n\geq6$ and $\sqrt N\geq2K$.
Given $\mathscr F_J$ for $J\subsetneq[3]$, the remaining $m\geq n/6$ observations retain their joint law,
and $(\sigma/s)S^\circ$ has the form \eqref{eq:supp-sharp-interval-split} up to translation.
By \Cref{lem:supp-sharp-interval}\textup{\ref{item:supp-interval-probabilities}}
with \eqrefs{eq:supp-local-scale-equivalence,eq:supp-centered-local-fourth-moment},
\[
 \PP_P(|S^\circ-t|\leq w\mid\mathscr F_J)
 \lesssim\sqrt{(\sigma/s)w}+r^{1/4}\lesssim\sqrt w+\ell^{1/4}.
\]
Taking $p=1/2$ and $\delta=\ell^{1/4}$ in \eqref{eq:supp-pair-normalized-second-moment}
and using \eqref{eq:supp-pair-studentizer-consistency}, we obtain
\[
 d_{\mathrm K}(S^\circ,T^\circ)
 \lesssim_K\ell^{1/4}+(\EP|R-1|)^{1/2}\lesssim_K\ell^{1/4}.
\]
\end{proof}

\begin{proof}[Proof of \Cref{thm:supp-spectral-compactification}\textup{\ref{item:supp-pair-sampling}}]
For $\Delta\leq K$ and $Z\in\{S^\circ,T^\circ\}$,
\Cref{lem:supp-sharp-studentization}\textup{\ref{item:supp-studentization-rate}} gives
\[
 d_{\mathrm K}(Z,Q^{\mathrm{loc}})\leq d_{\mathrm K}(Z,S^\circ)+d_{\mathrm K}(S^\circ,Q^{\mathrm{loc}})
 \leq C_K\ell^{1/4}+d_{\mathrm K}(S^\circ,Q^{\mathrm{loc}}).
\]
Under the null, $s=\sigma$, $r=\ell$, $S^\circ=U$ and $Q^{\mathrm{loc}}\overset d=Q\overset d=U^G$.
Taking $K=1$ in the studentization bound and applying
\Cref{thm:supp-centered-pair-gaussian-comparison} with $\eta=0$ gives, for every $n\geq2$,
\[
 d_{\mathrm K}(Z,Q)\leq C\ell^{1/4}+d_{\mathrm K}(U,U^G)\lesssim\ell^{1/4}.
\]
Now suppose $\Delta\leq K$ and $\sqrt N\geq2K$.
By \eqrefs{eq:supp-local-scale-equivalence,eq:supp-local-compactification-identities,eq:supp-centered-local-fourth-moment},
\[
 \frac{\sigma}{s}\leq2,\qquad
 \frac{\sqrt N\|\eta\|^2}{s}=\frac{\sigma}{s}\Delta\leq2K,\qquad
 r\lesssim\ell.
\]
By \eqref{eq:supp-local-compactification-identities} and scale invariance,
$d_{\mathrm K}(S^\circ,Q^{\mathrm{loc}})=d_{\mathrm K}(U,U^G)$.
For $\Delta>0$, \Cref{thm:supp-centered-pair-gaussian-comparison} with signal bound $2K$ gives
\[
 d_{\mathrm K}(Z,Q^{\mathrm{loc}})\leq C_K\ell^{1/4}+d_{\mathrm K}(U,U^G)
 \lesssim_K\ell^{1/4}+r^{1/8}\lesssim_K\ell^{1/8}.
\]
Since $\ell^{1/4}\leq\ell^{1/8}$, the null bound also gives
\eqref{eq:supp-pair-observed-comparison} when $\Delta=0$.

By \eqref{eq:supp-local-compactification-identities} and \Cref{thm:supp-centered-pair-gaussian-comparison},
\[
 \omega_{Q^{\mathrm{loc}}}(\varepsilon)
 =\omega_{U^G}(\sigma\varepsilon/s)
 \leq C\sqrt{\sigma\varepsilon/(2s)}\leq C\sqrt{\varepsilon}.
\]
Under \eqref{eq:supp-pair-bounded-signal}, fixing $K$ above the limit superior
ensures that $\Delta\leq K$ and $\sqrt N\geq2K$ hold uniformly for all sufficiently large $n$.
\end{proof}

\subsubsection{Sharpness of the approximation rates}
\label{subsubsec:supp-sharp-rates}
The first two examples give the lower bounds in \Cref{prop:supp-sharp-rates}.
The third shows that both studentized laws can converge even when
the studentizer is inconsistent.

In the first two examples, take $2/n\leq u\leq u_0\leq1$ with $u_0$
sufficiently small. Write $U_m=m^{-1/2}\sum_{i=1}^m\epsilon_i$ for
i.i.d.\ Rademacher variables $\epsilon_i$. For $Z\sim N(0,1)$,
Berry--Esseen on $[-\sqrt t,\sqrt t]$ gives, uniformly in $m\geq1$ and $t\geq0$,
\begin{equation}
 \PP(U_m^2\leq t)=\PP_G(Z^2\leq t)+O(m^{-1/2}),\qquad
 \PP_G(Z^2\leq t)=2\Phi(\sqrt t)-1\asymp1\wedge\sqrt t .
 \label{eq:supp-sharp-sign-square}
\end{equation}

\begin{example}
\label{ex:supp-sharp-multiplier}
Let
\[
 W_i=\epsilon_i\delta_i/\sqrt p,\qquad p=\frac1{nu},\qquad
 \delta_i\overset{\mathrm{i.i.d.}}{\sim}\operatorname{Bernoulli}(p),\qquad
 (\delta_i)_i\indep(\epsilon_i)_i.
\]
Then $\eta=0$, $\sigma=1$, $Q\overset d=(Z^2-1)/\sqrt2$ and $\ell=u$.
The two $L^2(P)$ multiplier errors in \eqref{eq:supp-sharp-null-rates}
and $d_{\mathrm K}(S^\circ,T^\circ)$ are each at least a constant times $u^{1/4}$.
\end{example}

\begin{proof}
Since $|h_{12}|\leq1/p\leq n$, we have $\ell=1/(np)=u$.
We compare the distribution functions at $t_0=-1/\sqrt2$, the lower endpoint of $Q$.
For $L=\sum_i\delta_i$ and $\mathcal A=\{1/(2u)\leq L\leq2/u\}$,
$\E L=1/u$ and $\PP(\mathcal A^c)\leq4u^2\Var(L)\leq4u$.

On $\{L=k\}$, $k\geq2$, let $v$ collect the signs $\epsilon_i$ for which $\delta_i=1$.
The corresponding principal submatrix of the multiplier matrix is
$(vv^\top-I_k)/\sqrt{2k(k-1)}$.
The eigenvalues of $vv^\top-I_k$ are $k-1,-1,\ldots,-1$. Thus
\[
 (T^{\circ\ast}\mid\mathscr F_n)\overset d=\frac{(k-1)Z^2-Y}{\sqrt{2k(k-1)}},
 \qquad
 (T^\circ\mid L=k)\overset d=\frac{k(U_k^2-1)}{\sqrt{2k(k-1)}},
\]
where $Y\sim\chi^2_{k-1}$ and $Y\indep Z$.
We have $\PP_G(Q\leq t_0)=0$. For large $k$, \eqref{eq:supp-sharp-sign-square} gives
\[
 \begin{aligned}
 \PP(T^{\circ\ast}\leq t_0\mid\mathscr F_n)
 &\geq\PP_G(Y\geq\sqrt{k(k-1)}+\sqrt k)\,\PP_G(Z^2\leq k^{-1/2})
 \gtrsim k^{-1/4},\\
 \PP(T^\circ\leq t_0\mid L=k)
 &=\PP(U_k^2\leq1-\sqrt{1-1/k})\leq\PP(U_k^2\leq1/k)\lesssim k^{-1/2}.
 \end{aligned}
\]
The first factor in the multiplier bound tends to $1-\Phi(1/\sqrt2)>0$ by the CLT.
Averaging over $L$ gives $\PP(T^\circ\leq t_0)\leq C\sqrt u+\PP(\mathcal A^c)\lesssim\sqrt u$.
Hence, on $\mathcal A$ for small $u$,
\[
 \min\{d_{\mathrm K}^{\ast}(T^{\circ\ast},Q),
        d_{\mathrm K}^{\ast}(T^{\circ\ast},T^\circ)\}\gtrsim u^{1/4}.
\]
Taking $L^2(P)$ norms gives both multiplier lower bounds.

To compare $S^\circ$ and $T^\circ$, put $\mu=np=1/u$. Since $p\leq1/2$ and
$\E|\delta_i-p|^3\leq p(1-p)$, Berry--Esseen gives
\[
 \PP(L\geq\mu+\sqrt\mu)\geq1-\Phi\big((1-p)^{-1/2}\big)-C\mu^{-1/2}
 \geq1-\Phi(\sqrt2)-C\sqrt u\gtrsim1.
\]
Given $L=k\geq\mu+\sqrt\mu$, $S^\circ$ has law $k(U_k^2-1)/(p\sqrt{2N})$.
Since $1-p\sqrt N/k\geq1-\mu/k\geq\sqrt u/2$, \eqref{eq:supp-sharp-sign-square} gives
\[
 \PP(S^\circ\leq t_0\mid L=k)
 =\PP(U_k^2\leq1-p\sqrt N/k)
 \geq\PP(U_k^2\leq\sqrt u/2)\gtrsim u^{1/4},
\]
where $k^{-1/2}\leq\sqrt u$. Averaging over $L$ gives
$\PP(S^\circ\leq t_0)\gtrsim u^{1/4}$. Since
$\PP(T^\circ\leq t_0)\lesssim\sqrt u$, we obtain
$d_{\mathrm K}(S^\circ,T^\circ)\gtrsim u^{1/4}$.
\end{proof}

On $\{L=k\}$ with $k\geq2$ in \Cref{ex:supp-sharp-multiplier},
the matching in \Cref{lem:supp-empirical-squared-spectrum} gives
$\mathcal D^2=1/k^2+1/[k^2(k-1)]=1/[k(k-1)]$.
Thus $\sqrt{\mathcal D}\asymp k^{-1/2}$, whereas
$d_{\mathrm K}^{\ast}(T^{\circ\ast},Q)\gtrsim k^{-1/4}$ for large $k$.
This rules out extending
\Cref{lem:supp-gaussian-squared-spectrum}\textup{\ref{item:supp-squared-small-leading}}
to all spectra.

\begin{example}
\label{ex:supp-sharp-sampling}
For $0<c<1$ and $0\leq\theta\leq1/2$, set
$\lambda=\sqrt{cu}/4$, $d=\theta/\sqrt{n-1}$ and
\[
 X_i=(\epsilon_i,\sqrt{n\lambda/c}\,B_i),\qquad
 \eta=(0,d),\qquad W_i=X_i+\eta,
\]
where the $B_i$ are i.i.d., $(B_i)_i\indep(\epsilon_i)_i$,
$\PP(B_i=1)=\PP(B_i=-1)=c/(2n)$ and $\PP(B_i=0)=1-c/n$.
For sufficiently small fixed $c$ and all sufficiently small $u$,
we have $\ell,r\leq u$ and, with $b=\lambda+\theta\sqrt\lambda$,
\[
 \min\{d_{\mathrm K}(S^\circ,Q^{\mathrm{loc}}),d_{\mathrm K}(T^\circ,Q^{\mathrm{loc}})\}
 \gtrsim\sqrt b.
\]
\end{example}

\begin{proof}
We have $\mathsf A=\diag(1,\lambda)$ and
\[
 \sigma^2=1+(\lambda+d^2)^2,\qquad s^2=1+\lambda^2,\qquad
 \Delta\leq\frac{\sqrt N\|\eta\|^2}{s}
 =\frac{n\theta^2}{s\sqrt N}\leq\sqrt2\,\theta^2.
\]
Since $nu\geq2$, $d^2\leq u/4$ and $\lambda^2/c=u/16$,
\eqref{eq:supp-lindeberg-fourth-ratio} gives, uniformly in $c,\theta$ for small $u$,
\[
 \frac{\ell}{u}\leq\frac{\E\|W_i\|^4}{nu\sigma^2}
 =\frac{1+2(\lambda+d^2)+n\lambda^2/c+6\lambda d^2+d^4}{nu\sigma^2}
 \leq\frac12+\frac1{16}+O(\sqrt u)<1.
\]
Since the law of $X_i$ does not depend on $\theta$, setting $d=0$
in this calculation also gives $r\leq u$.

Set $x_\theta=(\theta^2-1)/(\sqrt2\,\sigma)$ to cancel the constant
$\theta^2-1$ in the Gaussian form. We show that for universal $c_0,C>0$,
\begin{equation}
 \PP_G(Q^{\mathrm{loc}}\leq x_\theta)\geq c_0\sqrt b,\qquad
 \PP(\min(S^\circ,T^\circ)\leq x_\theta)\leq C(\sqrt u+\sqrt{cb}).
 \label{eq:supp-sharp-sampling-cdfs}
\end{equation}

For the first bound, let $Z_1,Z_2$ be independent standard normals. Then
\[
 \sqrt2\,\sigma(Q^{\mathrm{loc}}-x_\theta)
 \overset d=Z_1^2+\lambda(Z_2^2-1)+2\theta\sqrt\lambda\,Z_2.
\]
On $\{-3/4\leq Z_2\leq-1/2\}$ the last two terms sum to at most
$-7\lambda/16-\theta\sqrt\lambda\leq-b/4$.
Hence, by independence and \eqref{eq:supp-sharp-sign-square},
\[
 \PP_G(Q^{\mathrm{loc}}\leq x_\theta)
 \geq\PP_G(-3/4\leq Z_2\leq-1/2)\,\PP_G(Z_1^2\leq b/4)\gtrsim\sqrt b.
\]

For the second bound, put $J=\sum_iB_i$ and $L=\sum_iB_i^2$.
Since $x_\theta<0$ and $S^\circ=\sqrt R\,T^\circ$,
\[
 \min(S^\circ,T^\circ)\leq x_\theta
 \quad\Longrightarrow\quad S^\circ\leq x_\theta(1\wedge\sqrt R).
\]
On this event, $|J|\leq L$ and $c\leq1$ give
\[
 \begin{aligned}
 U_n^2-2(b/c)L
 &\leq U_n^2+(\lambda/c)(J^2-L)+2\theta\sqrt{\lambda/c}\,(\sqrt N/n)J\\
 &=\sqrt2\,\sigma\{(\sqrt N/n)S^\circ-x_\theta\}\\
 &\leq(1-\theta^2)\{1-(\sqrt N/n)(1\wedge\sqrt R)\}
 \leq n^{-1}+(1-\sqrt R)_+.
 \end{aligned}
\]
Only a lower bound on $R$ is needed. Pairs with $B_i=B_j=0$ have $|h_{ij}|\geq1-d^2$, so
\[
 R\geq\frac{(n-L)(n-L-1)}N\frac{(1-d^2)^2}{\sigma^2}
 \geq1-\frac{2L}n-2d^2-(\lambda+d^2)^2.
\]
Thus $(1-\sqrt R)_+\leq(1-R)_+\lesssim u(1+L)$, giving $U_n^2\lesssim u(1+L)+(b/c)L$ on the event above.
Applying \eqref{eq:supp-sharp-sign-square} conditionally on the $B_i$ and using $\E\sqrt L\leq\E L=c$ gives
\[
 \PP(\min(S^\circ,T^\circ)\leq x_\theta)
 \lesssim n^{-1/2}+\sqrt u\,\E\sqrt{1+L}+\sqrt{b/c}\,\E\sqrt L
 \lesssim\sqrt u+\sqrt{cb}.
\]

Fix $c$ so that $C\sqrt c\leq c_0/4$. Since $\sqrt{u/b}\leq2(u/c)^{1/4}$,
we have $C\sqrt u\leq(c_0/4)\sqrt b$ for small $u$.
By \eqref{eq:supp-sharp-sampling-cdfs}, the Gaussian probability then exceeds
each sampling probability at $x_\theta$ by at least $(c_0/2)\sqrt b$.
\end{proof}

\begin{proof}[Proof of \Cref{prop:supp-sharp-rates}]
For each fixed $K>0$, choose $u_0(K)$ small enough that
$2/n\leq u\leq u_0(K)$ implies $\sqrt N\geq2K$.
\Cref{thm:supp-spectral-compactification} and \Cref{thm:supp-centered-pair-gaussian-comparison}
give the upper bounds for the Gaussian comparisons. Apply
\Cref{lem:supp-sharp-studentization}\textup{\ref{item:supp-studentization-rate}}
for studentization and the triangle inequality to compare the multiplier and sampling laws.

\Cref{ex:supp-sharp-multiplier} gives the lower bounds for studentization and
both multiplier comparisons. For the sampling laws, apply
\Cref{ex:supp-sharp-sampling} with $\lambda=\sqrt{cu}/4$ and $b=\lambda+\theta\sqrt\lambda$.
For fixed $\theta>0$, the linear coefficient $2\theta\sqrt\lambda$ dominates the quadratic coefficient $\lambda$. Hence
\[
 \begin{aligned}
 \theta=0
 &\quad\Longrightarrow\quad Q^{\mathrm{loc}}=Q,\qquad
 \sqrt b=\sqrt\lambda\asymp u^{1/4},\\
 \theta^2=\min\{1/4,K/2\}
 &\quad\Longrightarrow\quad 0<\sqrt N\|\eta\|^2/s\leq K,\qquad
 \sqrt b\asymp_K\lambda^{1/4}\asymp_K u^{1/8}.
 \end{aligned}
\]
By \eqref{eq:supp-local-compactification-identities},
$d_{\mathrm K}(U,U^G)=d_{\mathrm K}(S^\circ,Q^{\mathrm{loc}})$.
Since $r\leq u$, these choices of $\theta$ also give the lower bounds
for the two cases in \eqref{eq:supp-lindeberg-fourth-conclusion}.
\end{proof}

The equivalent conditions in
\Cref{thm:supp-spectral-compactification}\textup{\ref{item:supp-pair-studentization}}
characterize relative consistency of the studentizer.
The next example shows that the approximations for $T^\circ$ and $T^{\circ\ast}$
can hold even when these conditions fail.

\begin{example}
\label{ex:supp-inconsistent-studentizer}
Let $(\epsilon_i)_i$ and $(\delta_i)_i$ be independent sequences of
i.i.d.\ Rademacher and Bernoulli$(n^{-2})$ variables, respectively.
For $W_i=\epsilon_i\{1+(n-1)\delta_i\}$, the Lindeberg condition
\eqref{eq:supp-pair-fourth-moment} fails, yet
\[
 R\xrightarrow{P}\frac14,\qquad
 d_{\mathrm K}(T^\circ,Q)
 +\big\|d_{\mathrm K}^{\ast}(T^{\circ\ast},Q)\big\|_{L^2(P)}\longrightarrow0.
\]
With population normalization, $S^\circ\xrightarrow{d}Q/2$.
\end{example}

\begin{proof}
We have $\sigma=\E W_i^2=2-n^{-2}$.
With probability at least $1-1/n$, all $\delta_i=0$, so $R=1/\sigma^2$ and both
studentized statistics coincide with those formed from the $\epsilon_i$ alone.
The rank-one law $Q\overset d=(Z^2-1)/\sqrt2$ is the same for both score laws.
For the unperturbed Rademacher scores, $\ell=1/n$. The exceptional event adds
at most $1/n$ to the error in approximating the sampling law and
$1/\sqrt n$ to the $L^2(P)$ norm of the error in approximating the
conditional multiplier law.
Applying parts~\textup{\ref{item:supp-pair-multiplier}} and
\textup{\ref{item:supp-pair-sampling}} of \Cref{thm:supp-spectral-compactification}
to the unperturbed scores proves both approximations.
The limit of $S^\circ$ follows from $S^\circ=\sqrt R\,T^\circ$.

For the original scores, the event $\{\delta_1=\delta_2=1\}$ has probability
$n^{-4}$ and gives $|h_{12}|=n^2$. For each fixed $\varepsilon>0$
and all sufficiently large $n$,
\[
 \frac{\E[h_{12}^2\,\mathds 1\{|h_{12}|>\varepsilon n\sigma\}]}{\sigma^2}
 \geq\frac{n^{-4}\cdot n^4}{\sigma^2}=\frac1{\sigma^2}\longrightarrow\frac14.
\]
\end{proof}

\subsubsection{Coupling the local and central Gaussian quadratic forms}
\label{subsec:supp-gaussian-quadratic-coupling}

Fix $n\geq2$ and $P\in\mathcal C_n$.
Take an orthonormal basis $(e_j)$ of $\mathcal H$ with
$\eta\in\operatorname{span}\{e_1\}$. In \eqref{eq:supp-pair-gaussian-comparison-laws}
use $G_{\mathsf A}=\sum_j\zeta_j\mathsf A^{1/2}e_j$ for
$\mathsf A=\mathsf M,\mathsf C$ with the same independent $\zeta_j\sim N(0,1)$.
The series converge in $L^4$ since $\tr(\mathsf A)<\infty$ and
$\E_G\|U\|^4\leq3(\E_G\|U\|^2)^2$ for centered Gaussian $U$.
By \eqref{eq:supp-square-integrable-pair-moments}, $\mathsf M-\mathsf C=\eta\otimes\eta$,
so in $L^2$,
\[
 \|G_{\mathsf M}\|^2-\|G_{\mathsf C}\|^2
 =\lim_{m\to\infty}\sum_{i,j\leq m}\zeta_i\zeta_j
 \langle e_i,(\mathsf M-\mathsf C)e_j\rangle
 =\|\eta\|^2\zeta_1^2.
\]
Hence, with $d=\sqrt{(n-1)/n}\,\Delta/\sqrt2$,
\[
 D\coloneqq Q^{\mathrm{loc}}-Q
 =-\frac{\Delta(\zeta_1^2-1)}{\sqrt{2N}}
   +\frac{\sqrt{2(n-1)}}{\sigma}\langle G_{\mathsf C},\eta\rangle+d.
\]
The linear and centered quadratic terms are orthogonal, so $\E_G D=d$ and
\[
 \Var_G(D)
 =\frac{\Delta^2}{N}+\frac{2(n-1)\langle\eta,\mathsf C\eta\rangle}{\sigma^2}
 \leq 2\Delta\kappa-\frac{\Delta^2}{N},
\]
where $\langle\eta,\mathsf C\eta\rangle/\sigma^2
\leq\Delta\kappa/\sqrt N-\Delta^2/N$ and $n\geq2$.
Since $d^2\leq\Delta^2/2$ and
$(d-\Delta/\sqrt2)^2=\Delta^2/[2(n+\sqrt N)^2]\leq\Delta^2/N$,
\begin{align}
 \E_G|Q^{\mathrm{loc}}-Q|^2
 &\leq2\Delta\kappa+\Delta^2/2,
 \label{eq:supp-vanishing-signal-local-coupling}\\
 \E_G|Q^{\mathrm{loc}}-Q-\Delta/\sqrt2|^2
 &\leq2\Delta\kappa.
 \label{eq:supp-diffuse-local-central-coupling}
\end{align}

\begin{proof}[Proof of \Cref{lem:supp-pair-vanishing-signal}]
By \Cref{lem:supp-gaussian-quadratic-anticoncentration},
\eqref{eq:supp-vanishing-signal-local-coupling} and $\Var_G(Q)=1$,
\[
 d_{\mathrm K}(Q^{\mathrm{loc}},Q)\leq C(2\Delta\kappa+\Delta^2/2)^{1/4}.
\]
Since $\kappa\leq1$, this proves \eqref{eq:supp-pair-vanishing-signal}.
\end{proof}

\subsubsection{Support and spectral limits}
\label{subsec:supp-support-spectral-limit-proofs}

\begin{proof}[Proof of \Cref{prop:supp-spectral-limits}]
\emph{Part~\textup{\ref*{item:supp-spectral-support}}.}
Take $T$ to be the Gaussian term of $Q_b$ if $\|b\|_{\ell^2}<1$ and any summand with $b_j>0$ otherwise.
Then $T$ is independent of $Q_b-T$ and has a density positive on $(\operatorname{ess\,inf}T,\infty)$.
Conditioning on $Q_b-T$ shows that $Q_b$ is atomless and gives, for $x<y$,
\[
 \PP_G(x<Q_b<y\mid Q_b-T)>0
 \quad\text{whenever}\quad \PP_G(Q_b\leq y\mid Q_b-T)>0.
\]
Thus every such interval with $\PP_G(Q_b\leq y)>0$ has positive mass,
which gives the support and quantile assertions.

\emph{Part~\textup{\ref*{item:supp-spectral-convergence}}.}
Fatou's lemma gives $\sum_j b_j^2\leq1$. Put
$g(x)=\Lambda(x/\sqrt2)+x^2/2$.
By \eqref{eq:supp-gaussian-square-derivative},
$|g'(x)|=\sqrt2 x^2/|1-\mathrm i\sqrt2 x|\leq\sqrt2 x^2$ and $g(0)=0$.
For $a=(b_{n,j})_j$ or $a=b$, \eqrefs{eq:supp-centered-spectral-limit,eq:supp-gaussian-quadratic-cf}
and $ja_j^2\leq1$ give
\[
 \varphi_{Q_a}(t)=\exp\Big(-t^2/2+\sum_j g(ta_j)\Big),\qquad |g(ta_j)|\leq\tfrac{\sqrt2}3|t|^3j^{-3/2}.
\]
The term $-t^2/2$ includes the independent Gaussian component.
Since $Q_{n,P_n}\overset{d}{=}Q_{(b_{n,j})_j}$, dominated convergence
and L\'evy's continuity theorem \citep[Theorem~6.3(i)]{Kallenberg2021}
give the claim.
\end{proof}

\subsubsection{Normal approximation bounds and expansion}
\label{subsec:supp-normal-approximation-proofs}

For the marginal law of $Q$, use the spectral representation
$Q\overset{d}{=}\sum_j b_j X_j$ with independent $Z_j\sim N(0,1)$,
$X_j=(Z_j^2-1)/\sqrt2$ and $b_j=\lambda_j(\mathsf M)/\sigma$.
Then $\sum_j b_j^2=1$, $\kappa=b_1$ and $S_r=\sum_j b_j^r$ for $r=3,4,5$.
For \Cref{lem:supp-diffuse-gaussian-comparison}\textup{\ref{item:supp-central-normal-bounds}}
and \Cref{cor:supp-gaussian-quadratic-expansion} it suffices to use finite
sums. Truncating $b$ and normalizing in $\ell^2$ gives convergence of
$\|b\|_\infty,S_r$ and $L^2$ convergence of the forms, even for signed weights.
The cdfs converge uniformly since one independent summand has a density.

\begin{proof}[Proof of \Cref{lem:supp-diffuse-gaussian-comparison}]
\emph{Part~\textup{\ref*{item:supp-central-normal-bounds}}.}
Work in this spectral representation. We have $\kappa^3\leq S_3\leq\kappa\sum_j b_j^2=\kappa$.
For $Z\sim N(0,1)$, Berry--Esseen \citep[equation~(1.2)]{Bobkov2023}
gives $d_{\mathrm K}(Q,Z)\lesssim\E_G|X_1|^3 S_3$.

For the lower bound take $f(x)=-8e^{(8-x^2)/16}$.
With $u=1-x^2/8$ we have $xf(x)-f'(x)=-9f'(x)$ and
$f''(x)=ue^{u/2}\geq u$. Since $\E_G[Z_j^2X_j^2]=5$,
\[
 \E_G[Z_j^2 Q^2]=1+4b_j^2\leq5,\qquad
 \E_G[Z_j^2 f''(Q)]\geq3/8.
\]
Gaussian integration by parts \citep[Lemma~1]{Stein1981} gives
$\E_G[X_j h(Q)]=b_j\E_G[Z_j^2 h'(Q)]$.
Applying this identity with $h=f,f'$ and using $\E_G[f'(Z)]=0$ by symmetry, we obtain
\[
 \begin{aligned}
 \tfrac{3\sqrt2}8 S_3
 &\leq\sqrt2\sum_j b_j^3\E_G[Z_j^2 f''(Q)]
 =\sum_j b_j^2\E_G[(Z_j^2-1)f'(Q)]\\
 &=\E_G[Q f(Q)-f'(Q)]
 =9\{\E_G[f'(Z)]-\E_G[f'(Q)]\}
 \leq9\|f''\|_{L^1}d_{\mathrm K}(Q,Z).
 \end{aligned}
\]
The last inequality follows by integration by parts. Since
$\|f''\|_{L^1}=4f'(\sqrt8)=8\sqrt2$, this proves
\eqref{eq:supp-diffuse-gaussian-berry-esseen}.

\emph{Part~\textup{\ref*{item:supp-local-normal-equivalence}}.}
In the coupling of \eqref{eq:supp-diffuse-local-central-coupling}, put $Y=Q^{\mathrm{loc}}-\Delta/\sqrt2$.
By \eqrefs{eq:supp-cdf-perturbation-transfer,eq:supp-diffuse-gaussian-berry-esseen}
and Markov's inequality, for every $\varepsilon>0$,
\begin{equation}
 d_{\mathrm K}(Y,Z)\leq d_{\mathrm K}(Q,Z)+\frac{\varepsilon}{\sqrt{2\pi}}
 +\PP_G(|Y-Q|>\varepsilon)
 \leq C S_3+\frac{\varepsilon}{\sqrt{2\pi}}+\frac{2\Delta\kappa}{\varepsilon^2}.
 \label{eq:supp-diffuse-local-normal-bound}
\end{equation}
Under \eqref{eq:supp-pair-bounded-signal}, $\Delta$ is uniformly bounded for all large $n$.
Thus \eqref{eq:supp-pair-spectral-diffuseness} implies
\eqref{eq:supp-diffuse-local-normal-limit} by letting $n\to\infty$ and then
$\varepsilon\downarrow0$.

Conversely, assume \eqref{eq:supp-diffuse-local-normal-limit}.
In an orthonormal eigenbasis $(u_j)$ of $\mathsf C$, put
$a_j=\langle u_j,\mathsf C u_j\rangle/\sigma$ and
$h_j=\sqrt{2(n-1)a_j/\sigma}\,\langle\eta,u_j\rangle$.
By \eqref{eq:supp-pair-gaussian-comparison-laws},
$Y\overset{d}{=}d-\Delta/\sqrt2+\sum_j(a_jX_j+h_jZ_j)$,
where $d=\sqrt{(n-1)/n}\,\Delta/\sqrt2$.
Since $a,h\in\ell^2$, the series converges in $L^2$ and
\eqref{eq:supp-gaussian-square-integral} gives, for $t>0$,
\[
 D(t)\coloneqq-\frac{\log|\varphi_Y(t)|}{t^2}
 =\sum_j\left\{\frac{\log(1+2a_j^2t^2)}{4t^2}
 +\frac{h_j^2}{2(1+2a_j^2t^2)}\right\}.
\]
Each summand is bounded by $(a_j^2+h_j^2)/2$, so the limiting modulus is positive.
Both terms are nonincreasing in $t$, the first by concavity of $\log$.
Keeping only the first term for $a_*=\max_j a_j=\opnorm{\mathsf C}/\sigma$ gives
\[
 16\{D(1)-D(2)\}\geq\log\frac{(1+2a_*^2)^4}{1+8a_*^2}.
\]
Along every sequence $n_k\to\infty$, $P_k\in\mathcal C_{n_k}$, both
$D(1)$ and $D(2)$ tend to $1/2$ since $Y$ converges in law to $Z$.
The right side increases strictly from zero, so $a_*\to0$.
As $\mathsf M=\mathsf C+\eta\otimes\eta$, we obtain
$\kappa\leq a_*+\Delta/\sqrt N\to0$, proving \eqref{eq:supp-pair-spectral-diffuseness}.
\end{proof}

\begin{proof}[Proof of \Cref{cor:supp-gaussian-quadratic-expansion}]
Cauchy--Schwarz gives $S_3^2\leq S_4$ for real weights and, for nonnegative weights,
\begin{equation}
 S_3^3\leq S_3 S_4\leq S_4^2/S_3\leq S_5\leq\kappa^2 S_3.
 \label{eq:supp-edgeworth-power-sums}
\end{equation}
For real weights the $b_jX_j$ are independent and centered with total variance one. We have
\[
 L_r=\E_G|X_1|^r\sum_j|b_j|^r,\qquad
 \operatorname{cum}_r(Q)=2^{r/2-1}(r-1)!\,S_r\quad(r\geq2).
\]
By \citet[Proposition~5.2.3]{Bobkov2020} with $s=6$, the uniform cdf error of the
Edgeworth expansion is at most
$C\{L_6+\int_{1/L_3}^\infty|\varphi_Q(t)|\,\mathrm dt/t\}$.
If $8\|b\|_\infty^2\leq1$, \eqref{eq:supp-sharp-product} and Jensen's inequality give
\[
 \int_{1/L_3}^\infty|\varphi_Q(t)|\,\frac{\mathrm dt}{t}
 \leq\int_{1/L_3}^\infty\frac{\mathrm dt}{t(1+t^2/4)^2}
 \lesssim L_3^4\lesssim\Big(\sum_j b_j^2|b_j|\Big)^4\leq S_6.
\]
Otherwise $S_6>8^{-3}$ and boundedness suffices. With $A=\sqrt2 S_3/3$ and $B=S_4/2$,
the expansion \citep[p.~76]{Bobkov2020} becomes
\begin{equation}
 \medmuskip=2mu
 F_Q-\Phi=-A\phi''+B\phi^{(3)}+\frac{A^2}{2}\phi^{(5)}
 -\frac{2\sqrt2 S_5}{5}\phi^{(4)}-AB\phi^{(6)}-\frac{A^3}{6}\phi^{(8)}
 +O(S_6).
 \label{eq:supp-edgeworth-expansion}
\end{equation}
Since $-\phi''(x)=(1-x^2)\phi(x)$ and $S_3^2,|S_5|,S_6\leq S_4$,
this proves part~\textup{\ref*{item:supp-gaussian-quadratic-cdf}}.

For $b_j\geq0$, \eqref{eq:supp-edgeworth-power-sums} and \eqref{eq:supp-edgeworth-expansion} give, since $\phi^{(3)},\phi^{(5)}=O(y)$ for $y=|x|\wedge1$,
\begin{equation}
 |F_Q(x)-\Phi(x)-A(1-x^2)\phi(x)|\leq C(S_4 y+S_5).
 \label{eq:supp-edgeworth-pointwise}
\end{equation}
For part~\textup{\ref*{item:supp-gaussian-quadratic-distance}},
$|1-x^2|\phi(x)\leq\phi(0)(1-y^2/2)$, since the maximum for
$|x|\geq1$ is $2e^{-3/2}\phi(0)$. In \eqref{eq:supp-edgeworth-pointwise}, set $x=0$ for the lower bound and complete the square for the upper bound to obtain
\[
 A\phi(0)-C S_5\leq\|F_Q-\Phi\|_\infty
 \leq A\phi(0)+C(S_4^2/S_3+S_5).
\]
Now use \eqref{eq:supp-edgeworth-power-sums} and $A\phi(0)=S_3/(3\sqrt\pi)$.

For $m$ equal nonzero weights, $S_r=m^{1-r/2}$. At $x=0$, \eqref{eq:supp-edgeworth-expansion} gives
\[
 d_{\mathrm K}(Q,Z)\geq F_Q(0)-\tfrac12
 =\frac{1}{3\sqrt{\pi m}}+\frac{1}{270\sqrt\pi\,m^{3/2}}+O(m^{-2}).
\]
Since $S_5=m^{-3/2}$, part~\textup{\ref*{item:supp-gaussian-quadratic-distance}} gives the matching upper bound.
\end{proof}

\begin{proposition}
\label{prop:oracle-ridge-accuracy}
\begin{enumerate}[romanparts]
\item\label{item:supp-oracle-null-accuracy}
Let $W=W_1$. Suppose $\eta=0$, $\sigma\to\infty$, $\opnorm{\mathsf M}\lesssim1$
and $\|W\|^2\lesssim n/\sigma$ a.s., uniformly over $P\in\mathcal C_n$. Then
\[
 \big\|d_{\mathrm K}^{\ast}(T^{\circ\ast},Q)\big\|_{L^2(P)}
 +d_{\mathrm K}(T^\circ,Q)\lesssim\sigma^{-2}.
\]
\item\label{item:supp-oracle-ridge-accuracy}
Let $Z\sim N(0,1)$. For the oracle scores $W=W_{\gamma_n^\star,P}(O)$ at the
minimax ridge in \eqref{eq:main-minimax-rates}, assume bounded kernels, fixed
$\beta\geq1$ and either spectral regime in \eqref{eq:main-source-spectral-reference-classes}.
Uniformly over $P\in\cP_{0,n}$,
\[
 d_{\mathrm K}(T^\circ,Z)=\frac{S_3}{3\sqrt\pi}+O\big((n\rho_n^\star)^{-2}\big)\asymp(n\rho_n^\star)^{-1},
 \quad
 \big\|d_{\mathrm K}^{\ast}(T^{\circ\ast},T^\circ)\big\|_{L^2(P)}\lesssim(n\rho_n^\star)^{-2}.
\]
\end{enumerate}
\end{proposition}

\begin{proof}
\emph{Part~\textup{\ref*{item:supp-oracle-null-accuracy}}.}
We compare spectral moments for the multiplier law and use Gaussian replacement
and studentization for the sampling law. Set
\[
 X_i=W_i/\sqrt\sigma,\qquad X=W/\sqrt\sigma,\qquad
 \mathsf A=\mathsf M/\sigma,\qquad H_{ij}=\langle X_i,X_j\rangle,\qquad q(x)=\langle x,\mathsf A x\rangle.
\]
Since $\HSnorminline{\mathsf A}=1$, $\kappa=\opnorm{\mathsf A}\lesssim\sigma^{-1}$ and $\|X\|^2\lesssim n\sigma^{-2}$,
\begin{equation}
 1=\E H_{12}^2=\E q(X)\leq\E[q(X)^2]\leq\|q(X)\|_\infty\lesssim n\sigma^{-3},
 \quad \E H_{12}^4\leq\|H_{12}\|_\infty^2\E H_{12}^2\lesssim n^2\sigma^{-4}.
 \label{eq:supp-oracle-ridge-moments}
\end{equation}
Since $\E[H_{ij}^2\mid X_i]=q(X_i)$ for $i\ne j$, the Hoeffding decomposition gives
\[
 R-1=\frac2N\sum_{i<j}(H_{ij}^2-1)
 =\underbrace{\frac2n\sum_i\{q(X_i)-1\}}_{\eqqcolon\,P_1}
 +\underbrace{\frac2N\sum_{i<j}\{H_{ij}^2-q(X_i)-q(X_j)+1\}}_{\eqqcolon\,D_2}.
\]
By independence and degeneracy of the kernel in $D_2$, the summands in $P_1$ and $D_2$
are pairwise orthogonal in $L^2$. Using \eqref{eq:supp-oracle-ridge-moments}, we obtain
\[
 \begin{aligned}
 \E P_1^2&=\frac4{n^2}\sum_i\E[(q(X_i)-1)^2]
 =\frac4n\Var(q(X))\leq\frac4n\E[q(X)^2]\lesssim\sigma^{-3},\\
 \E D_2^2&=\frac2N\E\big[(H_{12}^2-q(X_1)-q(X_2)+1)^2\big]
 \leq\frac2N\E H_{12}^4\lesssim\sigma^{-4}.
 \end{aligned}
\]
Thus $\|R-1\|_{L^2}=(\E P_1^2+\E D_2^2)^{1/2}\lesssim\sigma^{-3/2}$.
Expanding $\E P_1^4$ and using \eqref{eq:supp-oracle-ridge-moments} gives
\[
 \begin{aligned}
 \E P_1^4
 &\lesssim n^{-3}\E[(q(X)-1)^4]+n^{-2}\big\{\E[(q(X)-1)^2]\big\}^2\\
 &\leq n^{-3}\|q(X)\|_\infty^2\E[q(X)^2]+n^{-2}\big\{\E[q(X)^2]\big\}^2
 \lesssim\sigma^{-9}+\sigma^{-6}\lesssim\sigma^{-6}.
 \end{aligned}
\]
Since $\{R<1/2\}\subseteq\{|P_1|+|D_2|>1/2\}\subseteq\{|P_1|>1/4\}\cup\{|D_2|>1/4\}$,
Markov's inequality gives
\begin{equation}
 \PP(R<1/2)\leq\PP(|P_1|>1/4)+\PP(|D_2|>1/4)
 \leq 4^4\E P_1^4+4^2\E D_2^2\lesssim\sigma^{-4}.
 \label{eq:supp-oracle-small-scale}
\end{equation}

\emph{Multiplier law.}
Use the eigenvalue matching of \Cref{lem:supp-empirical-squared-spectrum} for $X$, with
\[
 B_{ij}=\frac{H_{ij}}n\mathds 1\{i\ne j\},\qquad
 \tr(B^2)=\frac1{n^2}\sum_{i\ne j}H_{ij}^2=(1-1/n)R.
\]
For $B\ne0$ let $\wh\lambda$ list the eigenvalues of $B/\sqrt{\tr(B^2)}$, and set $\wh\lambda=\lambda$ for spectral comparisons when $B=0$.
On $\{R\geq1/2\}$, $\tr(B^2)\geq1/4$. Since $\tr B=0$, conditional diagonalization gives
\[
 T^{\circ\ast}=\frac{\xi^\top B\xi}{\sqrt{2\tr(B^2)}}
 \overset{d\mid\mathscr F_n}{=}\frac{\mathcal Q(\wh\lambda)}{\sqrt2},\qquad
 \wh S_r\coloneqq\sum_j\wh\lambda_j^r=\frac{\tr(B^r)}{\tr(B^2)^{r/2}}
 \quad(r=3,4).
\]
Subtracting the cdf expansions in
\Cref{cor:supp-gaussian-quadratic-expansion}\textup{\ref{item:supp-gaussian-quadratic-cdf}}
for $\wh\lambda$ and the eigenvalues of $\mathsf A$ gives
\begin{equation}
 d_{\mathrm K}^\ast(T^{\circ\ast},Q)\lesssim|\wh S_3-S_3|+\wh S_4+S_4.
 \label{eq:supp-oracle-multiplier-split}
\end{equation}
Since $t\mapsto t^{-3/2}$ is bounded and Lipschitz on $[1/4,\infty)$,
\[
 \begin{aligned}
 |\wh S_3-S_3|
 &=\left|\frac{\tr(B^3)-S_3}{\tr(B^2)^{3/2}}
 +S_3\{\tr(B^2)^{-3/2}-1\}\right|\\
 &\lesssim|\tr(B^3)-S_3|+S_3|\tr(B^2)-1|.
 \end{aligned}
\]
By \eqref{eq:supp-oracle-ridge-moments}, $n^{-1}\lesssim\sigma^{-3}$, so
$\|\tr(B^2)-1\|_{L^2}\leq\|R-1\|_{L^2}+n^{-1}\lesssim\sigma^{-3/2}$.

For distinct $i,j,k$, set $Y_{ijk}\coloneqq H_{ij}H_{jk}H_{ki}$. Since $B$ has zero diagonal,
\[
 \begin{aligned}
 \tr(B^3)
 &=\sum_i(B^3)_{ii}=\sum_{i,k}(B^2)_{ik}B_{ki}
 =\sum_{i,j,k}B_{ij}B_{jk}B_{ki}\\
 &=\frac1{n^3}\sum_{i,j,k}H_{ij}H_{jk}H_{ki}
 \mathds 1\{i\ne j\}\mathds 1\{j\ne k\}\mathds 1\{k\ne i\}
 =\frac1{n^3}\sum_{\substack{i,j,k\\\mathrm{distinct}}}Y_{ijk}.
 \end{aligned}
\]
By symmetry and conditional independence given the shared observations,
\[
 \begin{aligned}
 v_0&\coloneqq\Cov(Y_{123},Y_{456})=0,\\
 v_1&\coloneqq\Cov(Y_{123},Y_{145})=\Var(\E[Y_{123}\mid X_1]),\\
 v_2&\coloneqq\Cov(Y_{123},Y_{124})=\Var(\E[Y_{123}\mid X_1,X_2]),\\
 v_3&\coloneqq\Var(Y_{123}).
 \end{aligned}
\]
For $v_1,v_2,v_3$ we use $\mathsf A^2\preceq\kappa\mathsf A$, Cauchy--Schwarz and conditioning on $X_3$, respectively.
Together with \eqref{eq:supp-oracle-ridge-moments} and $\|H_{12}\|_\infty\lesssim n\sigma^{-2}$, these give
\[
 \begin{aligned}
 v_1&=\Var(\langle X_1,\mathsf A^2X_1\rangle)
 \leq\E\langle X_1,\mathsf A^2X_1\rangle^2\leq\kappa^2\E[q(X)^2]\lesssim n\sigma^{-5},\\
 v_2&=\Var(H_{12}\langle X_1,\mathsf A X_2\rangle)
 \leq\E[H_{12}^2q(X_1)q(X_2)]\leq\|q(X)\|_\infty^2\lesssim n^2\sigma^{-6},\\
 v_3&\leq\E[Y_{123}^2]\leq\|H_{12}\|_\infty^2\E[H_{23}^2H_{31}^2]
 =\|H_{12}\|_\infty^2\E[q(X)^2]\lesssim n^3\sigma^{-7}.
 \end{aligned}
\]
There are $O(n^{6-r})$ pairs of ordered triples sharing $r$ indices, each with covariance $v_r$. Thus
\[
 \Var(\tr(B^3))\lesssim\frac1{n^6}\sum_{r=1}^3n^{6-r}v_r
 =\frac{v_1}n+\frac{v_2}{n^2}+\frac{v_3}{n^3}
 \lesssim\sigma^{-5}+\sigma^{-6}+\sigma^{-7}\lesssim\sigma^{-5}.
\]
Since $\E\tr(B^3)=(1-1/n)(1-2/n)S_3$ and $S_3\leq\kappa$,
\begin{equation}
 \begin{aligned}
 \|\mathds 1_{\{R\geq1/2\}}(\wh S_3-S_3)\|_{L^2}
 &\lesssim\|\tr(B^3)-S_3\|_{L^2}+S_3\|\tr(B^2)-1\|_{L^2}\\
 &\lesssim\sigma^{-5/2}+S_3/n+S_3\sigma^{-3/2}\lesssim\sigma^{-5/2}.
 \end{aligned}
 \label{eq:supp-oracle-third-power}
\end{equation}

By \Cref{lem:supp-replacement-moments}\textup{\ref{item:supp-row-sums}} and \eqrefs{eq:supp-sharp-mult-squares,eq:supp-oracle-ridge-moments},
\begin{equation}
 \mathcal D^2=\sum_j(\wh\lambda_j^2-\lambda_j^2)^2,\qquad
 \E\mathcal D^2\lesssim\tau_n(X)\leq
 \max\left\{\frac{\E H_{12}^4}{n^2},\frac{\E[q(X)^2]}n\right\}\lesssim\sigma^{-3}.
 \label{eq:supp-oracle-squared-spectrum}
\end{equation}
On $\{R\geq1/2\}$, positive semidefiniteness of the full Gram matrix gives
\[
 B+\frac1n\diag(\|X_1\|^2,\ldots,\|X_n\|^2)\succeq0
 \quad\Longrightarrow\quad
 \min_j\wh\lambda_j\geq-\frac{\max_i\|X_i\|^2}{n\sqrt{\tr(B^2)}}\geq-C\sigma^{-2}.
\]
Since $\sum_j\wh\lambda_j^2=1$ and $S_3\leq\kappa$,
\[
 \wh S_4\leq\sum_j|\wh\lambda_j|^3
 =\wh S_3+2\sum_{\wh\lambda_j<0}|\wh\lambda_j|^3
 \leq\wh S_3+2C\sigma^{-2}\sum_{\wh\lambda_j<0}\wh\lambda_j^2
 \lesssim\sigma^{-1}+|\wh S_3-S_3|.
\]
Combining this with $\wh S_4\leq(\sqrt{S_4}+\mathcal D)^2\leq(\kappa+\mathcal D)^2\lesssim\sigma^{-2}+\mathcal D^2$ gives
\[
 \wh S_4\lesssim\sigma^{-2}+|\wh S_3-S_3|+\min\{\mathcal D^2,\sigma^{-1}\}
 \leq\sigma^{-2}+|\wh S_3-S_3|+\sigma^{-1/2}\mathcal D.
\]
Thus \eqrefs{eq:supp-oracle-third-power,eq:supp-oracle-squared-spectrum} give
\begin{equation}
 \|\mathds 1_{\{R\geq1/2\}}\wh S_4\|_{L^2}
 \lesssim\sigma^{-2}+\sigma^{-5/2}+\sigma^{-1/2}\|\mathcal D\|_{L^2}
 \lesssim\sigma^{-2}.
 \label{eq:supp-oracle-fourth-power}
\end{equation}
By \eqref{eq:supp-oracle-small-scale}--\eqref{eq:supp-oracle-fourth-power}
and $d_{\mathrm K}^\ast\leq1$ on $\{R<1/2\}$,
\begin{equation}
 \|d_{\mathrm K}^\ast(T^{\circ\ast},Q)\|_{L^2}
 \lesssim\PP(R<1/2)^{1/2}+\|\mathds 1_{\{R\geq1/2\}}(|\wh S_3-S_3|+\wh S_4)\|_{L^2}+S_4
 \lesssim\sigma^{-2}.
 \label{eq:supp-oracle-multiplier-bound}
\end{equation}

\emph{Sampling law.}
Take $G_1,\ldots,G_n\overset{\mathrm{i.i.d.}}{\sim}N(0,\mathsf A)$ independent of the sample.
For $U$ in \eqref{eq:supp-hilbert-gaussian-comparison-variables} with $\eta=0$ and $s=1$, put
\[
 U^{(i)}\coloneqq U(G_1,\ldots,G_i,X_{i+1},\ldots,X_n)
 \quad(0\leq i\leq n),\qquad U^{(0)}=S^\circ=\sqrt R\,T^\circ.
\]
We first bound $d_{\mathrm K}(S^\circ,Q)$, which also controls the tails in the studentization step.
\begin{equation}
 \begin{aligned}
 d_{\mathrm K}(T^\circ,Q)&\leq d_{\mathrm K}(S^\circ,Q)+d_{\mathrm K}(T^\circ,S^\circ),\\
 d_{\mathrm K}(S^\circ,Q)&\leq d_{\mathrm K}(S^\circ,U^{(n)})+d_{\mathrm K}(U^{(n)},Q).
 \end{aligned}
 \label{eq:supp-oracle-sampling-split}
\end{equation}

Gaussian replacement and studentization both require conditional bounds.
At the cutoff $L\coloneqq c_0\sigma^2$ in \eqref{eq:supp-sharp-smoothing} with $c_0>0$ small,
$r\coloneqq\ell_n(X)\lesssim\sigma^{-2}$ gives only $(rL)^4=O(1)$ in \eqref{eq:supp-sharp-interval-phase}.
For $n/7\leq m\leq n$, let
\[
 \widetilde U\coloneqq\sqrt{2/N}\sum_{1\leq j<k\leq m}\langle X_j,X_k\rangle+\sum_{j=1}^m g_j(X_j).
\]
Uniformly over measurable $g_j$, for $0\leq t\leq L$ and $w\geq0$,
\begin{equation}
 |\varphi_{\widetilde U}(t)|\lesssim(1+t)^{-8},\qquad
 \sup_z\PP(|\widetilde U-z|\leq w)\lesssim w+\sigma^{-2}.
 \label{eq:supp-oracle-conditional-decay}
\end{equation}
These bounds hold given any $\sigma$-field that is independent of the block and fixes $g_j,z,w$.
We prove \eqref{eq:supp-oracle-conditional-decay} at the end of part~\textup{\ref*{item:supp-oracle-null-accuracy}}.

For a Gaussian block, we need only the first bound in \eqref{eq:supp-oracle-conditional-decay} with $G_j$ in place of $X_j$ and the common linear shift $g_j(v)=\sqrt{2/N}\langle v,h\rangle$ from the cross terms.
Put $Q_r\coloneqq(\|G_r\|^2-\tr(\mathsf A))/\sqrt2$. An orthogonal rotation isolating $m^{-1/2}\sum_jG_j$ gives
\[
 \widetilde U
 =\frac{\|\sum_jG_j\|^2-\sum_j\|G_j\|^2+2\langle\sum_jG_j,h\rangle}{\sqrt{2N}}
 \overset d=\frac{(m-1)Q_1-\sum_{r=2}^m Q_r+\sqrt{2m}\langle G_1,h\rangle}{\sqrt N}.
\]
At frequency $t(m-1)/\sqrt N$, the $G_1$ factor has modulus $|K_1(\sqrt m\,h/(m-1))|$ by completing the square.
Independence, \eqref{eq:supp-shifted-gaussian-modulus} and \eqref{eq:supp-sharp-product} with $b=16$ and $16\kappa^2\leq1$ give, uniformly in $h$,
\[
 |\varphi_{\widetilde U}(t)|
 \leq\mathcal B_\lambda\!\left(\frac{t(m-1)}{\sqrt N}\right)
 \leq\left(1+\frac{t^2(m-1)^2}{8N}\right)^{-4}
 \lesssim(1+t)^{-8}.
\]

Split the pairs $(X_j,G_j)$ into six consecutive blocks of sizes differing by at most one, each at least $n/7$ for large $n$.
For terms indexed by $i$, condition on the block containing $i$. Any four observations then omit at least one of the other five.
Let $\mathscr H$ be the conditioning $\sigma$-field (trivial otherwise) and $\mathscr B_1,\ldots,\mathscr B_b$ those of the $b=5$ or $6$ remaining blocks.
If $V$ has either form above up to translation given each remaining block's complement, \Cref{lem:supp-sharp-studentization}\textup{\ref{item:supp-studentization-general}} gives
\begin{equation}
 |\E[Ze^{\mathrm i tV}]|\lesssim(1+t)^{-8}\E|Z|,
 \qquad Z\in\sum_{J\subsetneq[b]}L^1(\mathscr F_J),\quad 0\leq t\leq L.
 \label{eq:supp-oracle-weighted-decay}
\end{equation}
Put $V_j\coloneqq G_j$ for $j<i$ and $V_j\coloneqq X_j$ for $j>i$, so each remaining block contains only $G_j$ or only $X_j$.
With $S_{-i}\coloneqq\sum_{j\ne i}V_j$, $\mathscr F_{-i}\coloneqq\sigma(V_j:j\ne i)$ and $Y\in\{X_i,G_i\}$, we have
\[
 \begin{gathered}
 \begin{aligned}
 U^{(i-1)}&=A_i+J_i(X_i),&
 A_i&=\sqrt{2/N}\sum_{j<k,\,j,k\ne i}\langle V_j,V_k\rangle,\\
 U^{(i)}&=A_i+J_i(G_i),&
 J_i(y)&=\sqrt{2/N}\langle y,S_{-i}\rangle.
 \end{aligned}\\
 \E[J_i(Y)\mid\mathscr F_{-i}]=0,\qquad
 \E[J_i(Y)^2\mid\mathscr F_{-i}]=2q(S_{-i})/N,\qquad
 \E[J_i(G_i)^3\mid\mathscr F_{-i}]=0.
 \end{gathered}
\]
The Taylor terms through degree two cancel, leaving
\[
 \varphi_{U^{(i-1)}}(t)-\varphi_{U^{(i)}}(t)
 =\frac{(\mathrm i t)^3}{6}\E\!\left[e^{\mathrm i t A_i}\E[J_i(X_i)^3\mid\mathscr F_{-i}]\right]+r_i(t).
\]

Given $\mathscr H$, $Y$ is fixed and each product below uses at most four of the five blocks. Thus
\[
 J_i(Y)^4
 =\frac4{N^2}\sum_{j_1,\ldots,j_4\ne i}
 \prod_{\ell=1}^4\langle Y,V_{j_\ell}\rangle
 \in\sum_{J\subsetneq[5]}L^1(\mathscr F_J).
\]
On each of the five blocks $I$, $A_i+uJ_i(Y)$ has shift $h=\sum_{j\notin I,\,j\ne i}V_j+uY$.
By \eqref{eq:supp-oracle-weighted-decay} and \eqref{eq:supp-replacement-fourth-increment},
\[
 \begin{aligned}
 |r_i(t)|&\leq\frac{t^4}{6}\sum_{Y\in\{X_i,G_i\}}\int_0^1(1-u)^3
 \left|\E\!\left[J_i(Y)^4e^{\mathrm i t(A_i+uJ_i(Y))}\right]\right|\,\mathrm du\\
 &\lesssim\frac{t^4}{(1+t)^8}
 \frac{n^2\E[q(X)^2]+n\E H_{12}^4}{N^2}\lesssim\frac{t^4}{(1+t)^8n\sigma^3}.
 \end{aligned}
\]

For the cubic term, $\E|J_i(X_i)|^3\lesssim(n\sigma^{3/2})^{-1}$ loses a factor $\sqrt\sigma$. For an independent copy $X$, set
\[
 F\coloneqq\E_X\left[\langle X,S_{-i}\rangle^3-\sum_{j\ne i}\langle X,V_j\rangle^3\right],
 \qquad \E F=0,
\]
since each remaining triple has an index occurring once.
For $S_{-i,-j}=S_{-i}-V_j$ and $a(z)=\E_X[\langle X,z\rangle^2X]$, deleting $V_j$ gives
\[
 F-F_{-j}=3\{\langle a(S_{-i,-j}),V_j\rangle+\langle a(V_j),S_{-i,-j}\rangle\}.
\]
Whenever $\E[V\otimes V]=c\mathsf A$ and $f\in L^2$ is real, Cauchy--Schwarz gives
\[
 |\langle\E[fV],z\rangle|^2\leq c\,q(z)\E f^2,\qquad
 q(\E[fV])\leq\kappa\|\E[fV]\|^2\leq c\kappa^2\E f^2.
\]
In particular, $q(a(z))\leq\kappa^2\E_X\langle X,z\rangle^4$. Since
\[
 \E[\langle a(S_{-i,-j}),V_j\rangle^2\mid S_{-i,-j}]=q(a(S_{-i,-j})),\quad
 \E[\langle a(V_j),S_{-i,-j}\rangle^2\mid V_j]=(n-2)q(a(V_j)),
\]
the Efron--Stein inequality \citep[equation~(3.6)]{Boucheronetal2005}
and \eqref{eq:supp-replacement-fourth-increment} yield
\[
 \E F^2\leq\sum_{j\ne i}\E(F-F_{-j})^2
 \lesssim\kappa^2\sum_{j\ne i}\{\E\langle X,S_{-i,-j}\rangle^4+n\E\langle X,V_j\rangle^4\}
 \lesssim n^4\sigma^{-5}.
\]
Using $\E|\langle X,V_j\rangle|^3\leq(\E\langle X,V_j\rangle^4)^{1/2}\lesssim n\sigma^{-2}$ gives
\[
 \big\|\E[J_i(X_i)^3\mid\mathscr F_{-i}]\big\|_{L^1}
 =(2/N)^{3/2}\E|\E_X\langle X,S_{-i}\rangle^3|
 \lesssim\frac{\|F\|_{L^2}+n^2\sigma^{-2}}{N^{3/2}}\lesssim\frac1{n\sigma^2}.
\]
Each triple uses at most three blocks, so \eqref{eq:supp-oracle-weighted-decay} applies to the conditional moment. Thus
\[
 \begin{aligned}
 \left|\E\!\left[e^{\mathrm i t A_i}\E[J_i(X_i)^3\mid\mathscr F_{-i}]\right]\right|
 &\lesssim\frac{\|\E[J_i(X_i)^3\mid\mathscr F_{-i}]\|_{L^1}}{(1+t)^8}
 \lesssim\frac1{(1+t)^8n\sigma^2},\\
 |\varphi_{S^\circ}(t)-\varphi_{U^{(n)}}(t)|
 &\leq\sum_{i=1}^n|\varphi_{U^{(i-1)}}(t)-\varphi_{U^{(i)}}(t)|
 \lesssim\frac{t^3\sigma^{-2}+t^4\sigma^{-3}}{(1+t)^8}.
 \end{aligned}
\]
By \eqrefs{eq:supp-sharp-smoothing,eq:supp-oracle-conditional-decay} with $S^\circ$ as reference,
\begin{equation}
 d_{\mathrm K}(S^\circ,U^{(n)})
 \lesssim L^{-1}+\int_0^L\frac{t^2\sigma^{-2}+t^3\sigma^{-3}}{(1+t)^8}\,\mathrm dt
 \lesssim\sigma^{-2}.
 \label{eq:supp-oracle-replacement-bound}
\end{equation}

Taking $m=n$ and $h=0$ gives $U^{(n)}\overset d=((n-1)Q_1-\sum_{r=2}^n Q_r)/\sqrt N$.
In \eqref{eq:supp-sharp-mult-squares}, match $(n-1)\lambda_j/\sqrt N$ to $\lambda_j$ and each of the $n-1$ copies of $-\lambda_j/\sqrt N$ to zero. Thus
\[
 \mathcal D^2
 =\sum_j\left\{\left(\frac{n-1}{n}\lambda_j^2-\lambda_j^2\right)^2
 +(n-1)\left(\frac{\lambda_j^2}{N}\right)^2\right\}
 =S_4\left\{\frac1{n^2}+\frac{n-1}{N^2}\right\}
 =\frac{S_4}{N}.
\]
Since $\kappa\leq1/4$ eventually, \Cref{lem:supp-gaussian-squared-spectrum}\textup{\ref{item:supp-squared-diffuse}}
and \eqref{eq:supp-oracle-replacement-bound} give
\begin{equation}
 d_{\mathrm K}(U^{(n)},Q)\lesssim\sqrt{S_4/N}\lesssim n^{-1}\lesssim\sigma^{-3},
 \qquad d_{\mathrm K}(S^\circ,Q)\lesssim\sigma^{-2}.
 \label{eq:supp-oracle-numerator-bound}
\end{equation}

It remains to bound $d_{\mathrm K}(T^\circ,S^\circ)$ in \eqref{eq:supp-oracle-sampling-split}.
Since \eqref{eq:supp-pair-normalized-second-moment} with $p=1$ gives only $O(\sigma^{-3/2})$, we linearize $\sqrt R$.
For $|x|\leq\sqrt\sigma$, set $S_x\coloneqq S^\circ-xP_1/2$. Then
\[
 \begin{gathered}
 T^\circ\leq x\ \Longleftrightarrow\ S^\circ\leq x\sqrt R\quad(R>0),\qquad
 S_x\leq x\ \Longleftrightarrow\ S^\circ\leq x(1+P_1/2),\\
 |\PP(T^\circ\leq x)-\PP(S^\circ\leq x)|
 \leq d_{\mathrm K}(S_x,S^\circ)+|\PP(T^\circ\leq x)-\PP(S_x\leq x)|.
 \end{gathered}
\]

For the first term, $S_{ux}$ adds $-ux(q(v)-1)/n$ per observation and each summand of $P_1^2$ uses at most two blocks.
Taylor's formula and \eqref{eq:supp-oracle-weighted-decay} give
\[
 \left|\varphi_{S_x}(t)-\varphi_{S^\circ}(t)+\tfrac{\mathrm i tx}{2}\E[P_1e^{\mathrm i t S^\circ}]\right|
 \leq\frac{t^2x^2}{4}\int_0^1(1-u)\left|\E[P_1^2e^{\mathrm i t S_{ux}}]\right|\,\mathrm du
 \lesssim\frac{t^2x^2\sigma^{-3}}{(1+t)^8}.
\]
Since $S^\circ=A_1+J_1(X_1)$ and $\E[q(X_1)\mid\mathscr F_{-1}]=1$, exchangeability gives
\[
 \E[P_1e^{\mathrm i t S^\circ}]
 =2\E[(q(X_1)-1)e^{\mathrm i t S^\circ}]
 =2\E[(q(X_1)-1)e^{\mathrm i t A_1}(e^{\mathrm i tJ_1(X_1)}-1)].
\]
Expand in $J_1(X_1)$, conditioning the linear term on $\mathscr F_{-1}$.
Each summand of either weight uses at most two blocks besides the first. Thus \eqref{eq:supp-oracle-weighted-decay} with phases $A_1$ and $A_1+uJ_1(X_1)$ gives
\[
 (1+t)^8|\E[P_1e^{\mathrm i tS^\circ}]|
 \lesssim t\big\|\E[(q(X_1)-1)J_1(X_1)\mid\mathscr F_{-1}]\big\|_{L^2}
 +t^2\E[|q(X_1)-1|J_1(X_1)^2].
\]
The preceding Cauchy--Schwarz bound with $f=q(X)-1$ and \eqref{eq:supp-oracle-ridge-moments} yield
\[
 \begin{aligned}
 \E[(q(X_1)-1)J_1(X_1)\mid\mathscr F_{-1}]
 &=\sqrt{2/N}\sum_{j>1}\langle\E[(q(X)-1)X],X_j\rangle,\\
 \big\|\E[(q(X_1)-1)J_1(X_1)\mid\mathscr F_{-1}]\big\|_{L^2}^2
 &=\tfrac2n q\big(\E[(q(X)-1)X]\big)
 \leq\tfrac{\kappa^2}2\E P_1^2\lesssim\sigma^{-5},\\
 \E[|q(X_1)-1|J_1(X_1)^2]&=\tfrac2n\E[|q(X)-1|q(X)]
 \leq\tfrac2n\E[q(X)^2]\lesssim\sigma^{-3}.
 \end{aligned}
\]
Thus, for $0\leq t\leq L$ and $|x|\leq\sqrt\sigma$,
\[
 |\E[P_1e^{\mathrm i t S^\circ}]|\lesssim
 \frac{t\sigma^{-5/2}+t^2\sigma^{-3}}{(1+t)^8},\qquad
 |\varphi_{S_x}(t)-\varphi_{S^\circ}(t)|\lesssim\frac{t^2\sigma^{-2}}{(1+t)^7}.
\]
By \eqref{eq:supp-sharp-smoothing} and \eqref{eq:supp-oracle-conditional-decay} with $S^\circ$ as reference,
\begin{equation}
 d_{\mathrm K}(S_x,S^\circ)
 \lesssim\sigma^{-2}\left(1+\int_0^\infty\frac{t}{(1+t)^7}\,\mathrm dt\right)\lesssim\sigma^{-2}.
 \label{eq:supp-oracle-linear-shift}
\end{equation}

For the second term, $1+P_1/2=n^{-1}\sum_i q(X_i)\geq0$.
On $\{R\geq1/2\}$, if $\{T^\circ\leq x\}$ and $\{S_x\leq x\}$ differ, then
\[
 |S_x-x|\leq|S_x-x-(1+P_1/2)(T^\circ-x)|
 =\frac{|S^\circ(D_2-P_1^2/4)|}{\sqrt R(\sqrt R+1+P_1/2)}
 \leq2|S^\circ(D_2-P_1^2/4)|.
\]
Each summand of $S^\circ(D_2-P_1^2/4)$ uses at most four blocks. Since $\|S^\circ\|_{L^2}=1$,
\[
 \E|S^\circ(D_2-P_1^2/4)|\leq\|D_2\|_{L^2}+\tfrac14\|P_1\|_{L^4}^2\lesssim\sigma^{-2}.
\]
Given any five blocks, $S_x$ satisfies \eqref{eq:supp-oracle-conditional-decay}. Hence \eqref{eq:supp-oracle-small-scale} and \eqref{eq:supp-pair-random-width} with $p=r=1$, $a=2$ and $\delta=\sigma^{-2}$ give
\begin{equation}
 |\PP(T^\circ\leq x)-\PP(S_x\leq x)|
 \lesssim\sigma^{-2}+\E|S^\circ(D_2-P_1^2/4)|
 \lesssim\sigma^{-2}.
 \label{eq:supp-oracle-threshold-error}
\end{equation}

For $|x|>\sqrt\sigma$, the events $\{T^\circ\leq x\}$ and $\{S^\circ\leq x\}$ agree if $R\geq1/2$ and $|S^\circ|<\sqrt{\sigma/2}$.
Using $\E_G Q^4=3+12S_4$ with \eqref{eq:supp-oracle-small-scale} and \eqref{eq:supp-oracle-numerator-bound} gives
\[
 |\PP(T^\circ\leq x)-\PP(S^\circ\leq x)|
 \leq\PP(R<1/2)+2d_{\mathrm K}(S^\circ,Q)+4\sigma^{-2}\E_G Q^4
 \lesssim\sigma^{-2}.
\]
Combining this bound with \eqref{eq:supp-oracle-numerator-bound}--\eqref{eq:supp-oracle-threshold-error} gives
\begin{equation}
 d_{\mathrm K}(T^\circ,S^\circ)\lesssim\sigma^{-2},\qquad
 d_{\mathrm K}(T^\circ,Q)\leq d_{\mathrm K}(S^\circ,Q)+d_{\mathrm K}(T^\circ,S^\circ)\lesssim\sigma^{-2}.
 \label{eq:supp-oracle-sampling-bound}
\end{equation}

\emph{Proof of \eqref{eq:supp-oracle-conditional-decay}.}
Conditioning fixes the $g_j$ and preserves the joint law of the block.
For $0<t\leq L$, put $\theta\coloneqq t\sqrt{2/N}$ and choose an integer $1\leq k\leq m/2$ such that
\[
 nk\theta^2\asymp\min(t^2,\sigma^3),
 \qquad\text{for example,}\quad
 k\coloneqq\lfloor(m/2)\min(1,\sigma^3/t^2)\rfloor.
\]
Then $nk\theta^2/\sigma^3\lesssim1$ and $k\gtrsim n/\sigma\to\infty$ by $t\leq c_0\sigma^2$ and \eqref{eq:supp-oracle-ridge-moments}.
Let $Z_j\coloneqq X_j-X'_j$ with independent copies $X'_j$, $T_j\coloneqq\sum_{\ell=1}^jZ_\ell$ and $T_0\coloneqq0$.
For an independent copy $Y$ of $Z_1$, put
\[
 b(y)\coloneqq\E_Y\cos(\theta\langle y,Y\rangle)=|\E_X e^{\mathrm i\theta\langle y,X\rangle}|^2,\qquad
 F_k\coloneqq1-b(T_k),\qquad \mu\coloneqq\E F_k.
\]
Apply Cauchy--Schwarz over the last $m-k$ observations and duplicate the first $k$.
The phases depending only on the last $m-k$ observations cancel. Integrating out these observations gives
\[
 |\varphi_{\widetilde U}(t)|^2
 \leq\E\big|\E_X e^{\mathrm i\theta\langle X,T_k\rangle}\big|^{m-k}
 =\E(1-F_k)^{(m-k)/2}
 \leq\PP(F_k<\mu/2)+e^{-(m-k)\mu/4}.
\]
Since $|\theta\langle Y,Z_1\rangle|\lesssim c_0$ and $\E_{Z_1}\langle Y,Z_1\rangle^2=2q(Y)$,
\[
 1-b(Y)\asymp\theta^2q(Y),\qquad k(1-b(Y))\lesssim k\theta^2 n/\sigma^3\lesssim1.
\]
Hence $1-b(Y)^k\asymp k(1-b(Y))$. By independence, symmetry and $\E q(Y)=2$,
\[
 \E b(T_k)=\E_Y\prod_{j=1}^k\E_{Z_j}e^{\mathrm i\theta\langle Y,Z_j\rangle}=\E b(Y)^k,\qquad
 n\mu=n\E[1-b(Y)^k]\asymp nk\theta^2\asymp\min(t^2,\sigma^3).
\]

Let $\E_j[\cdot]\coloneqq\E[\cdot\mid Z_1,\ldots,Z_j]$. For the martingale
\[
 F_j\coloneqq\E_j F_k=\E_Y[1-b(Y)^{k-j}\cos(\theta\langle Y,T_j\rangle)],\qquad F_0=\mu,
\]
set $\tau\coloneqq\inf\{0\leq j\leq k:|F_j-\mu|\geq\mu/2\}$.
To apply Freedman's inequality \citep[Theorem~1.1]{Tropp2011} to $\pm(F_{j\wedge\tau}/\mu-1)$,
we bound the jumps and predictable quadratic variation via
\begin{equation}
 \frac{|F_j-F_{j-1}|}{\mu}\lesssim\sigma^{-1},\qquad
 \frac{\E_{j-1}[(F_j-F_{j-1})^2]}{\mu^2}\lesssim\frac1{k\sigma^2}
 \qquad(1\leq j\leq k,\ \tau\geq j).
 \label{eq:supp-oracle-freedman-bounds}
\end{equation}
Under \eqref{eq:supp-oracle-freedman-bounds}, the conditional variances of $\pm\mathds 1_{\{\tau\geq j\}}(F_j-F_{j-1})/\mu$ sum to $O(\sigma^{-2})$ since $\mathds 1_{\{\tau\geq j\}}$ is predictable.
Freedman's inequality at level $1/2$ and $m-k\geq n/14$ give
\[
 \begin{aligned}
 \PP(F_k<\mu/2)&\leq\PP(\tau\leq k)\leq2\exp\{-c/(\sigma^{-2}+\sigma^{-1})\}\lesssim e^{-c\sigma},\\
 |\varphi_{\widetilde U}(t)|^2&\lesssim e^{-c\sigma}+e^{-c\min(t^2,\sigma^3)}
 \lesssim(1+t)^{-16}\qquad(0\leq t\leq L).
 \end{aligned}
\]
Applying \eqref{eq:supp-sharp-smoothing} with cutoff $(2w+L^{-1})^{-1}$ gives
\[
 \sup_z\PP(|\widetilde U-z|\leq w)
 \leq\omega_{\widetilde U}(2w+L^{-1})
 \lesssim(2w+L^{-1})\int_0^L(1+t)^{-8}\,\mathrm dt
 \lesssim w+\sigma^{-2}.
\]

It remains to prove \eqref{eq:supp-oracle-freedman-bounds} for $0<t\leq L$.
On $\{\tau\geq j\}$, let $f\coloneqq b(Y)^{k-j}\sin(\theta\langle Y,T_{j-1}\rangle)$ and $v\coloneqq\E_Y[fY]$.
Applying
\[
 |\cos(u+h)-\cos u+h\sin u|\leq h^2/2
\]
with $u\coloneqq\theta\langle Y,T_{j-1}\rangle$ and $h\coloneqq\theta\langle Y,Z_j\rangle$ gives
\[
 \begin{aligned}
 |F_j-F_{j-1}-\theta\langle v,Z_j\rangle|
 &\leq\E_Y[1-b(Y)]+\frac{\theta^2}{2}\E_Y\langle Y,Z_j\rangle^2\\
 &\leq\theta^2(2+q(Z_j)).
 \end{aligned}
\]
As $\sin^2 u\leq2(1-a\cos u)$ for $a\coloneqq b(Y)^{k-j+1}$, $\E_Y f^2\leq2F_{j-1}\leq3\mu$. By Cauchy--Schwarz,
\[
 |\langle v,z\rangle|^2\leq2q(z)\E_Y f^2\lesssim q(z)\mu,\qquad
 \E_{j-1}\langle v,Z_j\rangle^2=2q(v)\leq4\kappa^2\E_Y f^2\lesssim\kappa^2\mu.
\]
Since $1\lesssim\E[q(Z_j)^2]\lesssim\|q(Z_j)\|_\infty\lesssim n/\sigma^3\lesssim k/\sigma^2$, $\kappa\lesssim\sigma^{-1}$ and $\mu\asymp k\theta^2$,
\[
 \begin{aligned}
 |F_j-F_{j-1}|
 &\leq\theta|\langle v,Z_j\rangle|+\theta^2(2+q(Z_j))\\
 &\lesssim\theta\sqrt{k\mu}/\sigma+\theta^2 k/\sigma^2\lesssim\mu/\sigma,\\[2mm]
 \E_{j-1}[(F_j-F_{j-1})^2]
 &\lesssim\theta^2 q(v)+\theta^4\E[(2+q(Z_j))^2]\\
 &\lesssim\theta^2\kappa^2\mu+\theta^4 k/\sigma^2\lesssim\mu^2/(k\sigma^2).
 \end{aligned}
\]

\emph{Part~\textup{\ref*{item:supp-oracle-ridge-accuracy}}.}
Under CI, $\eta=0$ and $\mathsf M=\Gamma_{\PCI}(\Gamma_{\PCI}+\gamma_n^\star I)^{-1}\preceq I$.
Since $\beta\geq1$, \Cref{lem:supp-source-spectral-effective-dimension} and \eqref{eq:main-minimax-rates} give
\[
 \sigma\asymp n\rho_n^\star\leq n\gamma_n^\star,\qquad
 \tr(\mathsf M^3)\asymp\tr(\mathsf M^2)=\sigma^2,\qquad
 S_3=\tr(\mathsf M^3)/\sigma^3\asymp\sigma^{-1}.
\]
Bounded kernels imply $\|W\|^2\lesssim1/\gamma_n^\star\lesssim n/\sigma$.
Write $G(x)=\Phi(x)+(\sqrt2/3)S_3(1-x^2)\phi(x)$. By \Cref{cor:supp-gaussian-quadratic-expansion}\textup{\ref{item:supp-gaussian-quadratic-cdf}},
\eqref{eq:supp-oracle-sampling-bound} and $S_4\leq\kappa^2\lesssim\sigma^{-2}$,
\begin{equation}
 \sup_x|\PP(T^\circ\leq x)-G(x)|
 \leq d_{\mathrm K}(T^\circ,Q)+\|F_Q-G\|_\infty\lesssim\sigma^{-2}.
 \label{eq:supp-oracle-cdf-expansion}
\end{equation}
Since $\|G-\Phi\|_\infty=S_3/(3\sqrt\pi)$, this gives the normal approximation in part~\textup{\ref*{item:supp-oracle-ridge-accuracy}}.
By \eqrefs{eq:supp-oracle-multiplier-bound,eq:supp-oracle-sampling-bound},
\[
 \|d_{\mathrm K}^\ast(T^{\circ\ast},T^\circ)\|_{L^2(P)}
 \leq\|d_{\mathrm K}^\ast(T^{\circ\ast},Q)\|_{L^2(P)}+d_{\mathrm K}(T^\circ,Q)
 \lesssim\sigma^{-2}.
\]
Consequently,
\[
 \frac{\|d_{\mathrm K}^\ast(T^{\circ\ast},T^\circ)\|_{L^2(P)}}{d_{\mathrm K}(T^\circ,Z)}
 =O\big((n\rho_n^\star)^{-1}\big).
\]
\end{proof}

\begin{corollary}
\label{cor:supp-oracle-size-distortion}
Under the assumptions of \Cref{prop:oracle-ridge-accuracy}\textup{\ref{item:supp-oracle-ridge-accuracy}}, let $c_p^\circ$ be the exact conditional $p$-quantile of $T^{\circ\ast}$ given $\mathscr F_n$.
Uniformly over $P\in\cP_{0,n}$ and $\alpha\in(0,1)$,
\[
 \PP_P(T^\circ>z_{1-\alpha})-\alpha
 =\tfrac{\sqrt2}{3}S_3(z_{1-\alpha}^2-1)\phi(z_{1-\alpha})+O\big((n\rho_n^\star)^{-2}\big).
\]
Moreover, uniformly over $P\in\cP_{0,n}$,
\[
 \begin{aligned}
 \sup_{\alpha\in(0,1)}\big|\PP_P(T^\circ>z_{1-\alpha})-\alpha\big|
 &\asymp(n\rho_n^\star)^{-1},\\
 \sup_{\alpha\in(0,1)}\big|\PP_P(T^\circ>c^\circ_{1-\alpha})-\alpha\big|
 &\lesssim(n\rho_n^\star)^{-2}.
 \end{aligned}
\]
\end{corollary}

\begin{proof}
The expansion follows from \eqref{eq:supp-oracle-cdf-expansion} at $x=z_{1-\alpha}$. By \Cref{prop:oracle-ridge-accuracy}\textup{\ref{item:supp-oracle-ridge-accuracy}},
\[
 \sup_{\alpha\in(0,1)}\big|\PP_P(T^\circ>z_{1-\alpha})-\alpha\big|
 =d_{\mathrm K}(T^\circ,Z)=\frac{S_3}{3\sqrt\pi}+O(\sigma^{-2})\asymp\sigma^{-1}.
\]
By continuity of $F_Q$ (\Cref{lem:supp-gaussian-quadratic-anticoncentration}), the quantile argument in the proof of \eqref{eq:supp-monte-carlo-rejection-transfer} gives, for $\varepsilon>0$,
\[
 \sup_{\alpha\in(0,1)}\big|\PP_P(T^\circ>c^\circ_{1-\alpha})-\alpha\big|
 \leq d_{\mathrm K}(T^\circ,Q)+\varepsilon+\PP_P\big(d_{\mathrm K}^\ast(T^{\circ\ast},Q)>\varepsilon\big).
\]
With $\varepsilon=C\sigma^{-2}$, \eqref{eq:supp-oracle-sampling-bound} and $\sigma\asymp n\rho_n^\star$ reduce the claim to proving that, for some $C>0$,
\begin{equation}
 \PP_P\big(d_{\mathrm K}^\ast(T^{\circ\ast},Q)>C\sigma^{-2}\big)\lesssim\sigma^{-2}.
 \label{eq:supp-oracle-uniform-cdf-event}
\end{equation}
On $\{R\geq1/2\}$, $\tr(B^2)\geq1/4$. By \eqref{eq:supp-oracle-multiplier-split} and the bound following it,
\[
 d_{\mathrm K}^\ast(T^{\circ\ast},Q)
 \lesssim |\tr(B^3)-S_3|+\sigma^{-1}|\tr(B^2)-1|+\tr(B^4)+\sigma^{-2}.
\]
It therefore suffices to verify that, outside a set of probability $O(\sigma^{-2})$,
\begin{equation}
 |\tr(B^2)-1|\lesssim\sigma^{-1},\qquad
 |\tr(B^3)-S_3|\lesssim\sigma^{-2},\qquad
 \tr(B^4)\lesssim\sigma^{-2}.
 \label{eq:supp-oracle-trace-bounds}
\end{equation}
We separate the first projections in the two trace expansions. For distinct $i,j,k$,
\[
 \begin{gathered}
 g_i\coloneqq\E[Y_{ijk}\mid X_i]-S_3=\langle X_i,\mathsf A^2X_i\rangle-S_3,\qquad
 \bar g\coloneqq n^{-1}\sum_i g_i,\\
 D_3\coloneqq n^{-3}\sum_{i,j,k\ \mathrm{distinct}}(Y_{ijk}-S_3-g_i-g_j-g_k),\\
 \tr(B^2)=(1-1/n)(1+P_1+D_2),\qquad
 \tr(B^3)=(1-1/n)(1-2/n)(S_3+3\bar g)+D_3.
 \end{gathered}
\]
Two residuals in $D_3$ sharing $r$ indices have covariance $v_r-rv_1$, zero for $r\leq1$.
Since $\E g_i^2=v_1$ and $\|g_i\|_\infty\leq\kappa\|q(X)\|_\infty\lesssim n\sigma^{-4}$, the bounds preceding \eqref{eq:supp-oracle-third-power} give
\[
 \E\bar g^4\lesssim\frac{\|g_1\|_\infty^2v_1}{n^3}+\frac{v_1^2}{n^2}\lesssim\sigma^{-10},\qquad
 \E D_3^2\lesssim\frac{v_2}{n^2}+\frac{v_3}{n^3}\lesssim\sigma^{-6}.
\]
By Markov's inequality and the bounds preceding \eqref{eq:supp-oracle-small-scale},
\[
 \begin{aligned}
 \PP_P(|P_1|+|D_2|>\sigma^{-1})
 &\lesssim\sigma^4\E P_1^4+\sigma^2\E D_2^2\lesssim\sigma^{-2},\\
 \PP_P(|\bar g|+|D_3|>\sigma^{-2})
 &\lesssim\sigma^8\E\bar g^4+\sigma^4\E D_3^2\lesssim\sigma^{-2}.
 \end{aligned}
\]
As $n^{-1}\lesssim\sigma^{-3}$ by \eqref{eq:supp-oracle-ridge-moments}, the first two bounds follow and imply $R\geq1/2$ for large $n$.

For the last bound, $K\coloneqq(H_{ij}/n)_{i,j}$ and $\wh{\mathsf A}\coloneqq n^{-1}\sum_i X_i^{\otimes2}$ share their nonzero eigenvalues.
Since $\sum_i K_{ii}^4\leq\sum_i(K^2)_{ii}^2\leq\tr(K^4)$, the Schatten norm triangle inequality gives
\[
 \tr(B^4)^{1/4}\leq2\tr(K^4)^{1/4}=2\tr(\wh{\mathsf A}^4)^{1/4}
 \leq2\big(S_4^{1/4}+\HSnorm{\wh{\mathsf A}-\mathsf A}\big).
\]
By \eqref{eq:supp-signed-ridge-dimension-comparison}, $\tr(\mathsf A)\asymp\sigma$. Thus, for sufficiently large $C$,
\[
 \Var(\tr\wh{\mathsf A})\leq n^{-1}\E\|X\|^4
 \lesssim\sigma^{-2}\tr(\mathsf A)\lesssim\sigma^{-1},\qquad
 \PP_P(\tr\wh{\mathsf A}>C\sigma)\lesssim\sigma^{-3}.
\]
On $\{\tr\wh{\mathsf A}\leq C\sigma,\ |D_2|\leq\sigma^{-1}\}$,
\[
 \HSnorm{\wh{\mathsf A}-\mathsf A}^2
 =\frac1{n^2}\sum_i\HSnorm{X_i^{\otimes2}-\mathsf A}^2+(1-1/n)D_2
 \lesssim\sigma^{-2}\tr\wh{\mathsf A}+n^{-1}+|D_2|\lesssim\sigma^{-1}.
\]
Since $S_4\lesssim\sigma^{-2}$, this proves \eqref{eq:supp-oracle-trace-bounds} and hence \eqref{eq:supp-oracle-uniform-cdf-event}.
\end{proof}

\section{Data-dependent ridge selection}
\label{sec:supp-data-adaptive-ridge}

Let $\gamma_{n,P}^{\circ}>0$ be a deterministic reference ridge and
$\wh\gamma_n>0$ a $(\mathscr D_n\vee\mathscr A_n)$-measurable ridge.
Keep $\wh\Psi_i$ and $\wh\Gamma_n$ fixed across ridges and use
$\wh\gamma_n$ in the test statistic and every multiplier draw.

All oracle quantities, estimation errors, comparison laws, standardized
separations and separation classes refer to $\gamma_n=\gamma_{n,P}^{\circ}$.
We consider deterministic classes $\mathcal C_n$ with $\sigma_{n,P}>0$
for all $n\geq2$ and $P\in\mathcal C_n$.

\begin{theorem}
\label{thm:supp-adaptive-oracle-results}
Let $B_n\to\infty$. For each of
\Cref{thm:uniform-null-calibration}, \Cref{thm:uniform-ridge-power}, and
\Cref{thm:regime-adaptive-local-power}, suppose that its assumptions hold at
$\gamma_{n,P}^{\circ}$ and that
\[
 \frac{\wh\gamma_n}{\gamma_{n,P}^{\circ}}=1+o_P(1)
\]
uniformly over the class specified in that theorem.
Then its conclusions hold with $\wh\gamma_n$ in the test statistic
and every multiplier draw.
\end{theorem}

\begin{proof}
Set $\gamma=\gamma_{n,P}^{\circ}$ and suppress $n,P$ in the notation of
\Cref{sec:supp-common-reductions}. Throughout this section, let
$\|H\|_{\mathrm{pair}}$ denote the maximum of the two quantities in
\eqref{eq:supp-score-numerator-perturbation}, with $D=\Dfun{\gamma}{P}$,
$\sigma=\sigma_{\gamma,P}$ and $\Delta=\sqrt N D/\sigma$ fixed at the reference ridge.
Write $h(t)$ and $\wh h(t)$ for the oracle and fitted pair matrices at
$\gamma(1+t)$ for $t>-1$.
With $\wh t=\wh\gamma_n/\gamma-1=o_P(1)$,
\eqref{eq:supp-generic-power-replacement} amounts to
$\|\wh h(\wh t)-h(0)\|_{\mathrm{pair}}=o_P(1)$.
Put $R=\gamma(\Gamma_{\PCI}+\gamma I)^{-1}$ and
$\mathsf A_t=(I+tR)^{-1}$. Since $0\preceq R\preceq I$,
$\opnorm{\mathsf A_t}\leq2$ for $|t|\leq1/2$.

Differentiating $h(t)=H_{\mathsf A_t}(W,W)$ gives
\[
 \mathsf A_t'=-\mathsf A_tR\mathsf A_t,\qquad
 h'(t)=-H_I(R^{1/2}\mathsf A_tW,R^{1/2}\mathsf A_tW).
\]
For $|t|\leq1/2$, $R^{1/2}\mathsf A_t$ is invertible with operator norm at most two.
Thus
\[
 \|\EP[R^{1/2}\mathsf A_t W_i]\|^2\leq4D,\qquad
 \HSnorm{R^{1/2}\mathsf A_t\mathsf M\mathsf A_t R^{1/2}}\leq4\sigma.
\]
Applying \Cref{lem:supp-full-pair-moments} to $R^{1/2}\mathsf A_t W_i$
and using Cauchy--Schwarz gives
\[
 \sup_{|t|\leq1/2}\EP\|h'(t)\|_{\mathrm{pair}}
 \lesssim\frac{D+\sqrt{\sigma D/n}+\sigma/\sqrt N}{D+\sigma/\sqrt N}+1\lesssim1.
\]
For $0<\delta\leq1/2$, Tonelli's theorem gives
\[
 \EP\sup_{|t|\leq\delta}\|h(t)-h(0)\|_{\mathrm{pair}}
 \leq\int_{-\delta}^{\delta}\EP\|h'(s)\|_{\mathrm{pair}}\,\mathrm ds
 \lesssim\delta.
\]

Under \Cref{ass:empirical-nuisance-rates},
\eqrefs{eq:supp-score-rate-conversion,eq:supp-covariance-rate-conversion}
give \eqrefs{eq:supp-aggregate-score-rates,eq:supp-aggregate-covariance-rate} at $\gamma$.
On $\{\opnorm{\mathsf E}\leq1/4\}$, whose probability tends uniformly to one,
\eqref{eq:supp-relative-ridge-positivity} gives, for all $|t|\leq1/2$,
\[
 \wh\Gamma_n+\gamma(1+t)I\succeq\gamma(3/4+t)I
 \succeq\tfrac12\gamma(1+t)I.
\]
Hence by \eqref{eq:supp-relative-covariance-factorization},
$\wh h(t)=H_{\wh{\mathsf A}_t}(W+e,W+e)$ with
$\wh{\mathsf A}_t=(I+tR+\mathsf E)^{-1}$, and
\[
 \opnorm{\wh{\mathsf A}_t}\leq4,\qquad
 \opnorm{\wh{\mathsf A}_t-\mathsf A_t}
 =\opnorm{\wh{\mathsf A}_t\mathsf E\mathsf A_t}\leq8\opnorm{\mathsf E}.
\]
By \eqref{eq:supp-aggregate-normalized-input-rates}, the bounds in
\eqrefs{eq:supp-aggregate-covariance-numerator-bound,eq:supp-aggregate-score-numerator-bound}
with $\wh{\mathsf A}_t,\mathsf A_t$ in place of $\mathsf A,\mathsf A_0$ are $o_P(1)$ uniformly over $|t|\leq1/2$. Thus
$\sup_{|t|\leq1/2}\|\wh h(t)-h(t)\|_{\mathrm{pair}}=o_P(1)$.

For $0<\delta\leq1/2$, on $\{|\wh t|\leq\delta\}$,
\[
 \|\wh h(\wh t)-h(0)\|_{\mathrm{pair}}
 \leq\sup_{|t|\leq\delta}\|\wh h(t)-h(t)\|_{\mathrm{pair}}
 +\sup_{|t|\leq\delta}\|h(t)-h(0)\|_{\mathrm{pair}}.
\]
Since $\wh t=o_P(1)$, Markov's inequality gives, for every $\varepsilon>0$,
\[
 \limsup_{n\to\infty}\sup_{P\in\mathcal C_n}
 \PP_P\left(\|\wh h(\wh t)-h(0)\|_{\mathrm{pair}}>\varepsilon\right)
 \lesssim\delta/\varepsilon.
\]
Letting $\delta\downarrow0$ proves \eqref{eq:supp-generic-power-replacement}.
For \Cref{thm:uniform-null-calibration} and \Cref{thm:regime-adaptive-local-power},
$\Delta$ is bounded and \Cref{ass:pair-fourth-moment} gives the
Lindeberg condition \eqref{eq:supp-pair-fourth-moment}
at $\gamma$. Hence
\Cref{prop:supp-common-inferential-transfer} gives
\eqrefs{eq:alternative-local-observed-approximation,eq:alternative-local-bootstrap-approximation}.
Under CI the two comparison laws coincide and have a continuous cdf, so
\Cref{lem:supp-monte-carlo-cdf-quantile-transfer} gives uniform size.
For local power, the comparison laws at $\gamma$ satisfy
\eqref{eq:supp-local-target-cdf-bracket-collapse}. Applying
\eqref{eq:supp-monte-carlo-local-rejection-transfer} to the fitted pairs at
$\wh\gamma_n$ as in the proof of \Cref{thm:regime-adaptive-local-power}
gives \eqref{eq:alternative-local-power-approximation} uniformly in $\alpha$.

For \Cref{thm:uniform-ridge-power}, \Cref{prop:supp-common-power-transfer}
applies directly to \eqref{eq:supp-generic-power-replacement}.
\end{proof}

\subsection{Scaling the ridge by a Schatten norm}
\label{sec:supp-covariance-ridge-scaling}

For $2\leq p<\infty$, write
$\|\mathsf A\|_{\cS_p}=\{\tr(|\mathsf A|^p)\}^{1/p}$ and set
$\|\mathsf A\|_{\cS_\infty}=\opnorm{\mathsf A}$.
For fixed $p\in[2,\infty]$ and deterministic $\varrho_n>0$, define
\begin{equation}
 \gamma_{n,P}^{\circ}\coloneqq\varrho_n\|\Gamma_{\PCI}\|_{\cS_p},
 \qquad
 \wh\gamma_n\coloneqq\varrho_n\|\wh\Gamma_n\|_{\cS_p}.
 \label{eq:supp-adaptive-schatten-ridges}
\end{equation}
Both norms are finite since the operators are HS.
Assume $\Gamma_{\PCI}\ne0$ and $\wh\Gamma_n\ne0$ a.s.
The choices $p=2$ and $p=\infty$ give the HS and operator
norms, respectively. The normalized tests in \Cref{sec:main-sim-null,sec:main-sim-local}
use $p=2$ and $\varrho_n=n^{-1/4}$.

For $c>0$, replacing $(\wh\Psi_i,\wh\Gamma_n)$ by
$(c\wh\Psi_i,c^2\wh\Gamma_n)$ multiplies $\wh\gamma_n$ by $c^2$.
The fitted pairs, test statistic and conditional multiplier law are unchanged.

The reverse triangle inequality and monotonicity of the Schatten norms give
\begin{equation}
 \left|\frac{\wh\gamma_n}{\gamma_{n,P}^{\circ}}-1\right|
 \leq\frac{\|\wh\Gamma_n-\Gamma_{\PCI}\|_{\cS_p}}{\|\Gamma_{\PCI}\|_{\cS_p}}
 \leq\frac{\HSnorm{\wh\Gamma_n-\Gamma_{\PCI}}}{\|\Gamma_{\PCI}\|_{\cS_p}}.
 \label{eq:supp-adaptive-schatten-relative-bound}
\end{equation}
By \eqref{eq:supp-empirical-pooled-covariance-rate}, the relative consistency
in \Cref{thm:supp-adaptive-oracle-results} follows if
$n^{-1/2}+E_{\Gamma,n,P}=o_P(\|\Gamma_{\PCI}\|_{\cS_p})$ uniformly over
the corresponding class.

\begin{corollary}
\label{cor:supp-adaptive-source-spectral-rate}
Under the assumptions of
\Cref{thm:intrinsic-detection-phase-transition}\textup{\ref{item:minimax-achievability}}, replacing
$\gamma_n^\star$ by
\[
 \wh\gamma_n=\gamma_n^\star\|\wh\Gamma_n\|_{\cS_p}>0\quad\text{a.s.},
 \qquad p\in[2,\infty]\ \text{fixed},
\]
preserves the minimax separation rate. In particular,
\eqrefs{eq:main-source-spectral-level,eq:main-source-spectral-boundary-power,eq:main-source-spectral-power,eq:main-source-spectral-consistency}
remain valid.
\end{corollary}

\begin{proof}
Take $\varrho_n=\gamma_n^\star$ in \eqref{eq:supp-adaptive-schatten-ridges}
and use the notation of the proof of \Cref{thm:supp-adaptive-oracle-results}.
Uniformly over $P\in\cP_n$, in either spectral regime,
\begin{equation}
 1\lesssim\opnorm{\Gamma_{\PCI}}\leq\|\Gamma_{\PCI}\|_{\cS_p}
 \leq\tr(\Gamma_{\PCI})\leq M_\Psi^2,\qquad \gamma_{n,P}^{\circ}\asymp\gamma_n^\star.
 \label{eq:supp-adaptive-source-spectral-scale-orders}
\end{equation}
Combining \eqref{eq:main-minimax-rates} with
\eqrefs{eq:supp-signed-ridge-dimension-comparison,eq:supp-signed-ridge-effective-balance} gives
\begin{equation}
 \sqrt{\tr(\mathsf M)}\asymp\sigma\asymp n\rho_n^\star\to\infty.
 \label{eq:supp-adaptive-source-spectral-oracle-orders}
\end{equation}
Hence \eqrefs{eq:supp-adaptive-schatten-relative-bound,eq:supp-empirical-pooled-covariance-rate} give
\begin{equation}
 \sigma|\wh t|\lesssim n\rho_n^\star\HSnorm{\wh\Gamma_n-\Gamma_{\PCI}}=o_P(1).
 \label{eq:supp-adaptive-source-weighted-ridge-error}
\end{equation}
Indeed, $\sqrt n\,\rho_n^\star\to0$, and $n\rho_n^\star E_{\Gamma,n,P}$
is $o_P(\gamma_n^\star)$ by \eqref{eq:main-intrinsic-nuisance-rates}
or $O_P(\rho_n^\star)$ by \eqref{eq:supp-full-sample-nuisance-rates}.

At $\gamma$, the proof of
\Cref{thm:intrinsic-detection-phase-transition}\textup{\ref{item:minimax-achievability}}
verifies \eqref{eq:supp-signed-ridge-relative-nuisance-rates} for both
estimator constructions. Thus \cref{prop:supp-source-spectral-raw-replacement} gives
\eqrefs{eq:supp-aggregate-numerator-replacement,eq:supp-aggregate-pairwise-replacement},
equivalently $\|\wh h(0)-h(0)\|_{\mathrm{pair}}=o_P(1)$.
By \eqref{eq:supp-signed-ridge-score-replacement-rates},
\[
 \frac{\|S_{W+e}\|}{\sqrt{1+\Delta}}+r_{W+e}=O_P(\sigma).
\]
By \eqrefs{eq:supp-minimax-inverse-event,eq:supp-adaptive-source-weighted-ridge-error},
$\{\opnorm{\mathsf E}\leq1/4,\ |\wh t|\leq1/2\}$ has probability tending uniformly to one.
On this event, the representation in the proof of \Cref{thm:supp-adaptive-oracle-results}
and $\opnorm{\wh{\mathsf A}_0}\leq2$ give
\[
 \wh{\mathsf A}_{\wh t}-\wh{\mathsf A}_0
 =-\wh t\,\wh{\mathsf A}_{\wh t}R\wh{\mathsf A}_0,
 \qquad
 \opnorm{\wh{\mathsf A}_{\wh t}-\wh{\mathsf A}_0}\leq8|\wh t|.
\]
By \eqrefs{eq:supp-score-pair-square-perturbation,eq:supp-adaptive-source-weighted-ridge-error},
\[
 \|\wh h(\wh t)-\wh h(0)\|_{\mathrm{pair}}
 \lesssim\frac{|\wh t|}{\sigma}
 \left(\frac{\|S_{W+e}\|^2}{1+\Delta}+r_{W+e}^2\right)
 =O_P(1)\,\sigma|\wh t|=o_P(1).
\]
The triangle inequality gives \eqref{eq:supp-generic-power-replacement}
with fitted pairs at $\wh\gamma_n$ and oracle pairs at $\gamma$.
For each fixed $\alpha$, the uniform power approximation in the proof of
\Cref{thm:intrinsic-detection-phase-transition}\textup{\ref{item:minimax-achievability}}
therefore applies at $\gamma$. For $c>0$, put $u=c/C_f$. On $\cP_n^f(c\rho_n^\star)$,
\eqref{eq:supp-intrinsic-source-standardized-signal-bound} gives
\begin{equation}
 D\geq\frac{u\rho_n^\star}{1+M_\Psi^2 u^{-1/\beta}},
 \qquad \Delta\gtrsim\frac{u}{1+M_\Psi^2 u^{-1/\beta}}.
 \label{eq:supp-adaptive-source-signal-retention}
\end{equation}
Thus the same argument gives all four conclusions.
\end{proof}

\section{Sufficient nuisance-rate conditions}
\label{sec:supp-polynomial-rates}

\begin{condition}
\label{cond:supp-polynomial-spectrum}
There exist constants $b_\Gamma>1$ and $0<C_\Gamma<\infty$,
independent of $n,P$, such that
\begin{equation*}
 \lambda_{j,P}\leq C_\Gamma j^{-b_\Gamma}
 \qquad
 (j\geq1,\ P\in\cP_{0,n}).
\end{equation*}
\end{condition}

This upper bound allows finite-rank, exponentially decaying and irregular
spectra, with zeros appended in finite rank. By the standing assumption
$\sigma_{n,P}>0$ for all sufficiently large $n$ and $P\in\cP_{0,n}$,
\begin{equation}
 0<\frac{\sigma_{n,P}^2}{m_{1,n,P}}
 =\frac{\sum_{j\geq1}\{\lambda_{j,P}/(\lambda_{j,P}+\gamma_n)\}^2}{\sum_{j\geq1}\lambda_{j,P}/(\lambda_{j,P}+\gamma_n)}
 \leq1.
 \label{eq:supp-spectral-balance-weighted-average}
\end{equation}

\begin{condition}
\label{cond:supp-spectral-balance}
For some constant $c_\vartheta\in(0,1]$ and all sufficiently large $n$,
\begin{equation}
 \inf_{P\in\cP_{0,n}}
 \frac{\sigma_{n,P}^2}{m_{1,n,P}}
 \geq c_\vartheta.
 \label{eq:effective-dimension-balance-lower-bound}
\end{equation}
\end{condition}

\begin{proposition}
\label{prop:supp-polynomial-spectral-amplification}
Under \Cref{cond:supp-polynomial-spectrum}, the following bounds hold
uniformly over $P\in\cP_{0,n}$ for all sufficiently large $n$.
\begin{equation}
 \sigma_{n,P}^2\leq m_{1,n,P}\leq C\gamma_n^{-1/b_\Gamma}.
 \label{eq:polynomial-upper-effective-dimensions}
\end{equation}
If \Cref{cond:supp-spectral-balance} also holds, then
\begin{equation}
 c_\vartheta\gamma_n\leq\tau_{\mu,n,P}\leq\gamma_n,
 \qquad
 \frac{m_{1,n,P}}{\sigma_{n,P}}
 =\gamma_n\tau_{\Gamma,n,P}^{-1}
 \leq C\gamma_n^{-1/(2b_\Gamma)}.
 \label{eq:supp-balanced-spectral-scales}
\end{equation}
\end{proposition}

\begin{proof}
By \eqref{eq:supp-spectral-balance-weighted-average} and
\Cref{cond:supp-polynomial-spectrum}, for every $\gamma_n>0$,
\begin{equation}
 \sigma_{n,P}^2\leq m_{1,n,P}
 \leq\sum_{j\geq1}\frac{1}{1+(\gamma_n/C_\Gamma)j^{b_\Gamma}}
 \leq\int_0^\infty\frac{\mathrm dx}{1+(\gamma_n/C_\Gamma)x^{b_\Gamma}}
 \lesssim\gamma_n^{-1/b_\Gamma},
 \label{eq:supp-polynomial-filter-tail-bound}
\end{equation}
by integral comparison since $b_\Gamma>1$.
Under \Cref{cond:supp-spectral-balance},
$m_{1,n,P}/\sigma_{n,P}\leq\sqrt{m_{1,n,P}/c_\vartheta}$, giving
\eqref{eq:supp-balanced-spectral-scales} by \eqref{eq:replacement-tolerances}.
\end{proof}

Under \Cref{cond:supp-polynomial-spectrum,cond:supp-spectral-balance},
\Cref{ass:pair-fourth-moment,ass:empirical-nuisance-rates} hold if,
uniformly over $P\in\cP_{0,n}$,
\begin{align}
 R_{\mu,X,n,P}R_{\mu,Y,n,P}
 &=o_P(\sqrt{\gamma_n/n}),
 \label{eq:polynomial-full-pair-nuisance-rates}\\
 \max_{J\in\{X,Y\}}R_{\mu,J,n,P}
 &=o_P(\sqrt{\gamma_n}),
 \label{eq:supp-balanced-squared-mean-rates}\\
 n\gamma_n^{2+1/b_\Gamma}&\to\infty,
 \label{eq:polynomial-covariance-sampling-rate}\\
 E_{\Gamma,n,P}&=o_P(\gamma_n^{1+1/(2b_\Gamma)}).
 \label{eq:supp-balanced-covariance-rates}
\end{align}
Indeed, for $d=\gamma_n^{-1/b_\Gamma}$ these pairs of conditions read
$E_{\mu,n,P}=o_P(\gamma_n)$ and $n^{-1/2}+E_{\Gamma,n,P}=o_P(\gamma_n/\sqrt d)$.
By \eqref{eq:supp-balanced-spectral-scales} these suffice, since
\eqref{eq:polynomial-covariance-sampling-rate} implies $n\gamma_n\to\infty$
in \eqref{eq:supp-fourth-moment-envelope-sufficient}.

For $0<\gamma_n\leq1$, \Cref{lem:supp-source-spectral-effective-dimension}
verifies both spectral conditions under \textup{(Poly)} in
\eqref{eq:main-source-spectral-reference-classes} with $b_\Gamma=b$.
Under \textup{(Exp)}, the same lemma gives
$m_{1,n,P}\asymp\sigma_{n,P}^2\asymp d=\log(e/\gamma_n)$.
Thus \eqref{eq:replacement-tolerances} gives the same sufficient conditions
with this $d$, replacing the last two rates by $n\gamma_n^2/d\to\infty$
and $E_{\Gamma,n,P}=o_P(\gamma_n/\sqrt d)$.

\subsection{Generic learner conditions at the minimax ridges}
\label{sec:supp-generic-minimax-compatibility}

\begin{condition}
\label{cond:fixed-marginal-nuisance-learning}
The fold partition is a Borel function of the external randomization
generating $\mathscr A_n$. For each fold $k$ and $J\in\{X,Y\}$, the CME and
conditional covariance estimates at $z$ are jointly measurable functions
only of $((J_i,Z_i))_{i\notin I_k}$, $z$ and this randomization.
The same functions are used under every $P$.
\end{condition}

\begin{proposition}
\label{prop:supp-fixed-marginal-generic-learner}
Under \Cref{cond:fixed-marginal-nuisance-learning}, for each $J\in\{X,Y\}$,
the distribution of
\begin{equation}
 \left(R_{\mu,J,n,P},R_{C,J,n,P},
 \max_{1\leq i\leq n}\HSnorm{\wh{\mathsf C}_{J,i}}\right)
 \label{eq:supp-fixed-marginal-error-law}
\end{equation}
depends on $P$ only through $P_{JZ}$.
For positive deterministic sequences $r_{\mu,J,n}$ and $r_{C,J,n}$,
any uniform prediction rates
\[
 R_{\mu,J,n,P}=O_P(r_{\mu,J,n}),\qquad
 R_{C,J,n,P}=O_P(r_{C,J,n}),\qquad J\in\{X,Y\},
\]
on $\cP_{0,n}$ therefore extend to all $P$ with $\PCI\in\cP_{0,n}$.

If, in addition,
\begin{equation}
 \max_{J\in\{X,Y\}}\max_{1\leq i\leq n}
 \HSnorm{\wh{\mathsf C}_{J,i}}=O_P(1)
 \label{eq:supp-covariance-output-bound}
\end{equation}
uniformly on $\cP_{0,n}$, then, uniformly over $P$ with $\PCI\in\cP_{0,n}$,
\begin{equation}
\begin{aligned}
 E_{\mu,n,P}
 &=O_P\left(r_{\mu,X,n}^2+r_{\mu,Y,n}^2
 +nr_{\mu,X,n}^2r_{\mu,Y,n}^2\right),\\
 E_{\Gamma,n,P}
 &=O_P\left(\frac{\sum_J(r_{C,J,n}+r_{\mu,J,n})}{\sqrt n}
 +r_{C,X,n}r_{C,Y,n}+\sum_Jr_{\mu,J,n}^2\right).
\end{aligned}
 \label{eq:supp-fixed-marginal-aggregate-rates}
\end{equation}
\end{proposition}

\begin{proof}
With common Borel versions of the conditional moments for each $P_{JZ}$,
\eqref{eq:supp-fixed-marginal-error-law} depends measurably only on
$((J_i,Z_i))_{i=1}^n$ and the external randomization. These have the same
law under $P$ and $\PCI$ for each $J$, so a union bound transfers all rates,
including \eqref{eq:supp-covariance-output-bound}.
Equation~\eqref{eq:main-weighted-mean-covariance-bias} and the subsequent definition
of $V_{\mu C,n,P}^2$ give $B_{\mu C,n,P}+V_{\mu C,n,P}^2=O_P(\sum_Jr_{\mu,J,n}^2)$,
which yields \eqref{eq:supp-fixed-marginal-aggregate-rates} by substitution.
\end{proof}

Under \textup{(Poly)}, write $a_\star=2b/(2b\beta+1)$ and
$t_\star=(2b+1)/(2b\beta+1)$. By \eqref{eq:main-minimax-rates},
$\gamma_n^\star=n^{-a_\star}$ and
$\gamma_n^\star/(n\rho_n^\star)=n^{-t_\star}$.

\begin{corollary}
\label{cor:supp-generic-minimax-nuisance}
In the setting of \Cref{sec:intrinsic-source-separation}, assume
\textup{(Poly)} with $b>1$ and $\beta>1$.
Suppose \Cref{cond:fixed-marginal-nuisance-learning}
holds. For $J\in\{X,Y\}$, assume \eqref{eq:supp-covariance-output-bound}
and the following rates hold uniformly over $Q\in\cP_{0,n}$,
\[
 R_{\mu,J,n,Q}^2=O_P(n^{-q_{\mu,J}}),\qquad
 R_{C,J,n,Q}^2=O_P(n^{-q_{C,J}}),\qquad
 0<q_{\mu,J},q_{C,J}\leq1.
\]
If
\begin{equation}
 \min_{J\in\{X,Y\}}q_{\mu,J}>t_\star,\qquad
 q_{\mu,X}+q_{\mu,Y}>1+a_\star,\qquad
 \frac{q_{C,X}+q_{C,Y}}2>t_\star,
 \label{eq:supp-generic-minimax-exponents}
\end{equation}
then \eqref{eq:main-intrinsic-nuisance-rates} holds uniformly over
$P\in\cP_n$ and \Cref{thm:intrinsic-detection-phase-transition}\textup{\ref{item:minimax-achievability}}
applies.
\end{corollary}

\begin{proof}
Since all exponents are at most one, for $J=X,Y$,
\[
 n^{-(1+q_{\mu,J})/2}\leq n^{-q_{\mu,J}}\leq n^{1-q_{\mu,X}-q_{\mu,Y}},
 \qquad n^{-(1+q_{C,J})/2}\leq n^{-(q_{C,X}+q_{C,Y})/2}.
\]
Thus in either
spectral regime \eqref{eq:supp-fixed-marginal-aggregate-rates} gives,
uniformly over $P\in\cP_n$,
\begin{equation}
 E_{\mu,n,P}=O_P\left(n^{1-q_{\mu,X}-q_{\mu,Y}}\right),
 \quad
 E_{\Gamma,n,P}=O_P\left(\sum_J n^{-q_{\mu,J}}
 +n^{-(q_{C,X}+q_{C,Y})/2}\right).
 \label{eq:supp-generic-minimax-aggregate-orders}
\end{equation}
Comparison with $n^{-a_\star}$ and $n^{-t_\star}$ gives
\eqref{eq:main-intrinsic-nuisance-rates} under
\eqref{eq:supp-generic-minimax-exponents}.
\end{proof}

For a common exponent $q\leq1$, \eqref{eq:supp-generic-minimax-exponents}
reduces to $q>\max\{(1+a_\star)/2,t_\star\}$.
At the minimax ridge with $b_\Gamma=b$,
\eqref{eq:polynomial-covariance-sampling-rate} requires $\beta>2+1/(2b)$.
\Cref{cor:supp-generic-minimax-nuisance} avoids this restriction because
\Cref{prop:supp-source-spectral-raw-replacement} analyzes the oracle
covariance fluctuation jointly with the pair statistic.

Under \textup{(Exp)} with $\beta>1$, assume
\Cref{cond:fixed-marginal-nuisance-learning}, \eqref{eq:supp-covariance-output-bound}
and the same prediction rates with common exponent $q$ uniformly on $\cP_{0,n}$.
At $q=(1+\beta^{-1})/2$,
\eqrefs{eq:main-minimax-rates,eq:supp-generic-minimax-aggregate-orders}
give, uniformly over $P\in\cP_n$,
\begin{equation}
 \frac{E_{\mu,n,P}}{\gamma_n^\star}
 =O_P\bigl((\log n)^{-1/(2\beta)}\bigr),\qquad
 \frac{\sqrt{\log n}\,E_{\Gamma,n,P}}{\gamma_n^\star}
 =O_P\bigl((\log n/n)^{(\beta-1)/(2\beta)}\bigr).
 \label{eq:supp-exponential-nuisance-rates}
\end{equation}
Both bounds vanish, so \eqref{eq:main-intrinsic-nuisance-rates} holds for
\begin{equation}
 \frac{1+\beta^{-1}}2\leq q\leq1.
 \label{eq:supp-exponential-learner-exponent}
\end{equation}

At $\beta=1$, $\gamma_n^\star=\rho_n^\star$ in both regimes, so
\eqref{eq:main-intrinsic-nuisance-rates} requires $E_{\Gamma,n,P}=o_P(n^{-1})$.
Even at $q=1$, \eqref{eq:supp-generic-minimax-aggregate-orders} gives only
$O_P(n^{-1})$. For full-sample independence testing, the proof of
\cref{thm:intrinsic-detection-phase-transition}\textup{\ref{item:minimax-achievability}}
verifies \eqref{eq:supp-signed-ridge-relative-nuisance-rates} using
\eqrefs{eq:supp-direct-empirical-score-bounds,eq:supp-full-sample-nuisance-rates} and
\cref{lem:supp-independence-relative-remainder}.
\Cref{sec:supp-binary-minimax} verifies the same conditions for binary responses with continuous $Z$.

\subsection{Verification of Example~\ref{ex:binary-continuous-z}}
\label{sec:supp-binary-minimax}

Fix $\beta\geq1$ and put $Q=\PCI$ and $\gamma=\gamma_n^\star$.
All bounds are uniform over $P\in\cP_n$.
For $P_Z$-almost every $z$, the four entries of the conditional joint
probability table differ from the products of their marginals by
$\pm\Cov_P(X,Y\mid Z=z)$. Thus the integrand in
\eqref{eq:extended-pearson-equality} is
\[
 D_z=\frac{\Cov_P(X,Y\mid Z=z)^2}
 {\prod_{J\in\{X,Y\}}p_J(z)(1-p_J(z))}
 =\operatorname{Corr}_P(X,Y\mid Z=z)^2.
\]

Given the folds, the training count in a cell $A$ is
$\ell\sim\operatorname{Bin}(N_k,p_A)$ with $N_k=n-|I_k|\asymp n$,
$p_A=P_Z(A)\asymp1/m$ and $m=\lfloor\sqrt n/\log n\rfloor$.
Given the folds and a positive count $\ell$, the cell mean \citep[Section~2.1]{CattaneoFarrell2013}
averages $\ell$ independent Bernoulli variables with mean within
$O(m^{-s})$ of $p_J(z)$ for $z\in A$ and has fourth central moment
$O(\ell^{-2})$. Thus, given the folds and $\ell$, the fourth moment of the
estimation error $\wh p_J(z)-p_J(z)$ is $O(m^{-4s}+1/[(\ell+1)(\ell+2)])$,
even for empty cells ($\ell=0$).
Shifting the binomial index by two gives, conditionally on the folds,
\[
 \E\frac1{(\ell+1)(\ell+2)}
 =\frac{\PP_P\{\operatorname{Bin}(N_k+2,p_A)\geq2\}}
 {(N_k+1)(N_k+2)p_A^2}\lesssim(m/n)^2.
\]
Integrating over $z$ gives, for fixed $s>1/2$,
\begin{equation}
 \EP\|\wh p_J-p_J\|_{L^4(P_Z)}^4
 \lesssim m^{-4s}+(m/n)^2=o(n^{-1}).
 \label{eq:supp-binary-cell-fourth-moment}
\end{equation}

The binary kernels identify the Bernoulli laws. The positive Fourier
coefficients in \eqref{eq:supp-detection-boundary-kernel} imply that
$k_Z$ is ISPD by Fourier uniqueness for finite signed measures.
Thus \Cref{ass:mu-kernels} holds. Identify the interaction space with
$\cH_Z$. Since $\mathsf C_{J\mid Z,P}(z)=p_J(z)(1-p_J(z))/0.24$,
\eqref{eq:gamma-conditional-factorization} gives
\[
 cT\preceq\Gamma_Q\preceq CT,\qquad T=\E[\phi_Z(Z)^{\otimes2}].
\]
The eigenvalues of $T$ are $(1+j^2)^{-1}$, $j\in\mathbb Z$.
Hence $\lambda_{j,Q}\asymp j^{-2}$ by the min--max principle.
With $d_j=d_{j,Q,\gamma}$ for $j=1,2$,
\eqref{eq:main-minimax-rates} and \Cref{lem:supp-source-spectral-effective-dimension} give
\begin{equation}
 d_1\asymp d_2^2\asymp\gamma^{-1/2}=n^{2/(4\beta+1)}\leq n^{2/5}.
 \label{eq:supp-binary-effective-dimension}
\end{equation}
For $w=w(Z)$ with $w(z)=\Gamma_{Q,\gamma}^{-1/2}\phi_Z(z)$,
the same operator comparison and the Fourier expansion give
\begin{equation}
 \begin{aligned}
 \opnorm{\E[w^{\otimes2}]}
 &=\opnorm{\Gamma_{Q,\gamma}^{-1/2}T\Gamma_{Q,\gamma}^{-1/2}}\lesssim1,\\
 \|w(z)\|^2
 &\lesssim\langle\phi_Z(z),(T+\gamma I)^{-1}\phi_Z(z)\rangle
 =\sum_{j\in\mathbb Z}\frac{1}{1+\gamma(1+j^2)}\lesssim d_1.
 \end{aligned}
 \label{eq:supp-binary-feature-bounds}
\end{equation}

For achievability, \Cref{prop:supp-source-spectral-raw-replacement}
and the proof of \Cref{thm:intrinsic-detection-phase-transition}\textup{\ref{item:minimax-achievability}}
reduce the problem to \eqref{eq:supp-signed-ridge-relative-nuisance-rates}.
Let $\E_k$ condition on $\mathscr A_n$ and the training observations
outside $I_k$. For $i\in I_k$, take $r_i$ and $V_i$ from either row below.
\[
 \begin{aligned}
 \wh\Psi_i-\Psi_P(O_i)&=r_i\phi_Z(Z_i),
 &V_i&=w(Z_i),\\
 \wh\Phi_{\Gamma,i}-\Phi_{\Gamma,P}^{\mathrm{orc}}(O_i)
 &=r_i\phi_Z(Z_i)^{\otimes2},
 &V_i&=w(Z_i)^{\otimes2}/d_2.
 \end{aligned}
\]
Suppress $i$. In the score expansions underlying
\eqrefs{eq:supp-pointwise-score-error-bound,eq:supp-direct-covariance-decomposition},
the terms of first order in the estimation errors have mean zero given
$Z$ and the training data. Since $p(1-p)$ is Lipschitz
on $[0,1]$, \eqrefs{eq:supp-cross-fitted-covariance-bias,eq:supp-boundary-covariance-normalizer}
give $r^2+|\E_k[r\mid Z]|\lesssim\sum_J|\wh p_J(Z)-p_J(Z)|^2$.
Thus \eqref{eq:supp-binary-cell-fourth-moment} and Cauchy--Schwarz give
\begin{equation}
 \EP[r^2]=o(n^{-1/2}),\qquad
 \EP[(\E_k[r\mid Z])^2]=o(n^{-1}).
 \label{eq:supp-binary-coefficient-moments}
\end{equation}

Write $V=w\otimes u$ with $u=1$ or $w/d_2$.
By \eqrefs{eq:supp-binary-effective-dimension,eq:supp-binary-feature-bounds},
$\sup_z\|u(z)\|\lesssim1$, so $V^{\otimes2}\preceq Cw^{\otimes2}\boxtimes I$ and
\begin{equation}
 \sup_z\|V(z)\|^2\lesssim d_1,\qquad
 \sup_{\|v\|=1}\E\langle v,V\rangle^2\lesssim1.
 \label{eq:supp-binary-common-feature-bounds}
\end{equation}
Since the held-out $Z$ has law $P_Z$ under $\E_k$,
$\|\E_k[rV]\|^2\lesssim\E_k[(\E_k[r\mid Z])^2]$ by Cauchy--Schwarz in
each unit direction. The observations in $I_k$ are conditionally i.i.d.,
so \eqrefs{eq:supp-binary-coefficient-moments,eq:supp-binary-common-feature-bounds} give
\[
 \begin{aligned}
 \EP\left[\left\|\frac1{\sqrt n}\sum_{i\in I_k}r_iV_i\right\|^2
 +\frac1n\sum_{i\in I_k}\|r_iV_i\|^2\right]
 &\leq 2\EP\|rV\|^2+n\EP\|\E_k[rV]\|^2\\
 &\lesssim d_1\EP[r^2]+n\EP[(\E_k[r\mid Z])^2]=o(1).
 \end{aligned}
\]
Since $K$ is fixed, we apply Cauchy--Schwarz across folds and then Markov's inequality.
The bound for the interaction score gives $\|S_{e,n,P}\|^2+r_{e,n,P}^2=o_P(1)$ in
\eqref{eq:supp-aggregate-score-errors}. By \eqref{eq:supp-covariance-remainder-definition},
the bound for the orthogonal covariance score gives
\[
 \frac{d_1}{d_2}\opnorm{\Gamma_{Q,\gamma}^{-1/2}\mathsf R_{\Gamma,n,P}\Gamma_{Q,\gamma}^{-1/2}}
 \leq\frac{d_1}{\sqrt n}\HSnorm{\frac1{\sqrt n}\sum_{i=1}^n r_iV_i}
 =o_P(1)
\]
since $d_1/\sqrt n\lesssim n^{-1/10}$ by \eqref{eq:supp-binary-effective-dimension}.
The lower bound follows from \Cref{thm:intrinsic-detection-phase-transition}\textup{\ref{item:minimax-converse}}
even for a singleton reference class. By \eqref{eq:extended-pearson-equality},
the separation rate for the $L^2(P_Z)$ norm of the conditional correlation
is $\sqrt{\rho_n^\star}=n^{-2/5}$ at $\beta=1$.

\section{Simulation details}
\label{sec:supp-additional-numerical-details}

For the kernel score tests, we use five-fold cross-fitting when
estimating conditional moments. In \Cref{sec:numerical-illustration},
IRIS uses $\wh\gamma_n=n^{-1/4}\|\wh\Gamma_n\|_{\mathrm{HS}}$ except in
\Cref{sec:main-sim-boundary}, where it uses $\gamma_n^\star$ from
\Cref{ex:binary-continuous-z} and Fixed uses $\gamma=1$.
We apply the eigenvalue floor at $\wh\gamma_n/2$ only in
\Cref{sec:main-sim-comparison,sec:epilepsy-eeg}.
We use $4{,}999$ Gaussian multiplier draws per
dataset in \Cref{sec:supp-null-calibration,sec:supp-local-power,sec:supp-detection-boundary}
and $1{,}999$ in \Cref{sec:supp-gaussian-comparison,sec:supp-orthogonal-covariance-simulation}.
As in \Cref{sec:numerical-illustration}, $B$ counts resampled statistics
at least as large as the observed statistic.

\subsection{Null calibration}
\label{sec:supp-null-calibration}

For the categorical designs in \Cref{sec:main-sim-null}, write $Q=\PCI$.
With unscaled Dirac kernels, stratum $z$ contributes $r_z-1$ eigenvalues
$\lambda_z=1/(4r_z)$. When $r_0=r_1=r$, all $L=2(r-1)$ positive
filtered eigenvalues equal $\tau=\lambda_0/(\lambda_0+\gamma_n)$, so
\[
 \kappa_{n,Q}=L^{-1/2},\qquad
 Q_{n,Q}\overset{d}{=}\frac{\chi_L^2-L}{\sqrt{2L}}.
\]

\begin{figure}[!htb]
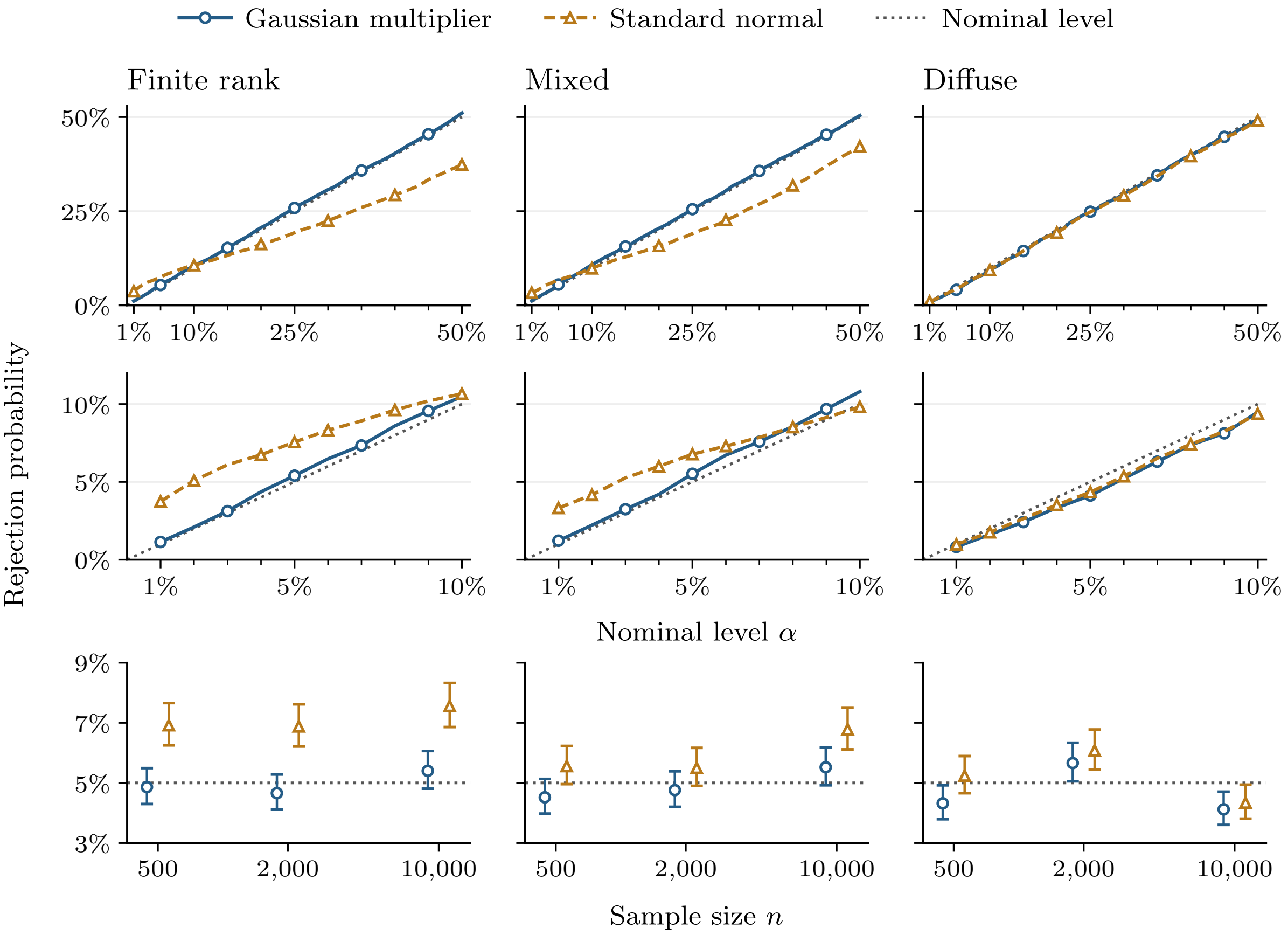

 \centering
 \KnownCalibrationFigure
 \caption{Null rejection rates with known conditional moments. The top two
 rows use $n=10{,}000$. The bottom row shows size at $5\%$ with pointwise
 $95\%$ Wilson intervals.}
 \label{fig:supp-null-calibration}
\end{figure}

For each sample size and design, the tests with estimated and known
conditional moments use the same $5{,}000$ independent samples, with
random folds of equal size.
Within each training stratum, the relative frequencies $p$ give the
fitted Dirac CME and $\diag(p)-pp^\top$ the fitted covariance.
The test with known conditional moments uses them in both scores.
Each test computes its own empirical reference covariance
\eqref{eq:reference-covariance-estimator}, ridge and pair scale.

\Cref{fig:main-null-calibration,fig:supp-null-calibration} compare
the two calibrations for $\alpha\in\{0.01,0.02,\ldots,0.50\}$.
With known conditional moments, standard-normal critical values still
gave rejection rates of $7.56\%$ and $6.78\%$ in the finite-rank and
mixed designs, respectively, at $n=10{,}000$ and the nominal $5\%$ level.

\subsection{Local power}
\label{sec:supp-local-power}

We retain the mixed and diffuse reference laws of
\Cref{sec:supp-null-calibration}. With $p_z=Q(Z=z)=1/2$, set
\begin{equation}
 \gamma_n\coloneqq n^{-1/4}\|\Gamma_Q\|_{\mathrm{HS}},\qquad
 \tau_z\coloneqq\frac{\lambda_z}{\lambda_z+\gamma_n},\qquad
 \sigma^2\coloneqq\sum_{z=0}^1(r_z-1)\tau_z^2 .
 \label{eq:supp-local-power-allocation}
\end{equation}
To generate $P_{\Delta,w}$, we use the response law in
\eqref{eq:main-binary-response} with $w_0=w$, $w_1=1-w$, and
\begin{equation}
 \theta_z^2=\frac{w_z\,\Delta\,\sigma}
  {p_z\tau_z\sqrt N},\qquad \theta_z\geq0 .
 \label{eq:supp-local-power-density}
\end{equation}
These alternatives preserve both conditional marginals.
Since $Y^2=1$ and the law of $(X,Z)$ is fixed, the scale at the
population ridge remains $\sigma$. The resulting signal is
\begin{equation}
 \Dfun{\gamma_n}{P_{\Delta,w}}=\sum_{z=0}^1 p_z\tau_z\theta_z^2
 =\frac{\Delta\,\sigma}{\sqrt N} .
 \label{eq:supp-local-power-calibration}
\end{equation}
At the population ridge in \eqref{eq:supp-local-power-allocation},
we evaluate $c_{n,P}(0.95)$ and $\PP_G(Q_{n,P}^{\mathrm{loc}}>c_{n,P}(0.95))$
by Fourier inversion of the central and local comparison laws,
respectively.

\begin{figure}[!htb]
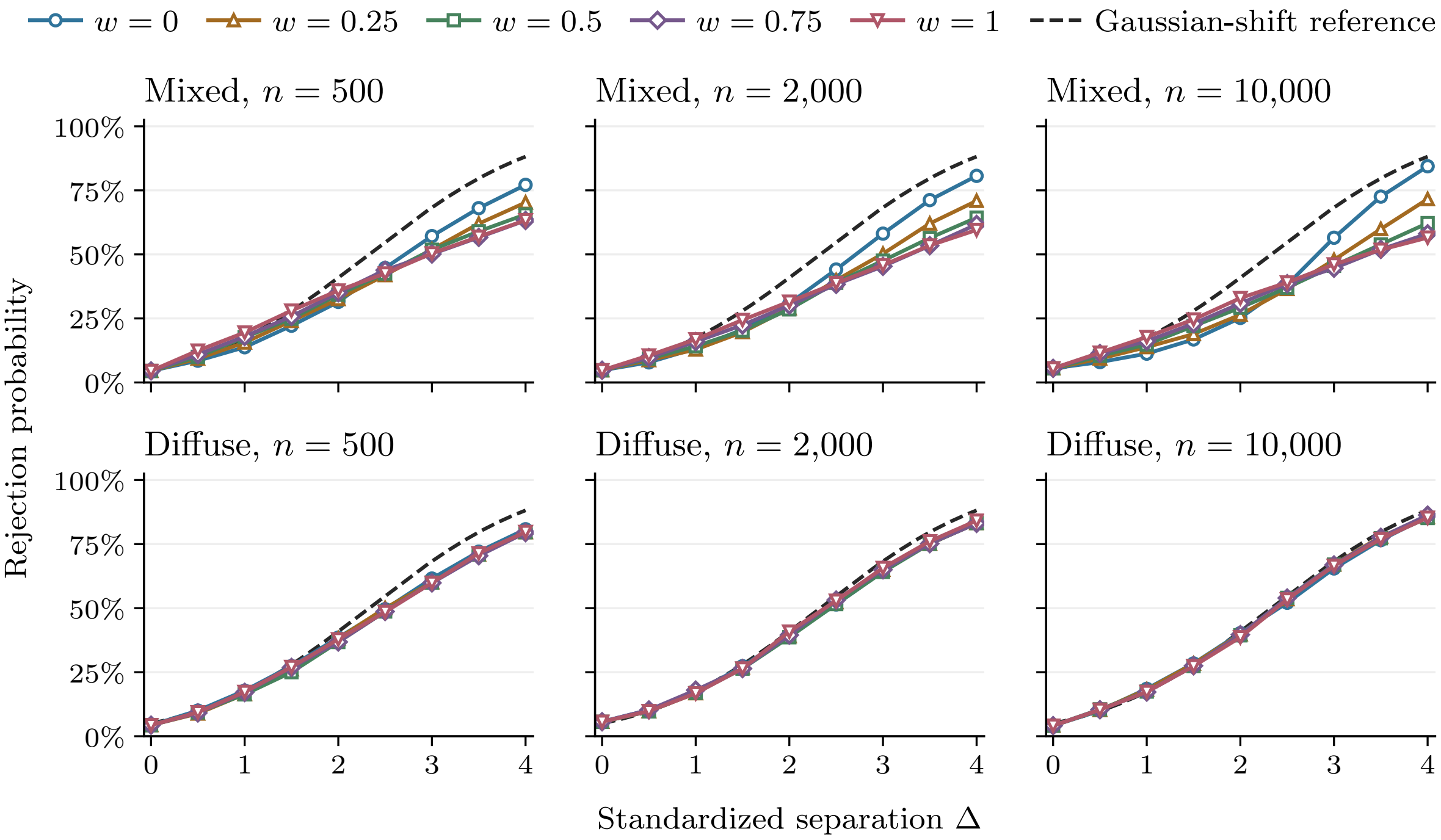

 \centering
 \KnownPowerFigure
 \caption{Local power of the $5\%$ multiplier test with known conditional
 moments. The dashed curve shows the Gaussian-shift reference
 $1-\Phi(z_{0.95}-\Delta/\sqrt{2})$.}
 \label{fig:supp-binary-local-power}
\end{figure}

Both tests use the same samples. At $\Delta=0$, we use all $5{,}000$
null replications from \Cref{sec:supp-null-calibration}. Each alternative
reuses $(X_i,Z_i)$, the folds and the uniform draws for generating $Y_i$
from the first $2{,}000$ replications. For each multiplier draw, we set
$\xi_i=Y_i\epsilon_i$, with
$\epsilon_1,\ldots,\epsilon_n\overset{\mathrm{i.i.d.}}{\sim}N(0,1)$
shared across paired settings.

In the mixed design at $n=10{,}000$, the test with known conditional moments also had
higher power for $w=1$ than for $w=0$ at $\Delta=2$ and lower power
at $\Delta=4$ (\Cref{fig:supp-binary-local-power}).
Across the $120$ diffuse alternatives in \Cref{fig:main-power-curves},
the mean absolute differences from empirical power with estimated moments
were $0.95$ percentage points for the quadratic approximation and $2.19$
for the Gaussian shift.

\subsection{Detection boundary}
\label{sec:supp-detection-boundary}

In \Cref{sec:main-sim-boundary}, both conditional margins given $Z=z$
are Bernoulli with success probability $p(z)=0.4+0.2\,\mathds{1}\{z\geq1/2\}$.
The density ratio relative to the CI reference law $Q$ is
\begin{equation}
 \frac{\mathrm{d}P_{\rho,\beta}}{\mathrm{d}Q}(x,y,z)
 =1+h_{\rho,\beta}(z)\frac{(x-p(z))(y-p(z))}{0.24}.
 \label{eq:supp-detection-boundary-density}
\end{equation}
We use $k_X(u,v)=k_Y(u,v)=uv/0.24$ and the circle kernel
\begin{equation}
 k_Z(z,z')=\pi\frac{e^{-2\pi d}+e^{-2\pi(1-d)}}{1-e^{-2\pi}}
 =1+2\sum_{j\geq1}\lambda_j\cos(2\pi j(z-z')),
 \label{eq:supp-detection-boundary-kernel}
\end{equation}
where $d=\min(|z-z'|,1-|z-z'|)$ and $\lambda_j=(1+j^2)^{-1}$ is the
reference eigenvalue for both the sine and cosine at frequency $j$.

Set $h_{0,\beta}\coloneqq 0$. For $\rho>0$, choose
$J$ with $\lambda_J^\beta\geq\rho\geq\lambda_{J+1}^\beta$ and set
\begin{equation}
 h_{\rho,\beta}\coloneqq\sqrt{\rho t}\,f_J+\sqrt{\rho(1-t)}\,f_{J+1},
 \qquad
 t\coloneqq\frac{\lambda_{J+1}^{-\beta}-\rho^{-1}}
         {\lambda_{J+1}^{-\beta}-\lambda_J^{-\beta}},
 \quad f_j(z)\coloneqq\sqrt{2}\cos(2\pi jz).
 \label{eq:supp-detection-boundary-signal}
\end{equation}
Then $\|h_{\rho,\beta}\|_{L^2}^2=\rho$ and
$\rho\{t\lambda_J^{-\beta}+(1-t)\lambda_{J+1}^{-\beta}\}=1$. Since
$\|h_{\rho,\beta}\|_\infty\leq2\sqrt{\rho}$, the density ratio is at least
$1-3\sqrt{\rho}\geq0.1$ for $\rho\leq0.09$.

For $\beta\in\{1,3/2,2\}$ and $n\in\{1{,}024,\,2{,}401,\,4{,}096,\,6{,}400,\,10{,}000\}$,
we simulate the null and a grid of alternatives with $0<\rho\leq0.09$.
The grid combines multiples of the theoretical separation rates
$n^{-4\beta/(4\beta+1)}$ and $n^{-\beta/(\beta+1)}$ with four fixed values.
The replication code gives the full grid. For each $(n,\beta)$, we use
$2{,}000$ independent replications with common random numbers across
methods and separations.

We compute the cross-fitted cell means $\wh p_{J,i}$ as in
\Cref{ex:binary-continuous-z}, separately on $[0,1/2)$ and $[1/2,1)$.
For the score in \eqref{eq:reference-covariance-estimator}, the scalar factors are
\begin{equation}
 \wh{\mathsf C}_{J,i}=\frac{\wh p_{J,i}(1-\wh p_{J,i})}{0.24},
 \qquad \wh{\mathsf S}_{J,i}=\frac{(J_i-\wh p_{J,i})^2}{0.24},
 \qquad J\in\{X,Y\}.
 \label{eq:supp-boundary-covariance-normalizer}
\end{equation}

For each method and $(n,\beta)$, we estimate $\wh\rho_{50}$ by fitting
isotonic regression to the rejection rates at positive $\rho$ and
interpolating linearly in $\log\rho$. For each method and $\beta$,
we regress $\log\wh\rho_{50}$ on $\log n$ across all five sample sizes.

At the nominal $5\%$ level, null rejection rates for IRIS
ranged from $4.25\%$ to $5.95\%$.

\subsection{Size and power in the Gaussian-mixture comparison}
\label{sec:supp-gaussian-comparison}

For each $(n,q)$ in \Cref{sec:main-sim-comparison}, we generate
$1{,}000$ null samples shared across all three values of $k$ and
$1{,}000$ alternative samples at $\rho=2/25$ for each $k\in\{1/2,1,2\}$.
Given $Z=z$, the ranks $U=F_z(X)$ and $V=F_z(Y)$
have joint density $1+\sqrt{\rho}\,h_k(u)h_k(v)$ on $[0,1]^2$.
At $k=1$, the ranks are uncorrelated since
$\Cov(U,V\mid Z=z)=\sqrt{\rho}\{\int_0^1 u h_1(u)\,\mathrm{d}u\}^2=0$.

Let $m_J\coloneqq\operatorname{med}\{\|J_i-J_j\|:1\leq i<j\leq n\}$
for $J\in\{X,Y,Z\}$. IRIS and Unnorm share the Gaussian kernels
$\exp(-\|u-v\|^2/m_J^2)$, fitted CMEs and multiplier draws. We estimate
the CMEs and conditional second moments by kernel ridge regression.

For IRIS, we compute the ridge from the full covariance estimate
\eqref{eq:reference-covariance-estimator}. We increase the projection rank through
$1{,}024$, $2{,}048$, $4{,}096$, $5{,}120$, $6{,}144$ and $8{,}192$
until the bounds on $B$ determine the $5\%$ decision or we reach the cap.
We compute the $p$-value from the approximation at the stopping rank.

For known moments at $n=400$ and $q=4$, we keep the same null samples,
bandwidths and multipliers. We recompute the covariance and ridge with
analytic CMEs and $128$-point Gauss--Hermite quadrature per component
for second moments, capping the rank at $4{,}096$.

\begin{figure}[!b]
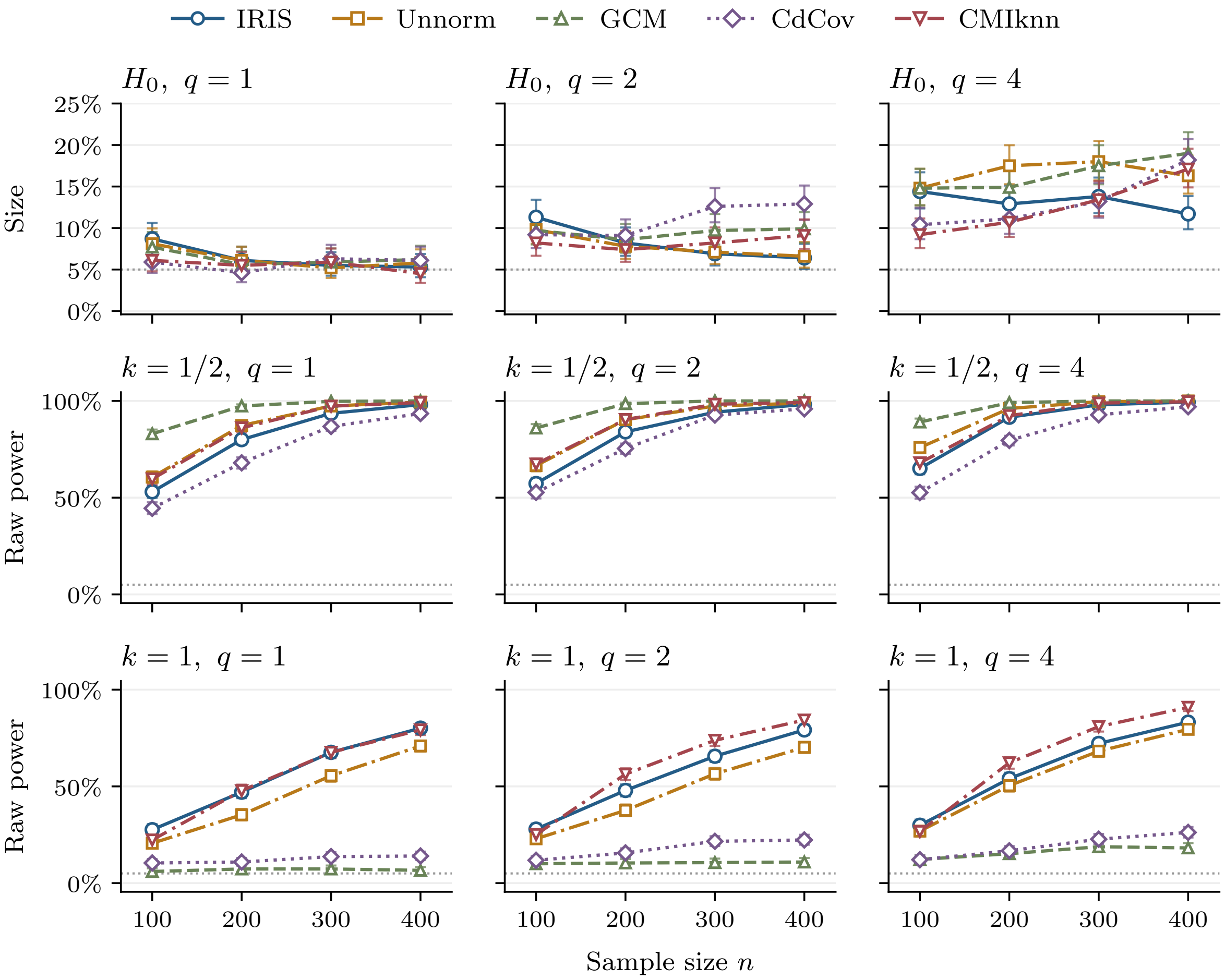

 \centering
 \RawPowerFigure
 \caption{Size and raw power at the nominal $5\%$ level ($\rho=2/25$ under
 the alternatives) with pointwise $95\%$ Wilson intervals.}
 \label{fig:supp-gaussian-additional-raw}
\end{figure}

For GCM, we use \texttt{GeneralisedCovarianceMeasure} 0.2.0 with its
default XGBoost regression (\texttt{xgboost} 1.7.11.1).
Our accelerated implementations of CdCov and CMIknn follow
\texttt{cdcsis} 2.0.5 and \texttt{Tigramite} 5.2.10.1, respectively.

CdCov uses $1{,}999$ local bootstrap draws and a Gaussian kernel with bandwidths
\[
 \frac{\operatorname{med}\{|Z_{ij}-Z_{\ell j}|:1\leq i<\ell\leq n\}}
 {\sqrt2\,\Phi^{-1}(0.75)}\,n^{-1/7},\qquad j=1,2,3.
\]
CMIknn uses the default rank transformation, $0.2n$ neighbors for
estimation and five neighbors in $Z$ for each of $1{,}999$ restricted shuffles of $Y$.
The four resampling tests reject at $p\leq0.05$ ($B\leq99$).

To adjust for size, we use the 50th smallest null $p$-value as the cutoff
for each method and $(n,q)$. We reject below the cutoff and weight ties
to give $50$ expected null rejections. We estimate power by averaging
the rejection probabilities over the $1{,}000$ samples at each $k$.

For the percentile intervals in \Cref{fig:main-gaussian-comparison},
we resample null and alternative datasets separately, keeping the five
tests paired and recalculating the cutoffs and tie weights in each resample.
With samples and multipliers fixed, the projection bounds preserved the
sign of the estimated size-adjusted power difference between IRIS and
Unnorm in all $24$ plotted settings.

\phantomsection\label{subsec:supp-gaussian-additional-comparison}
\Cref{fig:supp-gaussian-additional-raw} shows raw power. At $n=400$,
$q=4$ and $k=1$, the estimates were $83.2\%$ for IRIS and $90.9\%$
for CMIknn.

\FloatBarrier
\subsection{Orthogonal and plug-in covariance estimation}
\label{sec:supp-orthogonal-covariance-simulation}

We compare orthogonal and plug-in estimators of the reference covariance
using the same interaction scores, ridge and multiplier draws.
The conditional means are known, so we generate the residuals $R_J=J-\E[J\mid Z]$
directly for $J\in\{X,Y\}$.

Let $Z\sim\operatorname{Unif}([0,1]^3)$, $t(z)=2\pi(z_1+z_2+z_3)$ and
$v(z)=1-\tfrac12\cos(2t(z))$. Write $g_z$ and $G_z$ for the density and
cdf of $N(0,v(z))$. For $|\theta|\leq1$, the joint density of
$(R_X,R_Y)$ given $Z=z$ is
\begin{equation}
 g_z(r_X)g_z(r_Y)\bigl[1+\theta\cos(t(z)-\omega)
 \{2G_z(r_X)-1\}\{2G_z(r_Y)-1\}\bigr].
 \label{eq:supp-gaussian-design-sign-law}
\end{equation}
Both conditional marginals have density $g_z$, and CI holds at $\theta=0$.
Gaussian integration by parts gives $\Cov(X,Y\mid Z)=\theta v(Z)\cos(t(Z)-\omega)/\pi$,
which averages to zero at every phase $\omega$ since $t(Z)$ modulo $2\pi$ is uniform.

In this experiment we use the unbounded linear kernels $k_X(u,v)=k_Y(u,v)=uv$.
The conditional covariance operators then reduce to scalar variances, so we can
express the bias of each covariance score directly in terms of variance estimation errors.
With $\phi(z)=\sqrt2\{\cos(t(z)),\sin(t(z))\}^{\top}$, the interaction score
$\Psi=\phi(Z)R_XR_Y$ has mean $\Sigma_\theta=\theta b_\omega$
and CI-reference covariance $\Gamma$, where
\[
 b_\omega=\frac{1}{4\pi\sqrt2}
 \begin{pmatrix}3\cos\omega\\5\sin\omega\end{pmatrix},\qquad
 \Gamma=\E[\phi(Z)\phi(Z)^\top v(Z)^2]=\diag(5/8,13/8).
\]

We fit separate ridge regressions of $R_X^2$ and $R_Y^2$ on an
unpenalized intercept and $\sqrt2\cos(2t(Z))$ (kernel eigenvalue $16/49$).
For each held-out fold, we draw nested training samples from the remaining observations.
The training sample sizes are
$m=m(n,q)=\min(\lfloor0.8n\rfloor,\lceil2n^q\rceil)$ for $q\in\{0.5,1\}$.
We clip the cross-fitted variances $\wh v_{J,i}$ to $[0.05,2]$.
The plug-in estimator averages $\phi(Z_i)\phi(Z_i)^\top\wh v_{X,i}\wh v_{Y,i}$
and the orthogonal estimator averages the scores in \eqref{eq:reference-covariance-estimator}.

Let $\mathscr F$ be generated by the held-out $Z$, fold allocation and
both training sets, including their indices. Then $\E[R_J^2\mid\mathscr F]=v(Z)$.
With $e_J=\wh v_J-v(Z)$, the conditional biases of the plug-in and
orthogonal scores, up to the common factor $\phi(Z)\phi(Z)^\top$, are
\begin{equation}
\begin{aligned}
 \wh v_X\wh v_Y-v(Z)^2
 &=v(Z)(e_X+e_Y)+e_Xe_Y,\\
 \E[R_X^2\wh v_Y+\wh v_XR_Y^2
       -\wh v_X\wh v_Y\mid\mathscr F]-v(Z)^2
 &=-e_Xe_Y.
\end{aligned}
\label{eq:supp-orthogonal-covariance-bias}
\end{equation}
Orthogonalization removes the first-order terms. For
$s=\{1+(49/16)m^{-1/2}\}^{-1}$, the population ridge regressions
for the two conditional variances both yield
$1-\tfrac{s}{2}\cos(2t(Z))$, giving
\[
 \Gamma_{\mathrm{plugin}}^{\mathrm{pop}}-\Gamma
 =\frac{1-s}{8}\diag(3-s,-5-s),\qquad
 \Gamma_{\mathrm{orth}}^{\mathrm{pop}}-\Gamma
 =-\frac{(1-s)^2}{8}I.
\]
We set $\gamma=0.0625$ and, for each $\omega\in\{0,\pi/4,\pi/2\}$, choose
$\tau_\omega$ in $\theta_n=\tau_\omega/\sqrt n$ to target $50\%$ limiting
power at the $5\%$ level under normalization by $\Gamma$.
For $\theta_n\ne0$ and positive definite $\mathsf M$, define the ridge
signal and its relative bias by
\begin{equation}
 D_{\gamma,\theta_n}(\mathsf M)
 \coloneqq \Sigma_{\theta_n}^{\top}(\mathsf M+\gamma {I})^{-1}\Sigma_{\theta_n},\quad
 \text{relative bias (\%)}
 \coloneqq 100\left\{\frac{D_{\gamma,\theta_n}(\mathsf M)}{D_{\gamma,\theta_n}(\Gamma)}-1\right\}.
 \label{eq:supp-population-ridge-discrepancy}
\end{equation}
The plug-in fit overestimates the reference variance in the cosine
direction and underestimates it in the sine direction. For any $\gamma>0$,
this attenuates the signal at $\omega=0$ and inflates it at $\omega=\pi/2$.

For each $n\in\{500,1{,}000,2{,}000\}$ and $q$, we use $1{,}000$ common
null samples and $1{,}000$ alternative samples per phase. All phases share
covariates, squared residuals and training indices, hence the same variance fits.

Estimated power was higher with orthogonal than with plug-in normalization
at $\omega=0$ and lower at $\omega=\pi/2$, consistent with the direction
of the plug-in bias (\Cref{tab:supp-orthogonal-rejection}).
At all three simulated phases, the population-fitted ridge signal was closer to
$D_{\gamma,\theta_n}(\Gamma)$ under orthogonal normalization (\Cref{fig:supp-orthogonal-population}).

\begingroup
\setlength{\intextsep}{5pt}
\begin{figure}[!htb]
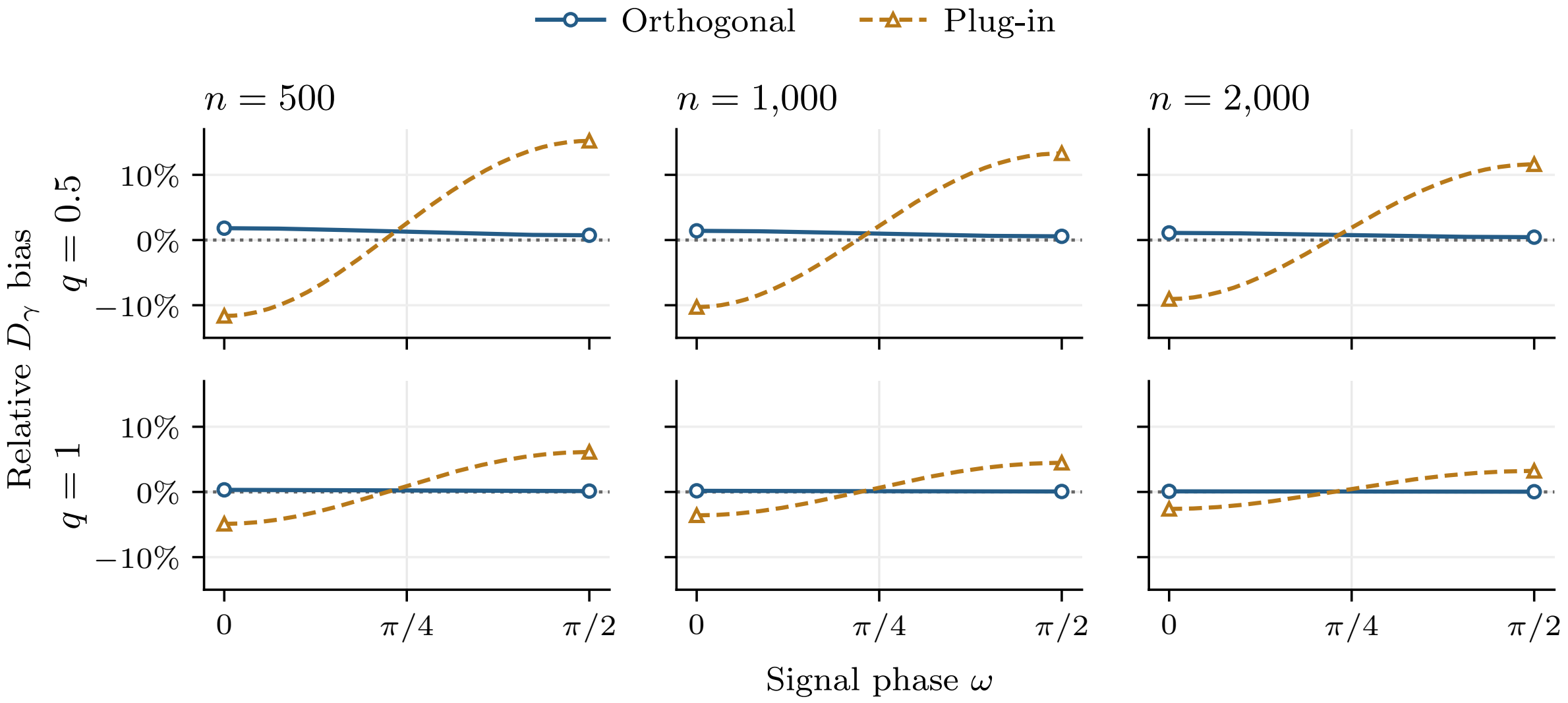

 \centering
 \PopulationBiasFigure
 \caption{Exact relative bias of the ridge signal computed with covariance
 matrices derived from the population regression fits.
 The labels mark the three simulated phases.}
 \label{fig:supp-orthogonal-population}
\end{figure}

\begin{table}[!htb]
 \centering
 \caption{Null rejection rates and power (\%) at the nominal $5\%$ level}
 \label{tab:supp-orthogonal-rejection}
 \resizebox{\linewidth}{!}{%
 \fontsize{9}{11.75}\selectfont
 \setlength{\tabcolsep}{1.48pt}%
 \begin{tabular*}{\dimexpr\linewidth*18/17\relax}{@{\extracolsep{\fill}}cr*{2}{r}*{3}{rrr}@{}}
 \toprule
 & & \multicolumn{2}{c}{Null} & \multicolumn{3}{c}{$\omega=0$}
 & \multicolumn{3}{c}{$\omega=\pi/4$} & \multicolumn{3}{c}{$\omega=\pi/2$}\\
 \cmidrule(lr){3-4}\cmidrule(lr){5-7}\cmidrule(lr){8-10}\cmidrule(l){11-13}
 $q$ & $n$ & O & P & O & P & \multicolumn{1}{c}{Diff. (SE)}
 & O & P & \multicolumn{1}{c}{Diff. (SE)} & O & P & \multicolumn{1}{c}{Diff. (SE)}\\
 \midrule
0.5 & 500 & 4.0 & 4.3 & 53.1 & 47.1 & $+6.0\,(0.79)$ & 53.0 & 51.6 & $+1.4\,(0.71)$ & 51.5 & 56.4 & $-4.9\,(0.70)$ \\
 & 1,000 & 4.2 & 4.3 & 50.0 & 44.0 & $+6.0\,(0.78)$ & 50.9 & 50.3 & $+0.6\,(0.60)$ & 51.5 & 54.8 & $-3.3\,(0.57)$ \\
 & 2,000 & 5.5 & 5.7 & 49.5 & 44.2 & $+5.3\,(0.72)$ & 48.4 & 48.6 & $-0.2\,(0.60)$ & 48.5 & 51.4 & $-2.9\,(0.57)$ \\
\addlinespace[3pt]
1 & 500 & 3.9 & 3.8 & 53.3 & 51.0 & $+2.3\,(0.49)$ & 52.4 & 52.0 & $+0.4\,(0.40)$ & 52.1 & 54.2 & $-2.1\,(0.50)$ \\
 & 1,000 & 4.1 & 4.1 & 49.9 & 47.8 & $+2.1\,(0.53)$ & 50.9 & 50.5 & $+0.4\,(0.37)$ & 51.7 & 53.2 & $-1.5\,(0.43)$ \\
 & 2,000 & 5.5 & 5.7 & 49.2 & 47.9 & $+1.3\,(0.41)$ & 48.3 & 48.6 & $-0.3\,(0.41)$ & 48.6 & 49.4 & $-0.8\,(0.35)$ \\
 \bottomrule
 \end{tabular*}}\par
 \vspace{2bp}
 \resizebox{\linewidth}{!}{%
 \begin{minipage}{\dimexpr\linewidth*20/19\relax}
 \fontsize{10}{12.21}\selectfont
 O and P denote orthogonal and plug-in normalization. Power differences
 (O minus P) and their paired Monte Carlo standard errors are in
 percentage points. Each estimate uses $1{,}000$ replications.
 \end{minipage}}
\end{table}
\FloatBarrier
\endgroup

\end{supplementformat}
\endgroup

\begingroup
\setlength{\bibsep}{3pt}
\renewcommand{\refname}{References for the Supplementary Material}

\endgroup

\end{bibunit}

\end{document}